\documentclass[
aps,%
12pt,%
final,%
notitlepage,%
oneside,%
onecolumn,%
nobibnotes,%
nofootinbib,%
superscriptaddress,%
noshowpacs,%
centertags]%
{revtex4}

\onelinecaptionsfalse
\captionstyle{flushleft}

\renewcommand{\refitem}[1]{}

\usepackage{graphicx}
\usepackage{float}
\usepackage{color}
\usepackage{aas_macros}

\usepackage[section]{placeins}
\usepackage{flafter}

\def\la{\mathrel{\mathchoice {\vcenter{\offinterlineskip\halign{\hfil
$\displaystyle##$\hfil\cr<\cr\sim\cr}}}
{\vcenter{\offinterlineskip\halign{\hfil$\textstyle##$\hfil\cr
<\cr\sim\cr}}}
{\vcenter{\offinterlineskip\halign{\hfil$\scriptstyle##$\hfil\cr
<\cr\sim\cr}}}
{\vcenter{\offinterlineskip\halign{\hfil$\scriptscriptstyle##$\hfil\cr
<\cr\sim\cr}}}}}

\def\arcsec{\hbox{$^{\prime\prime}$}}
\def\utw{\smash{\rlap{\lower5pt\hbox{$\sim$}}}}
\def\udtw{\smash{\rlap{\lower6pt\hbox{$\approx$}}}}

\def\diameter{{\ifmmode\mathchoice
{\ooalign{\hfil\hbox{$\displaystyle/$}\hfil\crcr
{\hbox{$\displaystyle\mathchar"20D$}}}}
{\ooalign{\hfil\hbox{$\textstyle/$}\hfil\crcr
{\hbox{$\textstyle\mathchar"20D$}}}}
{\ooalign{\hfil\hbox{$\scriptstyle/$}\hfil\crcr
{\hbox{$\scriptstyle\mathchar"20D$}}}}
{\ooalign{\hfil\hbox{$\scriptscriptstyle/$}\hfil\crcr
{\hbox{$\scriptscriptstyle\mathchar"20D$}}}}
\else{\ooalign{\hfil/\hfil\crcr\mathhexbox20D}}%
\fi}}

\begin{document}



\title
{\bf
Studies of the Chemical Composition and Kinematics \\
of Massive Cores Showing Signs of Contraction
}

\vskip 2mm

\author{\firstname{L.~E.}~\surname{Pirogov}},
\email{pirogov@ipfran.ru}
\affiliation{%
Federal Research Center A.V. Gaponov-Grekhov Institute of Applied Physics of the Russian Academy of Sciences, Nizhny Novgorod, Russia}
\author{\firstname{S.~V.}~\surname{Salii}},
\affiliation{%
Ural Federal University, Yekaterinburg, Russia}
\author{\firstname{E.~M.}~\surname{Dombek}},
\affiliation{%
Federal Research Center A.V. Gaponov-Grekhov Institute of Applied Physics of the Russian Academy of Sciences, Nizhny Novgorod, Russia}
\author{\firstname{I.~I.}~\surname{Zinchenko}},
\affiliation{%
Federal Research Center A.V. Gaponov-Grekhov Institute of Applied Physics of the Russian Academy of Sciences, Nizhny Novgorod, Russia}
\author{\firstname{A.~F.}~\surname{Punanova}},
\affiliation{%
Onsala Space Observatory, Chalmers University of Technology, Sweden}

\vskip 3mm

\begin{abstract}

We present the results of an analysis of spectral observations at $\sim 1.2$~mm toward the massive star-forming regions G268.42--0.85, G328.567--0.535, and G340.969--1.022, which show signs of contraction.

The G268.42--0.85 and G328.567--0.535 regions each consist of two closely spaced cores, while G340.969--1.022 contains a single core. Assuming local thermodynamic equilibrium (LTE), we calculated column densities and fractional abundances of CH$_3$OH, c-C$_3$H$_2$, NO, SO$_2$, CCH, H$^{13}$CO$^+$, HCO, HN$^{13}$C, HNCO, SiO, SO, $^{34}$SO, H$_2$CS, HC$_3$N, HDCO, H$_2$CNH, and OCS near molecular emission peaks.
Chemical differentiation was found in G268.42--0.85: the G268.42~N core, with no signs of internal sources, exhibits enhanced abundances of NO, $^{34}$SO, SO$_2$, HNCO, and HDCO.
The G340.969--1.022 core displays enhanced abundances of methanol and SiO. The CH$_3$OH($11_0$--$10_1$~A$^+$) line emission within this core appears to be of a maser nature (a class~I methanol maser).
This line in other cores, as well as CH$_3$OH($5_2$--$4_1$~E), may contain both maser and thermal components. Gas density estimates for the cores from non-LTE modeling are $\sim 10^7$--$10^8$~cm$^{-3}$.

In G340.969--1.022, the SiO(6--5) line and several others exhibit high-velocity wings, indicating bipolar outflow. Analysis of the H$^{13}$CO$^+$(3--2) velocity maps revealed gradients from the southwestern edge toward the center of the G340.969--1.022 core ($\sim 5$~km/s/pc) and at the edges of the G268.42--0.85 cores ($\sim 4$~km/s/pc), possibly associated with gas inflow along filaments. In G268.42--0.85, the asymmetry of the optically thick HCO$^+$(3--2) profiles differs from that of HCO$^+$(1--0), suggesting gas kinematics that deviate from spherically symmetric contraction.

The cores are clearly at different evolutionary stages: G268.42~N appears to be at an early stage, G340.969--1.022 would represent the next stage, and G268.42~S and G328.567--0.535 can be classified as being at later stages.

\vskip 2mm
\noindent{\it Keywords: star formation, molecular clouds,
dense cores, molecular lines, chemical composition, gas kinematics}

\end{abstract}

\maketitle

\section{Introduction}

Despite the growing volume of observational data and results of numerical simulations, the scenario for the formation of high-mass stars remains a subject of debate (see, e.g., \cite{Tan14, Motte18, Beuther25}). Massive stars ($\gtrsim 8~M_{\odot}$) form within clusters and evolve significantly faster than the isolated, solar-mass stars located closer to us, for which the evolutionary scenario is, in general, well established \cite{Shu87}. From the very early stages of their evolution, massive stars begin to interact actively with their parent molecular-dust core, altering its chemical composition and influencing its structure and kinematics. This greatly complicates both the comparison with theoretical models and the classification of objects into specific evolutionary stages.

During the early phases of evolution, a protostellar core undergoes contraction driven by its own gravity. Various theoretical models, such as the model of a contracting, quasi-equilibrium turbulent core \cite{MT03} or the model of global, hierarchical collapse of a non-equilibrium core \cite{Vazquez19}, employ different radial profiles for the contraction velocity to describe this process.

Contracting cores can be identified by a characteristic ``blue'' asymmetry in the profiles of optically thick spectral lines, in contrast to symmetric optically thin line profiles (see, e.g., \cite{Evans99}). Spectral lines of the HCO$^+$ molecule serve as an effective indicator of gas contraction (see, e.g., \cite{Jack19}). Information on the radial profiles of contraction velocity can be obtained by fitting model-based profiles to observed spectral maps and adjusting the velocity profile parameters accordingly, though this procedure may yield ambiguous results. In \cite{PZ21,Pir23,Pir24}, radial contraction velocity profiles were derived using a novel method that compares the HCO$^+$(1--0) and H$^{13}$CO$^+$(1--0) spectral maps calculated within a spherically symmetric model with observed ones in selected cores associated with regions of massive star formation. The results indicate that the velocity depends only weakly on radial distance, suggesting that a model of a globally collapsing non-equilibrium core is a more plausible scenario.

Infrared continuum observations show that many cores where massive stars form are associated with junctions of intersecting molecular-dust filaments, known as ``hub-filament systems'' (HFS; see, e.g., \cite{Myers09, Motte18, Kumar20}). These structures exhibit enhanced density and often possess a non-spherical morphology. Non-isotropic accretion of material can occur along these filaments toward the HFS and the cores themselves. Within the cores, systematic motions such as non-isotropic contraction, rotation, or bipolar outflows may also occur and are not accounted for in spherically symmetric models. Failing to consider these factors can bias estimates derived from models that assume purely radial gas motions.

One of the objectives of this study is to investigate the structure and kinematics of selected massive cores by analyzing observational data in various molecular lines, including HCO$^+$(3--2) and H$^{13}$CO$^+$(3--2). These data offer higher angular resolution than previously available sets, facilitating the selection of an appropriate model for subsequent numerical simulations.

A second objective is to examine and compare the chemical composition of the cores. At certain stages in the evolution of a young, high-mass star, the chemical composition can become enriched due to the evaporation of molecules from the surfaces of dust grains. This analysis is crucial for assessing the evolutionary stage of the regions under study.

This work investigates three regions of massive star formation that exhibit a ``blue'' asymmetry in their HCO$^+$(1--0) lines. Previously, for two of these objects, estimates of the radial profiles of the contraction velocity were obtained based on an analysis using a spherically symmetric model \cite{Pir23,Pir24}.

The paper is structured as follows.
Section~\ref{sec:sources} provides a description of the objects under study.
Section~\ref{sec:observations} details the observations.
The observational results, including a description of the obtained molecular line maps and line parameters, are presented in Section~\ref{sec:obsresults}.
The physical parameters of the cores, estimates of their chemical composition, and the results of the analysis of methanol lines are given in Section~\ref{sec:physpar}.
The kinematic properties of the cores are discussed in Section~\ref{sec:kinematics}.
A discussion of the results is provided in Section~\ref{sec:discussion}.
The conclusions are presented in Section~\ref{sec:conclusions}.

\section{Objects of Research}
\label{sec:sources}

The MALT90 spectral survey \cite{Jack13, Rath16}, conducted in the 3-mm wavelength range, examined a representative sample of massive cores from the ATLASGAL catalog \cite{ATLASGAL} associated with various stages of the formation of massive stars and stellar clusters. It was found that, among more than a thousand objects exhibiting significant HCO$^+$(1--0) emission, the majority display a ``blue'' asymmetry, which may be an indicator of infalling gas \cite{Jack19}.

In \cite{Pir24}, maps of HCO$^+$(1--0) and H$^{13}$CO$^+$(1--0) for five MALT90 cores were analyzed by comparing them with maps generated by a spherically symmetric model; the study concluded that these cores are likely undergoing global collapse.
A similar result was obtained for the region G268.42--0.85, which is not included in the MALT90 survey and where the HCO$^+$(1--0) lines also exhibit a ``blue'' asymmetry \cite{Pir23}.
However, the conclusions were based on observations of only a single rotational transition of each molecule. New observations in several molecular lines in the 1.2~mm range, including HCO$^+$(3--2), H$^{13}$CO$^+$(3--2), HCN(3--2), and CS(5--4) were conducted toward previously studied regions (G268.42--0.85 and G328.567--0.535), as well as the MALT90 object G340.969--1.022, where the asymmetry of the HCO$^+$(1--0) lines suggests possible contraction.
The coordinates of the central positions of the observed regions, distance estimates, and associations with other objects are presented in Table~\ref{table:list}.
A brief description of the observed regions is provided below.

\begin{table}[htbp]
\centering
\caption{List of sources}
\begin{tabular}{l|c|c|c|l}
\noalign{\hrule}\noalign{\smallskip}
Source         &$\alpha$(2000) &$\delta$(2000) & $D$   & Associations \\
                 &(hh:mm:ss)     &($^{\circ}:\,':\,''$)  & (kpc) & with other objects\\
\noalign{\hrule}\noalign{\smallskip}
G268.42--0.85    & 09 01 54.3    &--47 43 59.0  & 1.7~\cite{Getman19}   & IRAS 09002--4732 \\
G328.567--0.535  & 15 59 37.4    &--53 45 51.7  & 2.9~\cite{Urq22}      & IRAS 15557--5337, RCW99 \\
G340.969--1.022  & 16 54 57.0    &--45 09 04.0  & 2.2~\cite{Urq22}      & IRAS 16513--4504 \\
\noalign{\hrule}\noalign{\smallskip}
\end{tabular}
\label{table:list}
\end{table}

In the G268.42 region\footnote{Here and throughout, abbreviated names for the objects are used.}
the source IRAS 09002--4732 ($L \sim 5 \times 10^4 L_{\odot}$ \cite{Pir07}) is associated with a young stellar cluster embedded in a dense gas-and-dust cloud; the dominant member of this cluster is an O7-type star \cite{Getman19}.
An ultracompact H~II region is also associated with the cluster \cite{Apai05,Tremblay22}.
This region has been observed in molecular lines \cite{Zin95,Lap98,Pir03}, as well as in the continuum at 1.2~mm \cite{Pir07} and 350~$\mu$m \cite{Pir22}.
The core mass and dust temperature are $\sim 360~M_{\odot}$ and $\sim 35$~K, respectively \cite{Pir22,Pir07}.
The region of molecular and dust emission consists of two closely spaced cores \cite{Pir22}.
An MSX mid-infrared source\,\footnote{NASA/IPAC Infrared Science Archive http://irsa.ipac.caltech.edu/}
and a water maser \cite{Urq09} are observed in the southern core.

The G328.567 region is associated with an extended H~II region \cite{Culverhouse11}, the source IRAS 15557--5337, a large-scale bipolar outflow observed in the near- and mid-infrared, and a cluster of near-infrared sources \cite{Phillips09}.
Hydrogen recombination lines have been detected toward the core \cite{Kim17}.
The core contains two MSX sources, which are classified in \cite{Molinari08} as massive stars of spectral type O8.
This core was included in a survey of massive protostars in the southern hemisphere conducted in CS and C$^{17}$O molecular lines, as well as in the 1.2~mm continuum \cite{Fontani05}.
The luminosity of the IRAS source, the mass of the core, and the dust temperature are $\log(L) \sim 5.3$, $\sim 350~M_{\odot}$, and $\sim 35$~K, respectively \cite{Urq22}.

The G340.969 region is an infrared-dark cloud with an HFS morphology \cite{Anderson21}.
The emission regions at 870~$\mu$m (from ATLASGAL) and 350~$\mu$m \cite{Peretto20} are nearly spherically symmetric.
Methanol and silicon monoxide lines have been detected in the core \cite{Rojas22}.
The core is associated with the source IRAS 16513--4504, as well as class I and class II methanol masers \cite{Lad19}. The luminosity of the IRAS source is $\log(L) \sim 3.73$ \cite{Urq22}.
The mass of the core is $411~M_{\odot}$ \cite{Csengeri17}, and the dust temperature is 21.4~K \cite{Urq22}.

\begin{figure}[htbp]

\begin{minipage}{0.4\textwidth}
    \includegraphics[width=\textwidth,angle=-0]{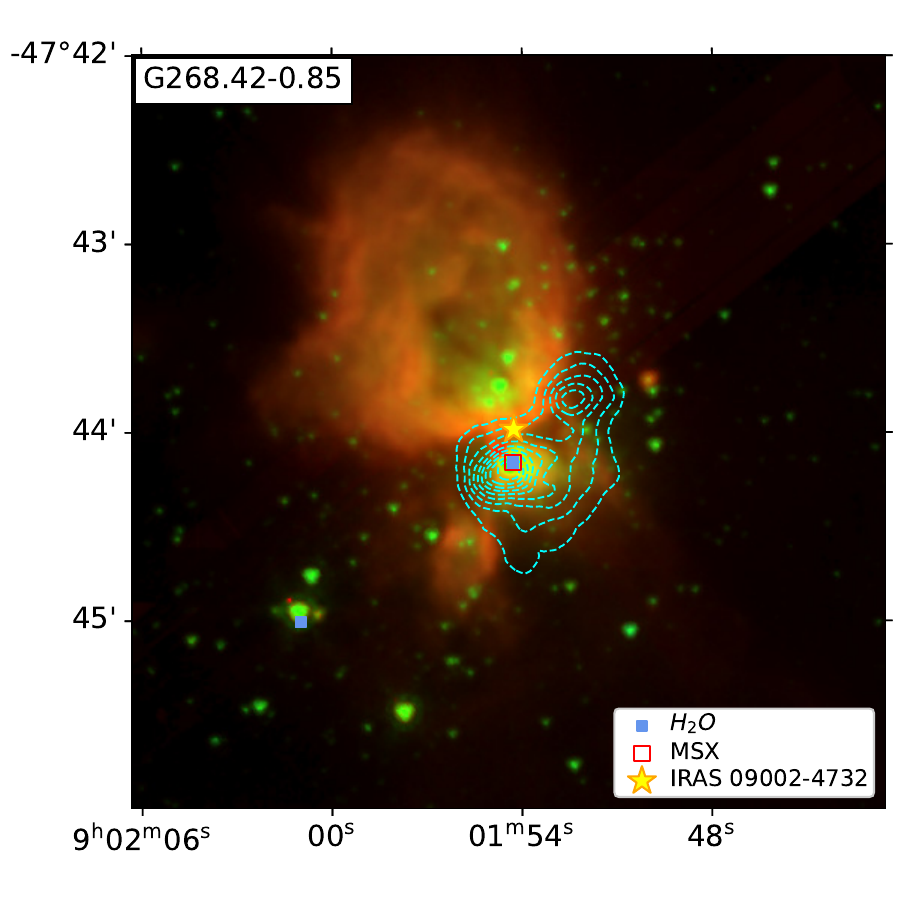}
\end{minipage}
\hspace*{3mm}
\begin{minipage}{0.4\textwidth}
    \includegraphics[width=\textwidth,angle=-0]{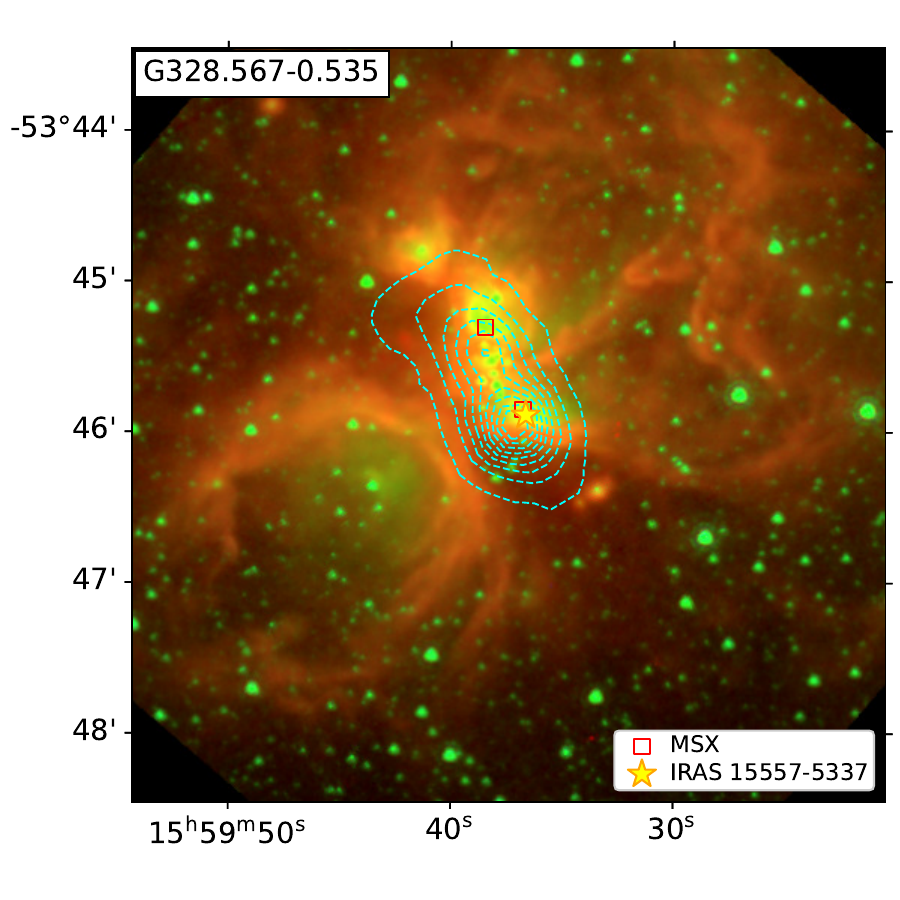}
\end{minipage}
\vspace{3mm}
\begin{minipage}[b]{0.4\textwidth}
    \includegraphics[width=\textwidth,angle=-0]{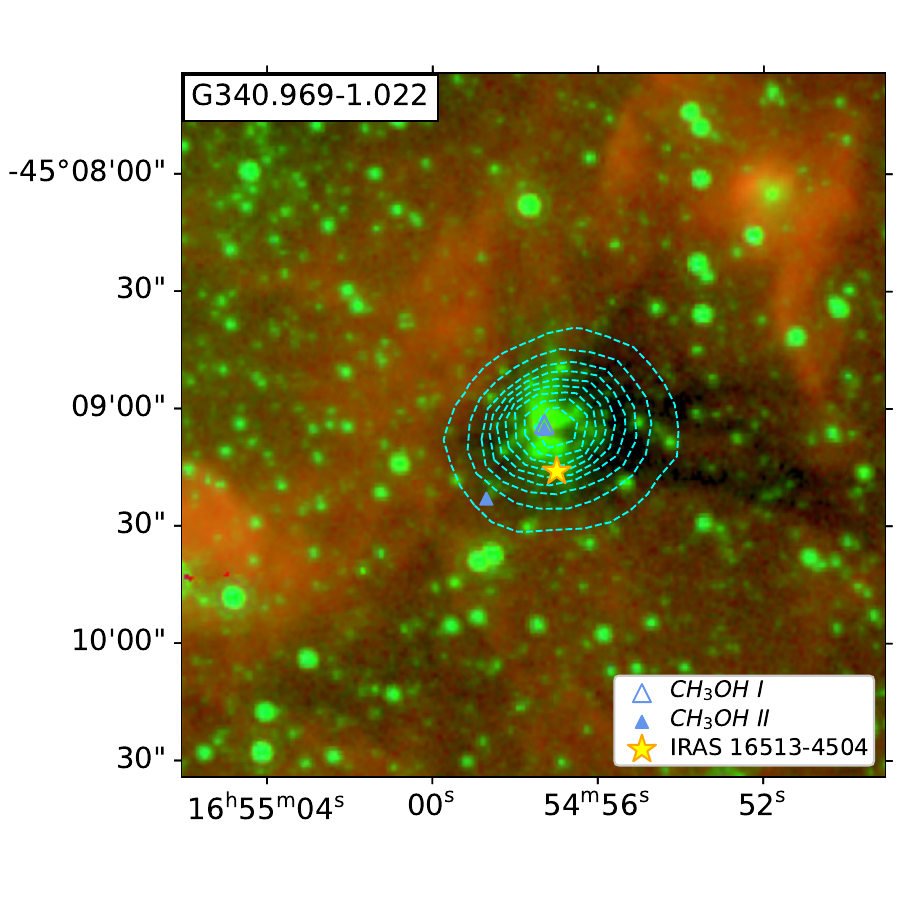}
\end{minipage}
\hspace{3mm}
\begin{minipage}[b]{0.4\textwidth}
    \includegraphics[width=\textwidth,angle=-0]{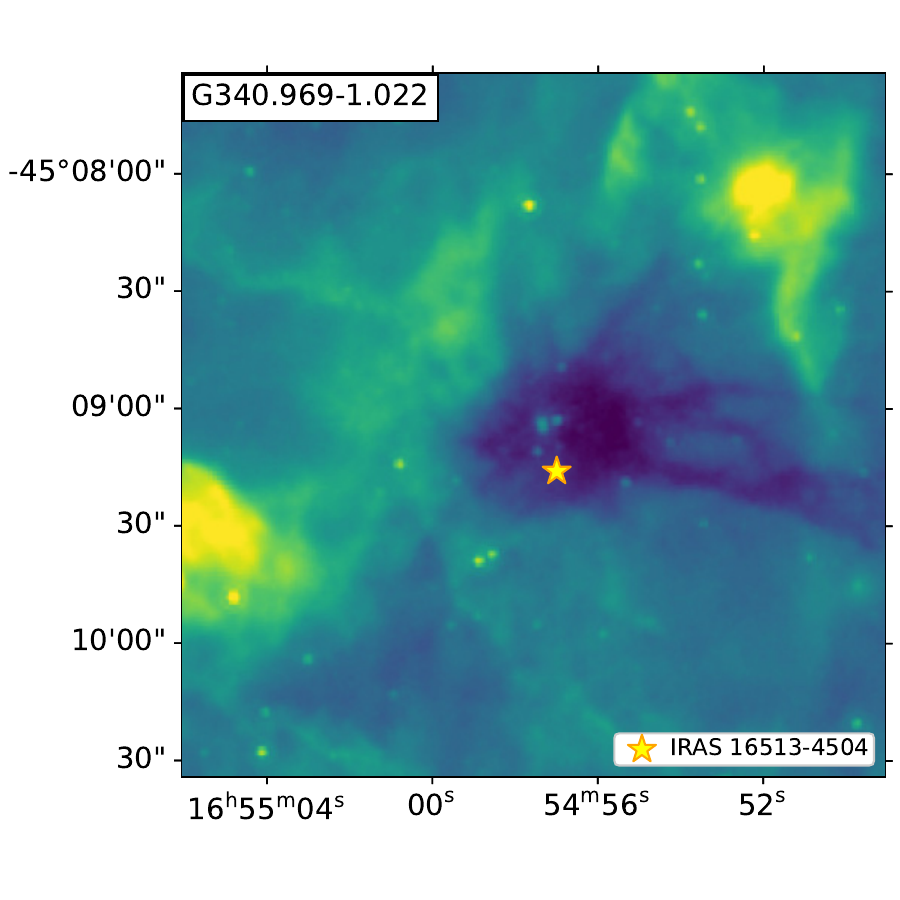}
\end{minipage}

\caption{\footnotesize
Maps of the observed regions in the mid- and far-infrared ranges.
Colored data from the Spitzer telescope are shown (5.8~$\mu$m in red, 4.5~$\mu$m in green, and 3.6~$\mu$m in blue), while contours represent intensity levels
at 350~$\mu$m (for G268.42) \cite{Pir22} and at 870~$\mu$m (for G328.567 and G340.969) \cite{ATLASGAL}.
The contours range from 10\% to 90\% of the peak values, which are 94.3, 12.5, and 11.2~Jy/beam for G268.42, G328.567, and G340.969, respectively.
The maps also indicate the positions of IRAS sources, maser sources, and MSX sources.
The right-hand panel in the bottom row shows a map of G340.969 at 8~$\mu$m, based on Spitzer data.
}
\label{fig:IRmaps}
\end{figure}

Figure~\ref{fig:IRmaps} presents continuum maps of the objects in the mid-infrared range, based on data from the Spitzer telescope\footnote{https://irsa.ipac.caltech.edu/data/SPITZER/GLIMPSE/},
as well as in the far-infrared/submillimeter range at wavelengths of $350~\mu\text{m}$ (for G268.42) \cite{Pir22}
and $870~\mu\text{m}$\footnote{https://www.eso.org/qi/catalog/show/67} (for G328.567 and G340.969).
The maps for G268.42 and G328.567 reveal large-scale structures (loops, bubbles) extending from the cores, which appear to be the result of expanding H~II regions \cite{Samal18} and/or outflows.
Figure~\ref{fig:IRmaps} also shows a separate map of G340.969 at $8~\mu\text{m}$ (Spitzer data); in the region to the north and west of the core, dark lanes converging toward the core are visible---these are filaments that form an HFS.

\section{Observations}
\label{sec:observations}

Observations were conducted on August 27 and 29, 2024, using the APEX-12m telescope \cite{Gusten06} (project 0113.F--9305a-2024).
The observations utilized the dual-band heterodyne receiver nFLASH230 equipped with an SIS mixer at the front end and tuned to a frequency of 261.8~GHz in the upper sideband.
Spectral analysis was performed using four 4-GHz FFT spectrometers (two per sideband, with a total bandwidth of $2\times 4$~GHz), each consisting of 65,536 channels.
The width of a single channel was $\sim 61$~kHz, providing a velocity resolution of $\sim 0.06$--$0.07$~km/s.
The broad bandwidth allowed for the simultaneous observation of the HCO$^+$(3--2), HCN(3--2), and H$^{13}$CO$^+$(3--2) lines in the upper sideband ($\sim 260$--$268$~GHz), as well as the CS(5--4) line in the lower sideband ($\sim 244$--$252$~GHz).
A number of other molecular lines were also captured within the upper and lower sidebands.
The full width at half maximum (FWHM) of the telescope's main beam in these frequency ranges was $\sim 23$--$25''$.
During the observations, the precipitable water vapor (PWV) content and the system noise temperature varied within the ranges of 0.7--1.2~mm and $\sim 90$--$110$~K, respectively.
The main-beam efficiency in this frequency range was 0.75. This factor was used to convert the intensity scale to the $T_{\rm MB}$ scale.

Mapping was performed in ``On-The-Fly'' (OTF) mode, where $1.5'\times 1.5'$ regions centered at the coordinates listed in Table~\ref{table:list} were scanned multiple times with a step size of $7\arcsec$ along each coordinate. The integration time at each point was 1~s, and the total mapping time was $\sim 1$~h for G328.567 and G340.969 and $\sim 2$~h for G268.42.
Reference (off-source) positions were selected in areas devoid of enhanced continuum emission, located several arcminutes away from the map centers, based
on Herschel data processed with the PPMAP algorithm \cite{Marsh17}\footnote{http://www.astro.cardiff.ac.uk/research/ViaLactea/}.
Pointing and focus checks were conducted by observing the carbon stars IRAS~15194--5115, L02~Pup, and R~Lep in the CO(2--1) line (at a frequency of $\sim 230.5$ GHz).

Preliminary processing of the spectral data was carried out using the CLASS program from the GILDAS software package\footnote{http://iram.fr/IRAMFR/GILDAS}.
From the maps obtained in OTF mode, final maps with a fixed grid spacing, $8''$ in both coordinates (Nyquist sampling) were generated. Since the baselines of the data were nearly linear, a first-order polynomial was subtracted from each spectral sub-band (bandwidth of $\sim 4$~GHz). In this process, certain segments (``windows'') were excluded---specifically those containing strong spectral lines, high-intensity narrow-band spikes (often found at the edges of the band), or local distortions caused by atmospheric effects (identified through visual inspection of spectra averaged over the entire observed region). Using higher-order polynomials did not reduce the residual noise variance. The resulting spectra were then used to detect and identify spectral lines. After baseline subtraction, the rms noise level per channel ($\Delta T_{MB}$) was $\sim 0.06$--$0.07$~K for G268.42, and $\sim 0.1$~K for G328.567 and G340.969.

\section{Observation Results}
\label{sec:obsresults}

A list of the lines detected in at least one of the observed regions is presented in Table~\ref{table:lines}. In addition to the HCO$^+$(3--2), HCN(3--2), and CS(5--4) lines which exhibit the highest intensities, the list includes series of lines from methanol, CCH, c-C$_3$H$_2$, NO, and SO$_2$, as well as individual lines from other molecules. Some weak lines were detected only toward the core centers. Along with the transition designation and rest frequency, the table lists the upper-level energy expressed in temperature units.
The frequency and energy values are taken from the CDMS database\footnote{https://cdms.astro.uni-koeln.de/classic/}, except HCO, whose data are taken from the JPL database\,\footnote{https://spec.jpl.nasa.gov/ftp/pub/catalog/catform.html}.

\subsection{Source Maps}
\label{sec:maps}

\begin{figure}[htbp]

\begin{minipage}[b]{0.235\textwidth}
    \includegraphics[width=\textwidth,angle=-90]{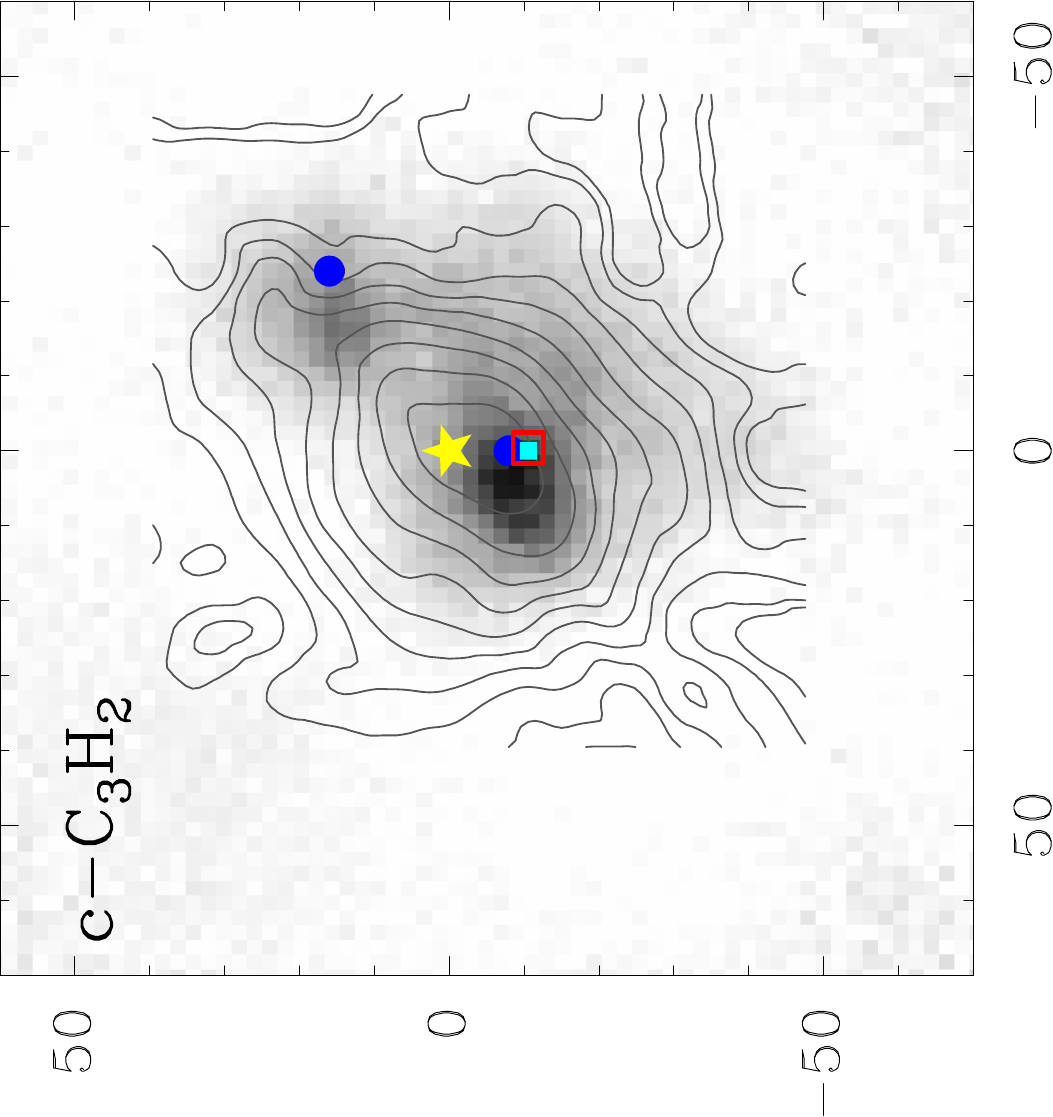}
\end{minipage}
\hspace{0.3mm}
\begin{minipage}[b]{0.235\textwidth}
    \includegraphics[width=\textwidth,angle=-90]{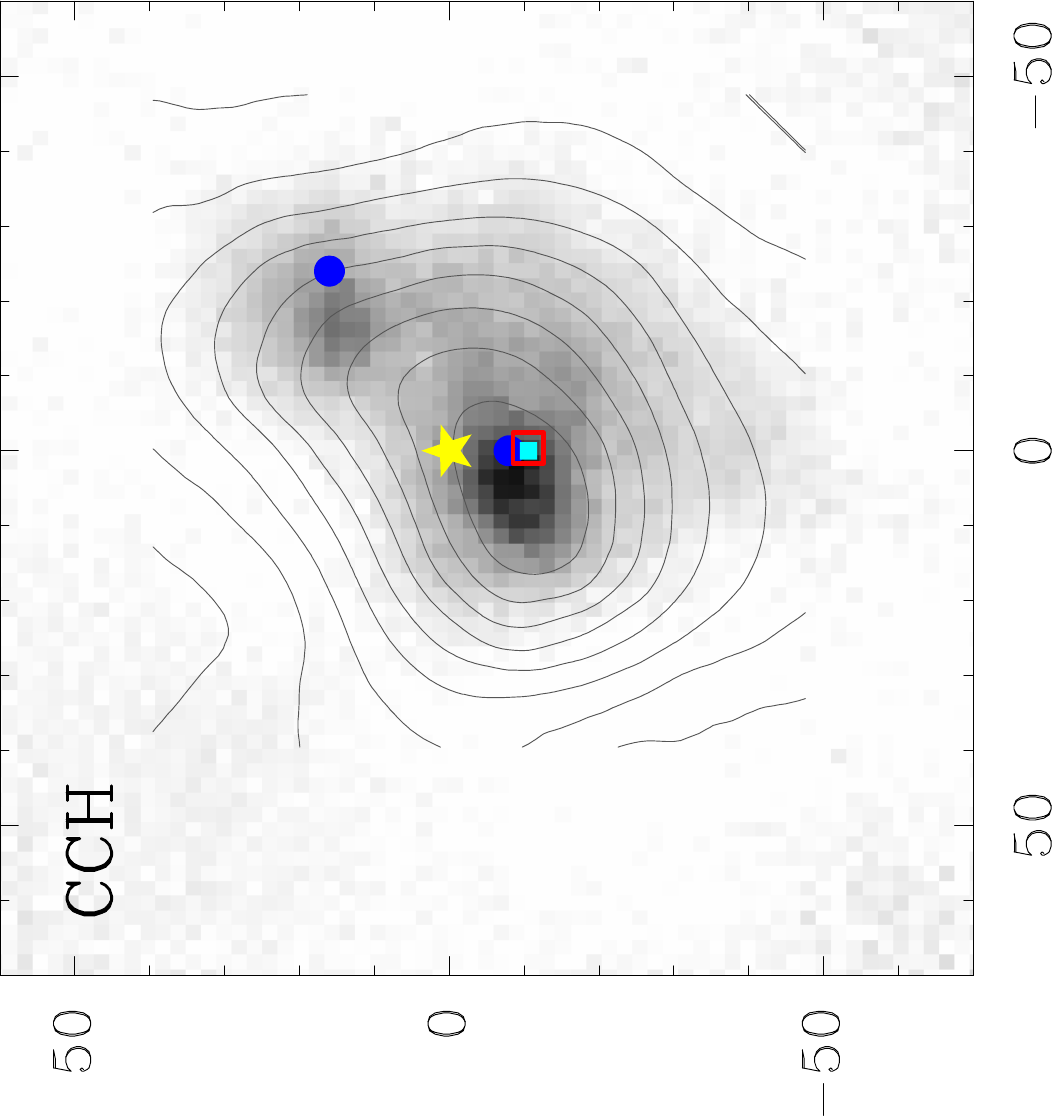}
\end{minipage}
\hspace{0.3mm}
\begin{minipage}[b]{0.235\textwidth}
    \includegraphics[width=\textwidth,angle=-90]{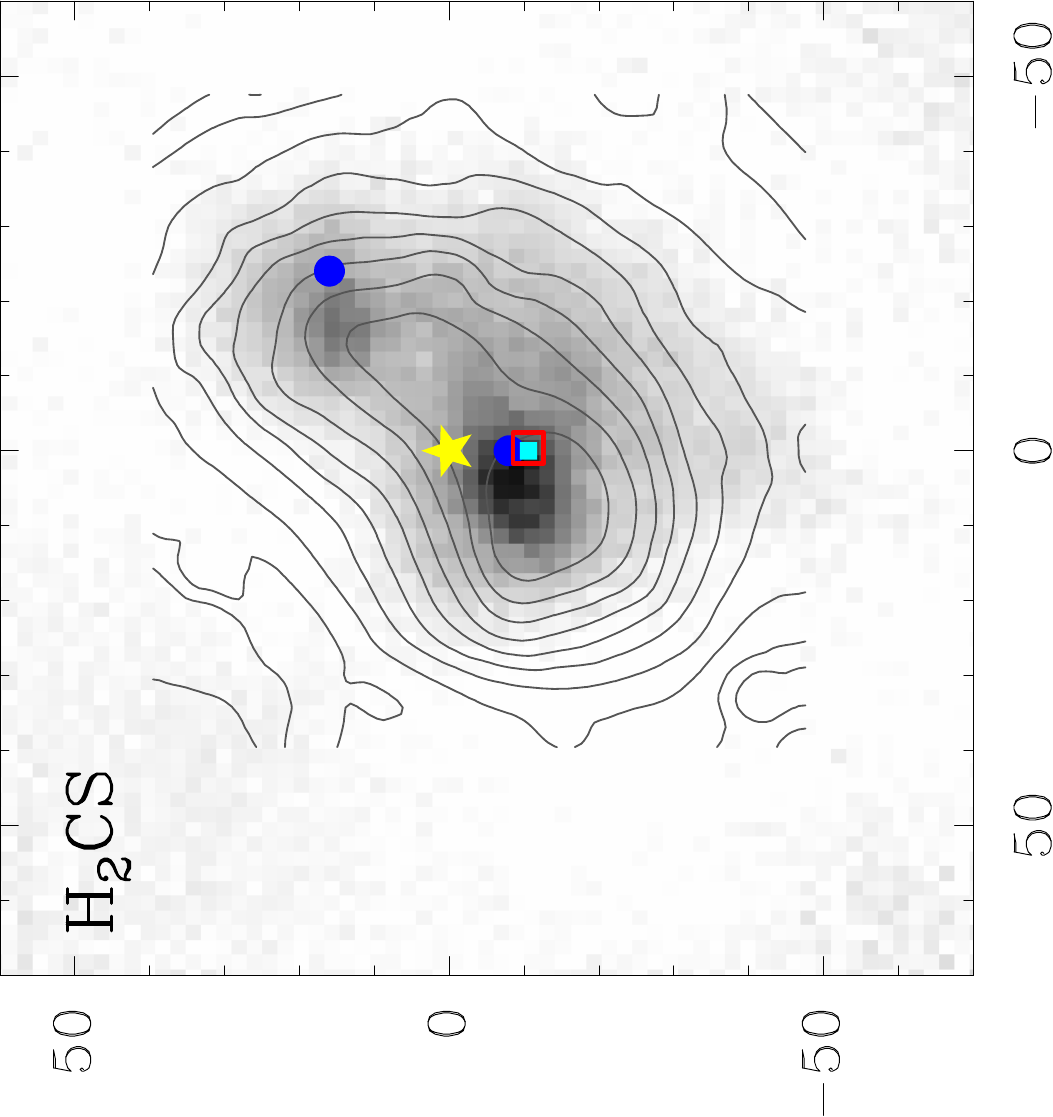}
\end{minipage}
\hspace{0.3mm}
\begin{minipage}[b]{0.235\textwidth}
    \includegraphics[width=\textwidth,angle=-90]{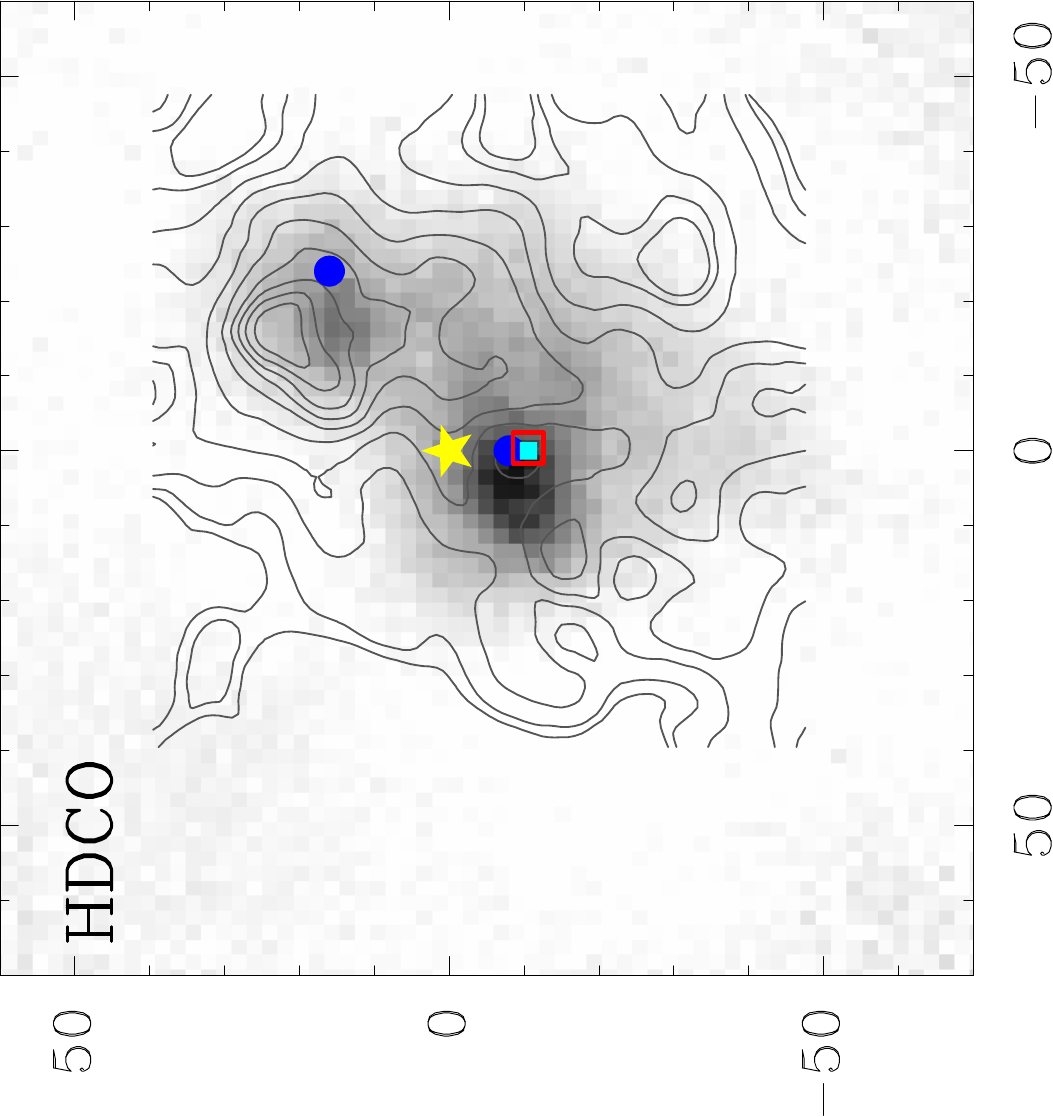}
\end{minipage}

\begin{minipage}[b]{0.235\textwidth}
    \includegraphics[width=\textwidth,angle=-90]{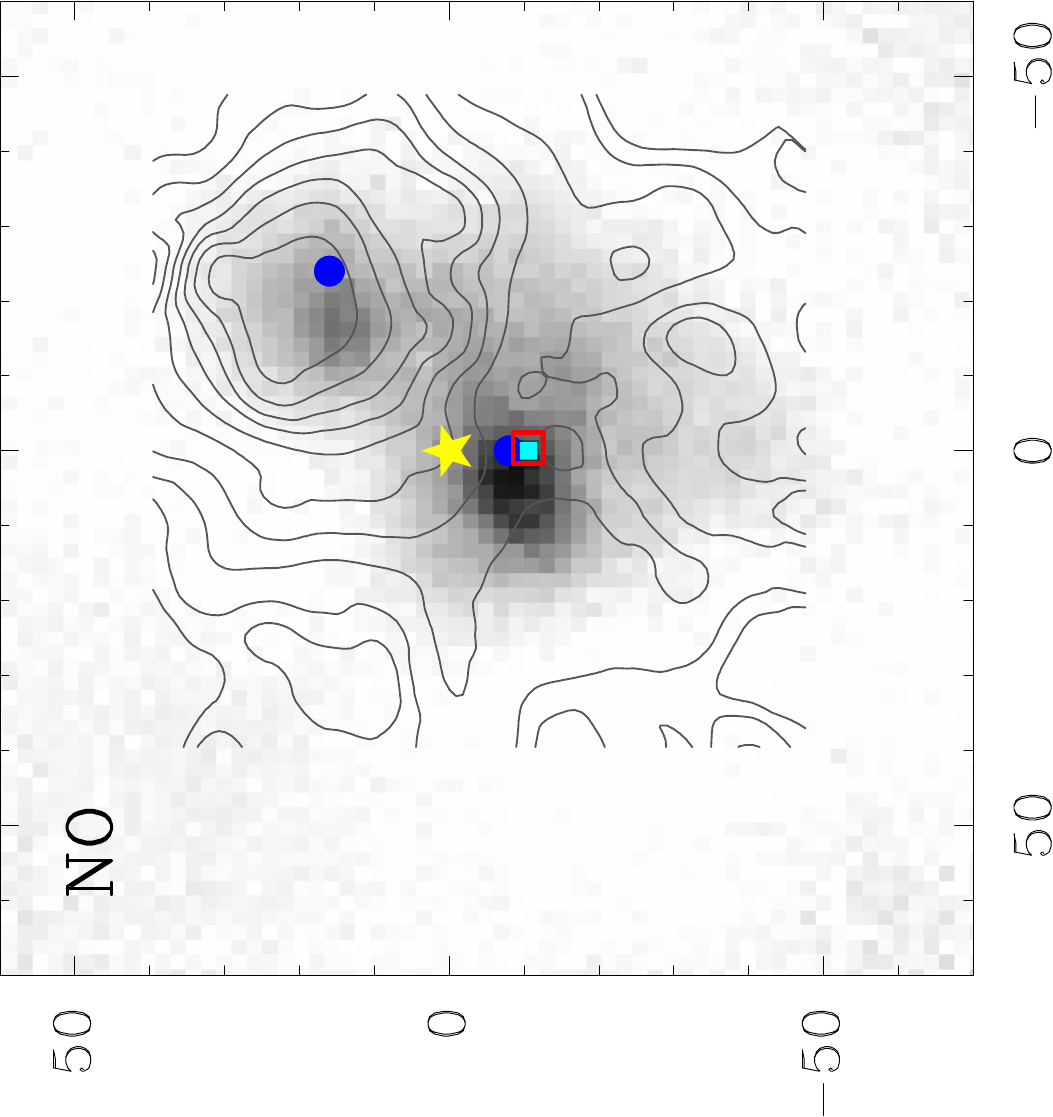}
\end{minipage}
\hspace{0.3mm}
\begin{minipage}[b]{0.235\textwidth}
    \includegraphics[width=\textwidth,angle=-90]{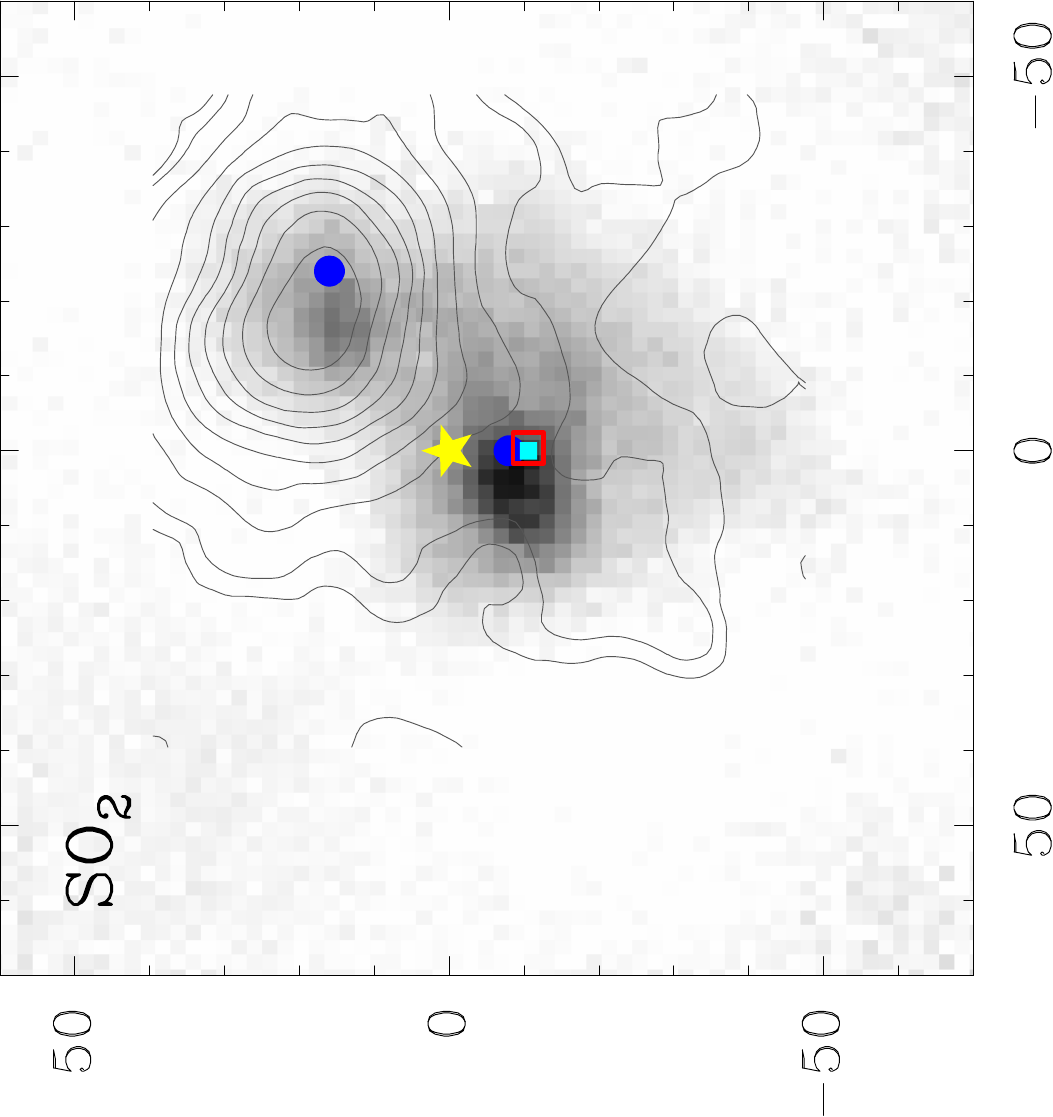}
\end{minipage}
\hspace{0.3mm}
\begin{minipage}[b]{0.235\textwidth}
    \includegraphics[width=\textwidth,angle=-90]{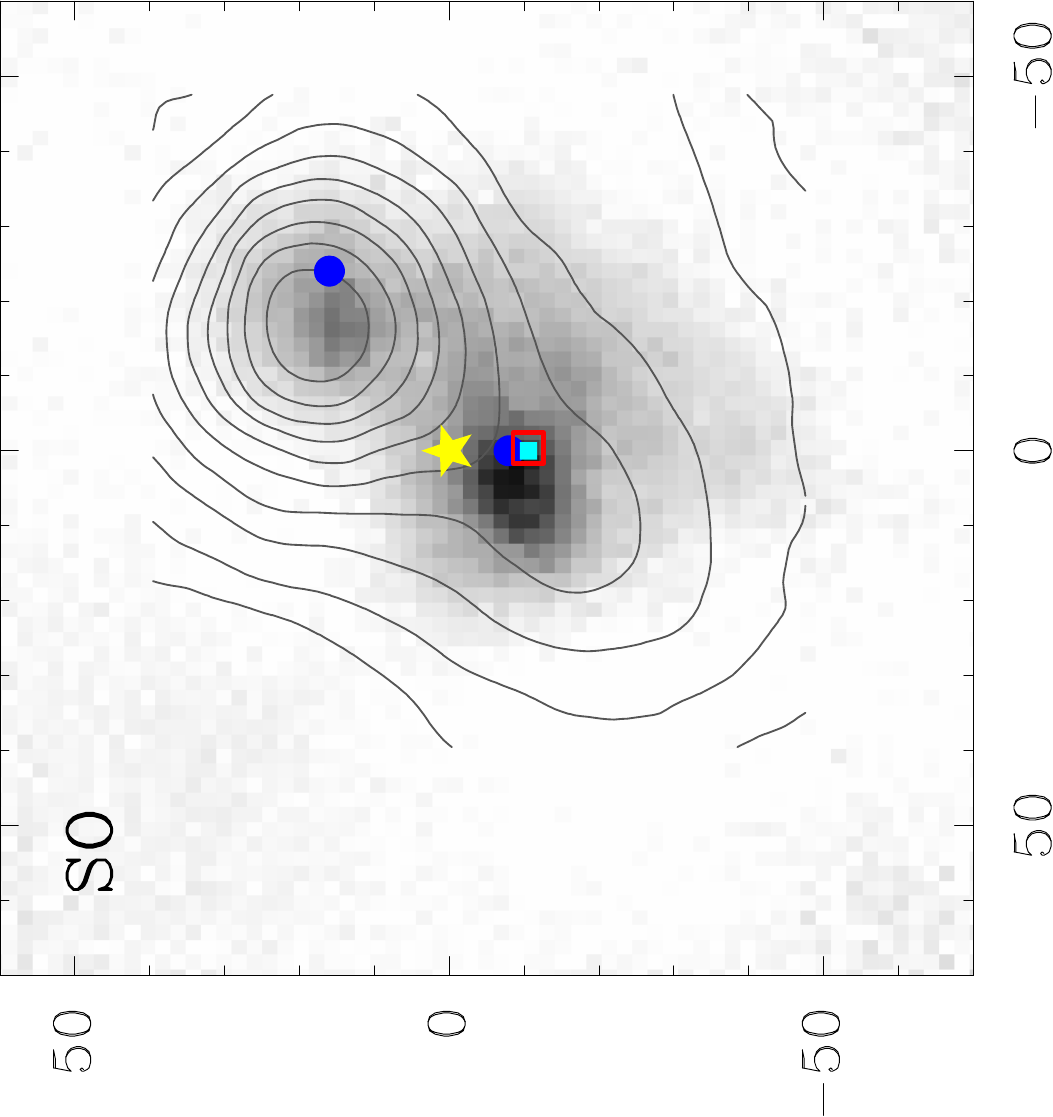}
\end{minipage}
\hspace{0.3mm}
\begin{minipage}[b]{0.235\textwidth}
    \includegraphics[width=\textwidth,angle=-90]{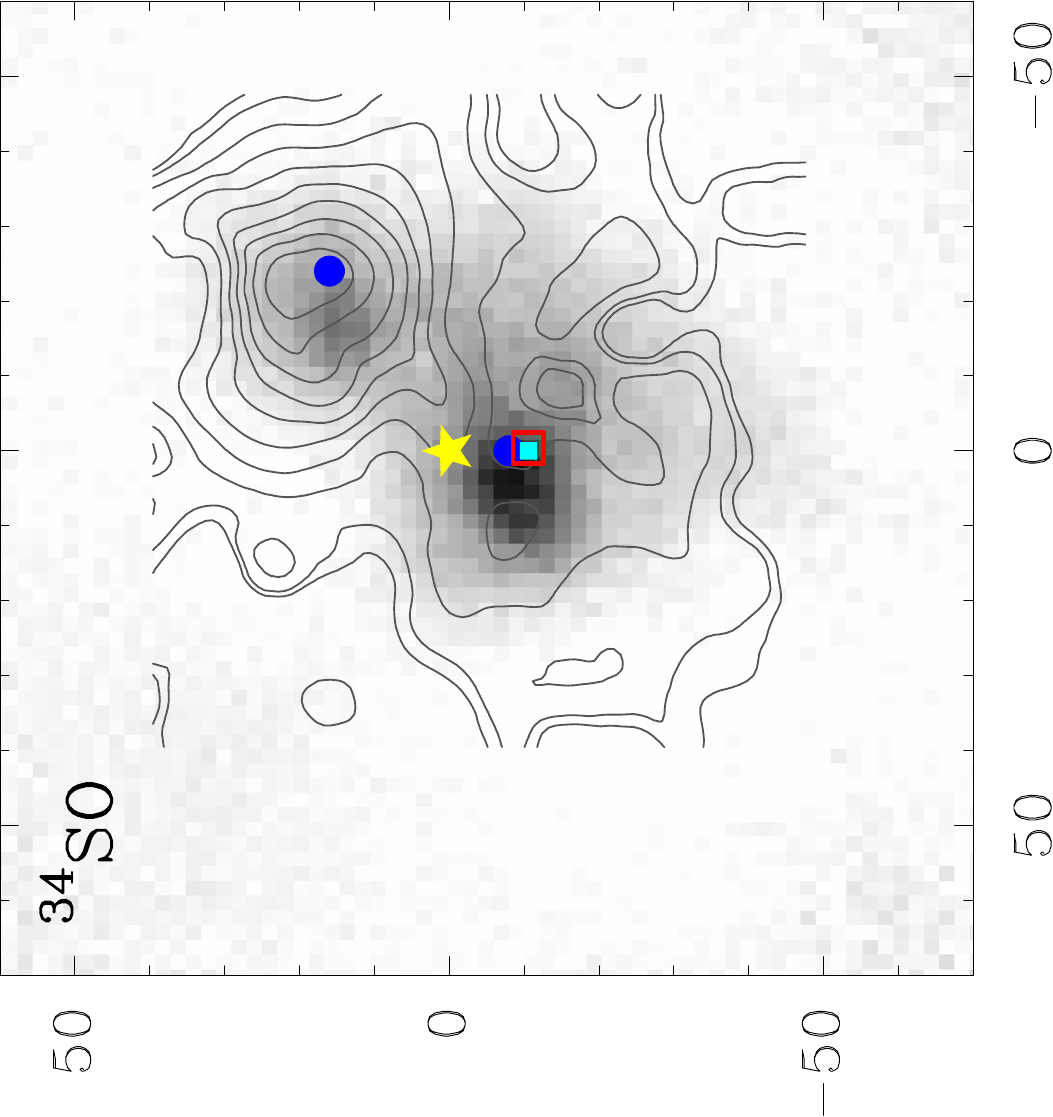}
\end{minipage}

\begin{minipage}[b]{0.235\textwidth}
    \includegraphics[width=\textwidth,angle=-90]{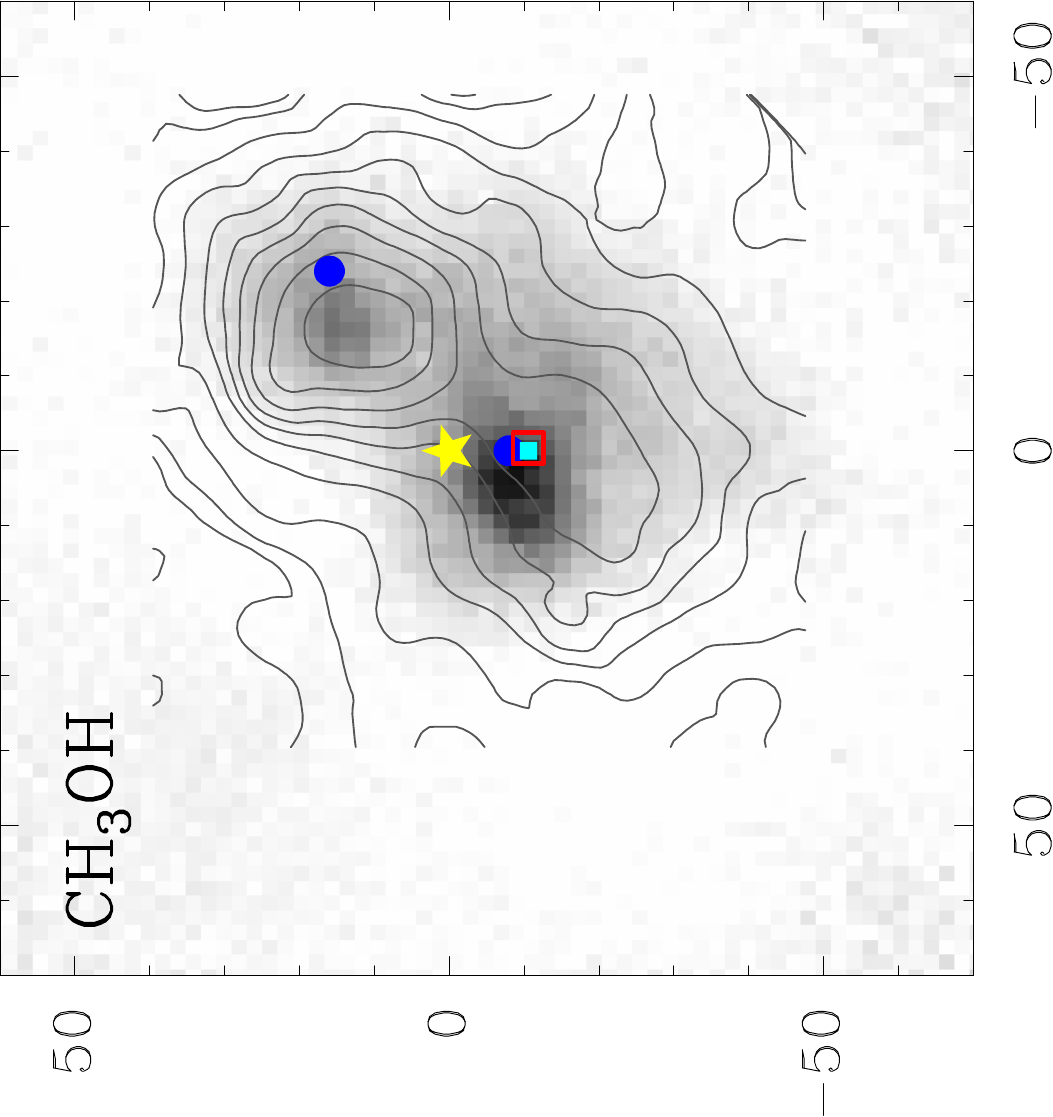}
\end{minipage}
\hspace{0.3mm}
\begin{minipage}[b]{0.235\textwidth}
    \includegraphics[width=\textwidth,angle=-90]{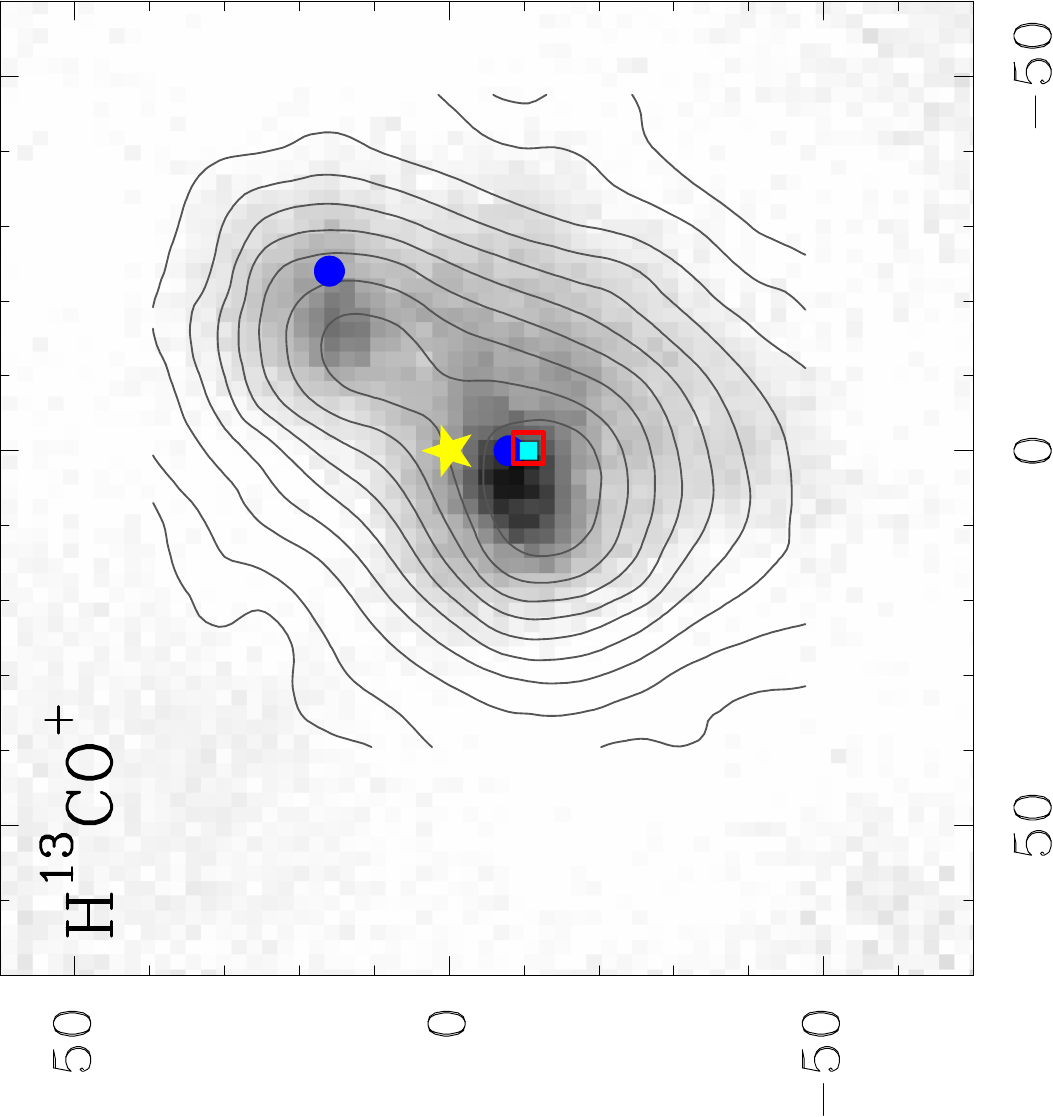}
\end{minipage}
\hspace{0.3mm}
\begin{minipage}[b]{0.235\textwidth}
    \includegraphics[width=\textwidth,angle=-90]{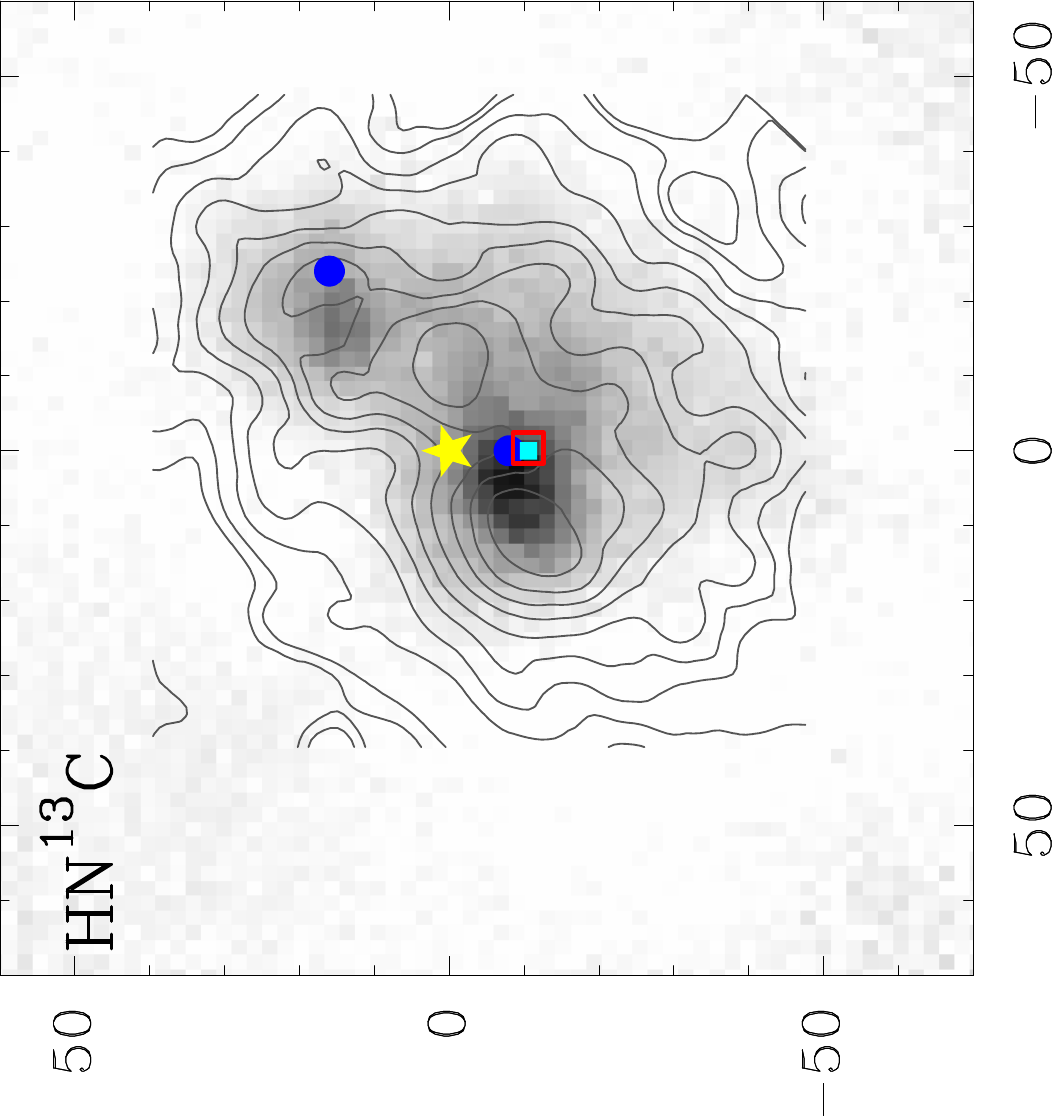}
\end{minipage}
\hspace{0.3mm}
\begin{minipage}[b]{0.235\textwidth}
    \includegraphics[width=\textwidth,angle=-90]{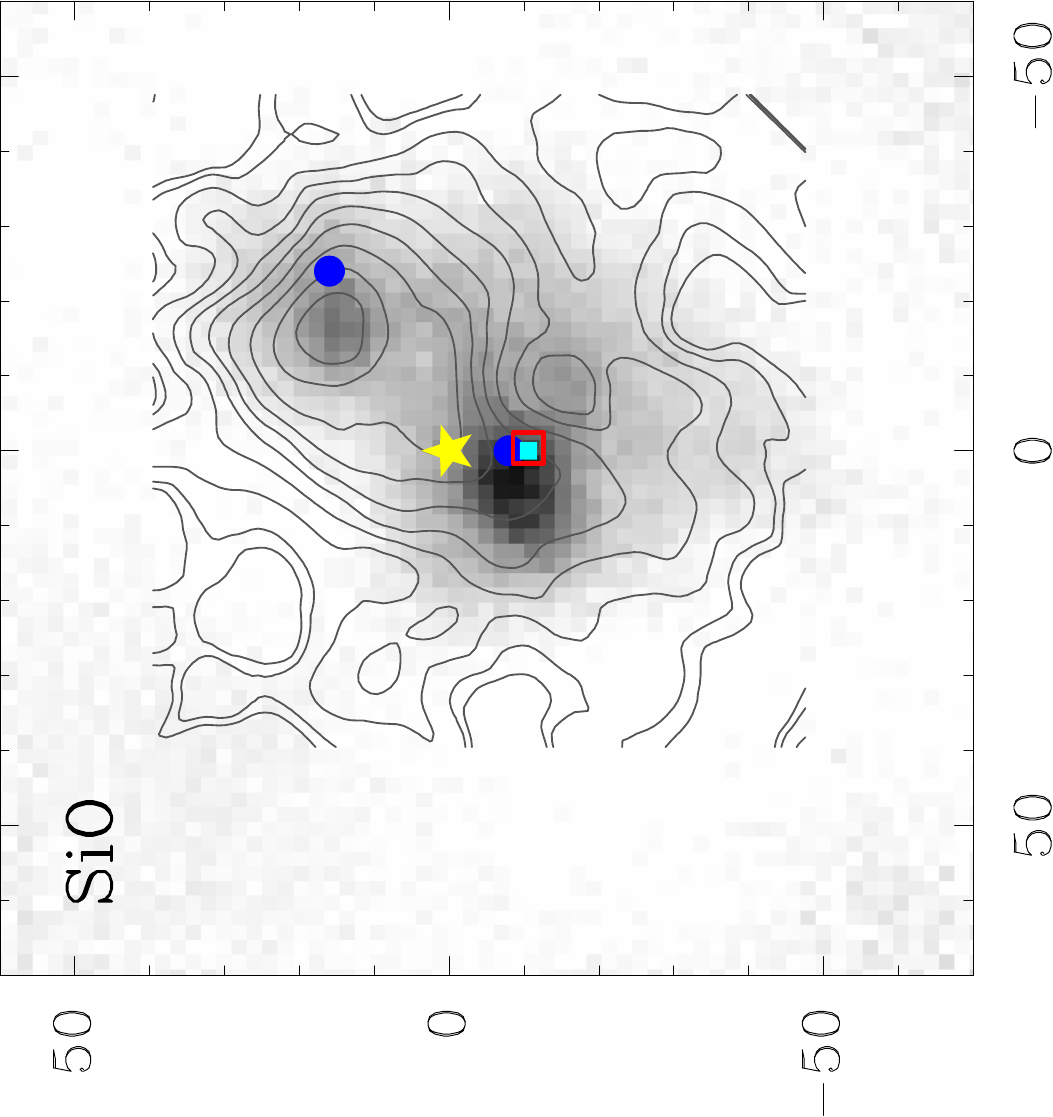}
\end{minipage}

\hspace{10mm}
\begin{minipage}[b]{0.235\textwidth}
    \includegraphics[width=\textwidth,angle=-90]{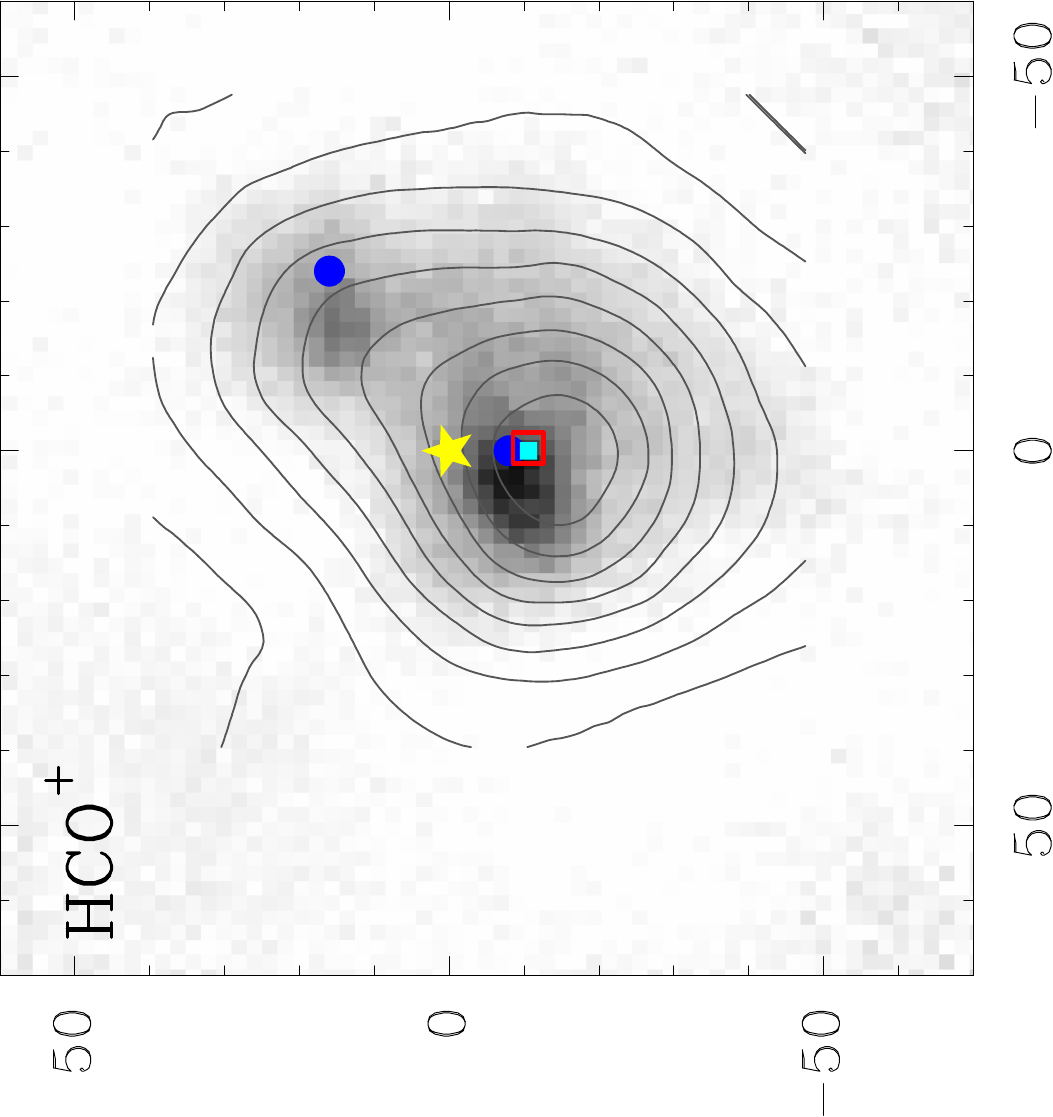}
\end{minipage}
\hspace{0.3mm}
\begin{minipage}[b]{0.235\textwidth}
    \includegraphics[width=\textwidth,angle=-90]{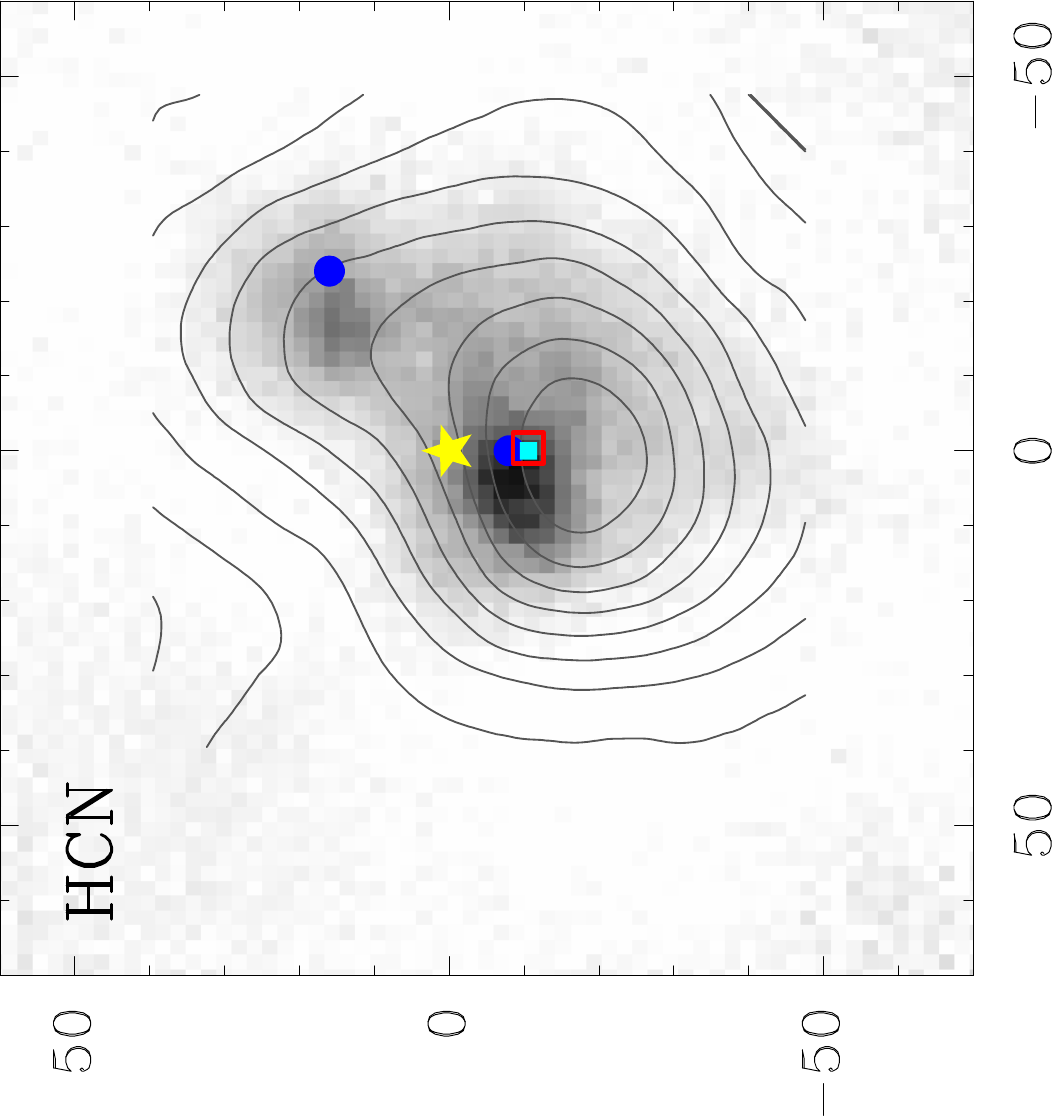}
\end{minipage}
\hspace{0.3mm}
\begin{minipage}[b]{0.235\textwidth}
    \includegraphics[width=\textwidth,angle=-90]{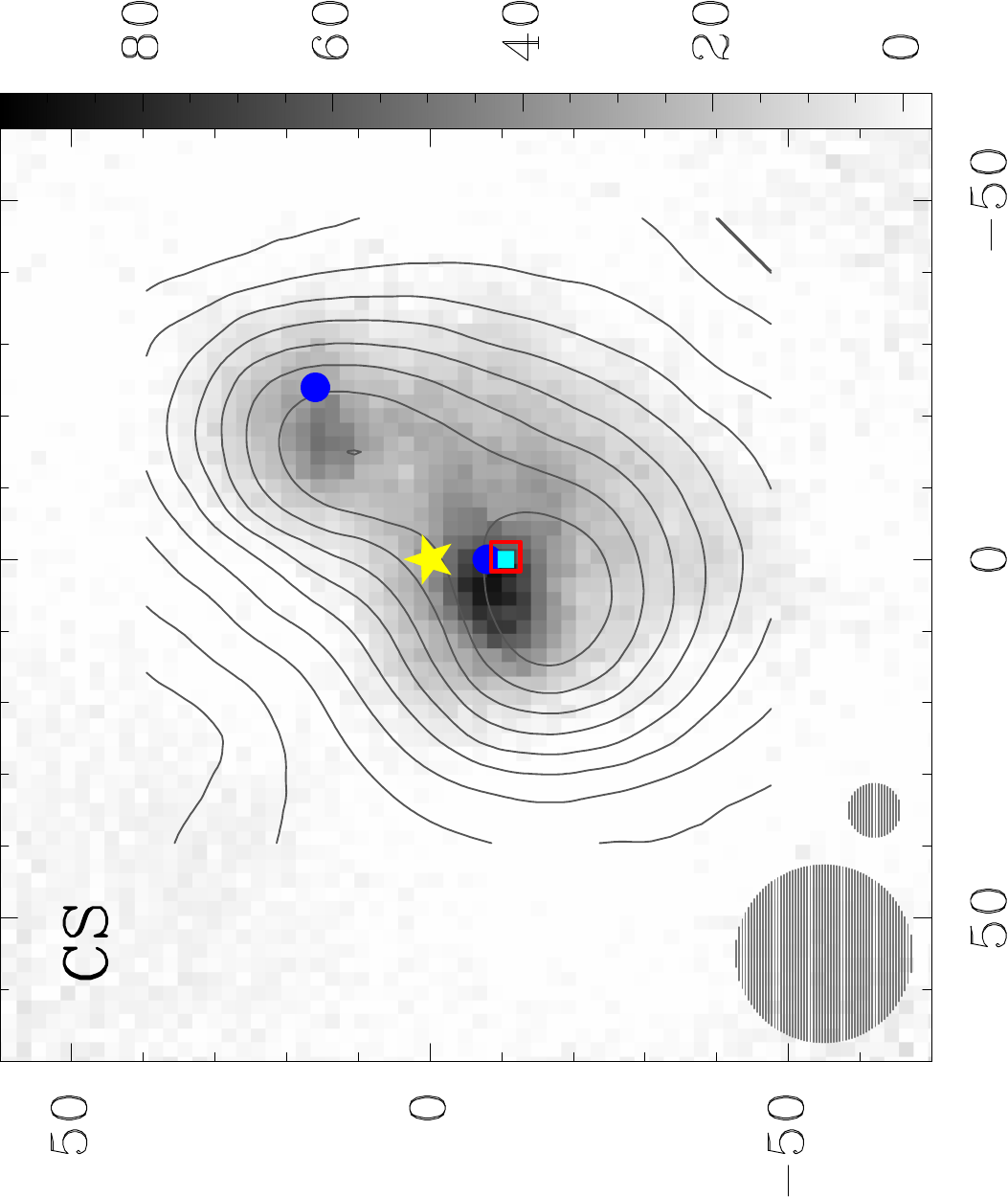}
\end{minipage}

\caption{\footnotesize
Integrated intensity maps of molecular lines observed in G268.42--0.85 (contours).
The contours represent levels of 5\%, 10\% and then to 90\% of the peak values with 10\% increments.
The peak values (in K~km/s) are: 1.4 for c-C$_3$H$_2$($7_{0,7}$--$6_{1,6}$),
25.2 for CCH (integrated over two lines: $J=7/2$--$5/2$, $F=3$--$2$ and 2--1),
2.4 for H$_2$CS, 0.5 for HDCO,
3.1 for NO (integrated over three lines: $\Pi^+$ $J=5/2$--$3/2$, $F=7/2$--$5/2$, $5/2$--$3/2$, and 3/2--1/2),
2.5 for SO$_2$($13_{1,13}$--$12_{0,12}$), 19.2 for SO, 0.8 for $^{34}$SO,
1.7 for CH$_3$OH($5_1$--$4_1$~A$^-$), 6.0 for H$^{13}$CO$^+$, 0.8 for HN$^{13}$C,
0.7 for SiO, 54.5 for HCN, 82.8 for HCO$^+$, and 42.8 for CS.
The grayscale background shows the 350~$\mu$m continuum map \cite{Pir22}. The intensity scale at 350~$\mu$m~(Jy/beam) is shown on the CS map.
The maps display IRAS source (yellow star) and MSX source (red square), as well as an H$_2$O maser (filled blue square).
Small blue circles indicate the positions for which column densities and fractional molecular abundances were calculated (Sect.~5.2).
The bottom-left corner of the CS map shows the main-beam sizes of the APEX-12m telescope (24$''$ at 1200~$\mu$m and 7.5$''$ at 350~$\mu$m).
}
\label{G268mom0}
\end{figure}

\begin{figure}[htbp]

\begin{minipage}[b]{0.235\textwidth}
    \includegraphics[width=\textwidth,angle=-90]{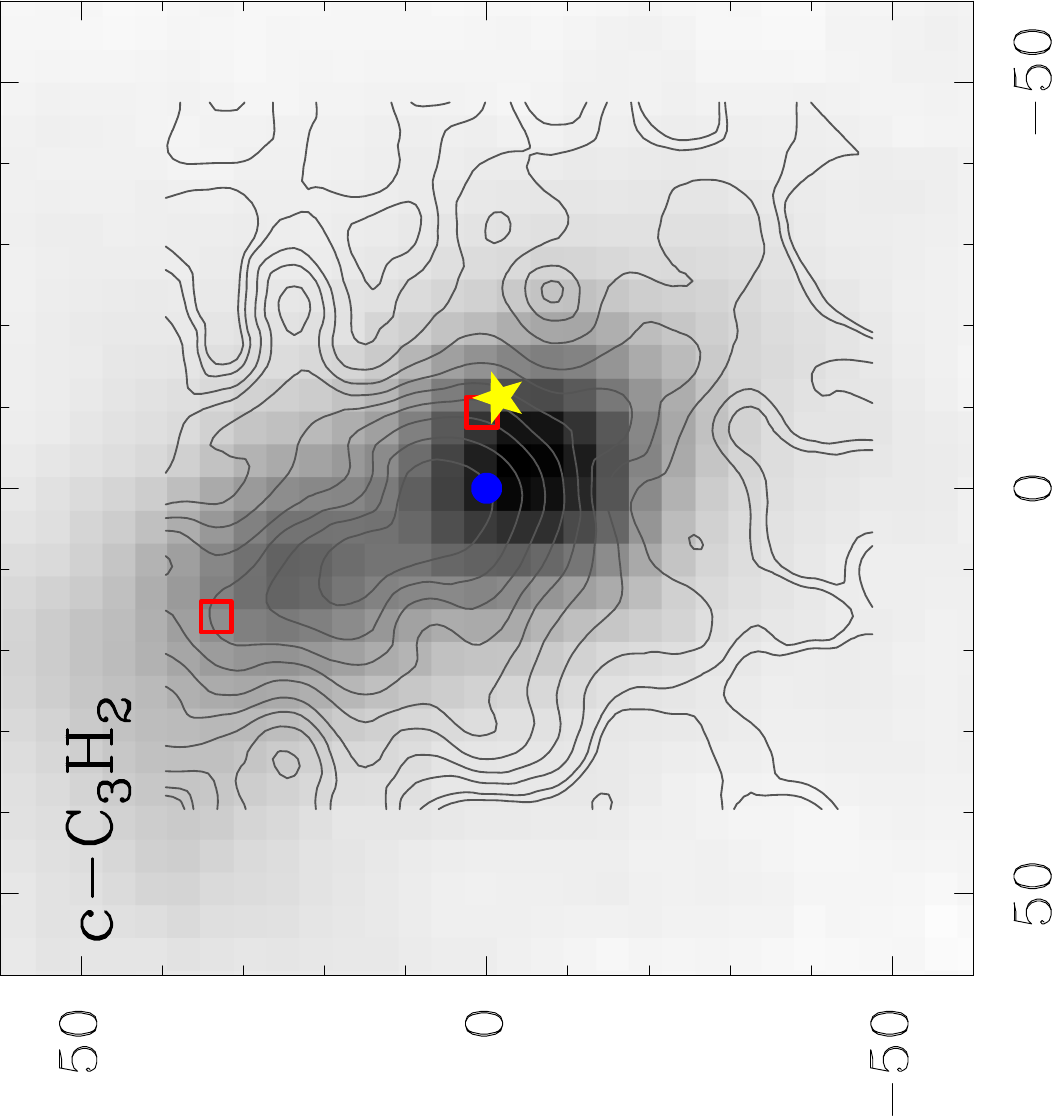}
\end{minipage}
\hspace{0.3mm}
\begin{minipage}[b]{0.235\textwidth}
    \includegraphics[width=\textwidth,angle=-90]{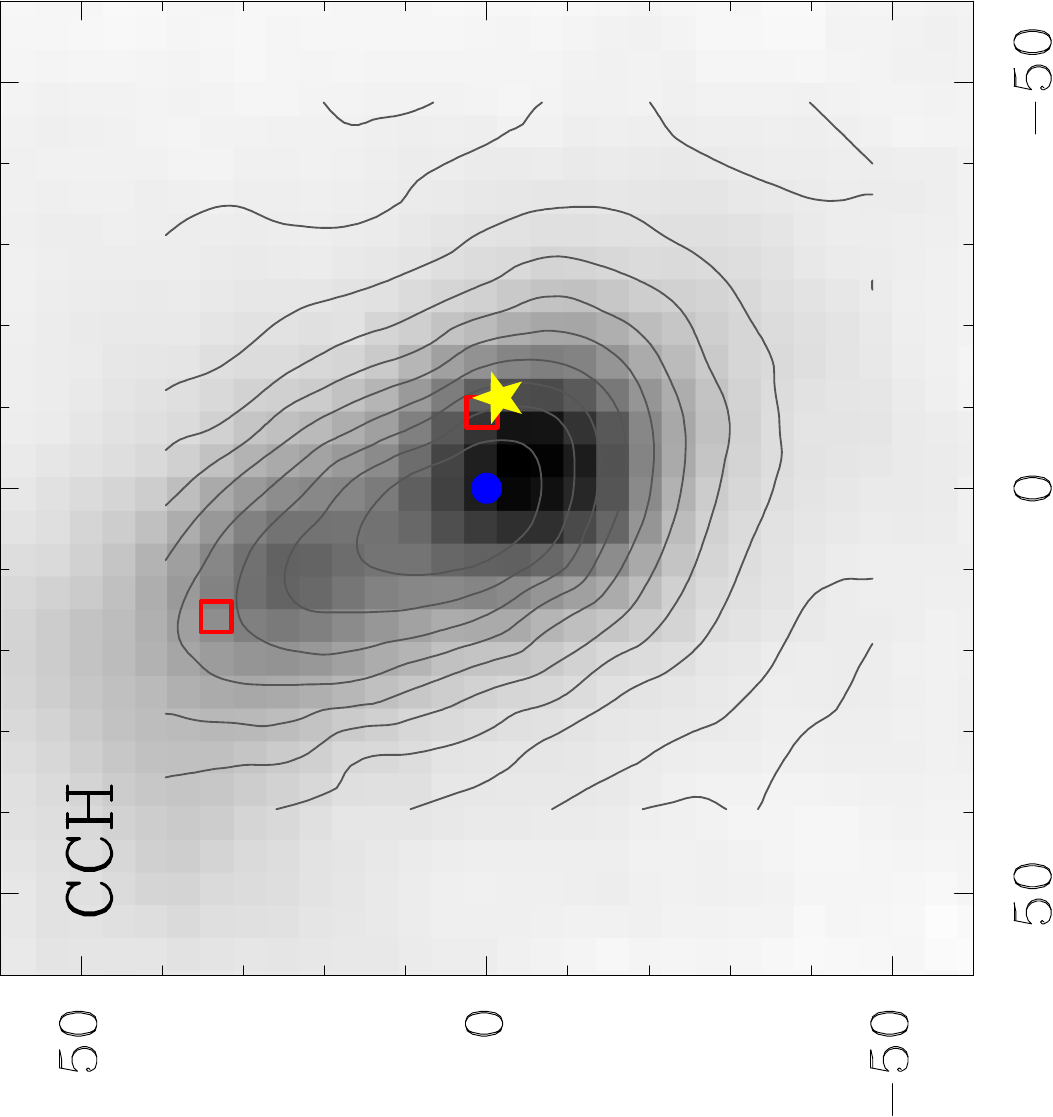}
\end{minipage}
\hspace{0.3mm}
\begin{minipage}[b]{0.235\textwidth}
    \includegraphics[width=\textwidth,angle=-90]{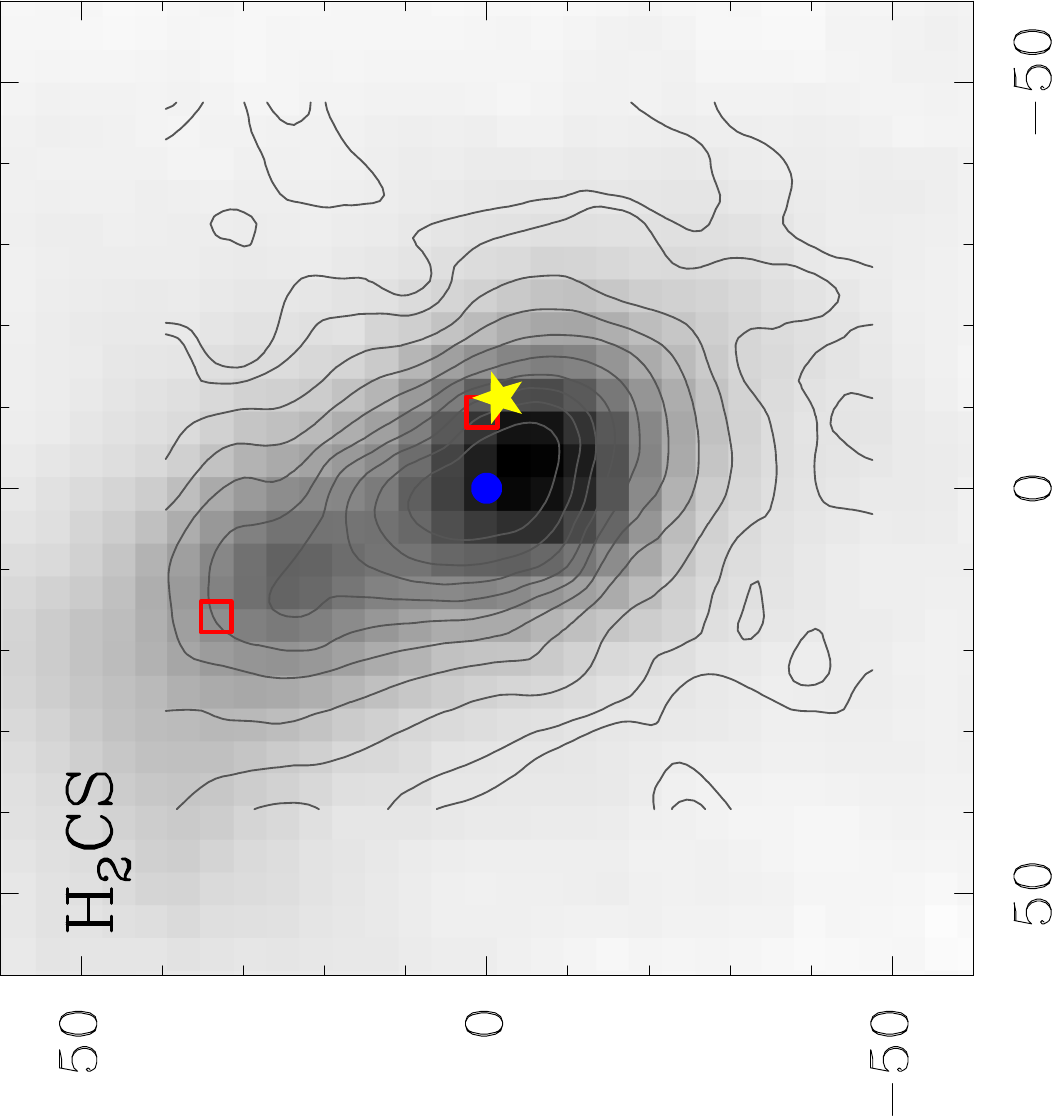}
\end{minipage}
\hspace{0.3mm}
\begin{minipage}[b]{0.235\textwidth}
    \includegraphics[width=\textwidth,angle=-90]{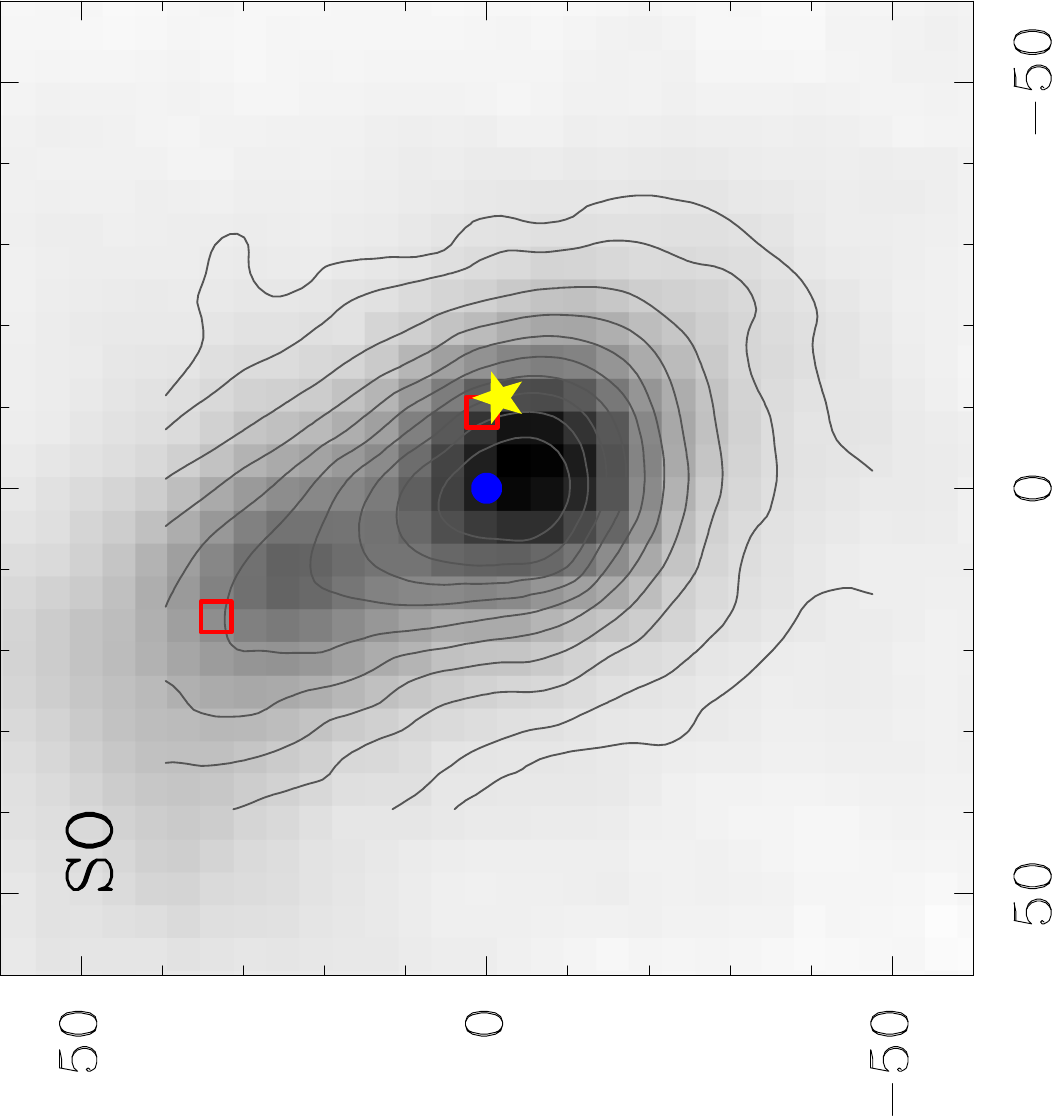}
\end{minipage}

\begin{minipage}[b]{0.235\textwidth}
    \includegraphics[width=\textwidth,angle=-90]{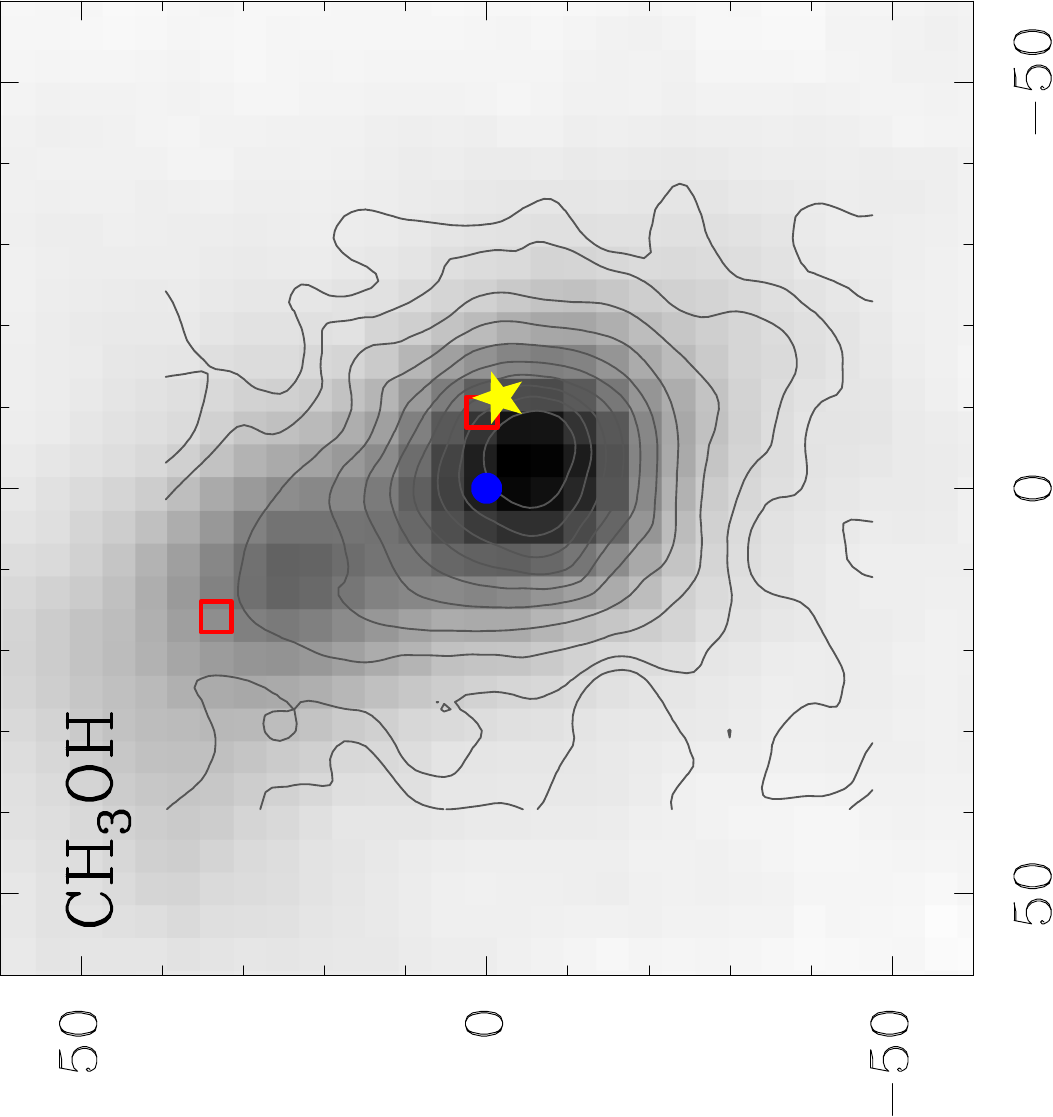}
\end{minipage}
\hspace{0.3mm}
\begin{minipage}[b]{0.235\textwidth}
    \includegraphics[width=\textwidth,angle=-90]{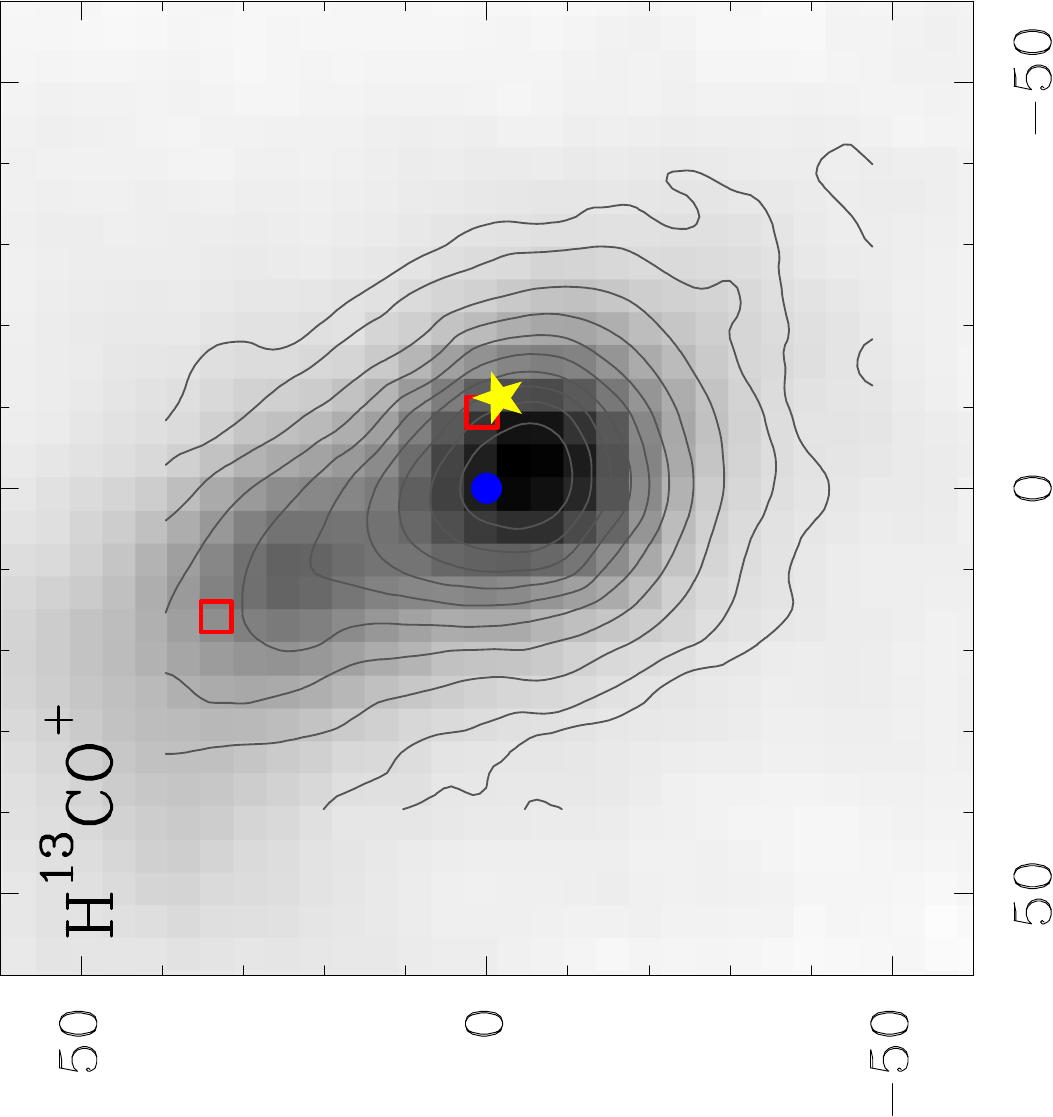}
\end{minipage}
\hspace{0.3mm}
\begin{minipage}[b]{0.235\textwidth}
    \includegraphics[width=\textwidth,angle=-90]{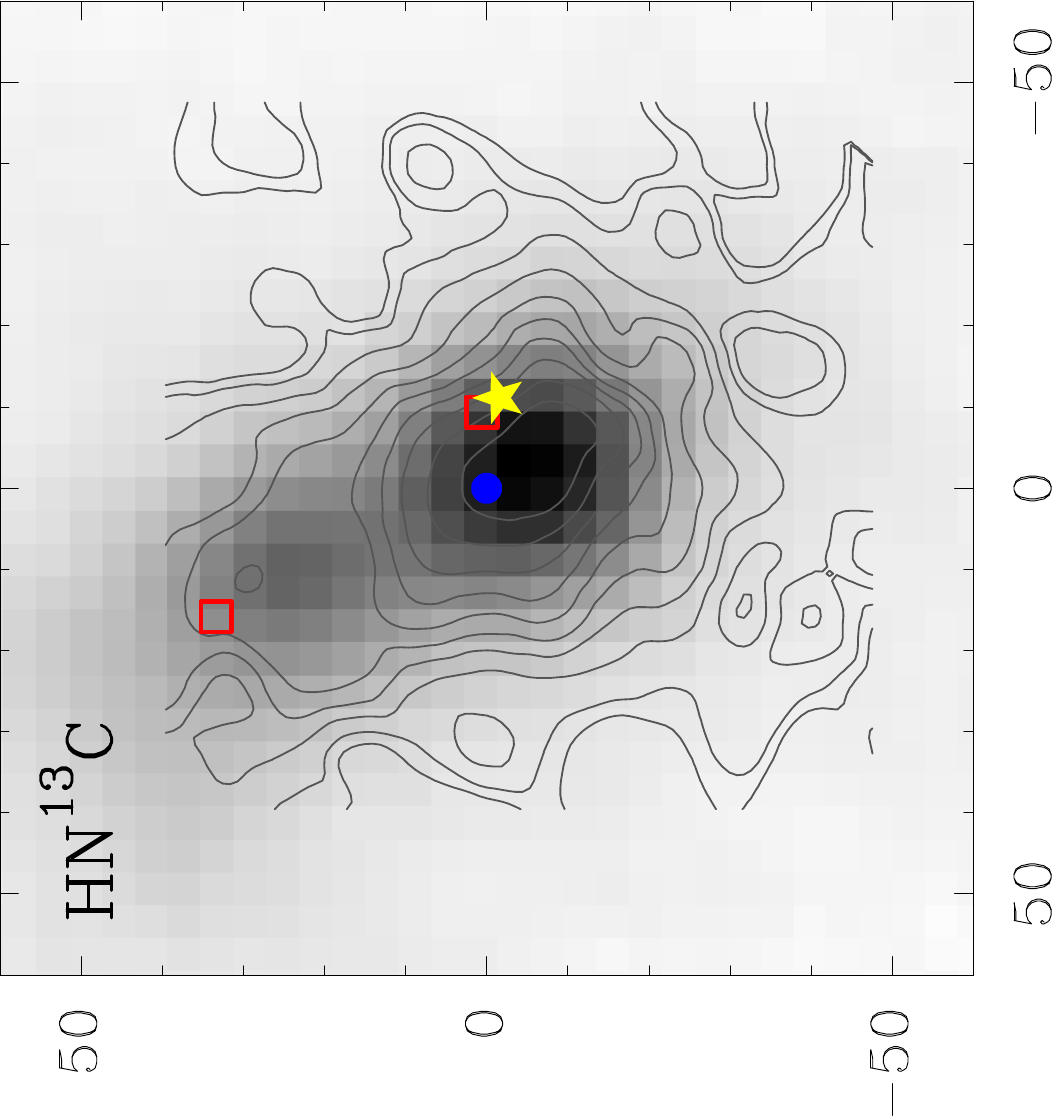}
\end{minipage}
\hspace{0.3mm}
\begin{minipage}[b]{0.235\textwidth}
    \includegraphics[width=\textwidth,angle=-90]{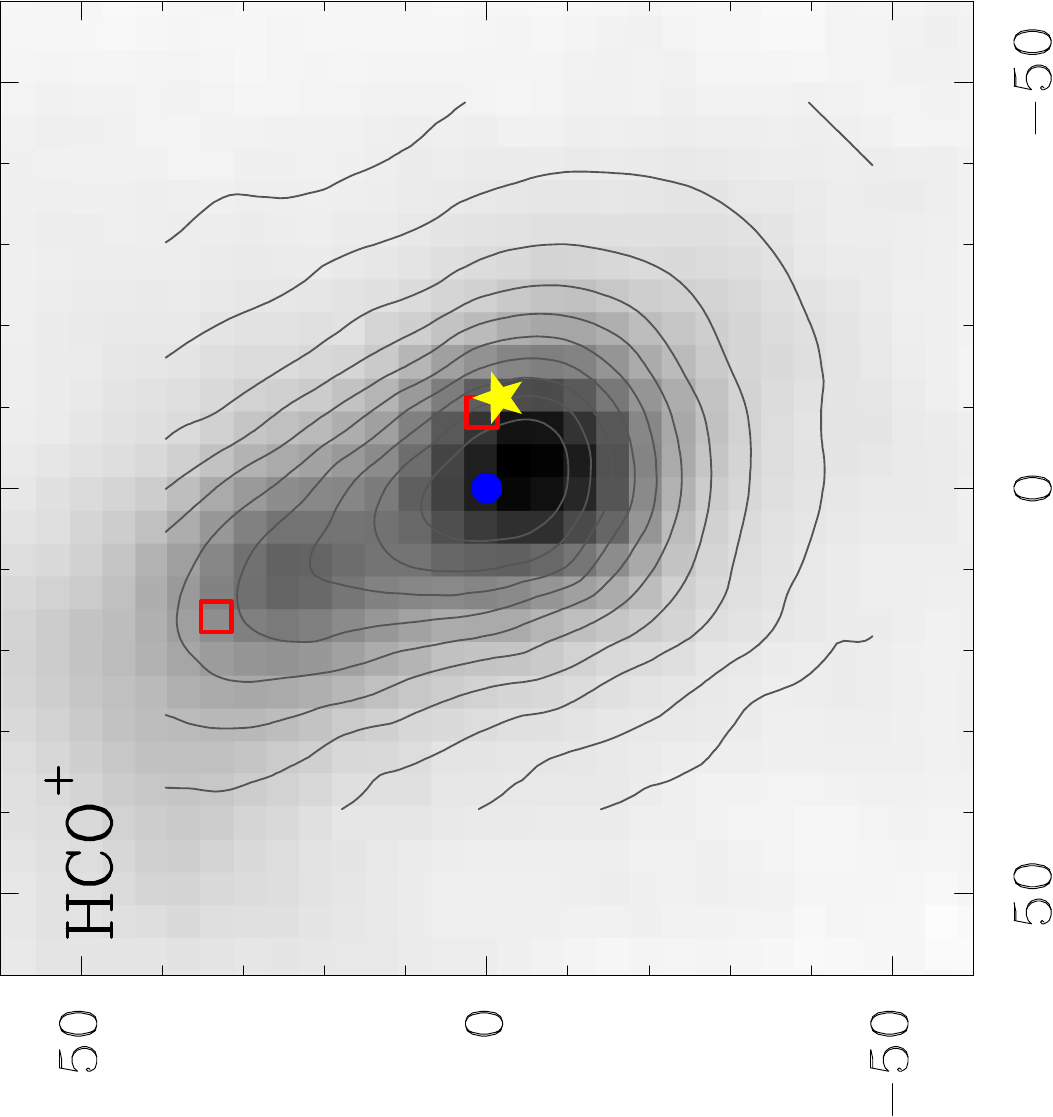}
\end{minipage}

\begin{minipage}[b]{0.235\textwidth}
    \includegraphics[width=\textwidth,angle=-90]{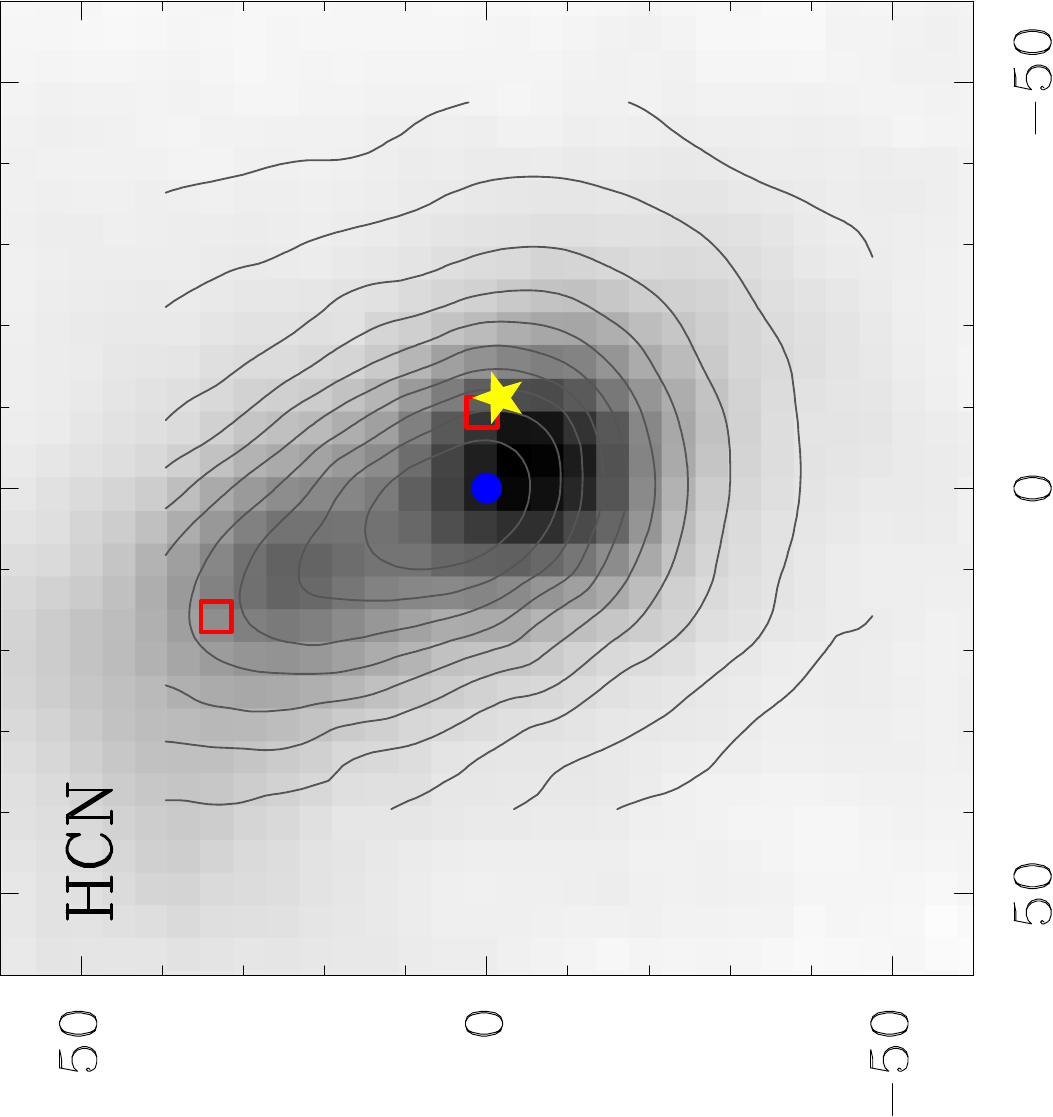}
\end{minipage}
\hspace{0.3mm}
\begin{minipage}[b]{0.235\textwidth}
    \includegraphics[width=\textwidth,angle=-90]{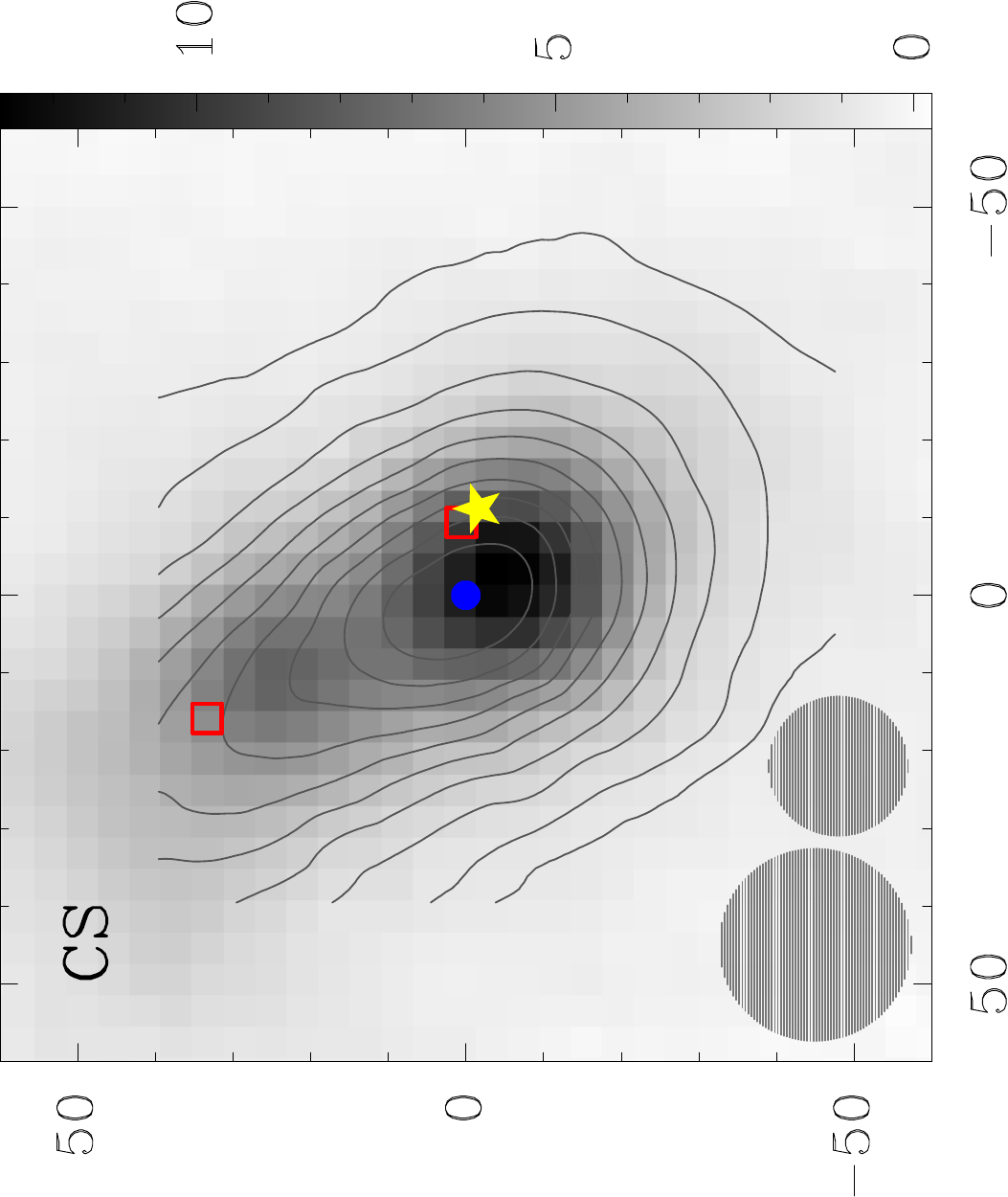}
\end{minipage}


\caption{\footnotesize
Integrated intensity maps of molecular lines observed in G328.567--0.535 (contours).
The contours represent levels of 5\%, 10\% and then to 90\% of the peak values in 10\% increments.
The peak values (in K~km/s) are:
1.1 for c-C$_3$H$_2$($7_{0,7}$--$6_{1,6}$),
19.5 for CCH (integrated over two lines: $J=7/2$--$5/2$, $F=3$--$2$ and 2--1),
3.6 for CH$_3$OH($5_1$--$4_1$~A$^-$),
3.8 for H$_2$CS, 7.7 for SO,
6.7 for H$^{13}$CO$^+$, 1.3 for HN$^{13}$C,
71.2 for HCO$^+$, 85.2 for HCN, and 68.9 for CS.
The grayscale background shows the 870~$\mu$m continuum map \cite{ATLASGAL}.
The intensity scale for the 870~$\mu$m cmap (Jy/beam) is shown on the CS map.
The maps display IRAS source (yellow star) and MSX sources (red squares).
The small blue circle indicates the position for which column densities and fractional molecular abundances were calculated (Sect.~5.2).
The bottom-left corner of the CS map shows the main-beam sizes of the APEX-12m telescope (24$''$ at 1200~$\mu$m and 18$''$ at 870~$\mu$m).}
\label{G328mom0}
\end{figure}

\begin{figure}[htbp]

\begin{minipage}[b]{0.235\textwidth}
    \includegraphics[width=\textwidth,angle=-90]{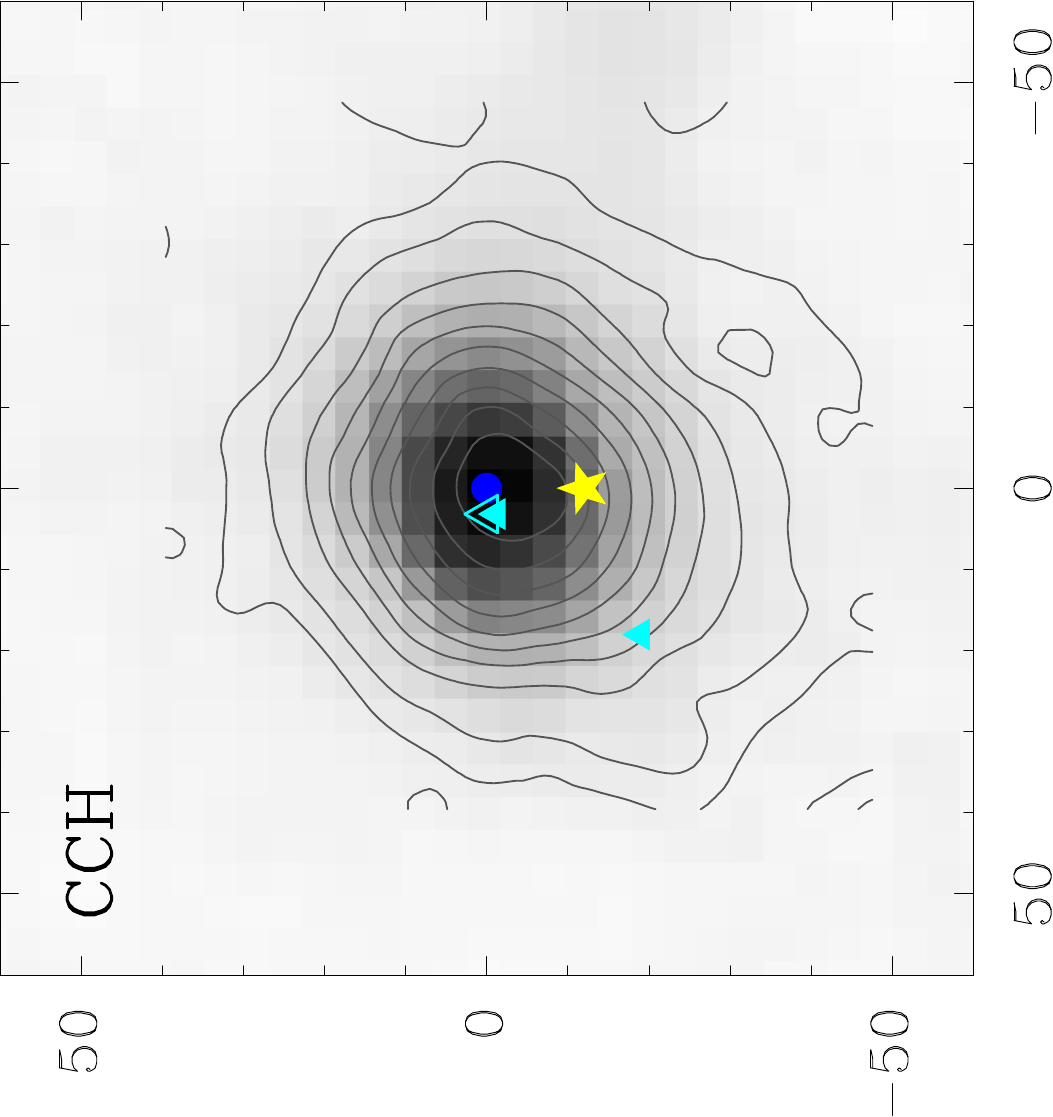}
\end{minipage}
\hspace{0.3mm}
\begin{minipage}[b]{0.235\textwidth}
    \includegraphics[width=\textwidth,angle=-90]{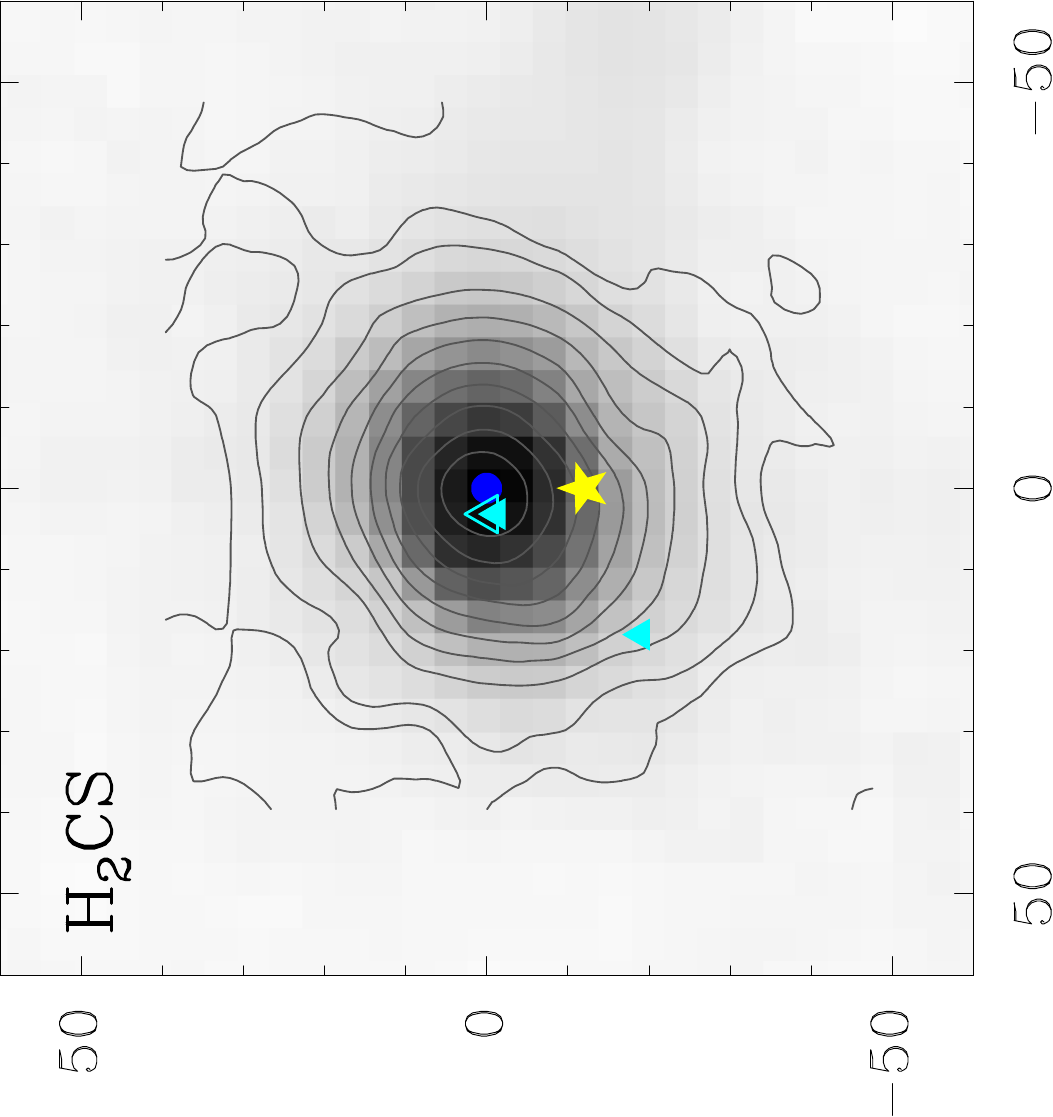}
\end{minipage}
\hspace{0.3mm}
\begin{minipage}[b]{0.235\textwidth}
    \includegraphics[width=\textwidth,angle=-90]{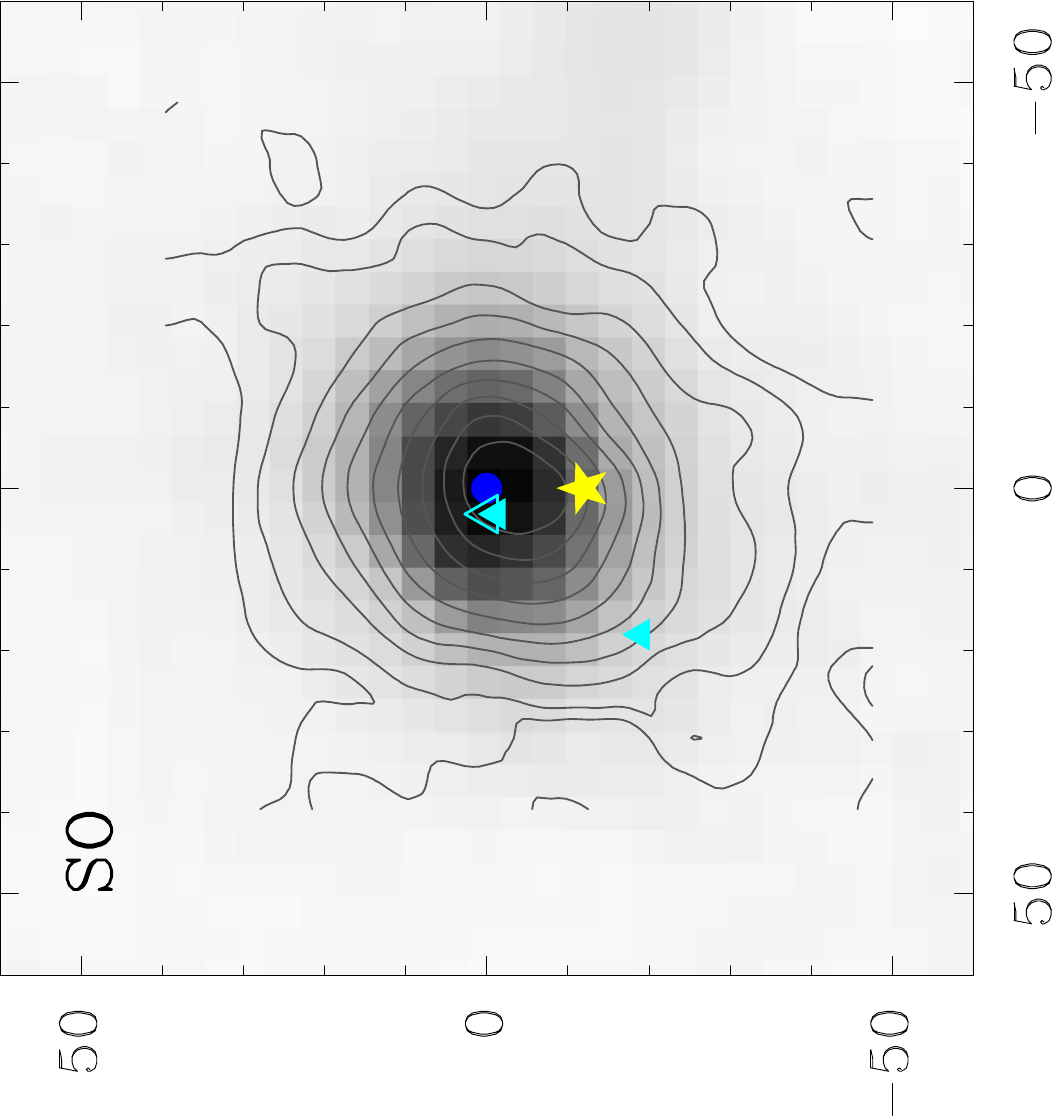}
\end{minipage}
\hspace{0.3mm}
\begin{minipage}[b]{0.235\textwidth}
    \includegraphics[width=\textwidth,angle=-90]{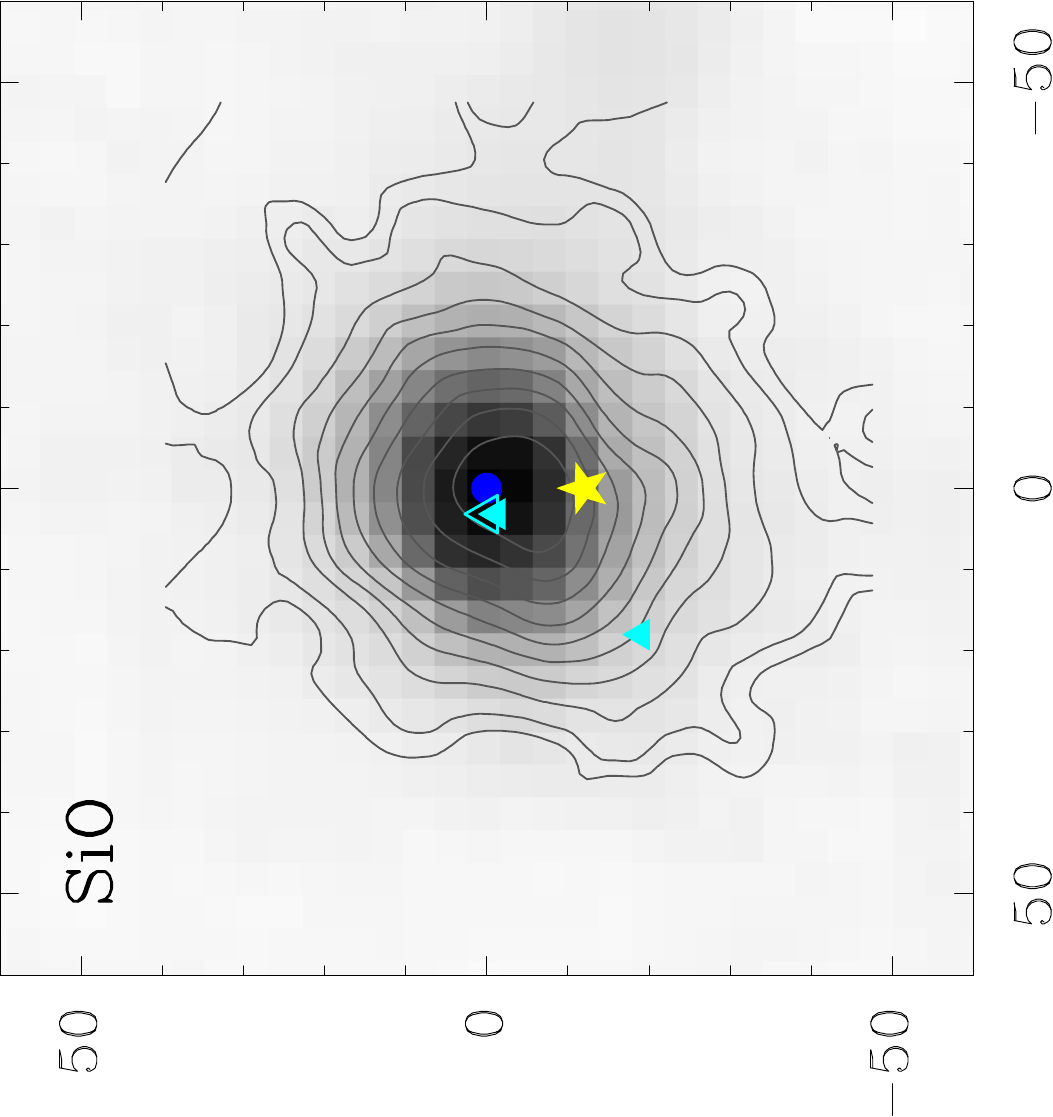}
\end{minipage}

\begin{minipage}[b]{0.235\textwidth}
    \includegraphics[width=\textwidth,angle=-90]{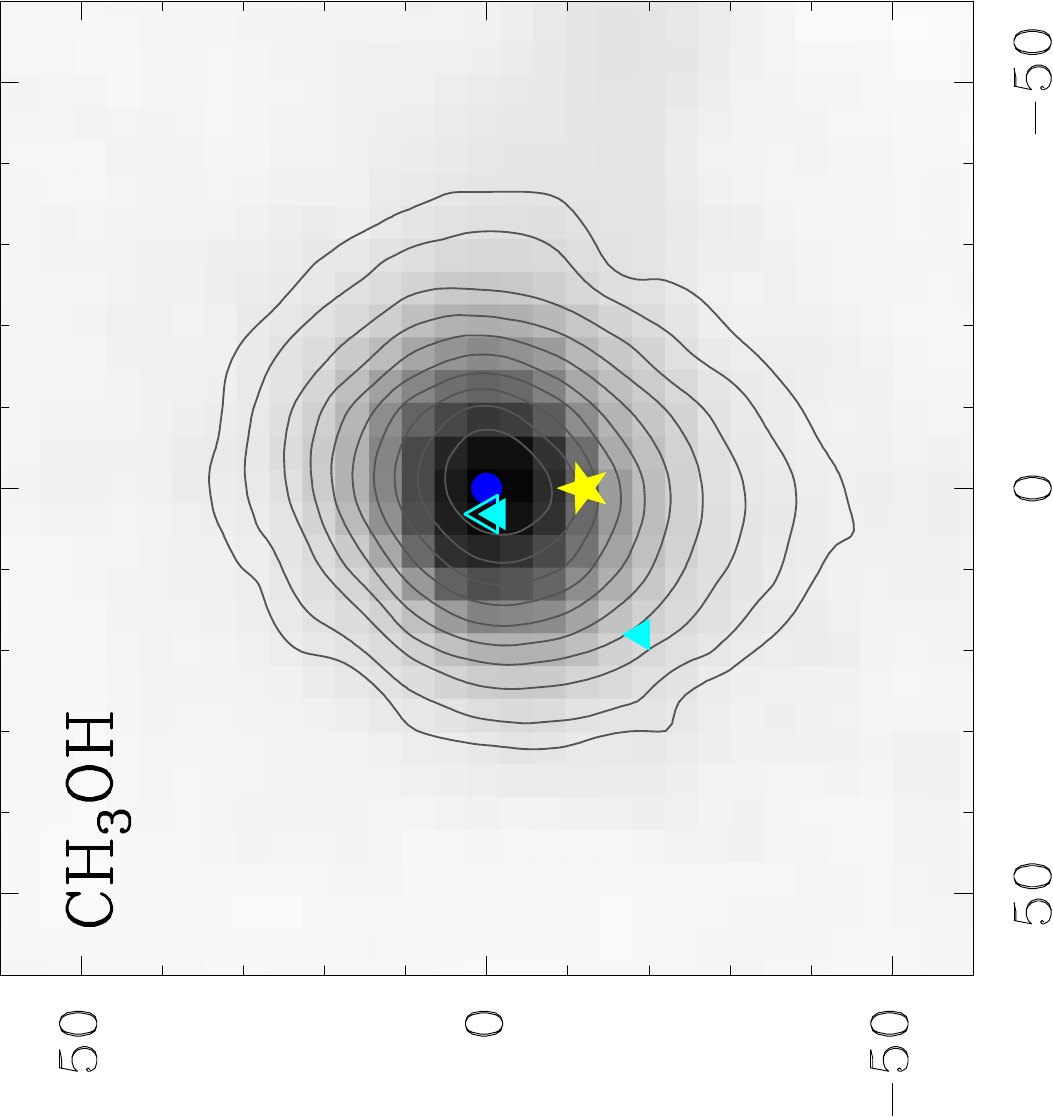}
\end{minipage}
\hspace{0.3mm}
\begin{minipage}[b]{0.235\textwidth}
    \includegraphics[width=\textwidth,angle=-90]{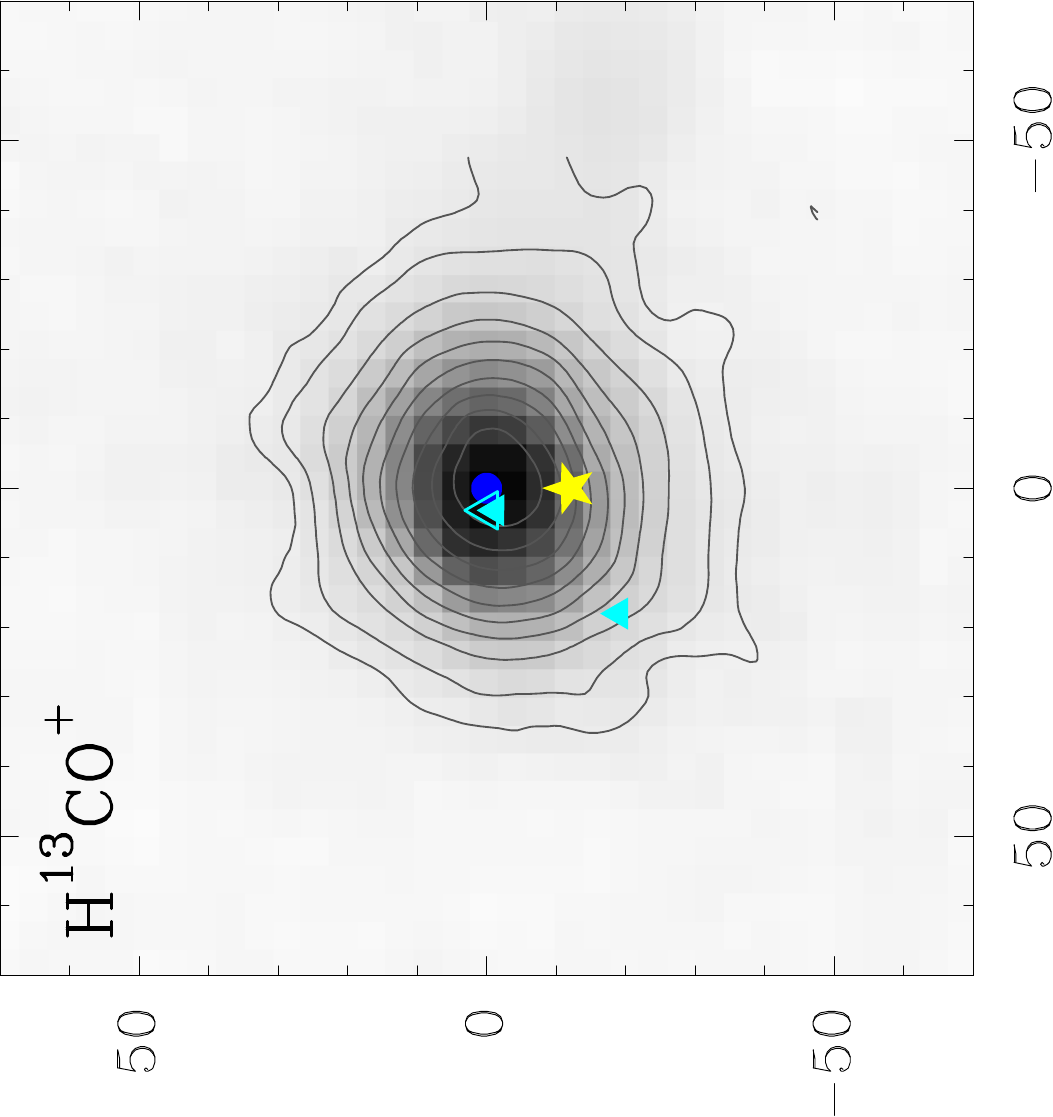}
\end{minipage}
\hspace{0.3mm}
\begin{minipage}[b]{0.235\textwidth}
    \includegraphics[width=\textwidth,angle=-90]{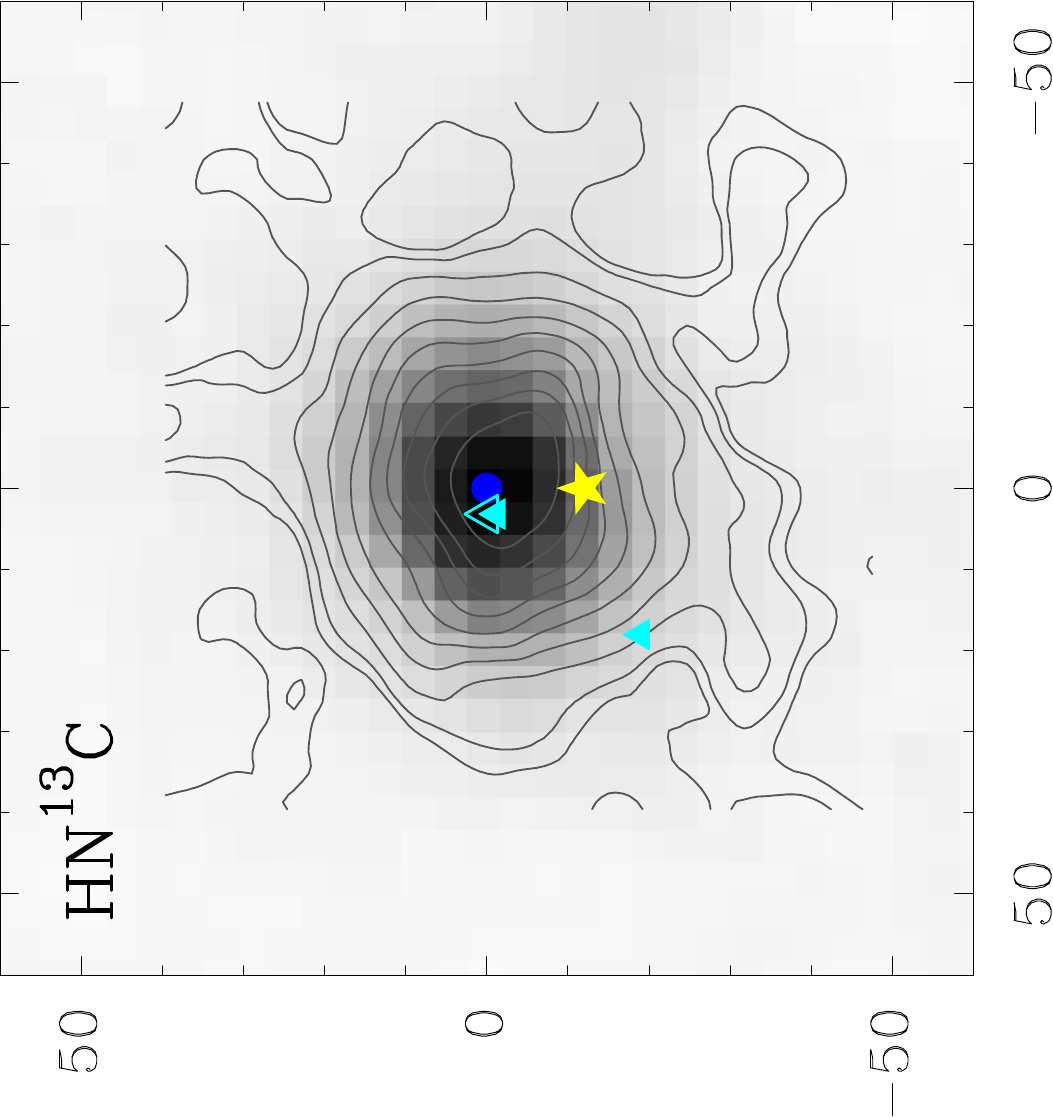}
\end{minipage}
\hspace{0.3mm}
\begin{minipage}[b]{0.235\textwidth}
    \includegraphics[width=\textwidth,angle=-90]{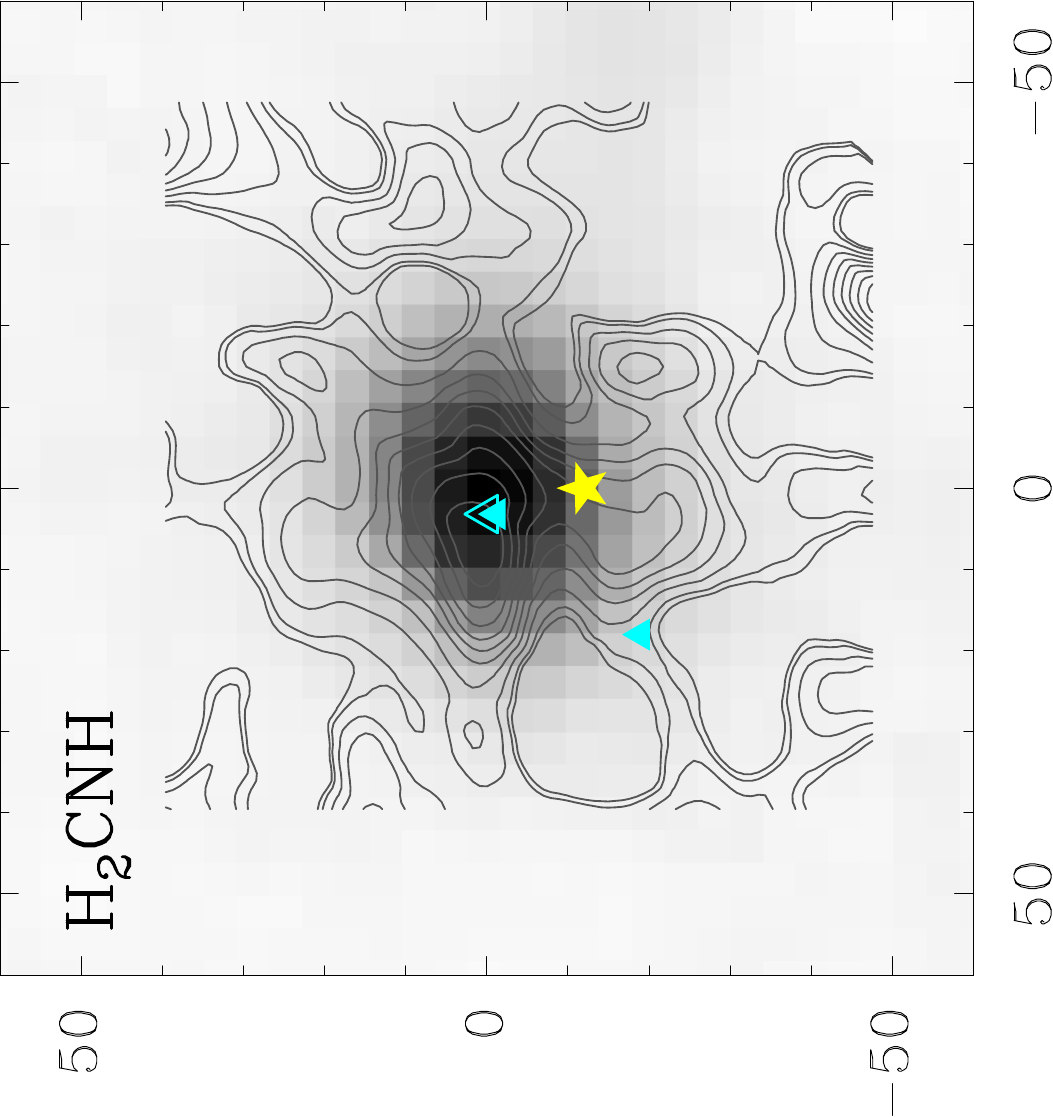}
\end{minipage}

\hspace{10mm}
\begin{minipage}[b]{0.235\textwidth}
    \includegraphics[width=\textwidth,angle=-90]{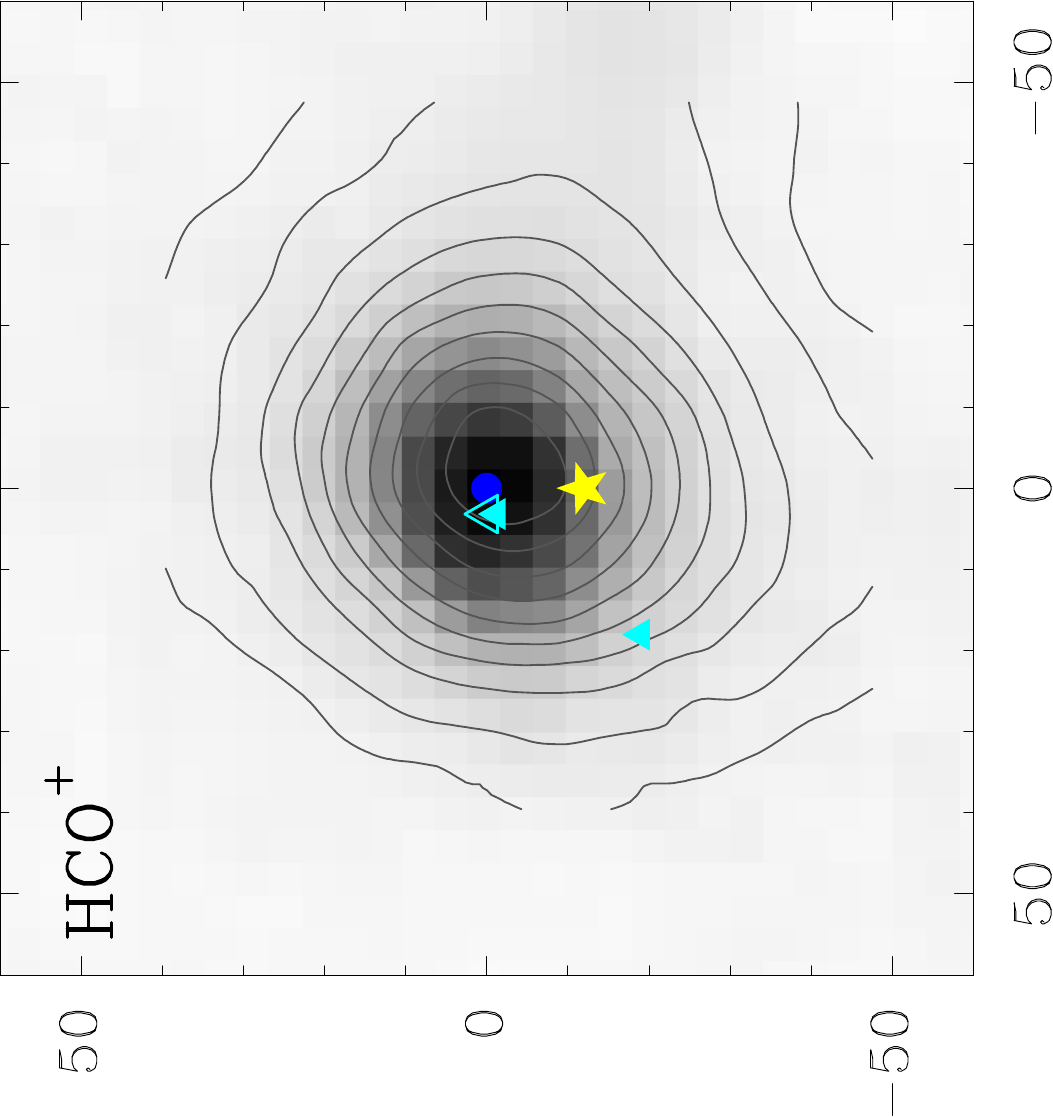}
\end{minipage}
\hspace{0.3mm}
\begin{minipage}[b]{0.235\textwidth}
    \includegraphics[width=\textwidth,angle=-90]{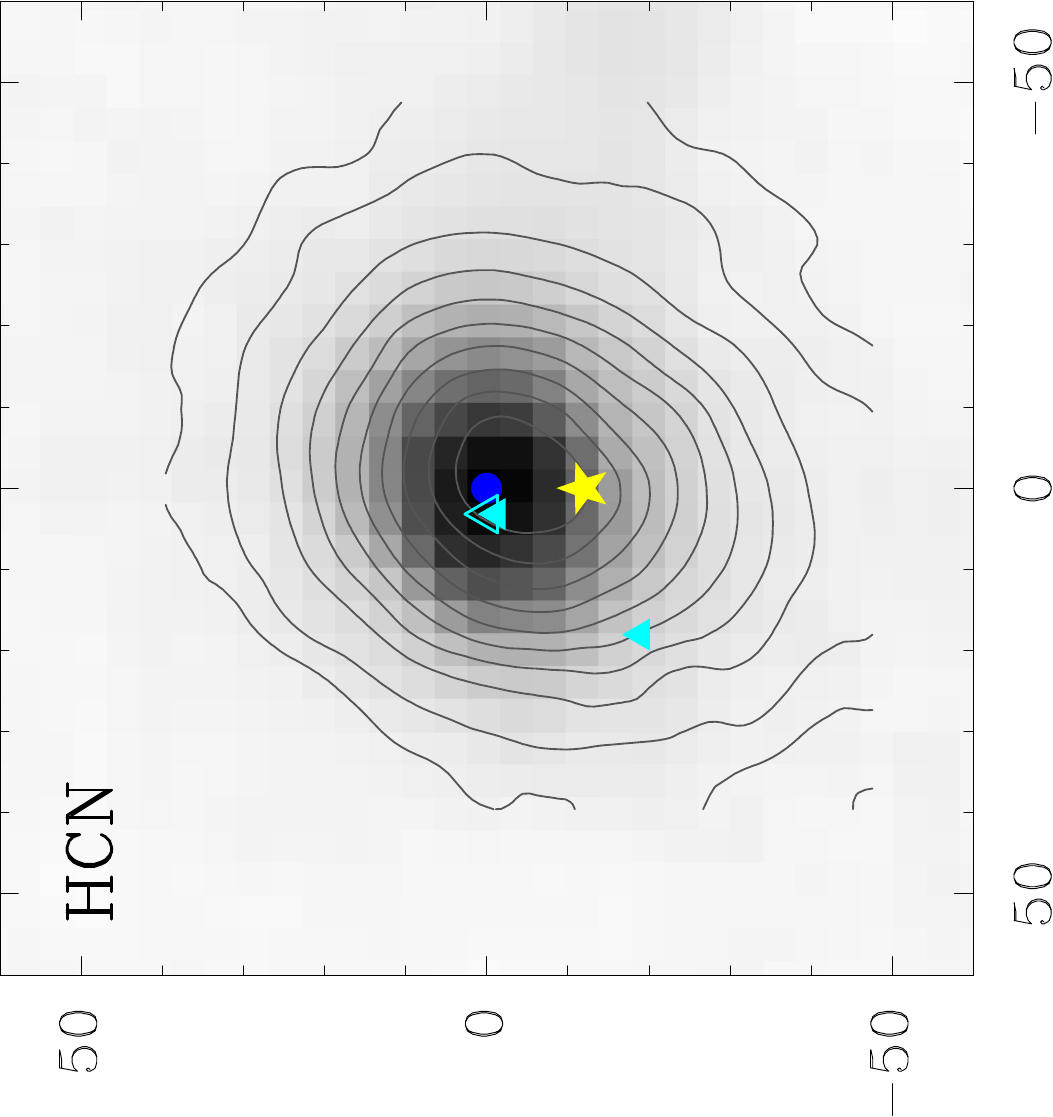}
\end{minipage}
\hspace{0.3mm}
\begin{minipage}[b]{0.235\textwidth}
    \includegraphics[width=\textwidth,angle=-90]{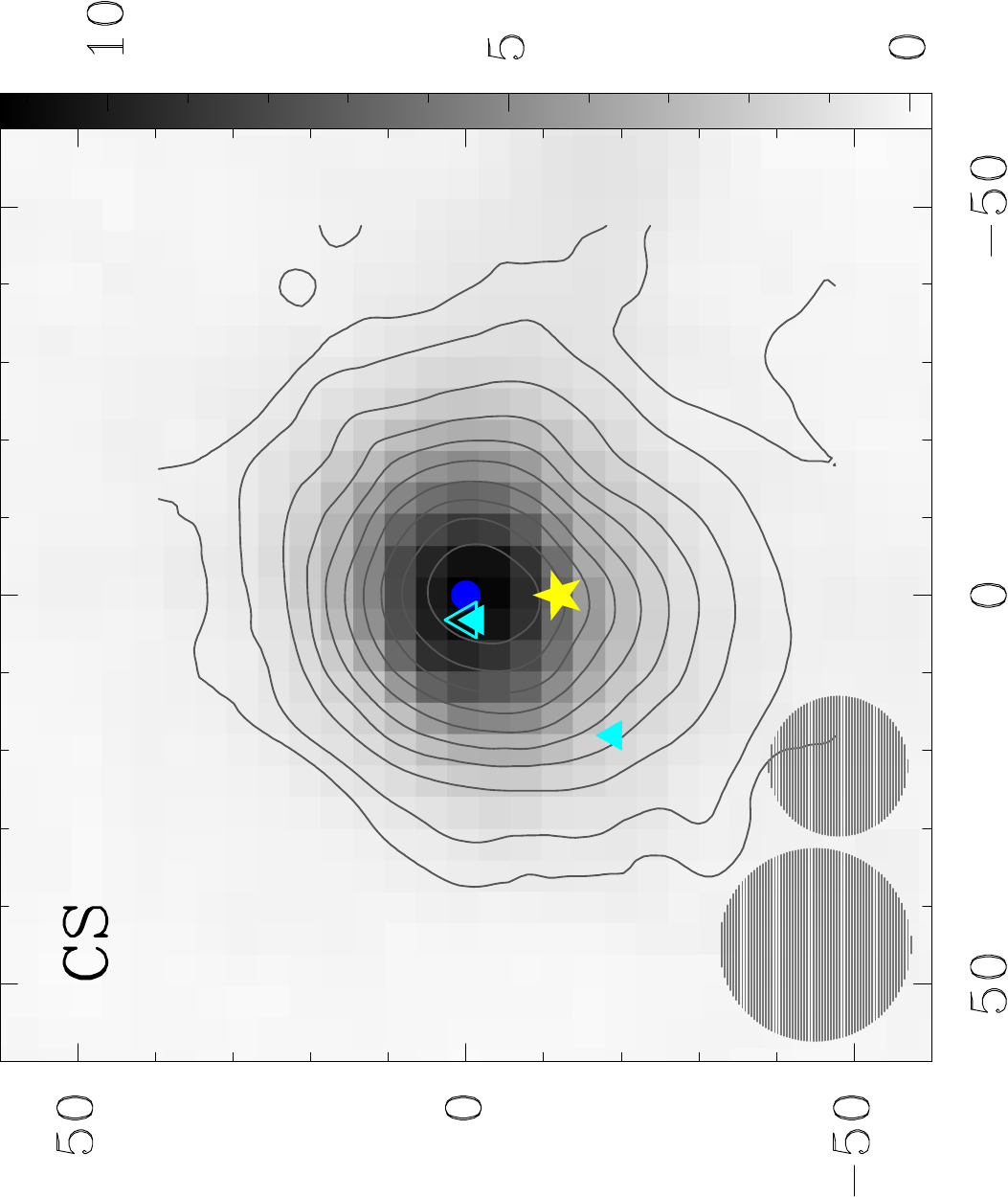}
\end{minipage}

\caption{\footnotesize
Integrated intensity maps of molecular lines observed in G340.969--1.022 (contours).
The contours represent levels of 5\%, 10\% and then to 90\% of the peak values in 10\% increments.
The peak values (in K~km/s) are:
13.1 for CCH (integrated over two lines: $J=7/2$--$5/2$, $F=3$--$2$ and 2--1),
4.2 for H$_2$CS, 11.7 for SO, 10.0 for SiO,
11.8 for CH$_3$OH($5_1$--$4_1$~A$^-$),
7.2 for H$^{13}$CO$^+$, 1.4 for HN$^{13}$C, 0.7 for H$_2$CNH ($4_{1,3}$--$3_{1,2}$),
68.9 for HCO$^+$, 63.2 for HCN, and 44.6 for CS.
The grayscale background shows the 870~$\mu$m continuum map \cite{ATLASGAL}.
The intensity scale for the 870~$\mu$m cmap (Jy/beam) is shown on the CS map.
The maps display the IRAS source (yellow star) and methanol masers (open blue triangle represents class~I methanol maser, while filled triangles represent a class~II methanol masers).
The small blue circle indicates the position for which column densities and fractional molecular abundances were calculated (Sect.~5.2).
The bottom-left corner of the CS map shows the main-beam sizes of the APEX-12m telescope (24$''$ at 1200~$\mu$m and 18$''$ at 870~$\mu$m).}
\label{G340mom0}
\end{figure}

Maps of the integrated line intensities are shown in Figs.~\ref{G268mom0}--\ref{G340mom0}.
These maps also display dust continuum emission (at 350~$\mu$m for G268.42 \cite{Pir22} and at 870~$\mu$m for the other two regions \cite{ATLASGAL}).
The positions of IRAS, MSX sources, and maser sources are indicated on the maps.

The 350~$\mu$m continuum emission in G268.42 is concentrated in two cores, with the southeastern core exhibiting higher intensity (Fig.~\ref{G268mom0}).
Significant differences in the spatial distribution of various molecular lines are observed in this region.
Emission from c-C$_3$H$_2$, CCH, H$_2$CS, H$^{13}$CO$^+$, CS, HCN, and HCO$^+$ is primarily concentrated toward the southeastern core (G268.42~S), whereas lines of NO, SiO, SO, SO$_2$, and CH$_3$OH are most intense toward the northwestern core (G268.42~N; Fig.~\ref{G268mom0}).

The 870~$\mu$m continuum map of G328.567, much like the molecular line maps, shows an elongation along the northeast--southwest axis; this is likely due to the presence of two closely spaced cores associated with MSX sources. No significant differences in the spatial intensity distribution of the various lines are generally noted.
The intensity peaks for most lines are located near the position of the IRAS source in the southwestern part of the region (Fig.~\ref{G328mom0})

The morphology of the 870~$\mu$m emission region in G340.969 is nearly spherically symmetric. The shapes of the molecular emission regions are also nearly spherically symmetric and correlate with the continuum (Fig.~\ref{G340mom0}).

\newpage

\newpage

\subsection{Line Parameters}
\label{parlines}

Secondary processing of the spectral data including the extraction of spectral ranges containing lines, the subtraction of first-order polynomials, and the determination of line parameters via Gaussian fitting was performed using the CLASS software package and our own custom-developed programs.

The derived line parameters: integrated and peak intensities, velocities corresponding to the intensity peaks, and full widths at half maximum ($FWHM$) are presented in Table~\ref{table:parln} for selected positions near the centers of the molecular emission regions. These positions are marked on the maps (Figs.~\ref{G268mom0}--\ref{G340mom0}). For the G268.42 region, the line parameters are provided for the positions $(0'', -8'')$ and $(-24'', 16'')$, which are close to the centers of the S and N cores, respectively (Fig.~\ref{G268mom0}).
The c-C$_3$H$_2$ and H$^{13}$CO$^+$ molecular lines toward G268.42 N exhibit two components.
Significant differences in the spatial distribution of various molecular lines are observed in this region.

At the ($0'',0''$) position in G340.969, the CH$_3$OH, SO and SiO lines exhibit broad wings.
For these lines, Table~\ref{table:parln} provides the results of a two-component fit, with each component having a distinct central velocity and width.

For molecules with high optical depth (CS, HCN, and HCO$^+$), whose profiles toward the central regions of the cores deviate from a Gaussian shape, Table~\ref{table:parln} lists only the integrated intensities.

The spectra of CCH and NO consist of closely spaced lines.
Table~\ref{table:parln} presents the integrated intensities of three NO lines and the CCH doublet (see the footnote to Table~\ref{table:parln} and the caption to Fig.~\ref{G268mom0}).
The other parameters provided for these molecules are derived from the fit and correspond to the specific line listed in the first column of Table~\ref{table:parln}.
Toward the position close to emission peak in G268.42~N, the SO lines have an optical depth greater than unity ($\tau \sim 1$--$2$, as obtained from the fit).
The H$^{13}$CO$^+$(3--2) line optical depth toward G268.42~S is also close to unity.

\section{Physical Parameters and Chemical Composition of Cores}
\label{sec:physpar}

\subsection{Sizes, Velocity Dispersions, and Virial Masses of Cores}
\label{sec:sizes}

To estimate the sizes of the emission regions, a convolution of a two-dimensional elliptical Gaussian function (with free parameters) and a two-dimensional circular Gaussian (with a width equal to the telescope main-beam width) was fitted to the integrated intensity maps (see \cite{Pir03} for details).
The sizes of the cores were determined as the geometric mean of the major and minor axes of the fitted two-dimensional elliptical Gaussian.
The center coordinates of the fitted ellipses (expressed as offsets $\Delta\alpha$ and $\Delta\delta$ from the map center), the axis ratios, and the angular ($\Delta\Theta$) and linear ($d$) sizes of the emission regions measured at half-maximum intensity level for various spectral lines are presented in Table~\ref{table:physpar}, along with their associated uncertainties.
The centers of the emission regions for the various lines are located within $5''$ of one another in both the G340.969 and G268.42~N cores (with the exception of the SiO line).
In the G268.42~S and G328.567 cores, the centers of the emission regions for the c-C$_3$H$_2$($7_{0,7}$--$6_{1,6}$) line are shifted by a larger distance relative to those found for the other spectral lines.
The mean sizes of the emission regions are $\sim 0.4$~pc for G268.42~S, $\sim 0.2$~pc and $\sim 0.25$~pc for G268.42~N and G340.969, respectively. In G328.567, the sizes of the regions vary from $\sim 0.24$~pc for methanol to $\sim 0.6$~pc for CCH; this may be due to the presence of two closely spaced cores that are not resolved in our observations.

\begin{figure}[htbp]

\begin{minipage}[b]{0.25\textwidth}
    \includegraphics[width=\textwidth,angle=-90]{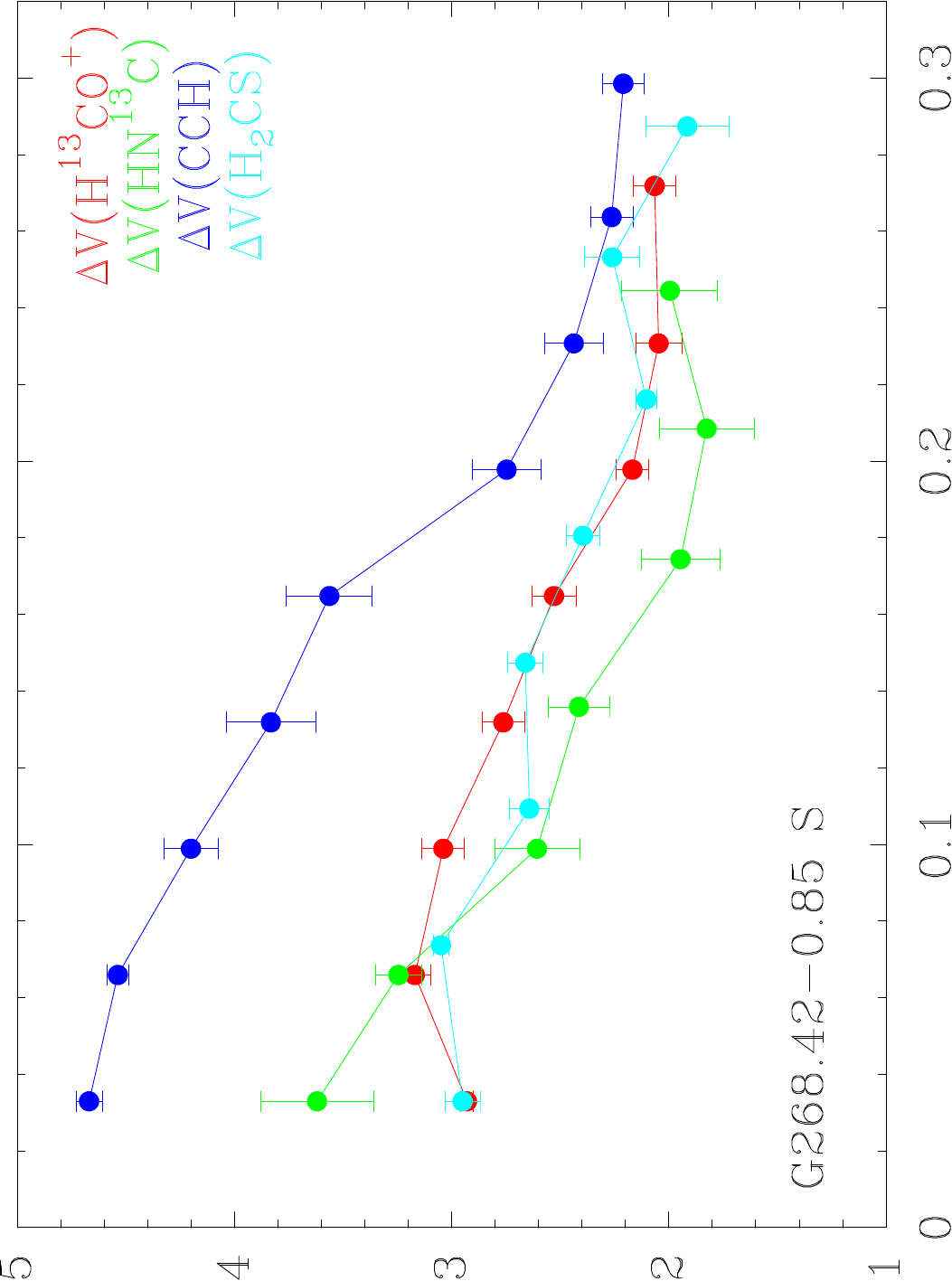}
\end{minipage}
\hspace{18mm}
\begin{minipage}[b]{0.25\textwidth}
    \includegraphics[width=\textwidth,angle=-90]{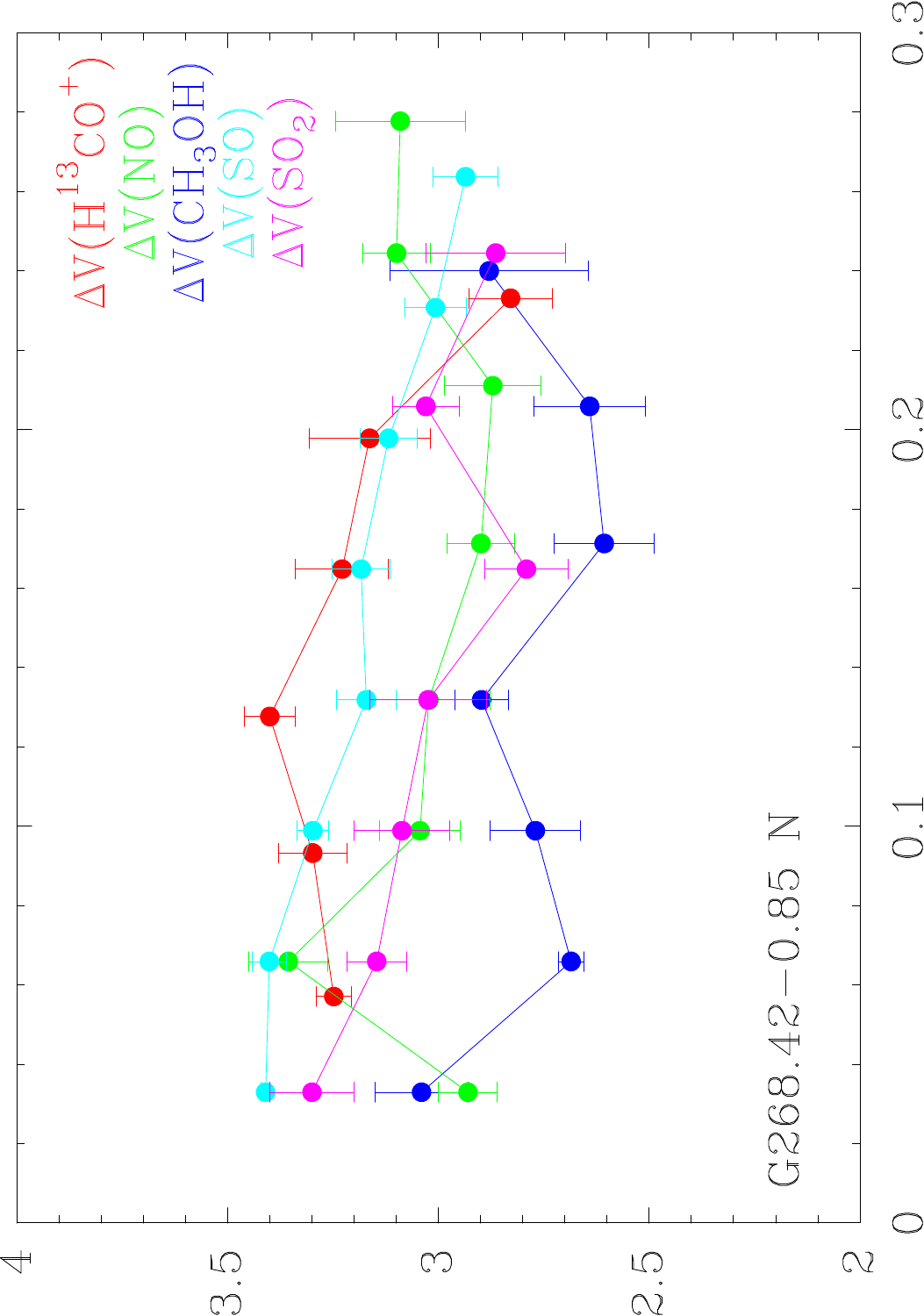}
\end{minipage}

\vskip 1mm

\begin{minipage}[b]{0.25\textwidth}
    \includegraphics[width=\textwidth,angle=-90]{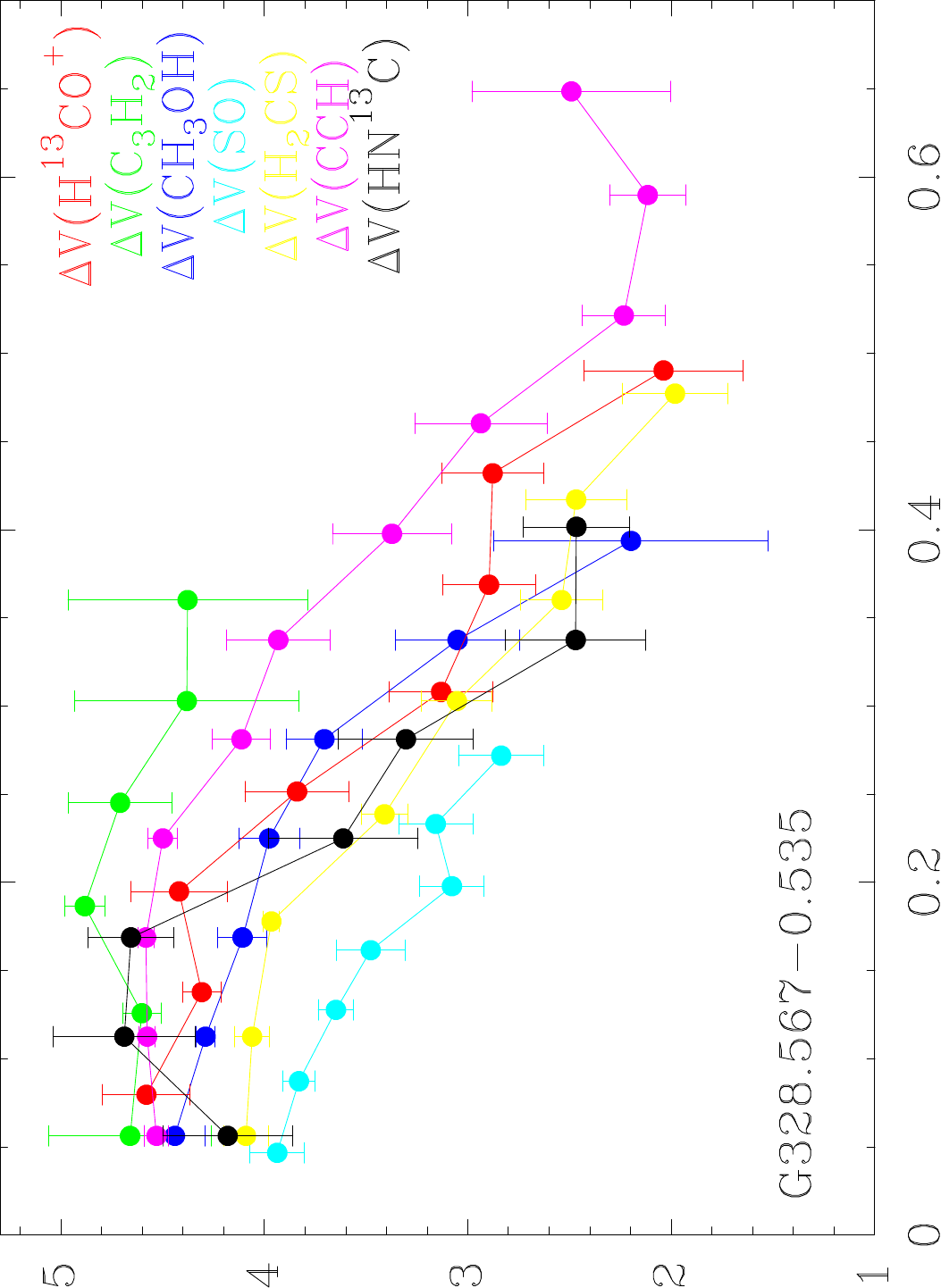}
\end{minipage}
\hspace{20mm}
\begin{minipage}[b]{0.25\textwidth}
    \includegraphics[width=\textwidth,angle=-90]{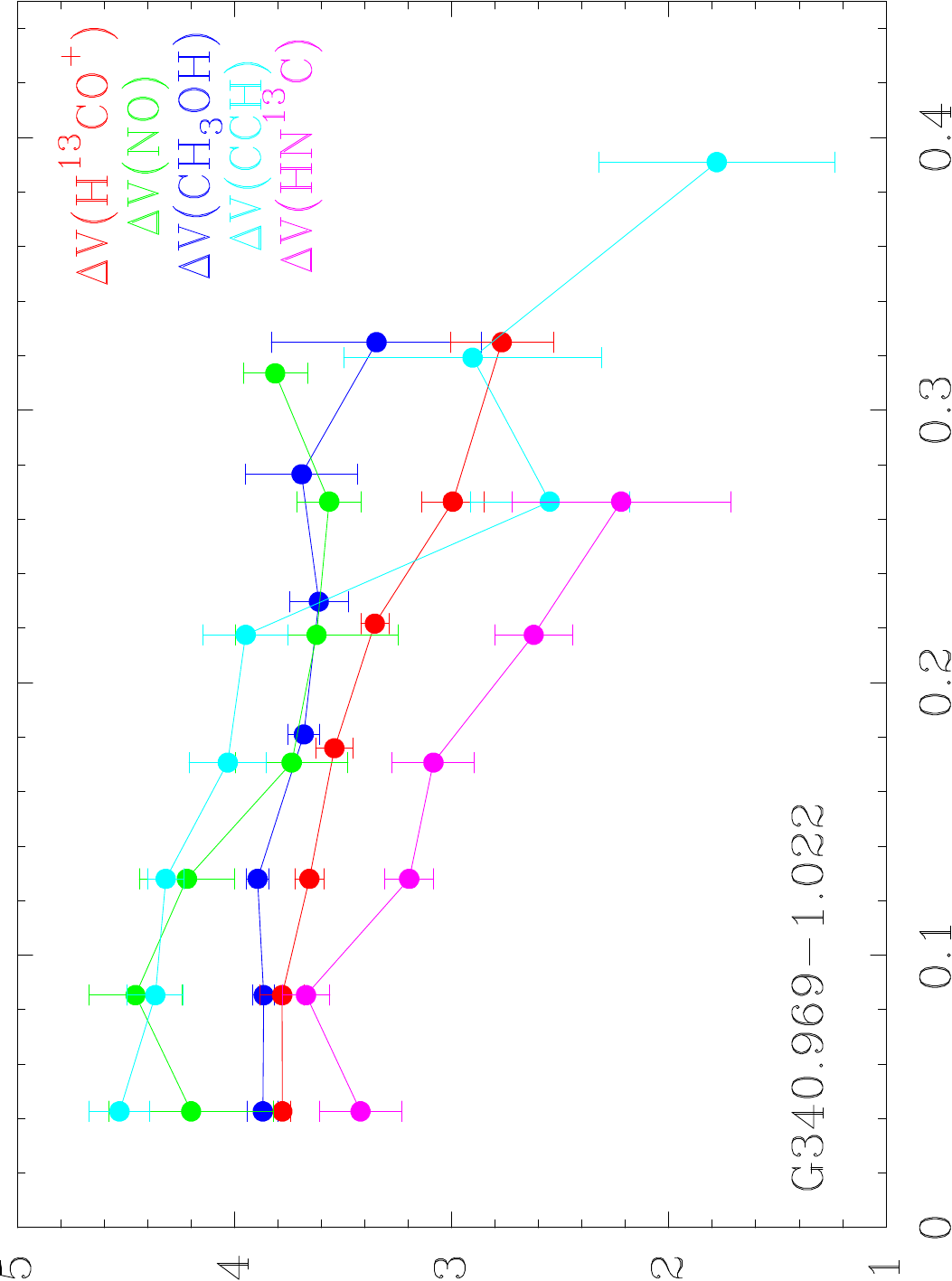}
\end{minipage}

\caption{\footnotesize
Dependence of the averaged widths of various lines on impact parameters.
The vertical axis scale is in km/s, the horizontal axis scale is in pc.
}
\label{fig:dv-b}
\end{figure}

Table~\ref{table:physpar} presents line widths averaged over the regions enclosed by the half-maximum contour of the integrated intensity.
The observed line widths significantly exceed the expected thermal widths, indicating non-thermal (turbulent) velocity dispersions within the cores.
Figure~\ref{fig:dv-b} shows the dependence of line widths averaged within specific ranges of integrated intensity on the impact parameter.
Mean line widths and their associated uncertainties were calculated using weights inversely proportional to the squares of the individual line-width uncertainties at each point
(see \cite{Pir03} for details).
In G268.42~S, G328.567, and G340.969, the line widths are $\sim 1.5$--$2$ times greater toward the centers of the emission regions than at the periphery
(in the latter case, a larger scatter is observed between the different trends).

In G268.42~N, no clear trends are observed. Based on the core sizes and mean line widths, the virial masses can be estimated as
$M_{\rm vir}(M_{\odot}) = 105 \langle\Delta V\rangle^2 \cdot d$, where $\langle\Delta V\rangle$ and $d$ are expressed in km/s and pc, respectively (see, e.g., \cite{Pir03}).
This expression is valid for spherically symmetric cores of constant density, without accounting for external pressure and magnetic fields.
Since the central regions of the cores (with the exception of G268.42~N) clearly exhibit enhanced dynamical activity connected with the influence of young stellar objects,
the $\langle\Delta V\rangle$ values for G268.42~S and G340.969 were the approximate line widths at the periphery (2.2 and 3.5~km/s, respectively).
For G268.42~N, a value of 3~km/s was used. The core sizes were taken as the mean values of the emission region sizes in various lines (Table \ref{table:physpar}):
0.4~pc for G268.42~S, 0.2~pc for G268.42~N, and 0.25~pc for G340.969.
The resulting virial masses are:
$\sim 200~M_{\odot}$ (G268.42~S),
$\sim 190~M_{\odot}$ (G268.42~N),
$\sim 320~M_{\odot}$ (G340.969).
For the G328.567 region, where individual cores could not be resolved in the observations, no calculations were performed.
The core masses ($M$), derived from dust continuum observations, are $\sim 360~M_{\odot}$ (G268.42~S) \cite{Pir22} and $411~M_{\odot}$ (G340.969) \cite{Csengeri17}.
The virial parameters ($\alpha=M_{\rm vir}/M$) are $\sim 0.6$ and $\sim 0.8$ for G268.42~S and G340.969, respectively.
These values are typical for regions of massive star formation (see, e.g., \cite{Kauffmann13}).
Note that values of $\alpha < 2$ may indicate gravitational instability or the presence of a magnetic field that keeps the cores in equilibrium \cite{Kauffmann13}.

\subsection{Column Densities of Molecules}
\label{sec:colden}

The MADCUBA software package\,\footnote{http://cab.inta-csic.es/madcuba/MADCUBA\_IMAGEJ/ImageJMadcuba.html}
was used to calculate the column densities of molecules. It facilitated the search for specific molecular lines across the entire frequency range, while the SLIM program from this package was employed to fit model profiles (under the assumption of local thermodynamic equilibrium) to the observational data \cite{MADCUBA}.
The CDMS and JPL spectral databases were used to identify the relevant molecular lines.
The fitting parameters included the molecular column density ($N$), the excitation temperature ($T_{\rm EX}$), the line width and center (which were constrained to be identical when analyzing multiple transitions of the same molecule), and the optical depth of each line.
Unlike the rotational diagram method, this approach which assumes the same line widths and centers and allows for the visual inspection of fit results enables data selection; specifically, it allows for the exclusion of lines that deviate significantly in velocity or width from the rest (for example, maser lines).

Molecular column densities were calculated toward the positions listed in Table~\ref{table:parln}.
Fractional molecular abundances ($X$) were determined as the ratio of the column density of each molecule to the column density of molecular hydrogen. The latter was estimated based on dust continuum observations toward these positions, using regions $24''$ in size, at a wavelength of 1.2~mm for G268.42 \cite{Pir07} and at 870~$\mu$m for G328.567 and G340.969 (ATLASGAL). Dust temperatures were assumed to be 30~K (for both cores in G268.42), 35~K (for G328.567), and 23~K (for G340.969), close to the estimates from the literature \cite{Pir07,Urq22}. The dust opacity coefficient at a given wavelength $\lambda$ was calculated as $k_{\lambda} = k_{1200} (1200/\lambda)^{\beta}$, where $k_{1200}$ (the value at~1.2 mm) is $1\text{ cm}^2 \text{ g}^{-1}$ \cite{OH94}, and the index $\beta$ is taken to be 2.

\begin{figure}[htbp]

\begin{minipage}[b]{\textwidth}
    \includegraphics[width=\textwidth,angle=-0]{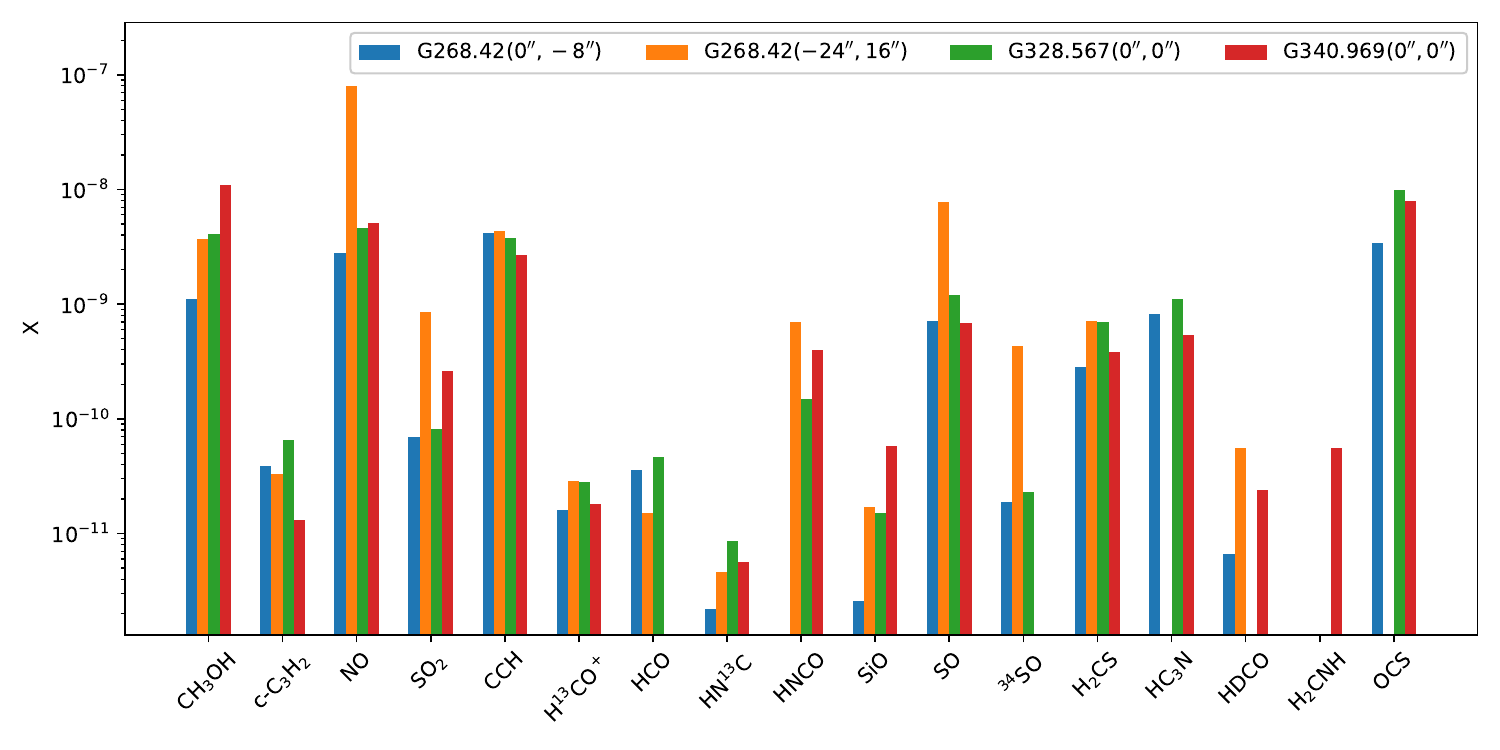}
\end{minipage}
\caption{\footnotesize
Fractional molecular abundances calculated toward positions close to molecular peaks in the cores.}
\label{fig:colden_histo}
\end{figure}

The calculated column densities, excitation temperatures, and fractional molecular abundances toward specific core positions are presented in Table \ref{table:colden}. In cases where only a single line was detected, or where the fitting process failed to converge, the excitation temperature was set to a value close to the excitation temperature of thermal methanol lines. The excitation temperatures of SO$_2$ toward G268.42($0'',-8''$) and G340.969($0'',0''$), calculated from several lines of this molecule, were found to be significantly higher than the corresponding values for methanol, indicating that the SO$_2$ lines trace regions with higher temperatures.
In calculating $N$(SO$_2$) for these positions as well as for G268.42($-24'',16''$) the derived $T_{\rm EX}$(SO$_2$) values were used.
For the majority of other lines toward G268.42($-24'',16''$), the excitation temperature was assumed to be 15~K, consistent with the $T_{\rm EX}$ estimates obtained for methanol, CCH, SO, and HNCO.
In the latter case, the $T_{\rm EX}$ value calculated from several HNCO lines is $13\pm 8$~K; a value of 15~K was adopted for the calculation of $N$(HNCO).
For G268.42($0'',-8''$), G328.567($0'',0''$), and G340.969($0'',0''$), the excitation temperatures for most lines were set to 20~K, 20~K, and 30~K, respectively, values close to the $T_{\rm EX}$(CH$_3$OH) estimates for these cores.
It should be noted that varying the excitation temperature from 20~K to 30~K does not significantly affect the $N$ estimates (the largest discrepancy is a factor of $\sim 2$, observed for HNCO). Figure~\ref{fig:colden_histo} shows a histogram of the fractional molecular abundances for all four positions.
We note enhanced abundance of NO, SO, $^{34}$SO, SO$_2$, HNCO, and HDCO in G268.42~N compared to the other cores, as well as higher abundances of SiO and methanol in this core compared to G268.42~S.
The G340.969 core exhibits higher abundances of methanol and SiO than the others. It should be noted that the H$_2$CNH emission was detected in this core.

\subsection{Analysis of Methanol Lines}
\label{sec:ch3oh}

Methanol lines were detected in all three regions (Table~\ref{table:parln}).
The largest number of lines and the highest intensities were observed in G340.969.
Using the SLIM program (from the MADCUBA package), we analyzed the methanol line parameters toward the aforementioned positions and determined the values of $N$ and $T_{\rm EX}$.
An analysis of the entire set of detected methanol lines revealed that, for some of them, the intensities and the center positions of the model profiles differed from the observed ones.
Among the lines observed in G340.969, the CH$_3$OH($11_0$--$10_1$\,A$^+$) line (250.507~GHz) stands out (Fig.~\ref{fig:G340_ch3oh}).
In addition to its high intensity, this line is distinguished from others by a narrower main profile and broad wings.
The $11_0$--$10_1$~A$^+$ transition belongs to a series of known class I methanol maser transitions, which also includes the $7_0$--$6_1$~A$^+$ transition at 44~GHz and the $8_0$--$7_1$~A$^+$ transition at 95~GHz.
In \cite{Baek23}, a comparative analysis of maps of the massive protostar S255IR~NIRS3 examining this specific line alongside others known to trace thermal and maser emission demonstrated
that the $11_0-10_1$\,A$^+$ line is a maser transition. Although the limited angular resolution of our observations did not allow us to distinguish between the centers of the emission regions for the $11_{0}$--$10_{1}$~A$^+$ line and other methanol lines, the emission region for this line is smaller than that of the $5_{1}$--$4_{1}$~A$^-$ line (243.916 GHz), which is of thermal origin (16$''$ and 23$''$, respectively).
Thus, the distinct profile shape of the $11_{0}$--$10_{1}$~A$^+$ line, its enhanced intensity, and the smaller size of its emission region lead to the conclusion that it is of maser origin.

The $5_{2}$--$4_{1}$~E line (266.838~GHz) also exhibits an intensity higher than that predicted by the model, even though its center position and line width are similar to those of thermal lines (Fig.~\ref{fig:G340_ch3oh}). No difference was found between the sizes of the emission regions for this line and the $5_{1}$--$4_{1}$~A$^-$ line. In \cite{Chen19}, this line observed in the massive star-forming region G352.630--1.067 was identified as a class I methanol maser. It is possible that, in the case of G340.969, the enhanced intensity of the $5_{2}$--$4_{1}$~E line is due to the presence of maser emission in addition to thermal emission; the latter determines the observed line width and the size of the emission region. It should be noted that the $4_2$--$5_1$~A$^+$ line (247.228~GHz) is a potential class II methanol maser, according to both model predictions \cite{Sobolev97,Cragg05} and observational characteristics \cite{Hernandez19}. However, this line is quite weak in our observed sources, which prevents us from drawing any firm conclusions regarding its nature.
Excluding the $11_0$--$10_1$~A$^+$, $5_2$--$4_1$~E, and $4_2$--$5_1$~A$^+$ lines from the dataset used for the LTE model analysis yields better fitting results (Fig.~\ref{fig:G340_ch3oh}).
The excitation temperature of the thermal methanol lines in G340.969 was found to be 31.2(0.2)~K.

In the G268.42 and G328.567 regions, the methanol lines are weaker than in G340.969, and fewer lines have been detected.
Toward the central positions of both cores in G268.42, as well as in G328.567, the $5_{2}$--$4_{1}$~E line is clearly detected.
The center of this line is slightly shifted in velocity relative to the centers of the other lines, and its intensity is significantly higher than the model-predicted value (see Figs.~\ref{fig:G268_ch3oh1}--\ref{fig:G328_ch3oh}).
The size of the emitting region for the $5_{2}$--$4_{1}$~E line in the G268.42~N core is smaller than that for the $5_1$--$4_1$~A$^-$ line ($22''$ and $30''$, respectively).
For the G268.42~S core, where the methanol lines are weaker, such a comparison could not be made.
Although the $11_{0}$--$10_{1}$~A$^+$ lines in both G268.42 cores are weaker than the $5_{2}$--$4_{1}$~E line (in contrast to G340.969), their intensities also differ significantly from the model-predicted values (Figs.~\ref{fig:G268_ch3oh1}, \ref{fig:G268_ch3oh2}).
In G328.567, the observed profile of the $11_{0}$--$10_{1}$ A$^+$ line deviates from a Gaussian shape, and the line center is shifted in velocity relative to the centers of the other lines (Fig.~\ref{fig:G328_ch3oh}).
The size of the emitting region for G328.567 in this line is smaller than the corresponding size in the $5_1$--$4_1$~A$^-$ line.
Excluding the $11_0$--$10_1$~A$^+$, $5_2$--$4_1$~E, and $4_2$--$5_1$~A$^+$ lines from the analysis for G268.42~S, G268.42~N and G328.567 (as was done for G340.969) yields better fitting results.
The excitation temperatures calculated from the remaining set of lines are $\sim 18$~K and $\sim 15$~K for G268.42$(0'', -8'')$ and $(-24'', 16'')$, respectively, and $\sim 23$~K for G328.567.
The optical depth of the methanol lines in all the objects is much less than unity.

To estimate the density toward the specified positions within the cores, we performed methanol excitation calculations using a non-LTE model (the model is described in \cite{Salii22}).
The input parameters included the peak intensities of the thermal lines (obtained by fitting Gaussians to each observed line individually), the line widths, and the filling factor (the ratio of the emitting region size to the size of the telescope's main beam).
The kinetic temperatures were either set to fixed values close to the $T_{\rm EX}$ estimates derived from the LTE analysis or treated as free parameters.
The results of these calculations are presented in Table \ref{model_ch3oh}. The density values for which the model intensities best fit the observed data generally exceed $10^7\text{ cm}^{-3}$, ranging depending on the object from $10^{7.25}\text{ cm}^{-3}$ (for G268.42 and G340.969) to $10^{7.75}\text{ cm}^{-3}$ (for G328.567).
The density estimate for G340.969 is the most reliable, as it has the narrowest confidence interval ($\Delta\log(n)=0.5$).
For G268.42 and G328.567, where fewer lines were detected compared to G340.969, the density estimates are less reliable.
The model-derived fractional abundances of methanol, within their confidence intervals (Table~\ref{model_ch3oh}), are consistent with the estimates obtained from the LTE analysis (Table~\ref{table:colden}).

\begin{table}[htbp]
\centering
\caption
{Model-based non-LTE estimates of physical parameters from methanol line analysis}
\vskip 2mm
\footnotesize
\begin{tabular}{l|l|l|l|l|}
\noalign{\hrule}\noalign{\smallskip}
Source, position  & T$_{\rm KIN}$(K) & $\log$(n(H$_2$)) & $\log$(N(CH$_3$OH)/$\Delta$V) & $\log$(N(CH$_3$OH/N(H$_2$) \\
\noalign{\smallskip}\hline\noalign{\smallskip}
G268.42($0'',-8''$)   & 30 (25--35)      & 7.25 (6.75--7.75)    & 8.8 (8.7--8.9)      & --9.0 (--9.0..--5.5) \\
G268.42($-24'',16''$) & 60$^1$ (10--140) & 4.75$^1$ (3.0--7.5)  & 8.9$^1$ (8.8--10.6) & --7.0 (--9.0..--5.5) \\
                      & 20$^2$           & 7.25$^1$ (6.0--7.5)  & 8.9 (8.8--9.2)      & --9.0 (--9.0..--5.5) \\
G328.567($0'',0''$)   & 30 (20--50)      & 7.75$^1$ (4.5--8.5)  & 9.2 (9.0--9.4)      & --9.0 (--9.0..--8.5) \\
                      & 20$^2$           & 7.75 (5.75--8.0)     & 10.4 (9.4--10.5)    & --9.0 (--9.0..--8.5) \\
G340.969($0'',0''$)   & 40 (30--50)      & 7.25 (7.0--7.5)      & 9.6 (9.4--9.7)      & -8.0$^1$ (--8.5..--5.5) \\
                      & 30$^2$           & 7.25 (7.0--7.5)      & 10.9 (10.8--11.0)   & --8.6 (--9.0..-8.0) \\
\noalign{\smallskip}\hline\noalign{\smallskip}
\end{tabular}

\flushleft
{\footnotesize
$^1$ -- Additional minima are present; $^2$ -- fixed value.
The 95\% confidence intervals are given in parentheses.
The full width at half maximum ($FWHM$) of the methanol line was set to 3~km/s (for G268.42) and 5~km/s (for G328.567 and G340.969) and remained constant throughout the calculations.
The filling factor was assumed to be 100\% (for G268.42), 75\% (for G328.567), and 85\% (for G340.969) and remained constant throughout the calculations.
}
\label{model_ch3oh}
\end{table}

\section{Kinematic Properties of Cores}
\label{sec:kinematics}

\subsection{Line-of-sight Velocity Maps}

\begin{figure}[htbp]

\begin{minipage}[b]{0.38\textwidth}
    \includegraphics[width=\textwidth,angle=-90]{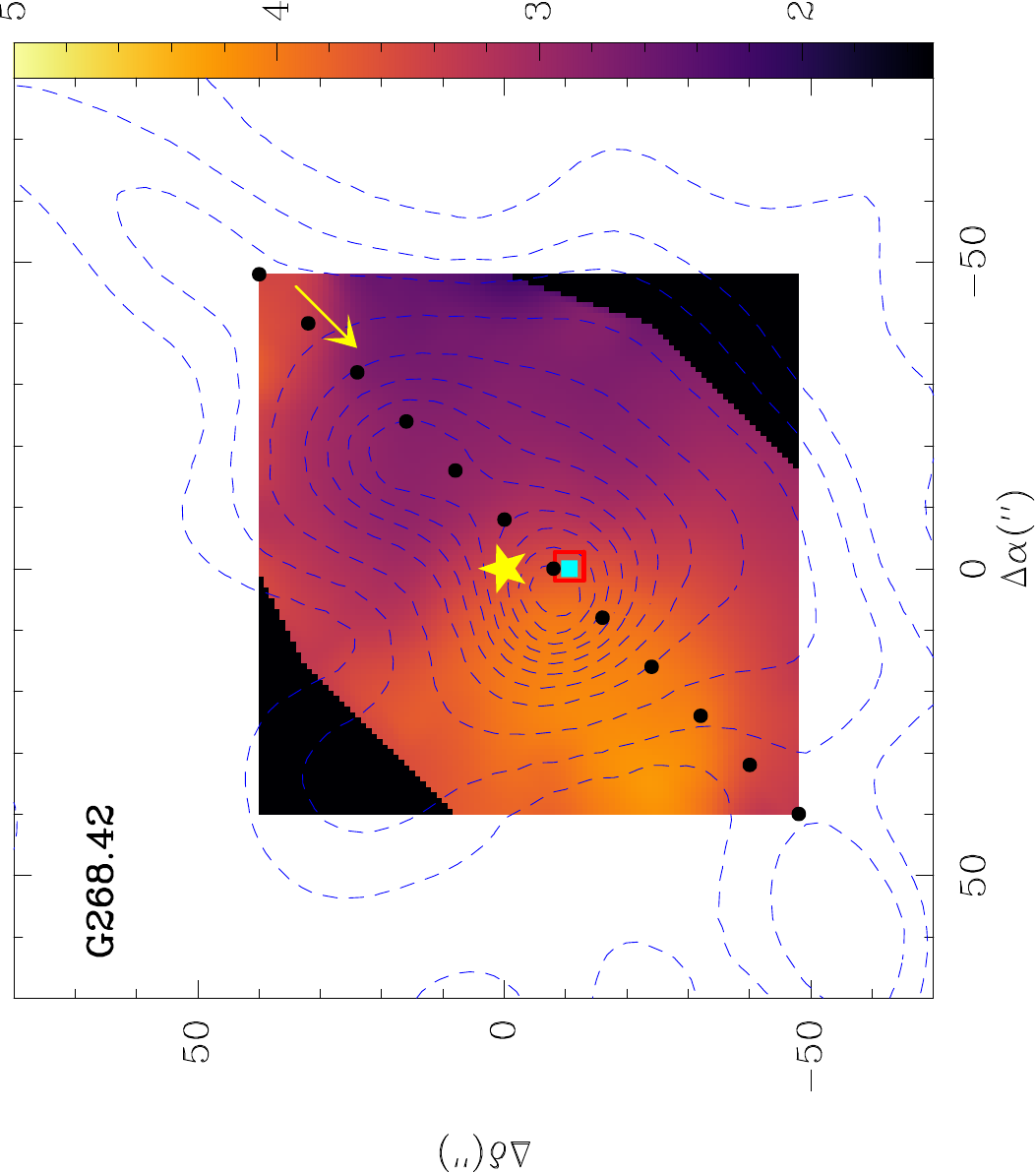}
\end{minipage}
\hspace{13mm}
\begin{minipage}[b]{0.3\textwidth}
    \includegraphics[width=\textwidth,angle=-90]{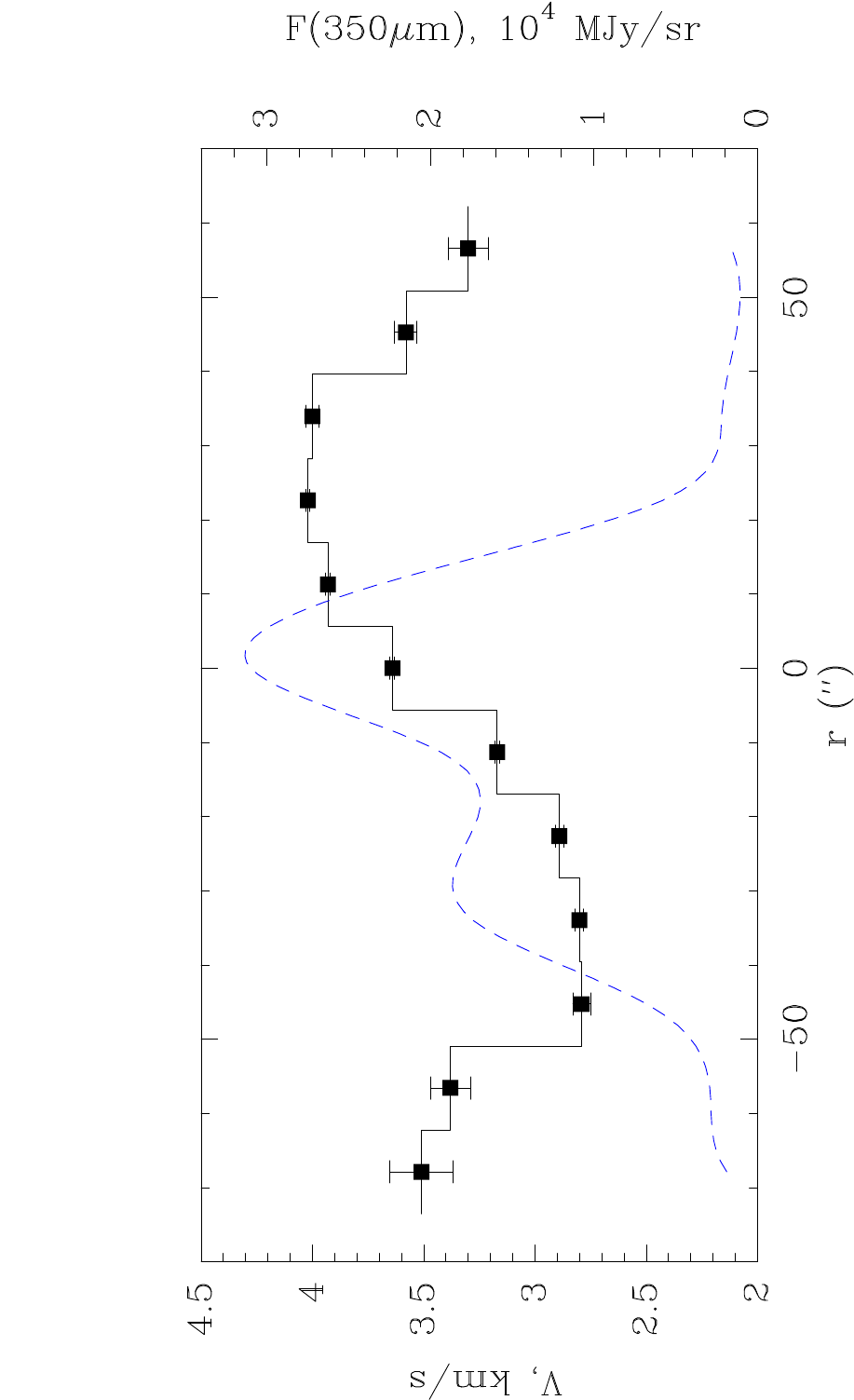}
\end{minipage}

\begin{minipage}[b]{0.38\textwidth}
    \includegraphics[width=\textwidth,angle=-90]{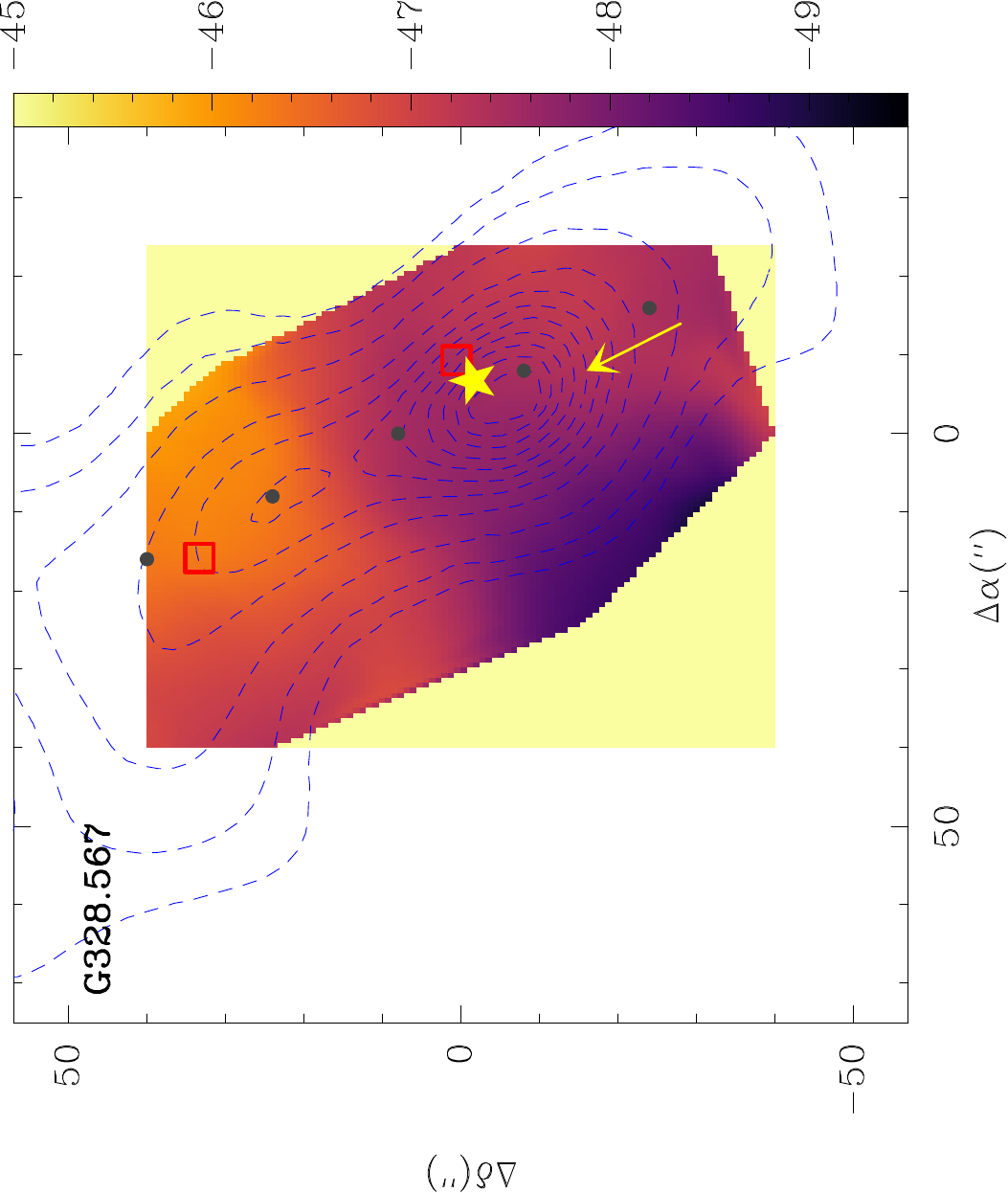}
\end{minipage}
\hspace{10mm}
\begin{minipage}[b]{0.3\textwidth}
    \includegraphics[width=\textwidth,angle=-90]{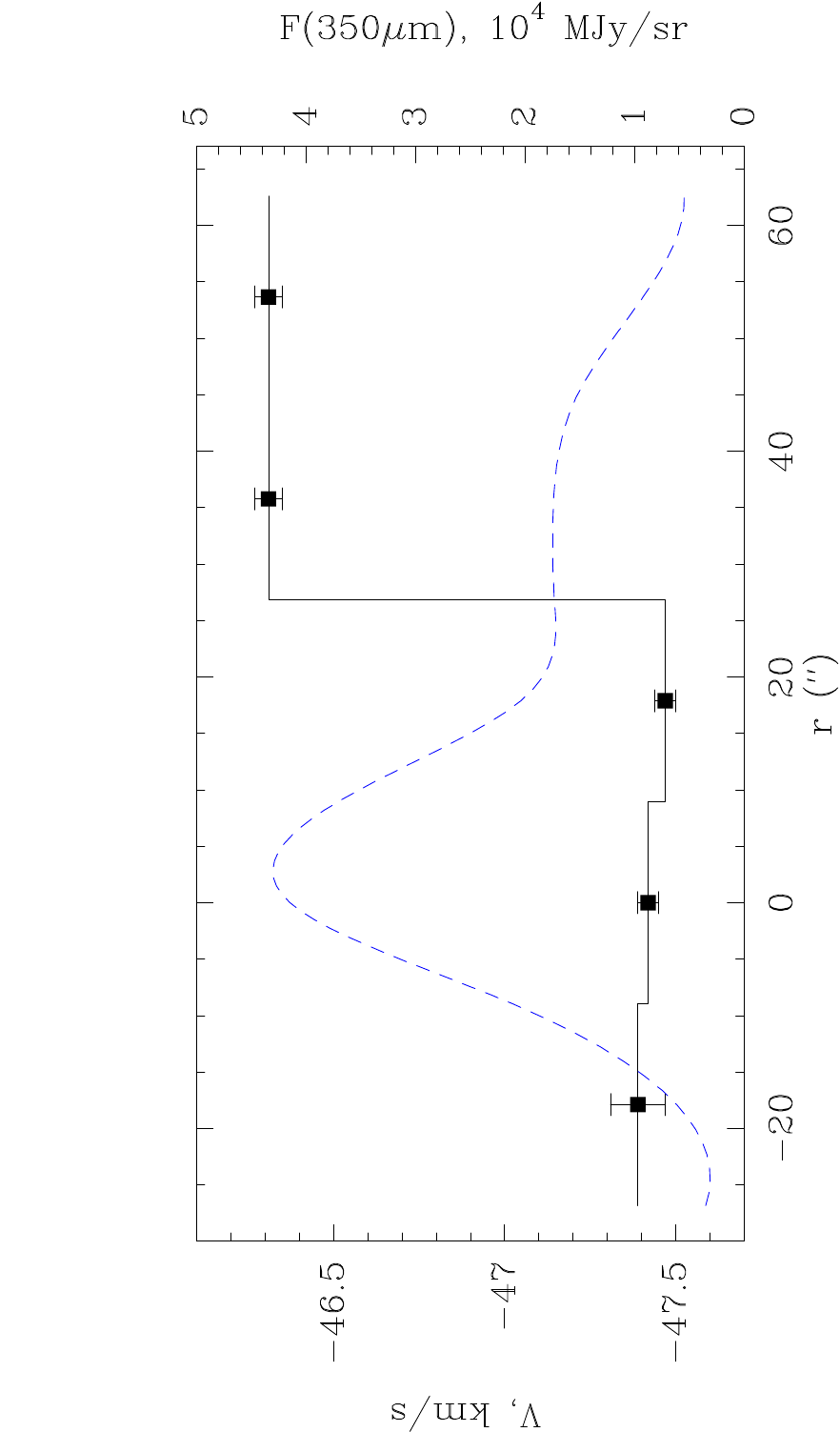}
\end{minipage}

\begin{minipage}[b]{0.38\textwidth}
    \includegraphics[width=\textwidth,angle=-90]{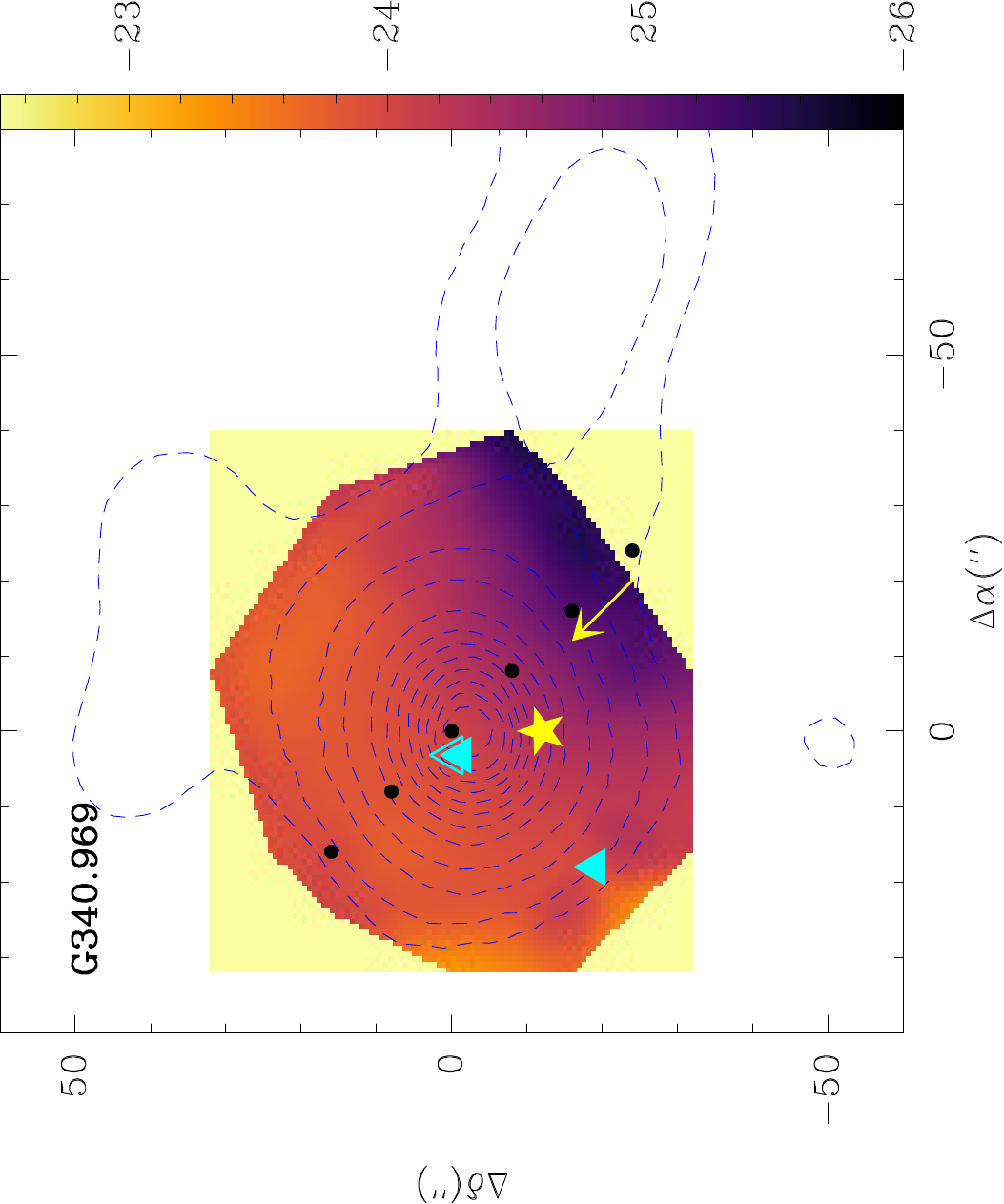}
\end{minipage}
\hspace{10mm}
\begin{minipage}[b]{0.3\textwidth}
    \includegraphics[width=\textwidth,angle=-90]{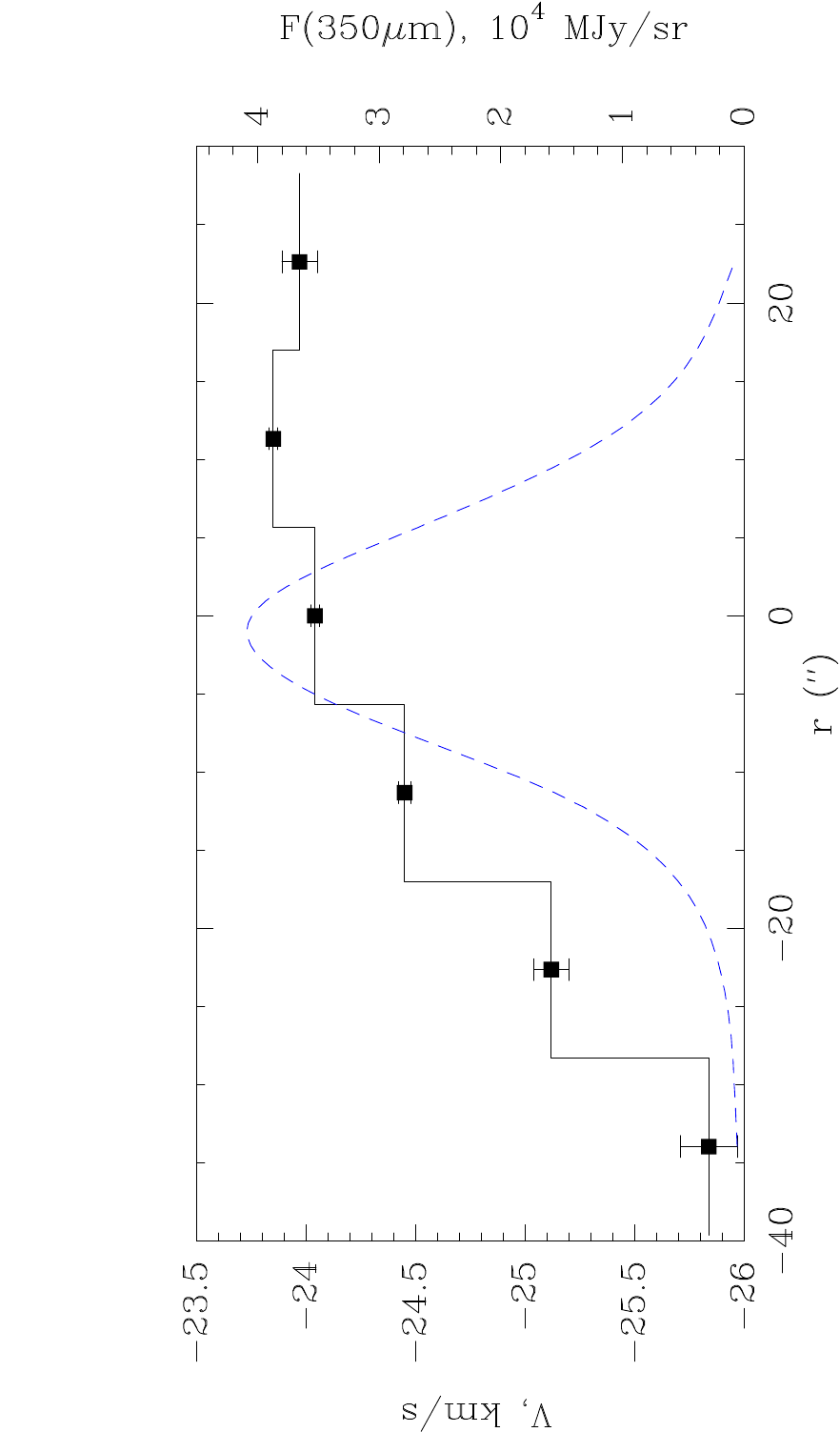}
\end{minipage}

\caption{
\footnotesize
The color images on the left show the spatial distribution of line-of-sight velocities for the H$^{13}$CO$^+$(3--2) line. The velocity scale is provided to the right of the images. The contours represent the 350~$\mu$m continuum emission (based on Herschel data), which are 3\%, 5\%, 10\% and then to 90\% of the peak values with 10\% increment for G268.42 and G328.567.
For G340.969 the contours are 1\%, 2\%, 5\%, 10\% and then to 90\% of the peak values with 10\% increment.
The peak 350~$\mu$m intensity values for G268.42, G328.567, and G340.969 are 32525~MJy/sr, 43169~MJy/sr, and 40605~MJy/sr, respectively. The plots on the right show the spatial profiles of velocity (step functions) and 350~$\mu$m brightness (blue dashed curves) along the cuts marked in the left-hand images, in the directions indicated by the arrows.
}
\label{fig:velmaps}
\end{figure}

Maps of the spatial distribution of gas line-of-sight velocities, determined from the H$^{13}$CO$^+$(3--2) lines, are presented in Fig.~\ref{fig:velmaps} (left panels, in color). These lines are well suited for this analysis because they appear to have low optical depth, as indicated by the symmetric shape of their profiles (in contrast to the profiles of the optically thick HCO$^+$(3--2) lines), while remaining sufficiently intense to trace the spatial distribution of line-of-sight velocities across the entire core. For comparison, the left panels of Fig.~\ref{fig:velmaps} also show maps of dust continuum emission at 350~$\mu$m, based on Herschel data\,\footnote{https://archives.esac.esa.int/hsa/whsa/}. Notably, the 350~$\mu$m map of G328.567 reveals two distinct intensity peaks, indicating the presence of two cores. The right panels display one-dimensional velocity and 350~$\mu$m intensity profiles along the cuts marked in the left panels.

Variations in line-of-sight velocity are observed in all three regions. In the central parts of G268.42 and G328.567, these velocity changes appear to be related to the velocity differences between neighboring cores ($\sim$\,1.5~km/s and $\sim$\,1~km/s, respectively). In G340.969, a positive velocity gradient is observed from the southwestern edge toward the center of the core. The velocity changes by $\sim$\,2~km/s
over a scale of $\sim$\,40'' ($\sim$\,0.4~pc), which corresponds to a value of $\sim$\,5~km/s/pc.
Velocity gradients are also observed at the northwestern edge of the G268.42~N core and at the southeastern edge of G268.42~S; these gradients are opposite in sign and have a similar magnitude of $\sim$\,4~km/s/pc.

\subsection{Emission of High-Velocity Gas in G340.969--1.022}

In this core, the line profiles of SiO, CH$_3$OH, and SO, as well as the optically thick line profiles of CS, HCO$^+$, and HCN, exhibit high-velocity wings. This indicates the presence of a molecular outflow, a characteristic feature of the early evolutionary stages of a young stellar object \cite{Arce07,Bally16}. The SiO(6--5) and HCN(3--2) lines display the most intense and broadest wings.

\begin{figure}[htbp]

\hspace{-5mm}

\begin{minipage}[b]{0.35\textwidth}
    \includegraphics[width=\textwidth,angle=-90]{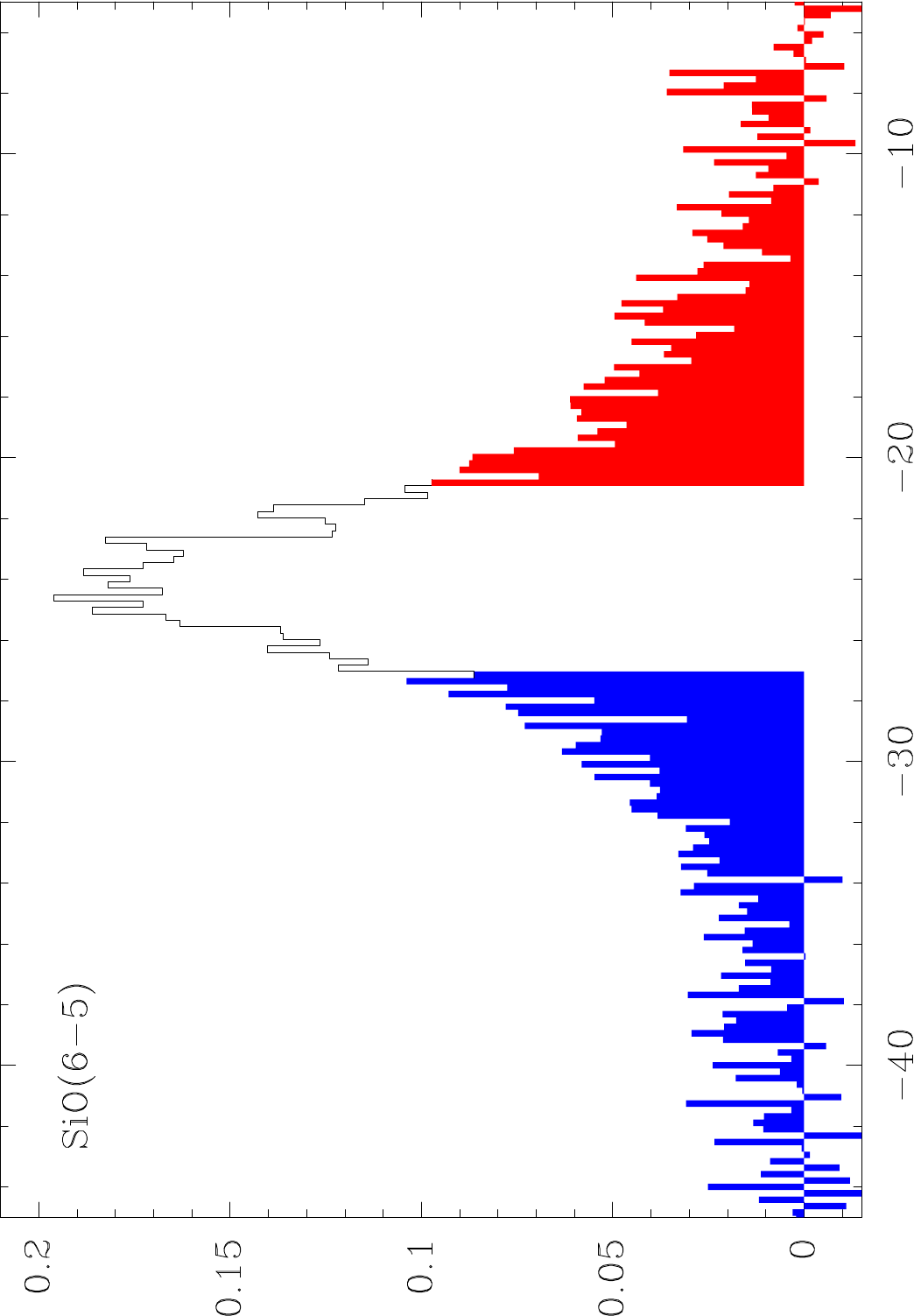}
\end{minipage}
\hspace{25mm}
\begin{minipage}[b]{0.38\textwidth}
    \includegraphics[width=\textwidth,angle=-90]{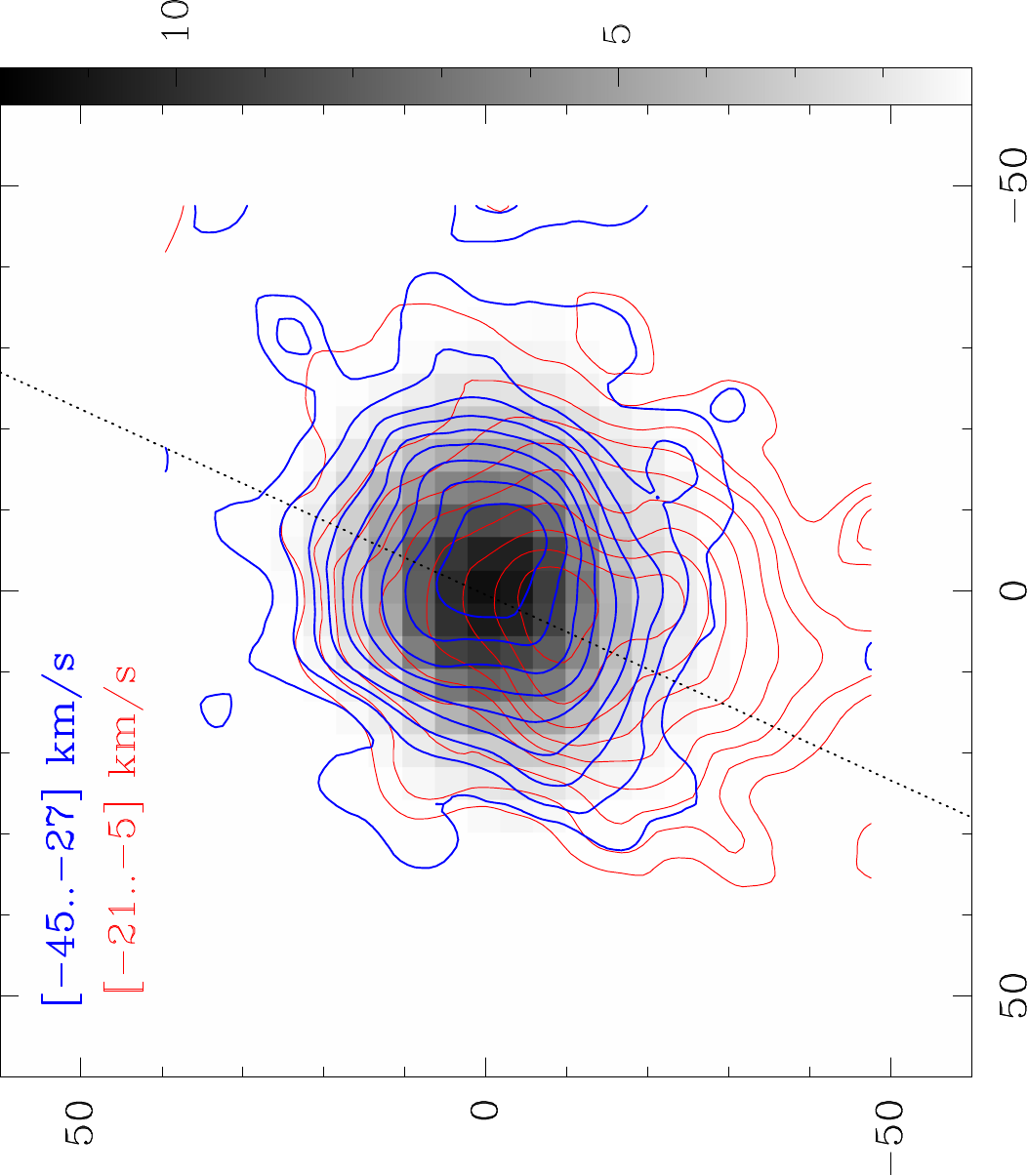}
\end{minipage}

\vskip 1mm

\begin{minipage}[b]{0.45\textwidth}
    \includegraphics[width=\textwidth,angle=-0]{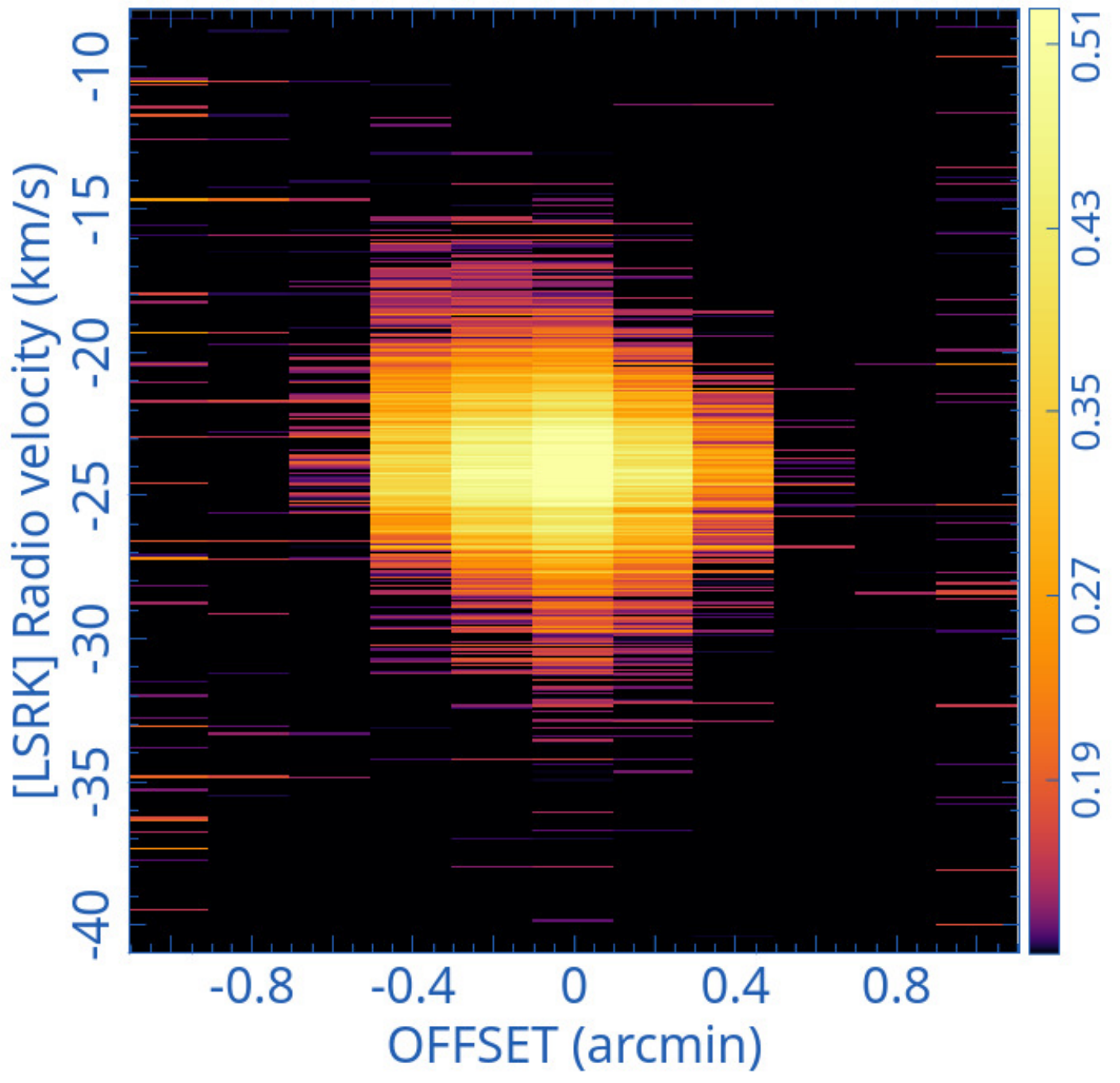}
\end{minipage}

\caption{\footnotesize
SiO(6--5) spectrum, averaged over the entire emission region (top-left panel). The high-velocity wings are highlighted in blue and red.
The spectral resolution has been smoothed by a factor of three. Top-right panel: spatial distribution of the high-velocity wings of the SiO(6--5) line in G340.969--1.022.
The contours range from 10\% to 90\% with 10\% increment of the peak values, which are 2.7~K~km/s for the red wing and 3.2~K~km/s for the blue wing.
The grayscale background shows the 870~$\mu$m continuum emission (the intensity scale, in Jy/beam, is provided to the right of the panel).
The axes represent offsets in arcseconds. Bottom panel: position-velocity diagram along the cut indicated by the dashed line in the top-right panel (oriented from bottom to top).
The vertical axes represent velocity (left) and channel intensity (right).
}

\label{fig:G340_SiO_wings}
\end{figure}

Fig.~\ref{fig:G340_SiO_wings} (top-left panel) shows the SiO(6--5) spectrum, averaged over the emission region. The velocity ranges corresponding to high-velocity gas are highlighted in blue and red. The top-right panel displays maps of the integrated intensities for the ``blue'' and ``red'' SiO(6--5) wings. The centers of these maps are offset by $\sim 12''$ ($\sim 0.13$~pc), indicating that the bipolar outflow is oriented at an angle to the line of sight.

The bottom panel presents a position--velocity diagram, calculated along the path marked by a dashed line in the top-right panel. The pattern in the diagram is slightly asymmetric; notably, the maximum velocity of the high-velocity gas increases with distance from the center, a characteristic typical of bipolar outflows from massive protostellar objects (see, e.g., \cite{Zin15,Zin21}).

Based on the parameters of the high-velocity gas derived from the SiO(6--5) line, it is possible to estimate the physical parameters of the outflow. Thus, the dynamical timescale of the outflow ($t_{\rm dyn}$) is given by $L/V$, where $L$ is the linear size of the region occupied by the high-velocity gas, and $V$ is the maximum velocity difference between the red-shifted and blue-shifted wings of the spectral lines.
Taking an approximate value of $L\sim 0.95$ pc, corresponding to the angular size of the outflow ($\sim 90''$) along the path indicated in Fig.~\ref{fig:G340_SiO_wings} (top-right panel),
and $V\sim 40$ km/s while neglecting projection effects, we obtain $t_{\rm dyn}\sim 2.3\times 10^4$~years,
which falls within the range of $t_{\rm dyn}$ estimates reported for samples of massive star-forming regions based on SiO data \cite{Liu21,GV23,Towner24}.
To estimate the outflow mass ($M_{\rm out}$), it is necessary to know the fractional abundance of SiO in the high-velocity gas, which can be several orders of magnitude higher than the abundance in the quiescent gas,
due to the destruction of dust grains in shock waves (see, e.g., \cite{Towner24}).
The column densities of the blueshifted and redshifted SiO wings, averaged over the emission region, are $N_{\rm blue}=1.9\times 10^{12}$~cm$^{-2}$
and $N_{\rm red}=1.7\times 10^{12}$~cm$^{-2}$. Adopting $X$(SiO)=10$^{-9}$ (a value used in similar calculations \cite{Liu21,GV23,Towner24}), we obtain a mass for the high-velocity gas of $\sim 30$~M$_{\odot}$
and a mass-outflow rate of $M_{\rm out}/t_{\rm dyn}\sim 1.3\times 10^{-3}$~M$_{\odot}$/yr. These estimates are consistent with those found for samples of massive star-forming regions \cite{Liu21,GV23,Towner24}.

\subsection{Profiles of Optically Thick Lines in Cores}

\begin{figure}[htbp]
\begin{minipage}[b]{0.36\textwidth}
    \includegraphics[width=\textwidth,angle=-0]{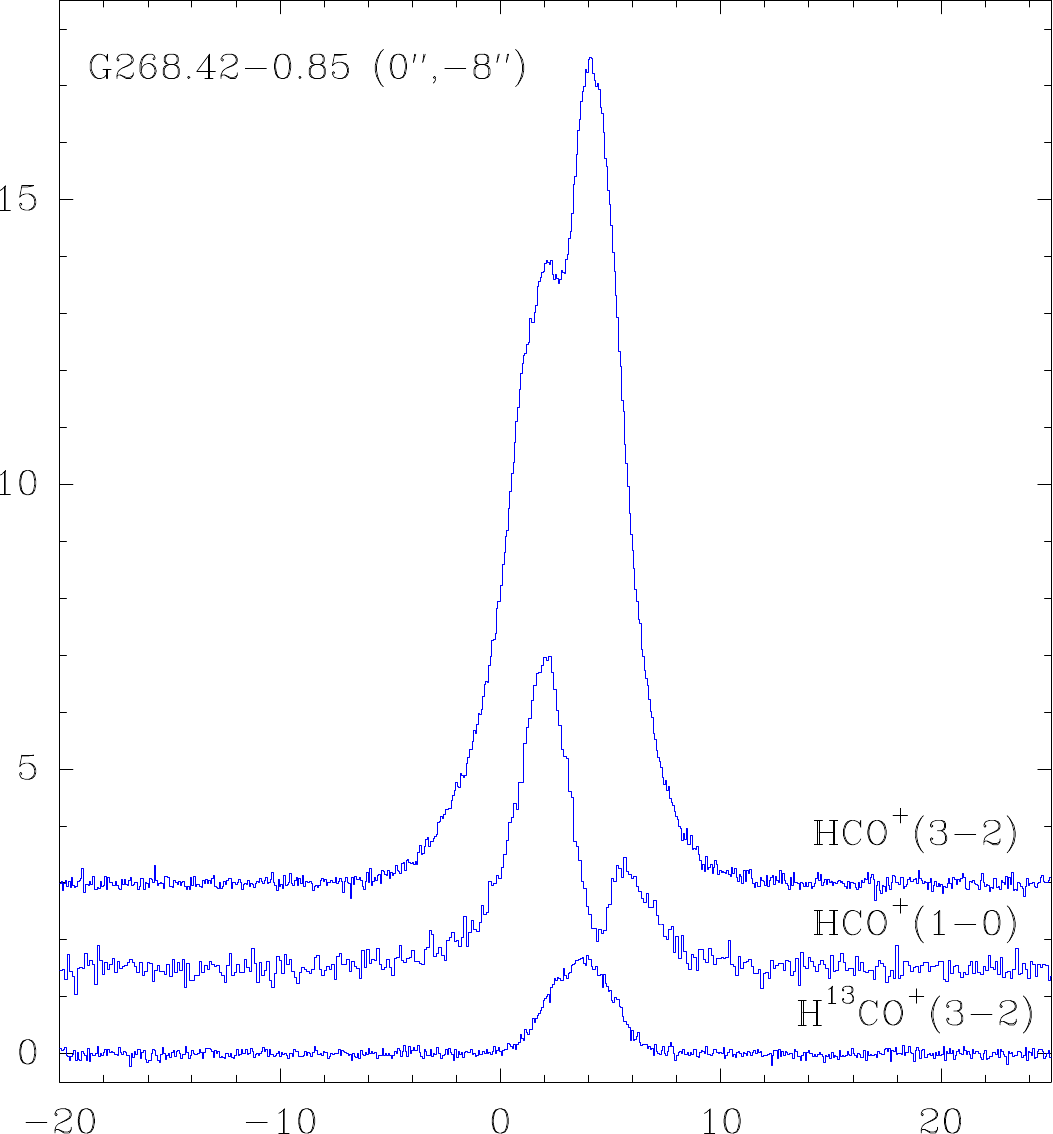}
\end{minipage}
\hspace{5mm}
\begin{minipage}[b]{0.36\textwidth}
    \includegraphics[width=\textwidth,angle=-0]{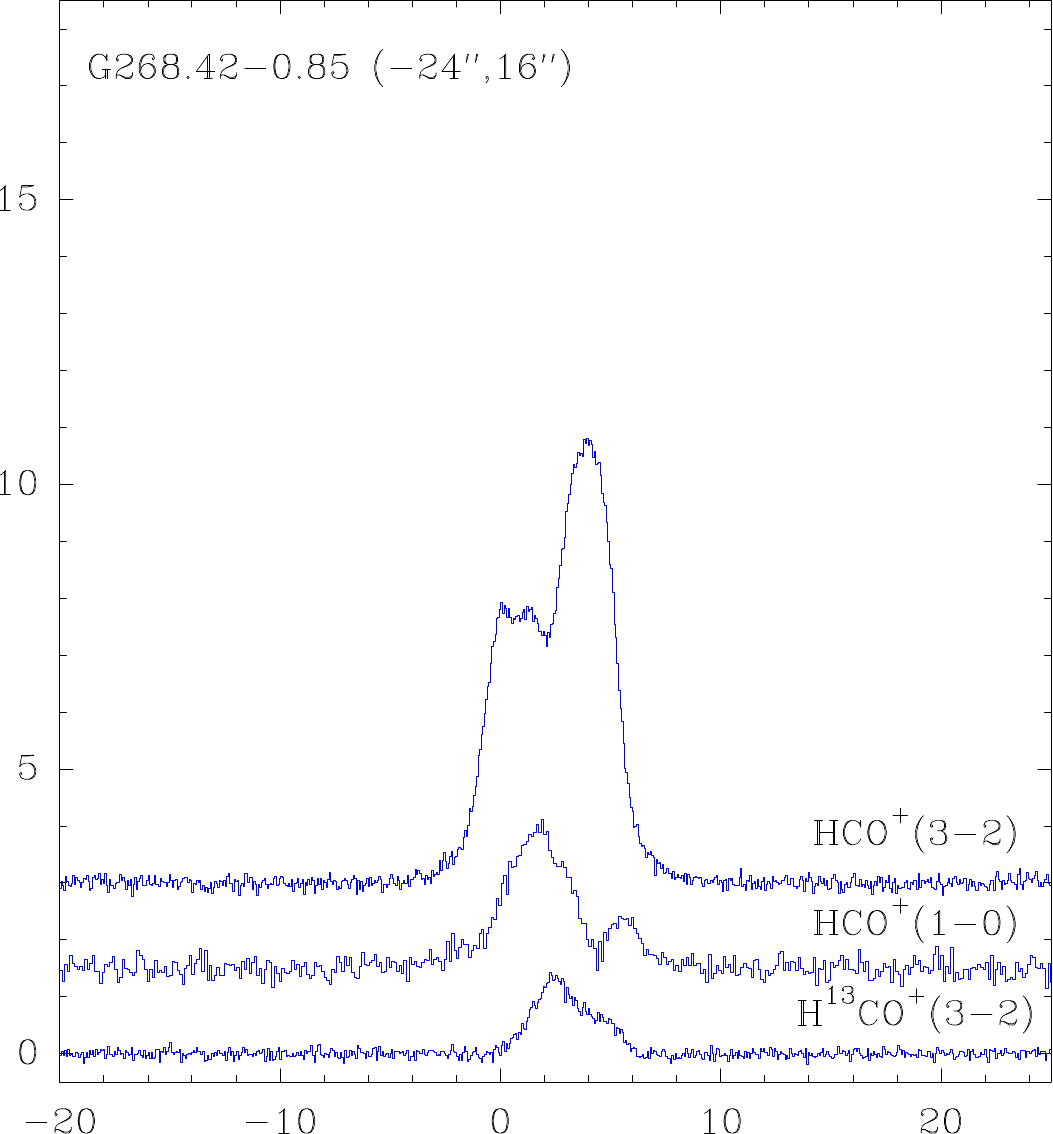}
\end{minipage}

\vskip 3mm

\begin{minipage}[b]{0.37\textwidth}
    \includegraphics[width=\textwidth,angle=-0]{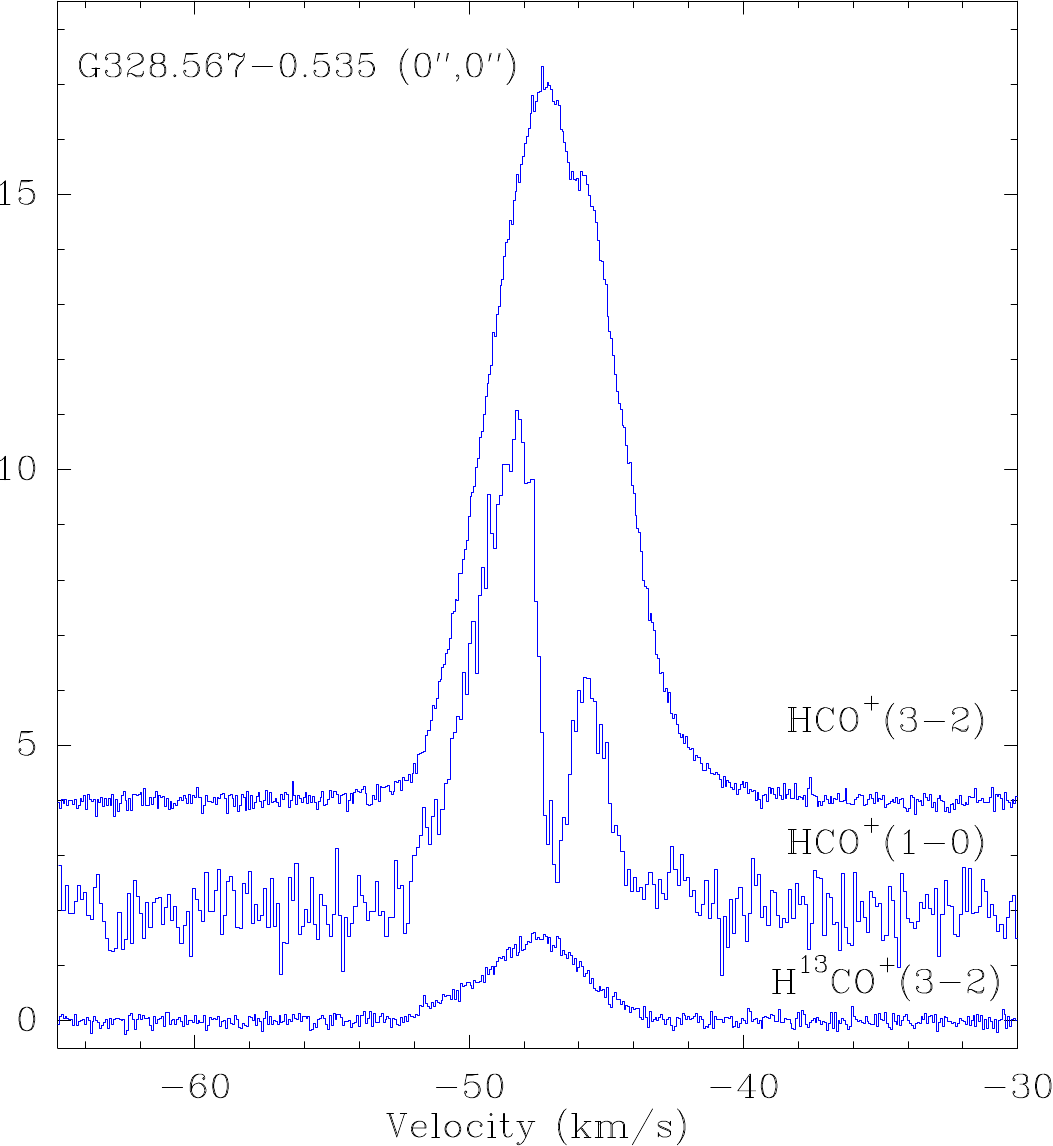}
\end{minipage}
\hspace{3.1mm}
\begin{minipage}[b]{0.37\textwidth}
    \includegraphics[width=\textwidth,angle=-0]{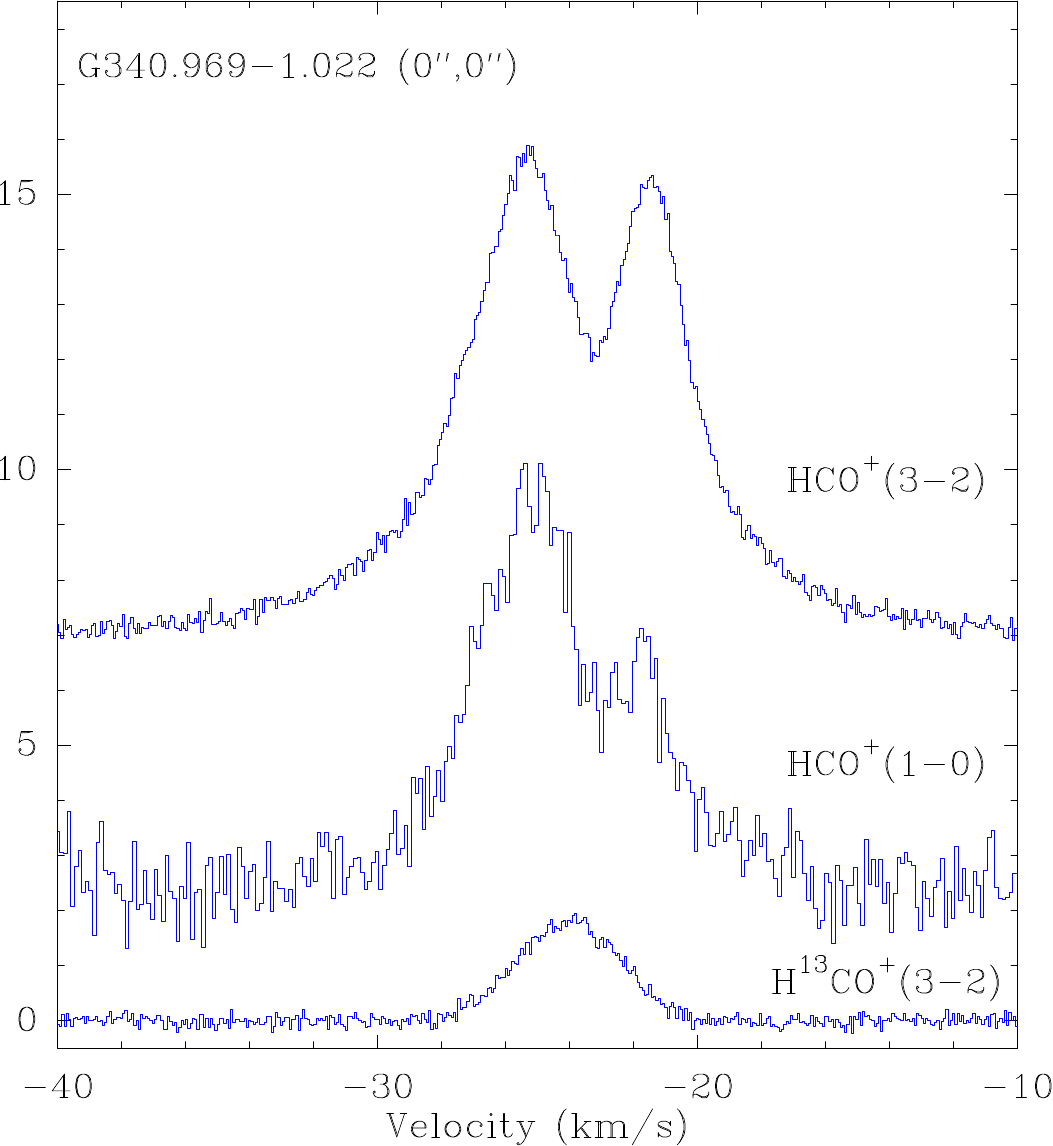}
\end{minipage}


\caption{\footnotesize
Observed line profiles of HCO$^+$(3--2) and H$^{13}$CO$^+$(3--2) toward positions near the peaks of the integrated intensities in the cores.
For comparison, HCO$^+$(1--0) line profiles are shown, based on \cite{Pir23} and data retrieved from the MALT90 archive (ATOA; http://atoa.atnf.csiro.au).
}
\label{fig:profiles}
\end{figure}

In all three regions studied, the HCO$^+$(1--0) line profiles exhibit a distinct ``blue'' asymmetry, characterized by two peaks of unequal intensity with a dip between them.
For the HCO$^+$(3--2) lines, however, this is not always the case. Figure \ref{fig:profiles} displays the observed HCO$^+$(3--2) and H$^{13}$CO$^+$(3--2) line profiles toward the central positions of the cores.
For comparison, the HCO$^+$(1--0) profiles for the same or nearby positions are also shown. This comparison reveals that a ``blue'' asymmetry is present to some extent in the HCO$^+$(3--2) profiles for G328.567 and G340.969; given the position of the line centers for the optically thin H$^{13}$CO$^+$(3--2) transition, this may indicate contraction. In contrast, for both positions in G268.42, the asymmetry of the HCO$^+$(3--2) lines is the opposite of that observed in the HCO$^+$(1--0) profiles. Clearly, the velocity-field structure in this region is more complex than expected for isotropic radial contraction of a spherically symmetric core. The line profiles of c-C$_3$H$_2$ and H$^{13}$CO$^+$ toward the position ($-24'', 16''$) in G268.42~N point to the existence of two velocity components (Table~\ref{table:parln},
Fig.~\ref{fig:profiles}).

\section{Discussion}
\label{sec:discussion}

Despite having similar masses, likely comparable densities, and a similar asymmetry in their HCO$^+$(1--0) line profiles, the cores studied exhibit differences in their physical parameters, structure, kinematics, and chemical composition.

The G268.42 and G328.567 regions each consist of two closely spaced cores, while the G340.969 region comprises a single core that is nearly spherically symmetric. In all the cores, the observed molecular line widths are significantly greater than the thermal widths and increase toward the core centers (with the exception of G268.42 N) which is evidently due to the influence of young protostellar objects.

The cores also differ in their chemical composition.
The G268.42 region is the richest in terms of the variety of molecular lines detected. Here, the source IRAS~09002--4732 is offset from the peaks of molecular emission (Fig. \ref{G268mom0}).
Near the center of the G268.42~S core, the location of an MSX source and an H$_2$O maser, the lines of c-C$_3$H$_2$, CCH, H$^{13}$CO$^+$, HN$^{13}$C, H$_2$CS, HCO, HC$_3$N, HC$^{17}$O$^+$, HCO$^+$, HCN, and CS
molecules exhibit the highest intensity.
The G268.42~N core is distinguished from G268.42~S and the other cores by more intense lines of NO, SO, $^{34}$SO, SO$_2$, HNCO, and HDCO, as well as higher abundances of these molecules.
Furthermore, the abundances of SiO and CH$_3$OH in G268.42~N are higher than in G268.42~S.
Enhanced abundances of SiO, SO, $^{34}$SO, and SO$_2$ may indicate the efficient evaporation of dust-grain mantles due to heating and/or shock waves associated with a protostellar object
(see, e.g., \cite{Harju98,Charnley97}); however, we have found no evidence for the existence of internal sources in G268.42~N.
The study in \cite{Getman19}, which systematizes data on the presence of mid-infrared sources in the extended region surrounding IRAS~09002--4732,
also contains no information about sources near the peak of molecular emission in G268.42~N.
Thus, if a protostellar object exists within the G268.42~N core, it must be obscured from the observer by gas with high extinction.
It should also be noted that no high-velocity wings such as those observed in G340.969 are detected in the SiO and SO lines in G268.42~N,
and the excitation temperature for most of the lines is evidently lower than in other cores that harbor internal sources (see Table~\ref{table:colden}).
The line broadening toward the central regions, which is observed in other cores, is not found in G268.42~N. An alternative hypothesis is that the chemical composition of the G268.42~N core
is influenced by an external shock wave, triggered by a high-velocity flow and/or the expansion of an H~II region associated with IRAS 09002--4732.
To test these hypotheses, further detailed studies of the G268.42 region with higher angular resolution are required.

The G328.567 cores contain two internal MSX sources, which are associated with massive O8-type stars \cite{Molinari08}.
The IRAS source is evidently linked to the southwestern core (Fig.~\ref{G328mom0}), where molecular lines are more intense.
The velocities of the cores in the G328.567 and G268.42 regions differ (by $\sim$ 1 km/s and $\sim$ 1.5 km/s, respectively).
No maser sources have been detected in the G328.567 region.

The G340.969 core contains known class I and II methanol masers, as well as an IRAS source. The methanol and SiO lines exhibit the highest intensity compared to other cores.
The CH$_3$OH $11_{0}$--$10_{1}$~A$^+$ line appears to be of maser origin (a new class I methanol maser in this core). It is likely that the $5_{2}$--$4_{1}$~E line in G340.969
also contains a maser component, in addition to a thermal one.
Both of these lines may also have maser components in the G268.42 and G328.567 cores. The G340.969 core hosts a high-velocity bipolar outflow, the parameters of which fall
within the range observed for outflows from massive protostellar objects.
The gas density in G340.969, calculated using non-LTE modeling
of thermal methanol lines ($n\sim 10^{7.25}$\,cm$^{-3}$), significantly exceeds the average density ($N$(H$_2$)/$d$(CH$_3$OH)$\sim 10^{5.4}$~cm$^{-3}$).
This discrepancy between average and model-based density estimates is frequently observed in cores associated with regions of massive star formation
and is typically attributed to the small-scale fragmentation of the dense gas (see, for example, \cite{Zin94}).
Continuum observations of G340.969 using the ALMA interferometer \cite{Anderson21} have revealed that this core consists of several fragments with sizes $\la 0.05$~pc.
If methanol emission originates from fragments with a low filling factor, this should lead to a significant discrepancy in density estimates.

The gas velocity in G340.969, as determined from the H$^{13}$CO$^+$(3--2) line along a cut from the southwestern edge toward the core center, exhibits a positive gradient of $\sim 5$~km/s/pc.
In the G268.42 region, gas velocity gradients of similar magnitude ($\sim 4$~km/s/pc) and opposite signs
are observed at the northwestern edge of G268.42~N and the southeastern edge of G268.42~S.
Dust emission maps at 350~$\mu$m (Fig.~\ref{fig:velmaps}), at levels of 1--3\% of the peak, reveal elongated structures
to the southeast and northwest of the G268.42 region, as well as to the southwest of G340.969, indicating the presence of filaments.
It is likely that the detected velocity gradients are associated with the inflow of gas along these filaments toward the cores.

The profiles of the optically thick HCO$^+$(3--2) line in G328.567 exhibit a slight ``blue'' asymmetry, whereas in G340.969, in addition to a ``blue'' asymmetry, the HCO$^+$(3--2) line shows a dip
between the ``blue'' and ``red'' peaks; this is evidently due to the greater optical depth of this line in G340.969 and different conditions
within the regions where these lines originate in the respective cores. In the G268.42 cores, the asymmetry of the HCO$^+$(3--2) lines is opposite to that observed for the HCO$^+$(1--0) lines.
Clearly, the gas kinematics in this region are more complex than those of a spherically symmetric collapse.
The gas here exhibits at least two velocity components along the line of sight, probably with differing physical parameters.
Constructing an adequate model for this object will require further observational studies with higher angular resolution.
The same conclusion applies to the G328.567 region, where the angular resolution of our observations is insufficient to resolve the kinematic structure of the two closely spaced cores.
Thus, among the objects studied, only the G340.969 core can, to a certain approximation, be compared with calculations based on a spherically symmetric collapse model.

The molecular and dust emission regions in G268.42 and G328.567 exhibit elongated morphologies (Figs.~\ref{G268mom0}, \ref{G328mom0}, and~\ref{fig:velmaps}); each contains two closely spaced cores.
These cores harbor internal sources, with the exception of the G268.42~N core.
Mid-infrared maps of these regions (Fig.~\ref{fig:IRmaps}) reveal large-scale bipolar structures, likely associated with expanding H~II regions and/or outflows.
Differences in the velocities of the cores may be attributable to the rotation of the regions.
At the edges of the G268.42 region, there are filaments from which gas may flow toward the cores.
According to the ``filaments-to-clusters'' paradigm \cite{Kumar20}, the G328.567 region appears to be at stage~IV, whereas the G268.42 region may correspond to stage~III.

Individual cores within the regions clearly differ in their evolutionary status.
The G268.42~N core appears to be at the earliest stage; it shows no signs of internal sources, masers, or outflows, yet it exhibits an enhanced abundance of NO, SO, $^{34}$SO, SO$_2$, and several other molecules.
The G340.969 core may be at a subsequent evolutionary stage, characterized by systematic motions (contraction and outflow), the presence of an IRAS source and methanol masers, and enhanced intensities of thermal methanol and SiO lines.
The G268.42~S and G328.567 cores evidently represent more advanced evolutionary stages. This is indicated by the higher bolometric luminosities of the associated IRAS sources compared to those of G340.969,
the presence of MSX sources, the absence of methanol masers, and the existence of large-scale bipolar structures in Spitzer maps, which may be the result of expanding H~II regions and/or outflows occurring at later stages of evolution.

\section{Conclusions}
\label{sec:conclusions}

To study the structure, kinematics, and chemical composition of the massive star-forming regions G268.42--0.85, G328.567--0.535, and G340.969--1.022---all of which are associated with IRAS sources and exhibit a ``blue'' asymmetry in their HCO$^+$(1--0) line profiles, a signature of infalling (contracting) gas---observations were conducted using the APEX-12m telescope. These observations targeted various molecular lines within the frequency ranges $\sim 244$--$252$ GHz and $\sim 260$--$268$ GHz.

The regions G268.42--0.85 and G328.567--0.535 each consist of two closely spaced cores, while G340.969--1.022 contains a single core with a nearly spherically symmetric shape. Using the MADCUBA software package and assuming local thermodynamic equilibrium (LTE), we calculated the column densities of several molecules CH$_3$OH, c-C$_3$H$_2$, NO, SO$_2$, CCH, H$^{13}$CO$^+$, HCO, HN$^{13}$C, HNCO, SiO, SO, $^{34}$SO, H$_2$CS, HC$_3$N, HDCO, H$_2$CNH, and OCS and determined their fractional abundances toward positions near the peaks of molecular emission. Chemical differentiation is present between the cores of G268.42--0.85. The G268.42~N core, which shows no evidence of internal sources, exhibits an enhanced abundance of NO, SO, $^{34}$SO, SO$_2$, HNCO, and HDCO molecules compared to the other cores.
The G340.969--1.022 core is characterized by an enhanced abundance of methanol and SiO.
The CH$_3$OH($11_0$--$10_1$~A$^+$) line in this core differs from other methanol lines in its parameters and is evidently a class~I methanol maser.
This line in the G268.42--0.85 and G328.567--0.535 regions, as well as the CH$_3$OH($5_2$--$4_1$~E) line in all three regions, may contain a maser component in addition to a thermal one.
Gas densities, derived by comparing observational data with the results of non-LTE model calculations, fall within the range of $\sim 10^7$--$10^8$ cm$^{-3}$ for positions near the centers of the cores.
The most reliable density estimate is that for G340.969--1.022 ($\sim 10^{7.25\pm 0.25}$ cm$^{-3}$).

The studied regions differ in their kinematic properties.
Line widths are generally larger near the centers of the emission regions than at the periphery, with the exception of the G268.42~N core.
The profiles of the SiO(6--5) line in G340.969--1.022, as well as those of certain other lines, exhibit high-velocity wings, which are indicative of a bipolar outflow. An analysis of the velocity maps of the H$^{13}$CO$^+$(3--2) line reveals line-of-sight velocity gradients at the edges of the G340.969--1.022 and G268.42--0.85 cores ($\sim 5$~km/s/pc and $\sim 4$~km/s/pc, respectively), which may be the result of gas inflowing toward the cores from the outside along filaments. The asymmetry of the optically thick HCO$^+$(3--2) line profiles in G268.42--0.85 is opposite to that observed in the HCO$^+$(1--0) line profiles, indicating complex kinematics that are inconsistent with a spherically symmetric collapse model.

The cores studied are evidently at different evolutionary stages. The G268.42~N core appears to be at the earliest stage. The G340.969--1.022 core represents the next stage of evolution, while the G268.42~S and G328.567--0.535 cores can be classified as being at later evolutionary stages.

\begin{acknowledgments}
The authors are grateful to the reviewer for valuable comments and suggestions that led to additional analysis of certain results and a more detailed discussion thereof.
The authors also thank P.~M.~Zemlyanukha for reading the manuscript and providing helpful comments.

This work was supported by the Russian Science Foundation (RSF) grant 24-12-00153.

Non-LTE estimates of physical conditions were carried out with financial support from the Ministry of Science and Higher Education of the Russian Federation (project no.~FEUZ-2026-0012).

Based on data obtained from the ESO Science Archive Facility (https://doi.org/10.18727/archive/20),
based in part on archival data obtained with the Spitzer Space Telescope (GLIMPSE survey), operated by the Jet Propulsion Laboratory, California Institute of Technology, under a contract with NASA,
and with the Herschel Space Observatory (including PPMAP data products).

\end{acknowledgments}

\vskip 10mm


\bibliographystyle{maik}
\bibliography{PAPER-ENG}


\clearpage

\appendix
\onecolumngrid

\makeatletter
\def\@sectioncntformat#1{\appendixname~\csname the#1\endcsname.\quad}
\def\section{%
  \@startsection{section}{1}{\z@}%
  {0.8cm \@plus1ex \@minus .2ex}%
  {0.5cm \@plus1ex \@minus.2ex}%
  {\normalfont\centering\MakeTextUppercase}%
}
\@addtoreset{figure}{section}
\@addtoreset{table}{section}
\makeatother

\renewcommand{\thefigure}{\thesection\arabic{figure}}
\renewcommand{\thetable}{\thesection\arabic{table}}

\section{\\ Additional Tables \& Figures}

\begin{table}[h!]
\scriptsize
\centering
\caption{List of detected molecular lines}
\vskip 2mm
\begin{tabular}{lcrr}
\noalign{\hrule}\noalign{\smallskip}
Molecule  &  Transition  & Frequency (MHz) & $E_u/k$ (K) \\
\noalign{\smallskip}\hline\noalign{\smallskip}
CH$_3$OH 	&	$5_1-4_1$ A$^-$		&	243915.788 	&	49.7 	\\
		&	$4_2-5_1$ A$^+$		&	247228.587	&	60.9	\\
		&     $11_0-10_1$ A$^+$		&	250506.853	&	153.1	\\
		&     $12_3-12_2$ A$^{-+}$	&	250635.200	&	230.8\\
		&     $11_8-11_2$ A$^{-+}$	&	250924.398	&	203.0	\\
		&     $10_3-10_2$ A$^{-+}$	&	251164.108	&	177.5	\\
		&	$9_3-9_2$ A$^{-+}$	&	251359.888	&	154.2	\\
		&	$8_3-8_2$ A$^{-+}$	&	251517.309	&	133.4	\\
		&	$2_1-1_0$ E		&	261805.675	&	28.0	\\
		&	$6_1-5_2$ E		&	265289.562	&	69.8	\\
		&	$5_2-4_1$ E		&	266838.148	&	57.1	\\
		&	$9_0-8_1$ E		&	267403.471	&	117.5	\\
\noalign{\smallskip}\hline\noalign{\smallskip}
H$_2$CS     	&	$7_{1,6}-6_{1,5}$	&	244048.504 	&	60.0 	\\
\noalign{\smallskip}\hline\noalign{\smallskip}
c-C$_3$H$_2$ 	&	$3_{2,1}-2_{1,2}$	&	244222.150 	&	18.2 	\\
		&	$5_{2,3}-4_{3,2}$	&	249054.368	&	41.0	\\
		&	$11_{4,7}-11_{3,8}$	&	251302.258	&	173.0	\\
		&	$7_{0,7}-6_{1,6}$	&	251314.367	&	50.7	\\
		&	$6_{1,5}-5_{2,4}$	&	251508.709	&	47.5	\\
		&	$6_{2,5}-5_{1,4}$	&	251527.311	&	47.5	\\
		&	$4_{4,1}-3_{3,0}$	&	265759.481	&	32.2	\\
\noalign{\smallskip}\hline\noalign{\smallskip}
SO$_2$     	&	$14_{0,14}-13_{1,13}$	&	244254.218 	&	93.9 	\\
                &	$10_{3,7}-10_{2,8}$	&	245563.422	&	72.7	\\
		&	$15_{2,14}-15_{1,15}$	&	248057.401	&	119.3	\\
		&	$13_{1,13}-12_{0,12}$	&	251199.675	&	82.2	\\
		&	$8_{3,5}-8_{2,6}$	&	251210.585	&	55.2	\\
		&	$11_{3,9}-11_{2,10}$	&	262256.905	&	82.8	\\
		&	$13_{3,11}-13_{2,12}$	&	267537.451	&	105.8	\\
\noalign{\smallskip}\hline\noalign{\smallskip}
CS       	&	 $5-4$               	&	244935.557 	&	35.3 	\\
\noalign{\smallskip}\hline\noalign{\smallskip}
H$_2$CNH       	&	$4_{1,4}-3_{1,3}$	&	245125.866 	&	37.3	\\
        	&	$4_{1,3}-3_{1,2}$	&	266270.024 	&	39.8 	\\
\noalign{\smallskip}\hline\noalign{\smallskip}
HC$_3$N       	&	 $27-26$               	&	245606.320 	&	165.0 	\\
           	&	 $29-28$               	&	263792.308 	&	189.9 	\\
\noalign{\smallskip}\hline\noalign{\smallskip}
$^{34}$SO 	&	 $6_5-5_4$          	&	246663.470 	&	49.9 	\\
\noalign{\smallskip}\hline\noalign{\smallskip}
HDCO       	&	 $4_{1,4}-3_{1,3}$     	&	246924.600 	&	37.6 	\\
\noalign{\smallskip}\hline\noalign{\smallskip}
\end{tabular}
\end{table}


\addtocounter{table}{-1}

\begin{table}[h!]
\centering
\caption{List of detected molecular lines (continued)}
\vskip 2mm
\scriptsize
\begin{tabular}{lcrr}
\noalign{\hrule}\noalign{\smallskip}
Molecule  &  Transition  & Frequency (MHz) & $E_u/k$ (K) \\
\noalign{\smallskip}\hline\noalign{\smallskip}
NO       	&	 $\Pi^+$ 5/2--3/2~~7/2--5/2~	&	250436.848 	&	19.2 	\\
        	&	 $\Pi^+$ 5/2--3/2~~5/2--3/2~ 	&	250440.659 	&	19.2 	\\
        	&	 $\Pi^+$ 5/2--3/2~~3/2--1/2~	&	250448.530 	&	19.2 	\\
        	&	 $\Pi^+$ 5/2--3/2~~3/2--3/2~	&	250475.414 	&	19.2 	\\
        	&	 $\Pi^+$ 5/2--3/2~~5/2--5/2~	&	250482.939 	&	19.2 	\\
        	&	 $\Pi^-$ 5/2--3/2~~5/2--5/2~	&	250708.245 	&	19.3 	\\
        	&	 $\Pi^-$ 5/2--3/2~~3/2--3/2~	&	250753.140 	&	19.3 	\\
        	&	 $\Pi^-$ 5/2--3/2~~7/2--5/2~	&	250796.436 	&	19.3 	\\
        	&	 $\Pi^-$ 5/2--3/2~~5/2--3/2~	&	250815.594 	&	19.3 	\\
        	&	 $\Pi^-$ 5/2--3/2~~3/2--1/2~	&	250816.954 	&	19.3 	\\
\noalign{\smallskip}\hline\noalign{\smallskip}
HCO             & 3(0,3)--2(0,2)~~7/2--5/2~~4--3&       260060.329      &       25.0    \\
                & 3(0,3)--2(0,2)~~7/2--5/2~~3--2&       260082.192      &       25.0    \\
                & 3(0,3)--2(0,2)~~5/2--3/2~~3--2&       260133.586      &       25.0    \\
                & 3(0,3)--2(0,2)~~5/2--3/2~~2--1&       260155.769      &       25.0    \\
		& 3(1,2)--2(1,1)~~7/2--5/2~~4--3&	263911.659      &       58.3    \\
		& 3(1,2)--2(1,1)~~7/2--5/2~~3--2&	263927.215      &       58.3    \\
\noalign{\smallskip}\hline\noalign{\smallskip}
H$^{13}$CO$^+$	&	 $3-2$               	&	260255.339 	&	25.0 	\\
\noalign{\smallskip}\hline\noalign{\smallskip}
SiO       	&	 $6-5$			&	260518.009 	&	43.8 	\\
\noalign{\smallskip}\hline\noalign{\smallskip}
HC$^{17}$O$^+$	&	 $3-2$			&	261164.92       &       25.1    \\
\noalign{\smallskip}\hline\noalign{\smallskip}
HN$^{13}$C	&	 $3-2$               	&	261263.513 	&	25.1 	\\
\noalign{\smallskip}\hline\noalign{\smallskip}
SO        	&	 $6_7-5_6$            	&	261843.721 	&	47.6 	\\
\noalign{\smallskip}\hline\noalign{\smallskip}
CCH       	&	 3--2~~7/2--5/2~~3--3	&	261978.120 	&	25.1 	\\
        	&	 3--2~~7/2--5/2~~4--3	&	262004.260 	&	25.1 	\\
        	&	 3--2~~7/2--5/2~~3--2	&	262006.482 	&	25.1 	\\
        	&	 3--2~~5/2--3/2~~3--2	&	262064.986 	&	25.2 	\\
        	&	 3--2~~5/2--3/2~~2--1	&	262067.469 	&	25.2 	\\
        	&	 3--2~~5/2--3/2~~2--2	&	262078.935 	&	25.2 	\\
        	&	 3--2~~5/2--5/2~~3--3	&	262208.614 	&	25.2 	\\
        	&	 3--2~~5/2--5/2~~2--2	&	262250.929 	&	25.2 	\\
\noalign{\smallskip}\hline\noalign{\smallskip}
HNCO		&	$12_{0,12}-11_{0,11}$	&	263748.625	&	82.3	\\
\noalign{\smallskip}\hline\noalign{\smallskip}
HCN		&	 $3-2$               	&	265886.434 	&	25.5 	\\
\noalign{\smallskip}\hline\noalign{\smallskip}
H$_2$C$^{34}$S	&	 $8_{1,8}-7_{1,7}$	&	265983.265 	&	70.6 	\\
\noalign{\smallskip}\hline\noalign{\smallskip}
OCS		&	 $22-21$               	&	267530.219 	&	147.7 	\\
\noalign{\smallskip}\hline\noalign{\smallskip}
HCO$^+$		&	 $3-2$               	&	267557.626 	&	25.7 	\\
\noalign{\smallskip}\hline\noalign{\smallskip}
\end{tabular}
\label{table:lines}
\end{table}


\begin{table}[h!]
\centering
\caption{Parameters of the observed lines}
\vskip 2mm
\scriptsize
\begin{tabular}{l|l|l|l|l|l|l|l|l|}
\noalign{\smallskip}\hline\noalign{\smallskip}
Line  & $I$ & $T_{\rm MB}$ & $V_{\rm LSR}$ & $\Delta V$
      & $I$ & $T_{\rm MB}$ & $V_{\rm LSR}$ & $\Delta V$ \\
      & (K km s$^{-1}$) & (K) & (km s$^{-1}$) & (km s$^{-1}$)
      & (K km s$^{-1}$) & (K) & (km s$^{-1}$) & (km s$^{-1}$) \\
\noalign{\hrule}\noalign{\smallskip}
       & \multicolumn{4}{|c|} {\bf G~268.42 (0$''$,--8$''$)}
       & \multicolumn{4}{|c|} {\bf G~268.42 (--24$''$,16$''$)} \\
\noalign{\smallskip}\hline\noalign{\smallskip}

CH$_3$OH($5_1-4_1$ A$^-$)
                             & 1.08(0.06) & 0.31(0.01) &3.86(0.07)  & 3.25(0.18)
                             & 1.44(0.06) & 0.49(0.02) &2.86(0.05)  & 2.74(0.11) \\
CH$_3$OH($11_0-10_1$ A$^+$)
                             & 0.37(0.04) & 0.09(0.01) &3.61(0.21)  & 3.92(0.51)
                             & 0.25(0.04) & 0.07(0.01) &1.89(0.24)  & 3.07(0.57) \\
CH$_3$OH($5_2-4_1$ E)
                             & 1.75(0.06) & 0.48(0.01) &2.98(0.05)  & 3.35(0.12)
                             & 2.23(0.07) & 0.76(0.02) &2.06(0.03)  & 2.66(0.08) \\
c-C$_3$H$_2(7_{0,7}-6_{1,6}$)
                             & 1.34(0.06) & 0.25(0.01) &2.73(0.10)  & 5.13(0.25)
                             & 0.35(0.02) & 0.11(0.01) &1.89(0.05)  & 1.45(0.13)   \\
                                     &&&&&& 0.10(0.01) &4.44(0.06)  & 1.61(0.16)   \\
NO(5/2--3/2~7/2--5/2)
                             & 0.83(0.08) & 0.09(0.02) & 3.14(0.23) & 3.68(0.44)
                             & 2.98(0.08) & 0.50(0.03) & 2.62(0.04) & 2.93(0.07)   \\
SO$_2(13_{1,13}-12_{0,12}$)
                             & 0.47(0.05) & 0.13(0.01) &3.22(0.16)  & 3.48(0.42)
                             & 2.46(0.05) & 0.74(0.01) &2.46(0.03)  & 3.24(0.08) \\
CCH(3--2~7/2-5/2~4--3)
                             & 24.72(0.08)& 3.15(0.03) &3.16(0.03)  & 4.20(0.03)
                             & 12.65(0.08)& 2.06(0.03) &2.67(0.04)  & 3.55(0.07) \\
SO(6$_7-5_6$)
                             & 7.36(0.06) & 2.16(0.01) &3.30(0.01)  & 3.16(0.02)
                             &17.26(0.06) & 4.94(0.02) &2.71(0.01)  & 3.33(0.05) \\
H$^{13}$CO$^+$(3--2)
                             & 5.83(0.05) & 1.66(0.01) &3.64(0.01)  & 3.35(0.03)
                             & 4.07(0.05) & 1.30(0.02) &2.47(0.03)  & 2.40(0.06) \\
                                     &&&&&& 0.52(0.02) &4.80(0.05)  & 1.57(0.10) \\
HC$^{17}$O$^+$(3--2)
                             & 0.18(0.04) & 0.03(0.01) &3.52(0.71)  & 6.70(1.81) &&&& \\
HN$^{13}$C(3--2)
                             & 0.57(0.05) & 0.19(0.01) &3.02(0.11)  & 2.92(0.26)
                             & 0.51(0.06) & 0.13(0.01  &2.29(0.18)  & 3.29(0.44) \\
SiO(6--5)
                             & 0.41(0.06) & 0.06(0.01) &3.77(0.46)  & 6.51(1.18)
                             & 0.59(0.06) & 0.18(0.02) &2.95(0.11)  & 2.75(0.27) \\
HNCO(12$_{0,12}-11_{0,11}$)
                             & 0.17(0.04) & 0.06(0.02) &4.36(0.33)  & 2.65(0.83)
                             & 0.37(0.06) & 0.19(0.03) &2.82(0.12)  & 1.64(0.29) \\
HCO(3(0,3)--2(0,2)~7/2--5/2~4--3)
                             & 0.38(0.05) & 0.11(0.01) &2.89(0.17)  & 3.31(0.42)
                             & 0.13(0.04) & 0.06(0.01) &3.44(0.28)  & 2.46(0.68) \\
H$_2$CS(7$_{1,6}-6_{1,5}$)
                             & 2.17(0.05) & 0.69(0.02) &3.87(0.03)  & 2.94(0.08)
                             & 1.46(0.06) & 0.49(0.02) &3.15(0.05)  & 2.82(0.12) \\
HC$_3$N(27--26)
                             & 0.22(0.04) & 0.07(0.01) &4.15(0.25)  & 2.97(0.61) &&&&\\
$^{34}$SO(6$_5-5_4$)
                             &&&&
                             & 0.81(0.06) & 0.24(0.01) &2.87(0.09)  & 3.05(0.21) \\
HDCO(4$_{1,4}-3_{1,3}$)
                             &&&&
                             & 0.46(0.05) & 0.13(0.01 &2.90(0.17)  & 3.68(0.41) \\
CS(5--4)
                             & 39.27(0.06) &&&
                             & 33.68(0.07) &&&\\
HCN(3--2)
                             & 47.52(0.07) &&&
                             & 27.65(0.08) &&&\\
HCO$^+$(3--2)
                             & 78.20(0.09) &&&
                             & 38.03(0.10) &&&\\
\noalign{\smallskip}\hline\noalign{\smallskip}
\end{tabular}
\end{table}


\addtocounter{table}{-1}

\begin{table}[h!]

\centering
\caption{Parameters of the observed lines (continued)}
\vskip 2mm
\scriptsize
\begin{tabular}{l|l|l|l|l|l|l|l|l|}
\noalign{\smallskip}\hline\noalign{\smallskip}
Line & $I$ & $T_{\rm MB}$ & $V_{\rm LSR}$ & $\Delta V$
      & $I$ & $T_{\rm MB}$ & $V_{\rm LSR}$ & $\Delta V$ \\
      & (K km s$^{-1}$) & (K) & (km s$^{-1}$) & (km s$^{-1}$)
      & (K km s$^{-1}$) & (K) & (km s$^{-1}$) & (km s$^{-1}$) \\
\noalign{\hrule}\noalign{\smallskip}
       & \multicolumn{4}{|c|} {\bf G~328.567(0$'',0''$)}
       & \multicolumn{4}{|c|} {\bf  G~340.969(0$'',0''$)} \\
\noalign{\smallskip}\hline\noalign{\smallskip}

CH$_3$OH(5$_1-4_1$ A$^-$)
                             & 3.35(0.08)  & 0.75(0.02) &--48.07(0.05)  & 4.22(0.13)
                             &16.36(0.12)  & 2.42(0.05) &--24.24(0.02)  & 3.87(0.07) \\
                         &&&&&             & 0.60(0.05) &--25.19(0.14)  &10.09(0.45) \\
CH$_3$OH(11$_0-10_1$ A$^+$)
                             & 1.50(0.07) & 0.26(0.01) &--48.28(0.15)  & 5.74(0.37)
                             & 8.93(0.10) & 1.41(0.05)  &--23.87(0.02)  & 1.21(0.05) \\
                         &&&&&            & 1.15(0.04)  &--24.12(0.04)  & 4.96(0.13) \\
CH$_3$OH(5$_2-4_1$ E)
                             & 4.58(0.08) & 1.06(0.02)  &--47.04(0.04)  & 4.11(0.09)

                             &18.01(0.12) & 2.85(0.09)  &--24.00(0.02)  & 3.44(0.08) \\
                         &&&&&            & 0.89(0.10)  &--24.31(0.09)  & 8.09(0.41) \\
c-C$_3$H$_2$(7$_{0,7}-6_{1,6}$)
                             & 0.94(0.08) & 0.17(0.01) &--46.59(0.21)  & 5.26(0.55)
                             & 0.58(0.05) & 0.12(0.01) &--24.03(0.23)  & 4.57(0.56)   \\
NO(5/2--3/2~7/2-5/2)
                             & 0.98(0.12) & 0.11(0.03) &--47.65(0.32) & 4.61(0.70)
                             & 2.04(0.14) & 0.18(0.04) &--24.36(0.20) & 4.42(0.43)   \\
SO$_2$(13$_{1,13}-12_{0,12}$)
                             &&&&
                             & 0.93(0.08) & 0.18(0.02) &--24.19(0.23)  & 5.14(0.56) \\
CCH(3--2~7/2-5/2~4--3)
                             &19.54(0.08) & 2.36(0.08) &--47.23(0.07)  & 4.53(0.06)
                             &13.06(0.14) & 1.68(0.11) &--24.28(0.15)  & 4.53(0.14) \\
SO($6_7-5_6$)
                             & 7.66(0.09) & 1.84(0.02) &--47.20(0.02)  & 3.82(0.04)
                             &11.29(0.12) & 1.34(0.03) &--23.93(0.03)  & 3.97(0.10) \\
                                     &&&&&& 0.41(0.03) &--24.17(0.19)  &13.65(0.69) \\
H$^{13}$CO$^+$(3--2)
                             & 6.68(0.07) & 1.45(0.02) &--47.63(0.02)  & 4.36(0.06)
                             & 7.20(0.07) & 1.81(0.02) &--24.04(0.02)  & 3.78(0.04) \\
HC$^{17}$O$^+$(3--2)
                             &&&&
			     & 0.40(0.07) & 0.09(0.02) &--23.53(0.37)  & 4.02(0.90) \\
HN$^{13}$C(3--2)
                             & 1.30(0.07) & 0.25(0.01) &--47.44(0.14)  & 4.89(0.34)
                             & 1.40(0.07) & 0.40(0.02) &--24.08(0.08)  & 3.42(0.19) \\
SiO(6--5)
                             & 0.73(0.06) & 0.15(0.01) &--47.00(0.22)  & 4.89(0.55)
                             & 9.64(0.13) & 0.62(0.02) &--24.00(0.07)  & 5.37(0.21) \\
                                     &&&&&& 0.34(0.03) &--26.04(0.25)  &19.68(1.12) \\
HNCO(12$_{0,12}-11_{0,11}$)
                             & 0.27(0.07) & 0.09(0.02) &--47.45(0.31)  & 2.61(0.74)
                             & 0.98(0.08) & 0.25(0.02) &--24.70(0.17)  & 4.00(0.43) \\
HCO(3(0,3)--2(0,2)~7/2--5/2~4--3)
                             & 0.27(0.07) & 0.07(0.01) &--47.39(0.38)  & 4.11(0.93) &&&&\\
H$_2$CS(7$_{1,6}-6_{1,5}$)
                             & 3.81(0.09) & 0.82(0.02) &--47.70(0.05)  & 4.09(0.11)
                             & 4.20(0.09) & 0.80(0.02) &--23.99(0.06)  & 4.99(0.15) \\
HC$_3$N(27--26)
                             & 0.28(0.05) & 0.09(0.01) &--47.41(0.27)  & 3.43(0.66)
                             & 1.21(0.06) & 0.20(0.01) &--23.98(0.17)  & 6.15(0.43) \\
$^{34}$SO(6$_5-5_4$)
                             &&&&
                             & 0.24(0.05) & 0.08(0.02) &--24.03(0.28)  & 2.92(0.67) \\
HDCO(4$_{1,4}-3_{1,3}$)
                             &&&&
                             & 0.63(0.06) & 0.15(0.01) &--24.28(0.17)  & 3.95(0.43) \\
H$_2$CHN(4$_{1,4}-3_{1,3}$)
                             &&&&
			     & 0.51(0.07) & 0.10 &--23.82(0.20)  & 4.73(0.47)  \\
H$_2$C$^{34}$S(8$_{1,8}-7_{1,7}$)
                             &&&&
                             & 0.65(0.07) & 0.12(0.01) &--23.87(0.28)  & 5.75(0.73) \\
OCS(22--21)
                             & 0.33(0.07) & 0.09(0.02) &--46.51(0.34)  & 3.31(0.82)
                             & 1.35(0.07) & 0.26(0.01) &--23.90(0.14)  & 5.13(0.34) \\
CS(5--4)
                             & 69.45(0.09) &&&
                             & 44.59(0.12) &&&\\
HCN(3--2)
                             & 85.88(0.11) &            &            &
                             & 62.68(0.13) &&&\\
HCO$^+$(3--2)
                             & 71.30(0.11) &            &            &
                             & 68.85(0.16) &&&\\
\noalign{\smallskip}\hline\noalign{\smallskip}
\end{tabular}

\flushleft
{\footnotesize
The integrated intensities of NO are calculated based on the three strongest lines in the $\Pi^+$ range ($F=7/2-5/2$; $5/2-3/2$; $3/2-1/2$).
The integrated intensities of CCH are calculated for a range that includes two overlapping lines ($J=5/2-3/2$; $F=4-3$ and $3-2$).
}
\label{table:parln}
\end{table}


\begin{table}[h!]
\centering
\caption{Parameters of emission regions and mean values of line widths}
\vskip 2mm
\scriptsize
\begin{tabular}{lllllll}
\noalign{\hrule}\noalign{\smallskip}
Line  & $\Delta\alpha$ & $\Delta\delta$ & Axis & $\Delta\Theta$ & $d$
       & $\langle\Delta V\rangle$ \\
       & ($'',''$)      & ($'',''$)    &  ratio    & ($''$)         & (pc)
       & (km s$^{-1}$)  \\
\noalign{\smallskip}\hline\noalign{\smallskip}
{\bf G268.42 S} \\
c-C$_3$H$_2$  & 1.4(0.5)   & --1.4(0.6)  & 1.6(0.1) & 36.7(1.5) & 0.30(0.02) & 4.2(0.1) \\
CCH           & 0.3(0.4)   & --7.8(0.4)  & 1.4(0.1) & 47.1(1.2) & 0.39(0.03) & 2.7(0.1) \\
H$^{13}$CO$^+$& --0.8(0.4) & --8.2(0.7)  & 1.6(0.1) & 44.9(1.5) & 0.37(0.03) & 2.8(0.1) \\
HN$^{13}$C    & --1.8(0.7) & --10.8(0.8) & 1.7(0.2) & 55.1(2.4) & 0.45(0.03) & 2.2(0.1) \\
H$_2$CS       & 0.1(0.6)   & --9.3(0.9)  & 1.3(0.1) & 40.0(2.0) & 0.33(0.03) & 2.6(0.1) \\
\noalign{\smallskip}\hline\noalign{\smallskip}
{\bf G268.42 N} \\
NO            & --20.3(0.6) & 17.6(0.6) & 1.1(0.1) & 32.0(1.4) & 0.26(0.02) & 3.0(0.1)  \\
SO$_2$        & --19.1(0.4) & 17.8(0.3) & 1.8(0.2) & 21.2(1.0) & 0.18(0.01) & 3.0(0.1)  \\
SiO           & --10.3(1.0) & 7.4(1.1)  & 1.7(0.3) & 29.4(2.7) & 0.24(0.03) & 3.4(0.2)  \\
SO            & --15.9(0.5) & 14.9(0.6) & 1.4(0.1) & 29.2(1.3) & 0.24(0.02) & 3.1(0.1)  \\
$^{34}$SO     & --20.2(0.9) & 17.0(0.9) & 1.3(0.3) & 19.9(2.6) & 0.16(0.02) & 2.6(0.2)  \\
CH$_3$OH
(5(1,4)--4(1,3)) & --14.9(0.7) &  8.6(0.9) & 1.7(0.3) & 30.1(2.3) & 0.25(0.02) & 2.6(0.1) \\
HDCO             & --16.3(0.9) & 15.2(1.2) & 1.2(0.3) & 17.8(3.1) & 0.23(0.03) & 3.3(0.1) \\
\noalign{\smallskip}\hline\noalign{\smallskip}
{\bf G328.567} \\
c-C$_3$H$_2$  & 7.6(0.9)   & 15.6(1.2)  & 2.0(0.3) & 34.6(2.6) & 0.49(0.04) & 4.6(0.2) \\
CCH           & 5.8(0.2)   & 9.3(0.3)   & 2.2(0.1) & 42.6(0.7) & 0.60(0.02) & 3.6(0.2) \\
H$^{13}$CO$^+$& 1.8(0.4)   & 1.4(0.5)   & 2.6(0.3) & 27.7(1.4) & 0.39(0.02) & 3.8(0.2) \\
HN$^{13}$C    & 0.9(0.6)   & 0.5(0.9)   & 2.4(0.3) & 32.2(2.1) & 0.45(0.03) & 3.5(0.2) \\
SO            & 4.1(0.4)   & 5.5(0.6)   & 2.6(0.2) & 34.0(1.3) & 0.48(0.02) & 3.5(0.1) \\
CH$_3$OH
(5(1,4)--4(1,3)) & --1.2(0.3) & --3.4(0.4) & 2.1(0.4) & 17.1(1.5) & 0.24(0.02) & 3.8(0.2)  \\
H$_2$CS          & 3.1(0.4)   & 5.8(0.6)   & 3.3(0.4) & 28.7(1.6) & 0.40(0.02) & 3.3(0.1)  \\
\noalign{\smallskip}\hline\noalign{\smallskip}
{\bf G340.969} \\
CCH           & 0.6(0.2)   & --3.4(0.2) & 1.3(0.1)   & 23.1(0.5) & 0.25(0.01) & 3.7(0.2) \\
H$^{13}$CO$^+$& --0.8(0.1) & --1.5(0.1) & 1.21(0.04) & 23.2(0.4) & 0.25(0.01) & 3.6(0.1) \\
HN$^{13}$C    & --1.1(0.4) & --2.1(0.4) & 1.2(0.1)   & 22.3(1.2) & 0.24(0.02) & 3.1(0.1) \\
CH$_3$OH
(5(1,4)--4(1,3)) & --0.2(0.1) & --1.7(0.1) & 1.5(0.1)   & 23.2(0.4) & 0.25(0.01) & 3.9(0.1) \\
H$_2$CS          & 0.9(0.3)   & --1.2(0.3) & 1.3(0.1)   & 20.2(0.9) & 0.22(0.01) & 4.5(0.2) \\
\noalign{\smallskip}\hline\noalign{\smallskip}
\end{tabular}
\label{table:physpar}
\end{table}



\begin{table}[h!]
\hspace{-20mm}
\centering
\caption{Column densities and fractional molecular abundances}
\vskip 2mm
\tiny
\begin{tabular}{l|l|l|l|l|l|l|l|l|l|l|l|l|}
\noalign{\hrule}\noalign{\smallskip}
Molecule  &\multicolumn{3}{|c|}{\bf G268.42($0'',-8''$)}
  &\multicolumn{3}{|c|}{\bf G268.42($-24'',16''$)}
  &\multicolumn{3}{|c|}{\bf G328.567($0'',0''$)}
  &\multicolumn{3}{|c|}{\bf G340.969($0'',0''$)} \\
\noalign{\smallskip}\hline\noalign{\smallskip}
          & $N$(cm$^{-2}$) & $T_{\rm EX}$(K) & $X$
	  & $N$(cm$^{-2}$) & $T_{\rm EX}$(K) & $X$
	  & $N$(cm$^{-2}$) & $T_{\rm EX}$(K) & $X$
	  & $N$(cm$^{-2}$) & $T_{\rm EX}$(K) & $X$ \\
\noalign{\smallskip}\hline\noalign{\smallskip}
CH$_3$OH       & 20.7(0.8)\,10$^{13}$   & 17.9(0.8) & 1.1\,10$^{-9}$   & 30.1(0.8)\,10$^{13}$  & 14.8(0.4) & 3.7\,10$^{-9}$  & 50.3(0.9)\,10$^{13}$   & 22.7(0.6) & 4.1\,10$^{-9}$  & 22.1(0.1)\,10$^{14}$   & 31.2(0.2) & 1.1\,10$^{-8}$ \\
c-C$_3$H$_2$   &  7.2(0.6)\,10$^{12}$   & 38(5)     & 3.9\,10$^{-11}$  &  2.7(0.2)\,10$^{12}$  & 27(6)     & 3.3\,10$^{-11}$ &  8(2)\,10$^{12}$       & 85(18)    & 6.5\,10$^{-11}$ &  2.6(0.3)\,10$^{12}$   & 23(6)     & 1.3\,10$^{-11}$ \\
NO             &  5.1(0.2)\,10$^{14}$   & 20        & 2.8\,10$^{-9}$   &  6.6(3.7)\,10$^{15}$  &  6.3(1.3) & 8.0\,10$^{-8}$  &  5.7(0.5)\,10$^{12}$   & 20        & 4.6\,10$^{-9}$  &  1.0(0.1)\,10$^{14}$   & 30        & 5.1\,10$^{-9}$  \\
SO$_2$         &  1.3(0.4)\,10$^{13}$   & 79(33)    & 6.9\,10$^{-11}$  &  7.0(0.6)\,10$^{13}$  & 23.4(1.6) & 8.5\,10$^{-10}$ &  1.0(0.5)\,10$^{13}$   & 20        & 8.1\,10$^{-11}$ &  5.2(0.9)\,10$^{13}$   & 112(23)   & 2.6\,10$^{-10}$ \\
CCH            &  7.7(0.2)\,10$^{14}$   & 14.5(0.4) & 4.2\,10$^{-9}$   &  3.5(0.4)\,10$^{14}$  & 15(2)     & 4.3\,10$^{-9}$  & 47.0(0.2)\,10$^{13}$   & 20        & 3.8\,10$^{-9}$  &  5.3(0.8)\,10$^{14}$   & 9.4(0.7)  & 2.7\,10$^{-9}$ \\
H$^{13}$CO$^+$ & 30.2(0.3)\,10$^{11}$   & 20        & 1.6\,10$^{-11}$  & 24.1(0.5)\,10$^{11}$  & 15        & 2.9\,10$^{-11}$ & 34.3(0.4)\,10$^{11}$   & 20        & 2.8\,10$^{-11}$ &  36.8(0.4)\,10$^{11}$  & 30        & 1.8\,10$^{-11}$ \\
HCO            &  6.7(0.6)\,10$^{12}$   & 20        & 3.6\,10$^{-11}$  &  1.2(0.6)\,10$^{12}$  & 15        & 1.5\,10$^{-11}$ &  5.7(1.5)\,10$^{12}$   & 20        & 4.6\,10$^{-11}$ &                        &           &  \\
HN$^{13}$C     &  4.1(0.3)\,10$^{11}$   & 20        & 2.2\,10$^{-12}$  &  3.8(0.5)\,10$^{11}$  & 15        & 4.6\,10$^{-12}$ & 10.6(0.6)\,10$^{11}$   & 20        & 8.6\,10$^{-12}$ &  11.3(0.5)\,10$^{11}$  & 30        & 5.7\,10$^{-12}$ \\
HNCO           &                        &           &                  &  5.8(0.7)\,10$^{13}$  & 15        & 7.0\,10$^{-10}$ &  1.8(0.5)\,10$^{13}$   & 20        & 1.5\,10$^{-10}$ &  7.9(2.7)\,10$^{13}$   & 23(4)     & 4.0\,10$^{-10}$ \\
SiO            &  4.8(0.9)\,10$^{11}$   & 20        & 2.6\,10$^{-12}$  &  1.4(0.1)\,10$^{12}$  & 15        & 1.7\,10$^{-11}$ &  1.9(0.2)\,10$^{12}$   & 20        & 1.5\,10$^{-11}$ & 11.5(0.2)\,10$^{12}$   & 30        & 5.8\,10$^{-11}$ \\
SO             &  1.4(0.1)\,10$^{14}$   & 20        & 7.2\,10$^{-10}$  &  6.4(0.8)\,10$^{14}$  & 14.6(0.7) & 7.8\,10$^{-9}$  & 14.3(0.1)\,10$^{13}$   & 20        & 1.2\,10$^{-9}$  &  13.7(0.2)\,10$^{13}$  & 30        & 6.9\,10$^{-10}$ \\
$^{34}$SO      &  3.6(1.1)\,10$^{12}$   & 20        & 1.9\,10$^{-11}$  &  3.6(0.2)\,10$^{13}$  & 15        & 4.3\,10$^{-10}$ &  2.8(1.3)\,10$^{12}$   & 20        & 2.3\,10$^{-11}$ &                        &           & \\
H$_2$CS        &  5.2(0.1)\,10$^{13}$   & 20        & 2.8\,10$^{-10}$  &  6.0(0.2)\,10$^{13}$  & 15        & 7.2\,10$^{-10}$ &  8.7(0.2)\,10$^{13}$   & 20        & 7.0\,10$^{-10}$ &  7.7(0.2)\,10$^{13}$   & 30        & 3.8\,10$^{-10}$ \\
HC$_3$N        &  1.5(0.3)\,10$^{14}$   & 20        & 8.2\,10$^{-10}$  &                       &           &                 &  1.4(0.4)\,10$^{14}$   & 20        & 1.1\,10$^{-9}$  &  1.1(0.1)\,10$^{13}$   & 30        & 5.4\,10$^{-10}$  \\
HDCO           &  1.2(0.4)\,10$^{12}$   & 20        & 6.7\,10$^{-12}$  &  4.6(0.5)\,10$^{12}$  & 15        & 5.6\,10$^{-11}$ &                        &           &                 & 4.8(0.5)\,10$^{12}$    & 30        & 2.4\,10$^{-11}$  \\
H$_2$CNH       &                        &           &                  &                       &           &                 &                        &           &                 & 1.1(0.1)\,10$^{13}$    & 28(5)     & 5.6\,10$^{-11}$  \\
OCS            &  6.3(2.2)\,10$^{14}$   & 20        & 3.4\,10$^{-9}$   &                       &           &                 &  1.2(0.4)\,10$^{15}$   & 20        & 9.9\,10$^{-9}$  &  16.0(0.9)\,10$^{14}$  & 30        & 8.0\,10$^{-9}$ \\
\noalign{\smallskip}\hline\noalign{\smallskip}
N(H$_2$)       & 1.9\,10$^{23}$         &           &                  & 8.2\,10$^{22}$        &           &                 & 1.2\,10$^{23}$         &           &                 & 2.0\,10$^{23}$ &&\\
\noalign{\smallskip}\hline\noalign{\smallskip}
\end{tabular}

\label{table:colden}
\end{table}



\begin{figure}[h!]

\begin{minipage}[b]{0.25\textwidth}
    \includegraphics[width=\textwidth,angle=-90]{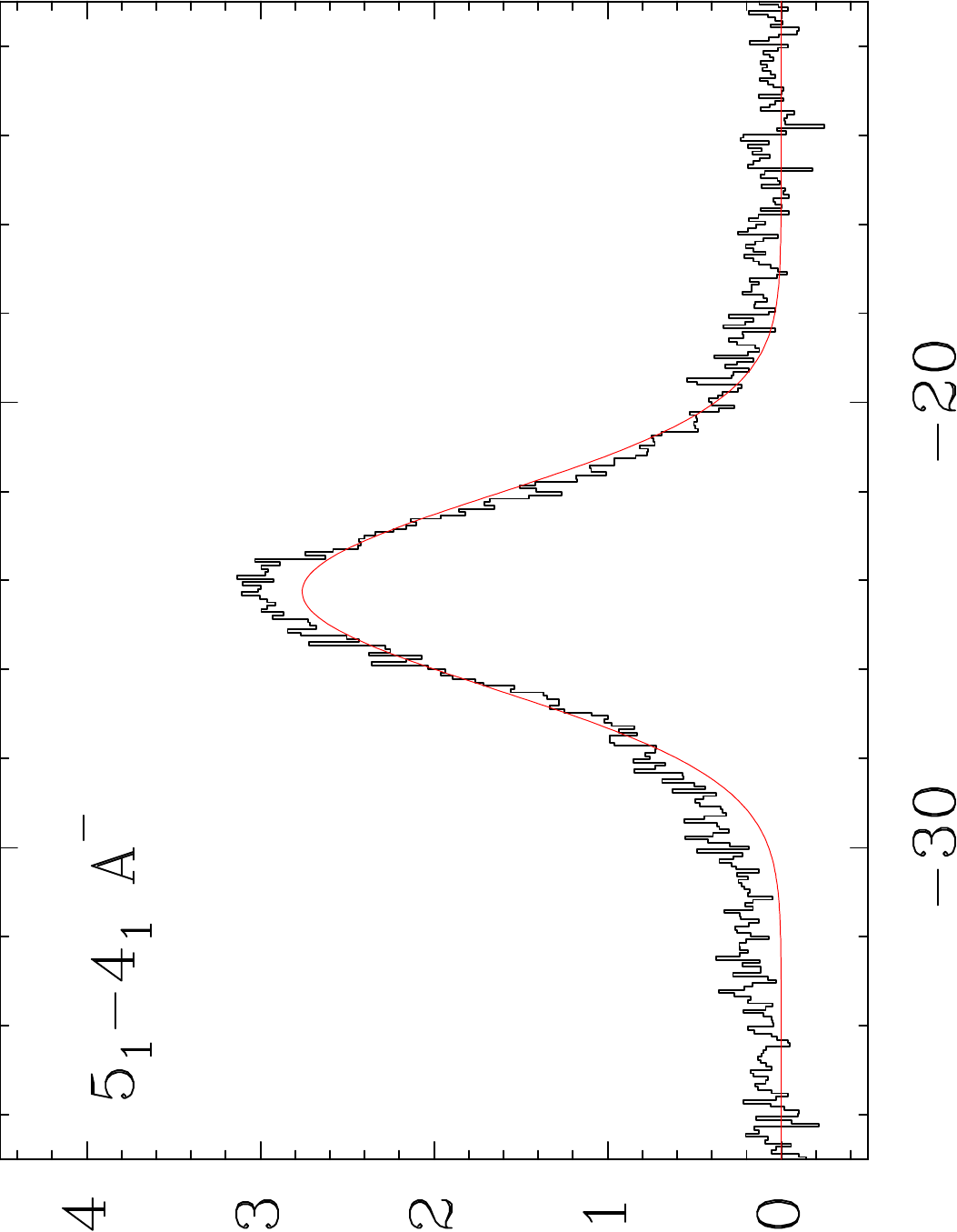}
\end{minipage}
\hspace{11mm}
\begin{minipage}[b]{0.25\textwidth}
    \includegraphics[width=\textwidth,angle=-90]{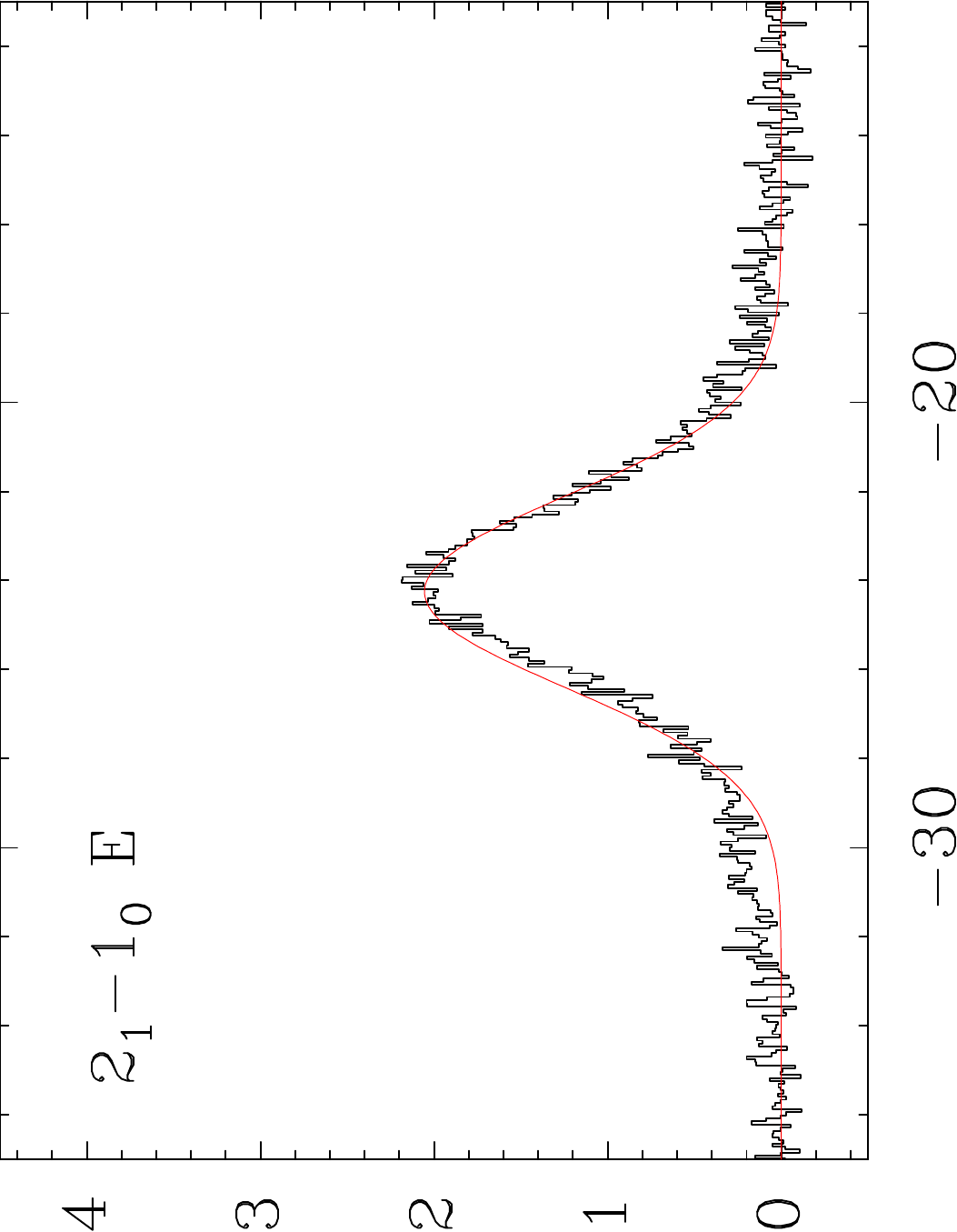}
\end{minipage}
\hspace{11mm}
\begin{minipage}[b]{0.25\textwidth}
    \includegraphics[width=\textwidth,angle=-90]{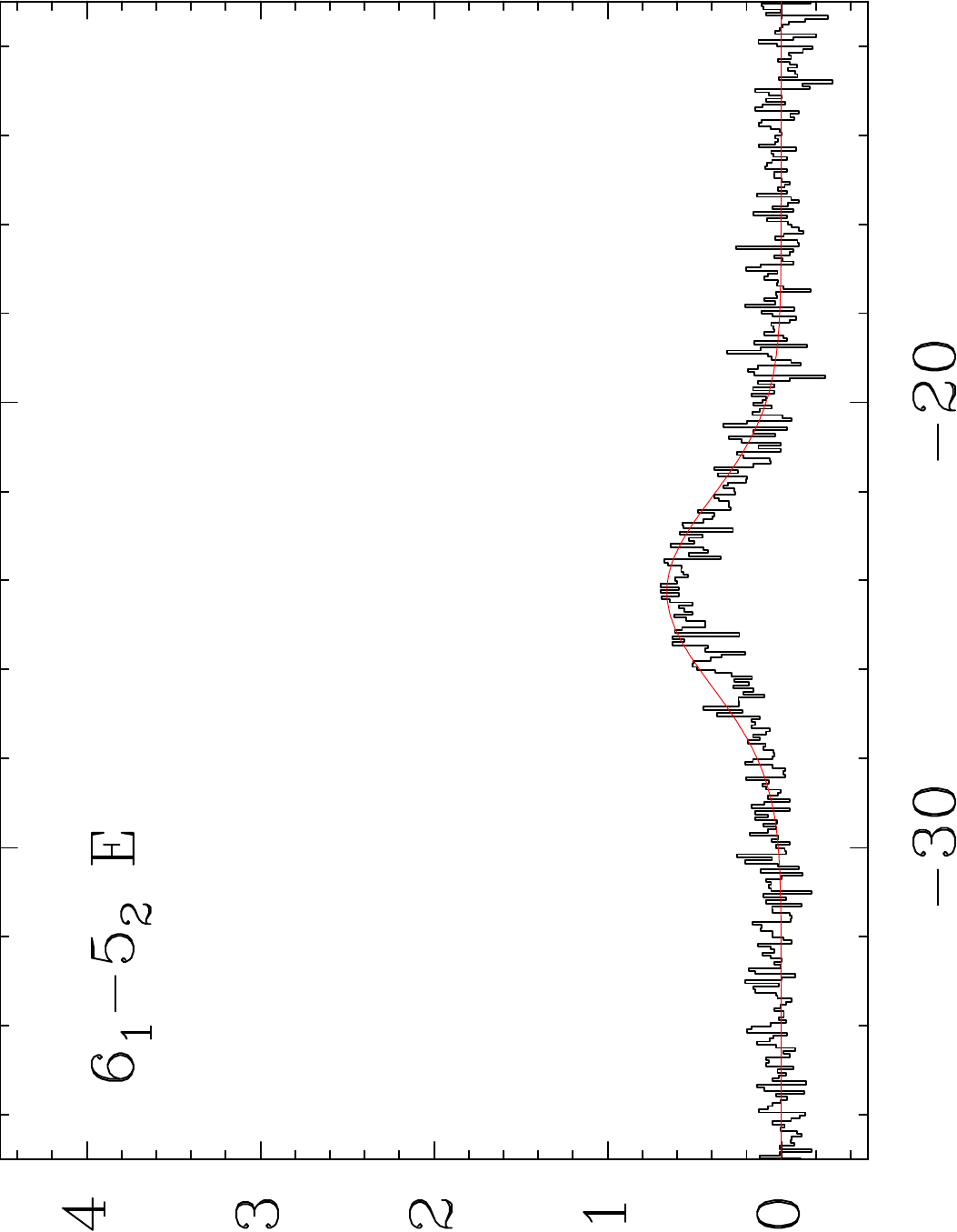}
\end{minipage}

\vskip 1mm
\begin{minipage}[b]{0.25\textwidth}
    \includegraphics[width=\textwidth,angle=-90]{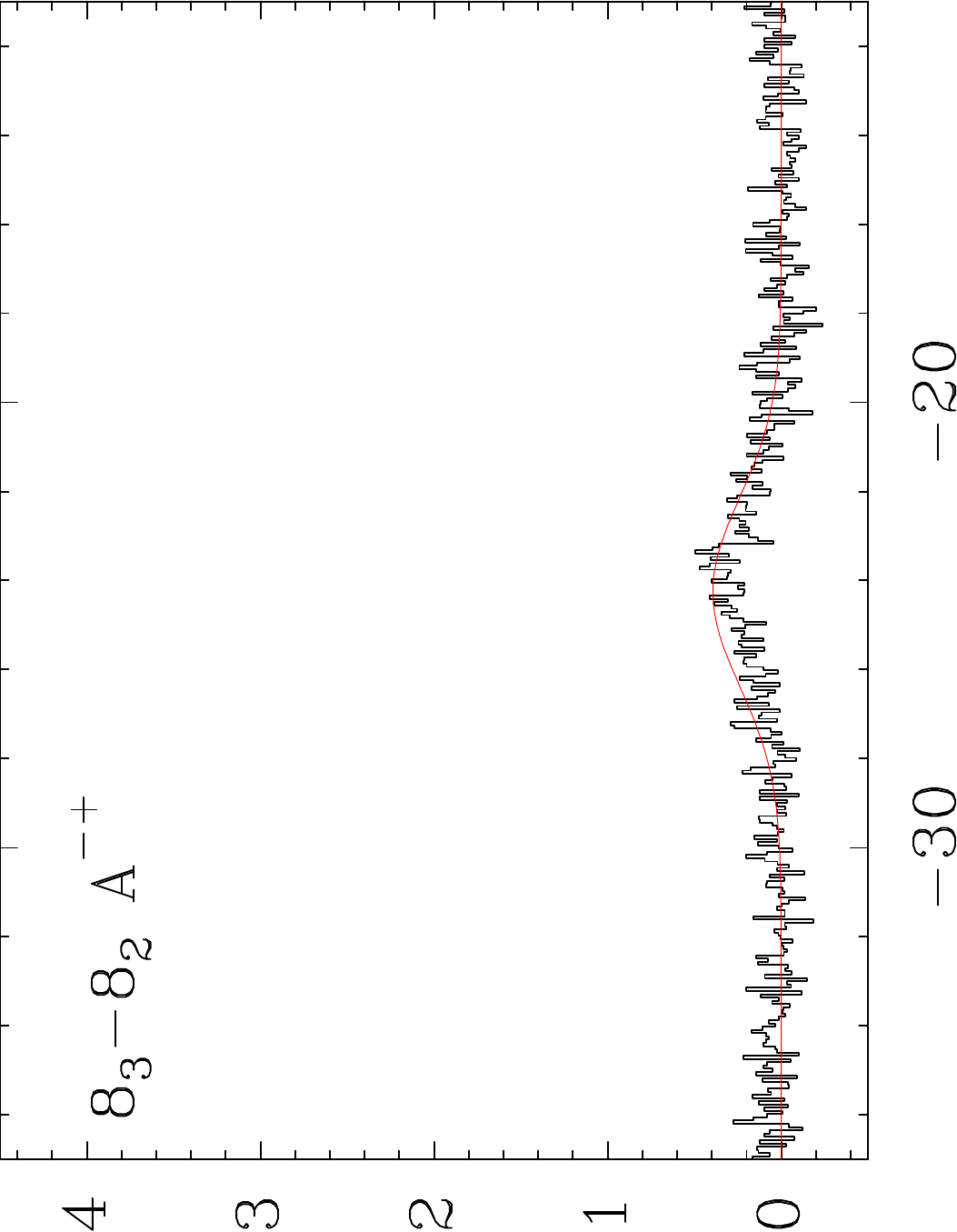}
\end{minipage}
\hspace{11mm}
\begin{minipage}[b]{0.25\textwidth}
    \includegraphics[width=\textwidth,angle=-90]{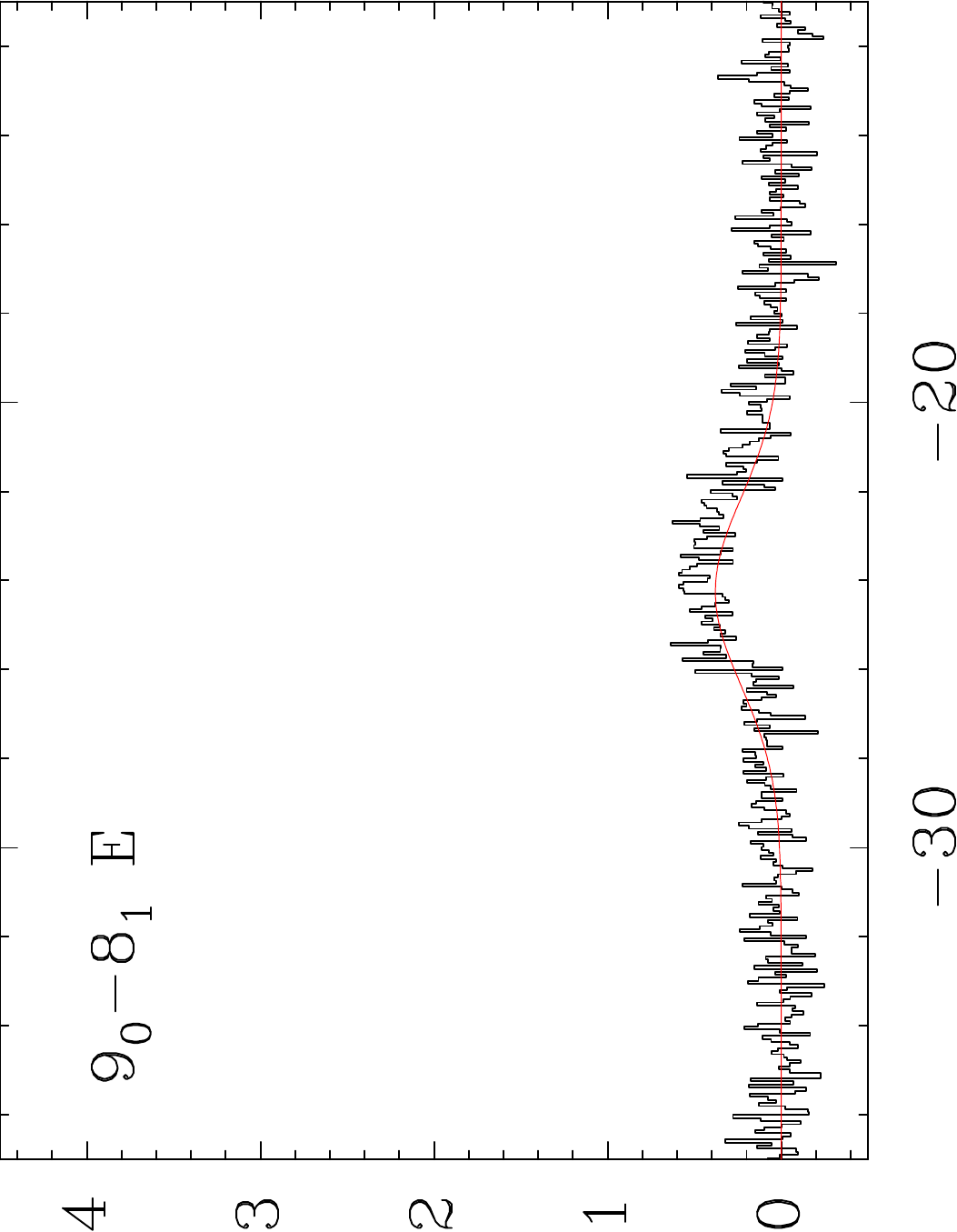}
\end{minipage}
\hspace{11mm}
\begin{minipage}[b]{0.25\textwidth}
    \includegraphics[width=\textwidth,angle=-90]{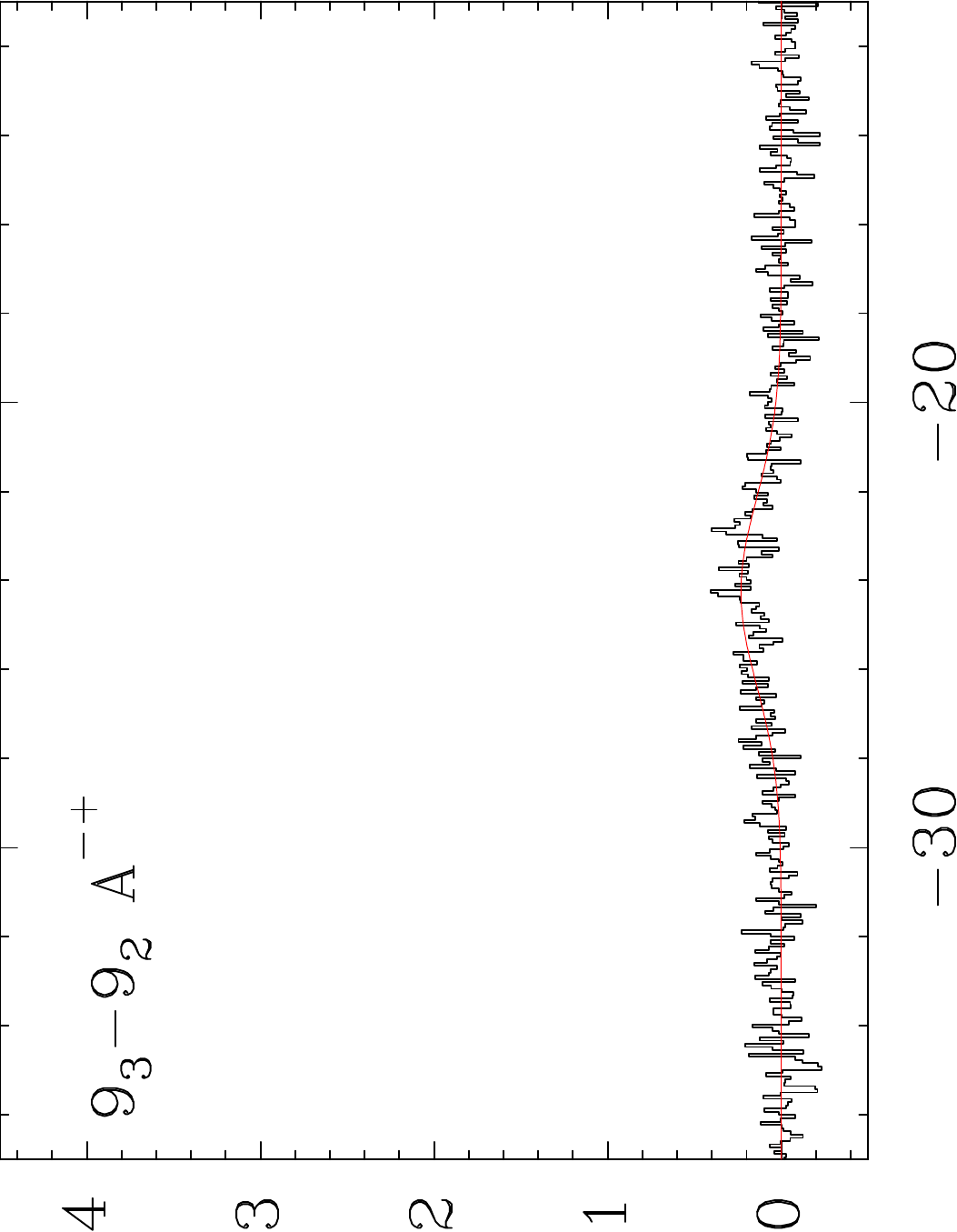}
\end{minipage}

\vskip 1mm
\begin{minipage}[b]{0.25\textwidth}
    \includegraphics[width=\textwidth,angle=-90]{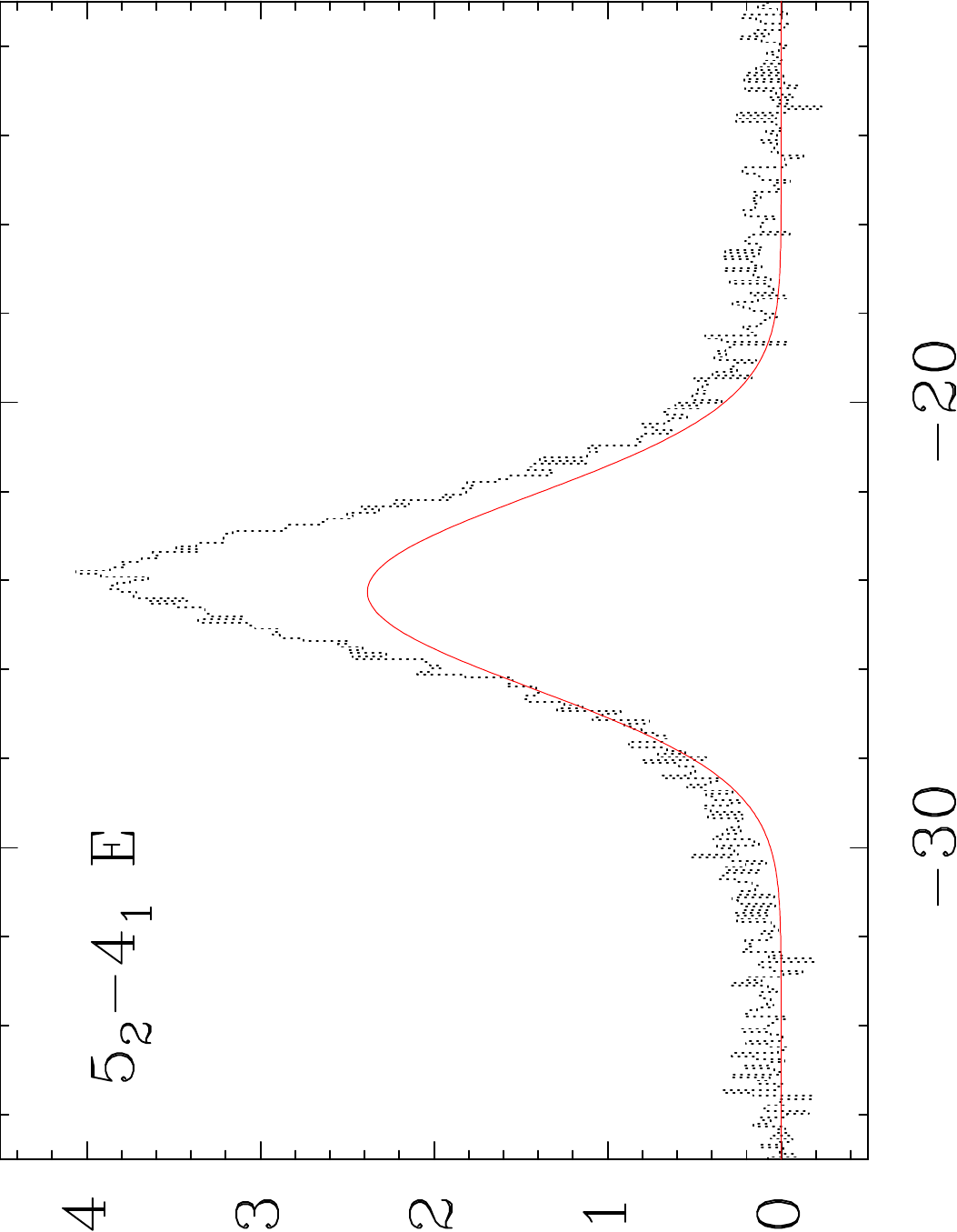}
\end{minipage}
\hspace{11mm}
\begin{minipage}[b]{0.25\textwidth}
    \includegraphics[width=\textwidth,angle=-90]{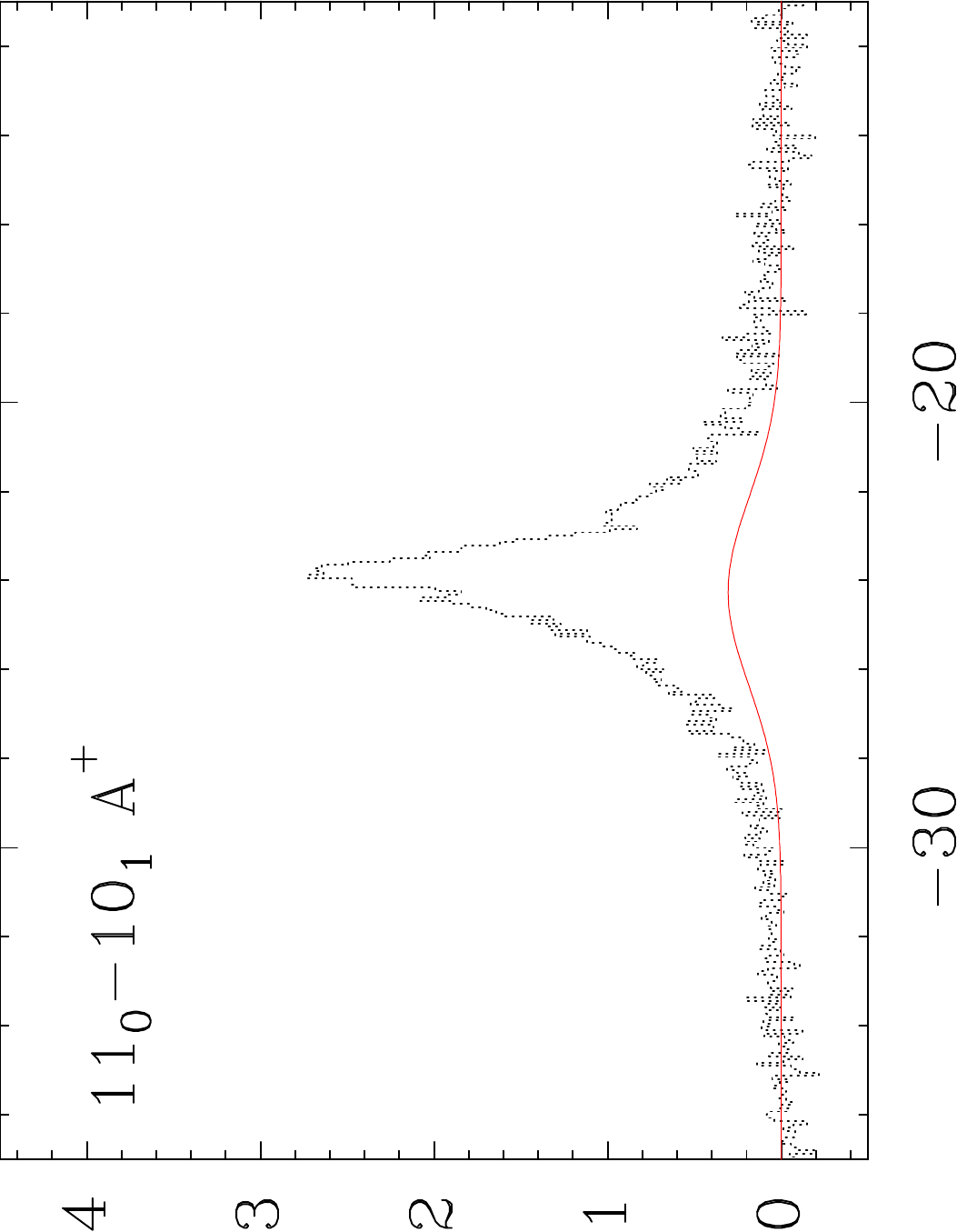}
\end{minipage}
\hspace{11mm}
\begin{minipage}[b]{0.25\textwidth}
    \includegraphics[width=\textwidth,angle=-90]{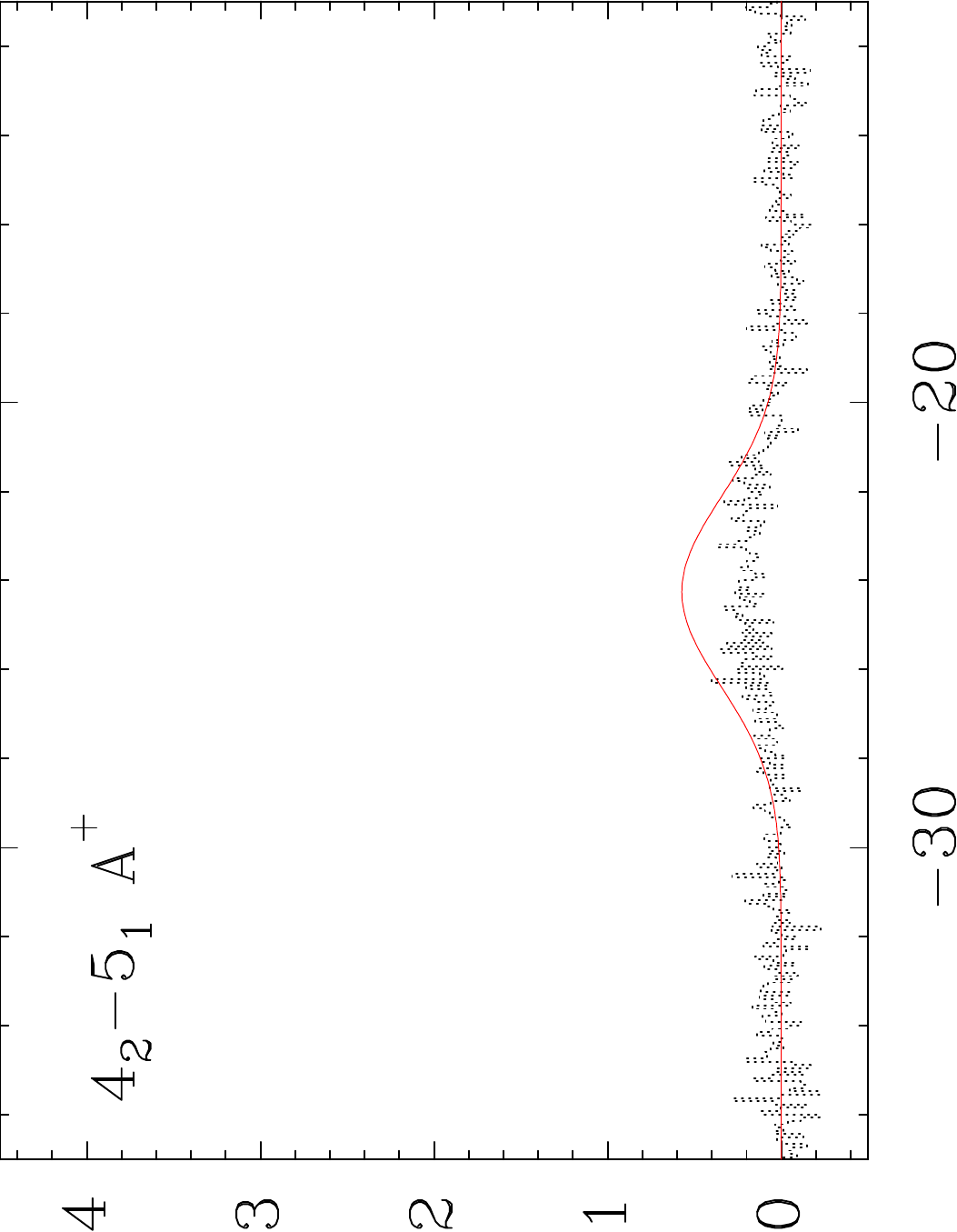}
\end{minipage}

\caption{\footnotesize
Results of the LTE analysis, performed using the SLIM (MADCUBA) program, for CH$_3$OH lines observed toward G340.969($0'',0''$).
The fitted curves are shown in red, while the observational data are represented by black histograms.
The bottom row displays the ($11_{0}-10_{1}$\,A$^+$), ($5_{2}-4_{1}$\,E), and ($4_2-5_1$\,A$^+$) lines, which were excluded from the analysis as they likely contain maser components (see text).}
\label{fig:G340_ch3oh}
\end{figure}

\begin{figure}[h!]

\begin{minipage}[b]{0.25\textwidth}
    \includegraphics[width=\textwidth,angle=-90]{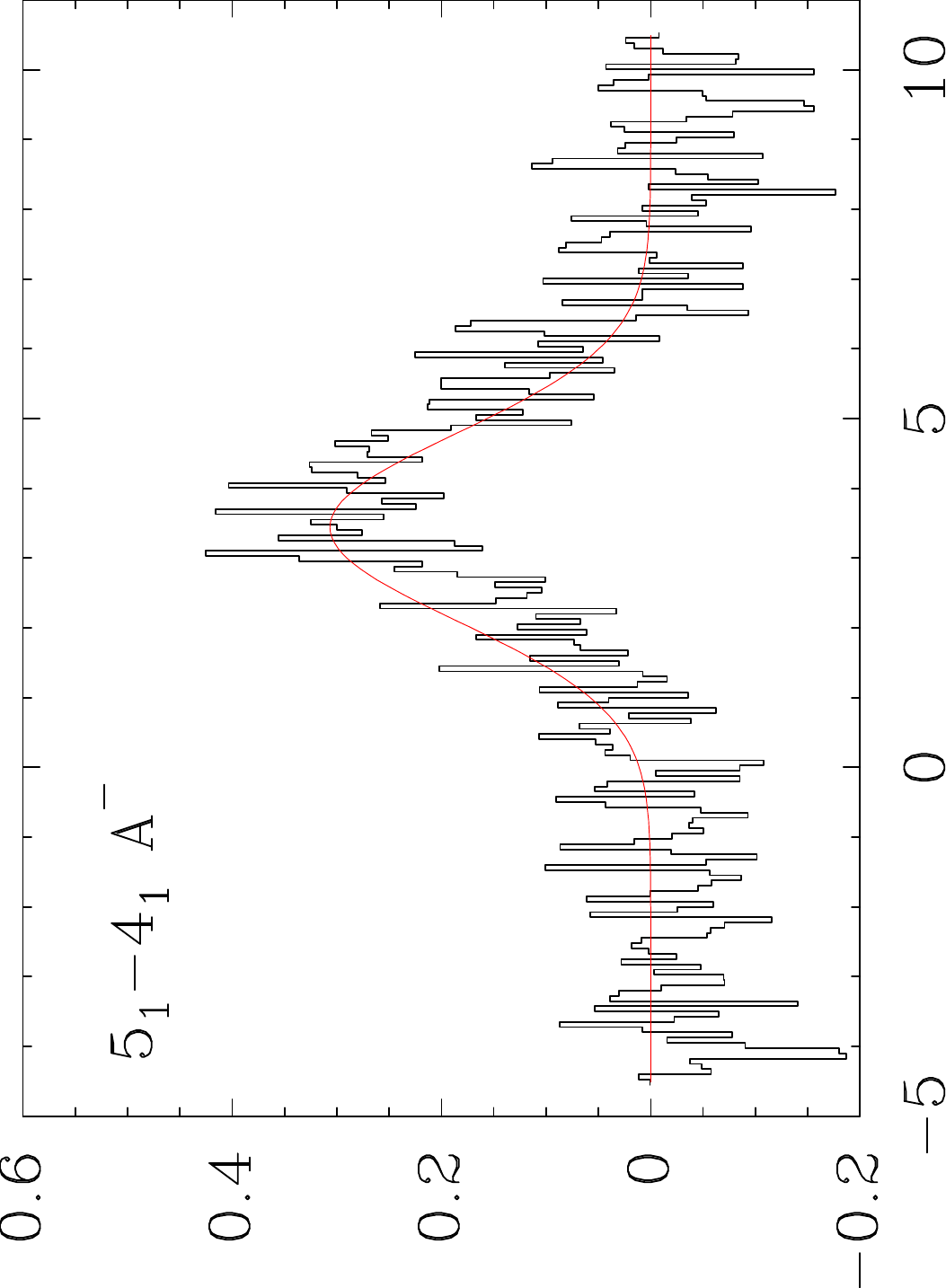}
\end{minipage}
\hspace{11mm}
\begin{minipage}[b]{0.25\textwidth}
    \includegraphics[width=\textwidth,angle=-90]{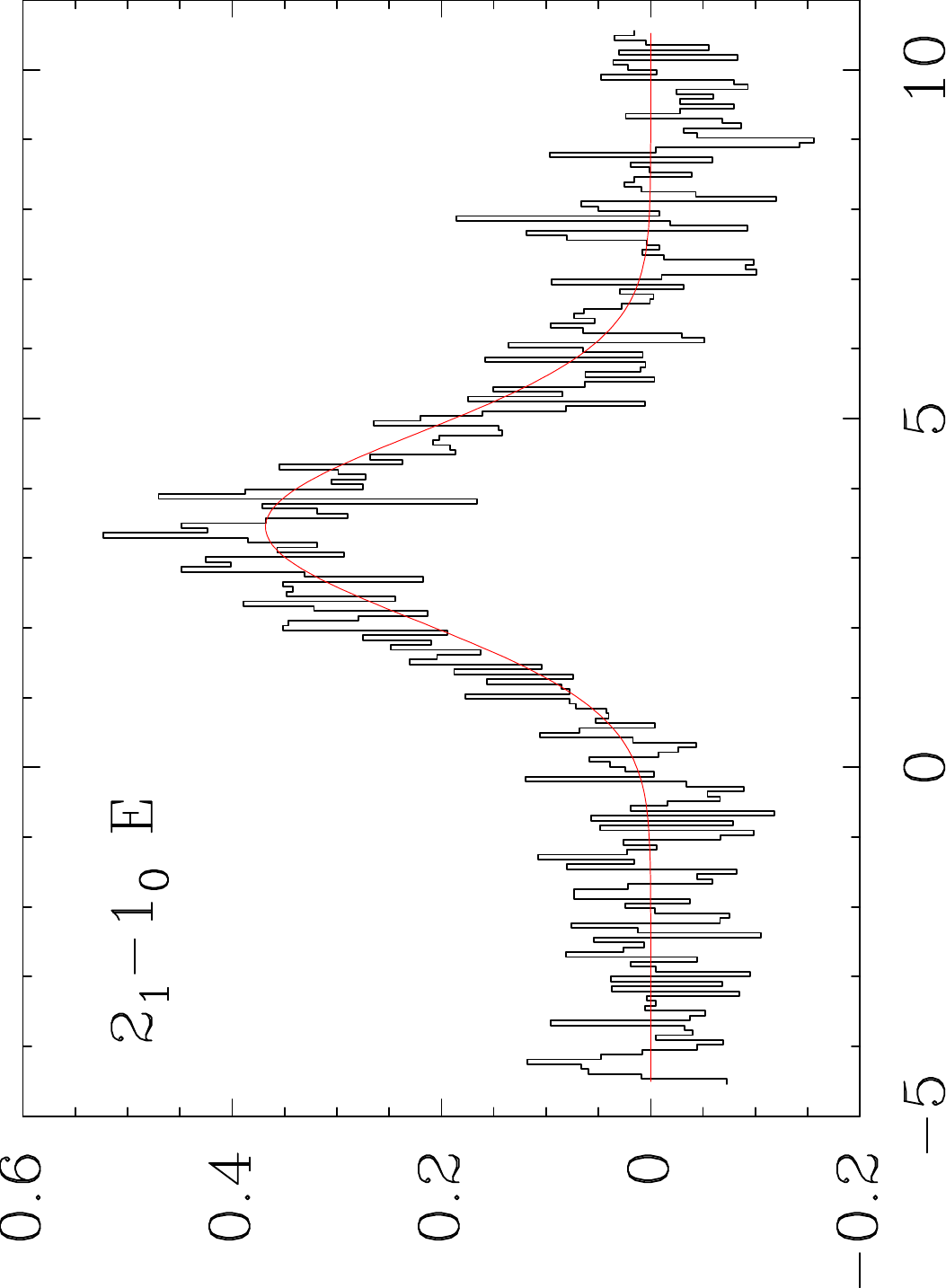}
\end{minipage}
\hspace{11mm}
\begin{minipage}[b]{0.25\textwidth}
    \includegraphics[width=\textwidth,angle=-90]{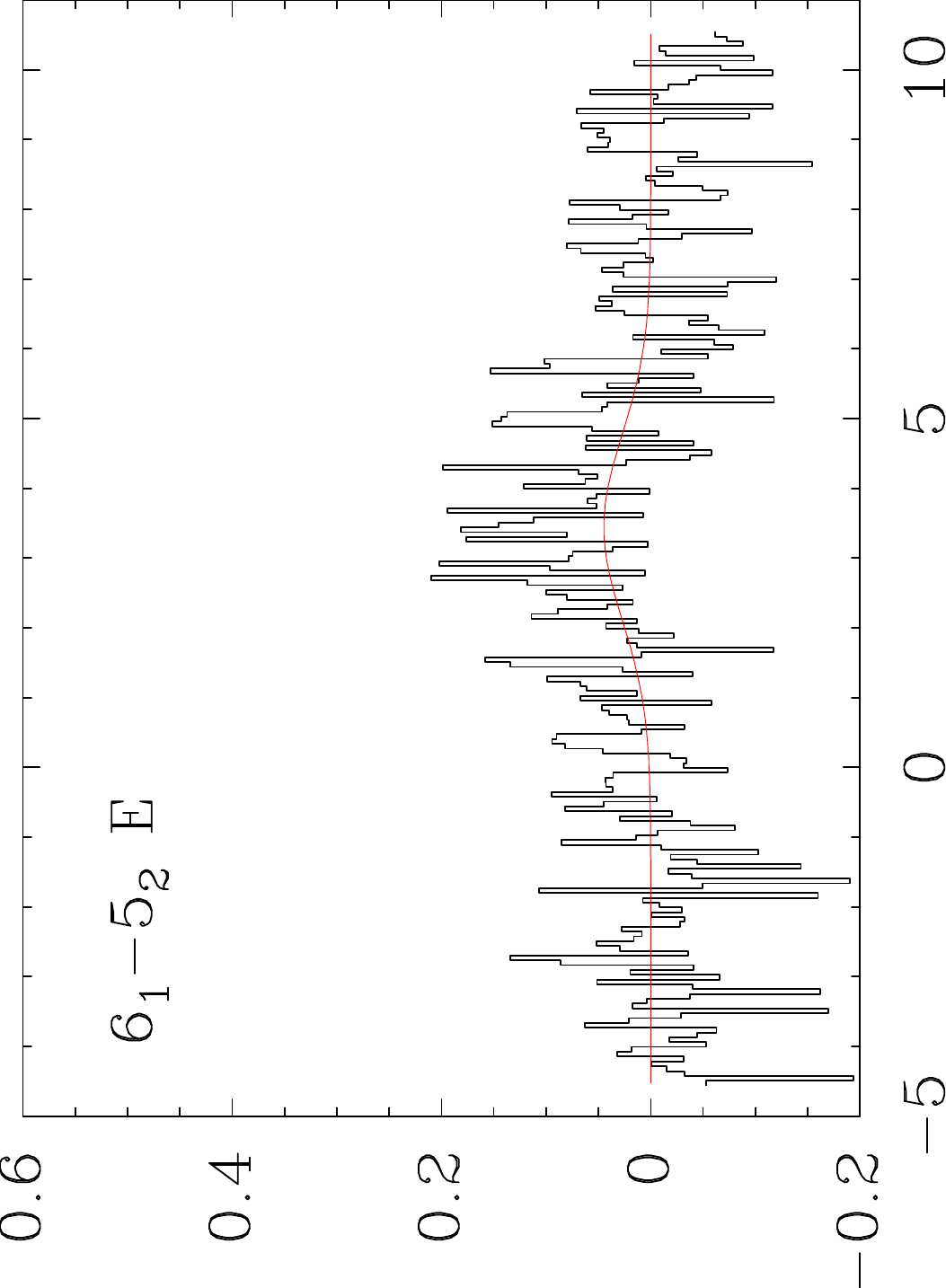}
\end{minipage}

\vskip 1mm
\begin{minipage}[b]{0.25\textwidth}
    \includegraphics[width=\textwidth,angle=-90]{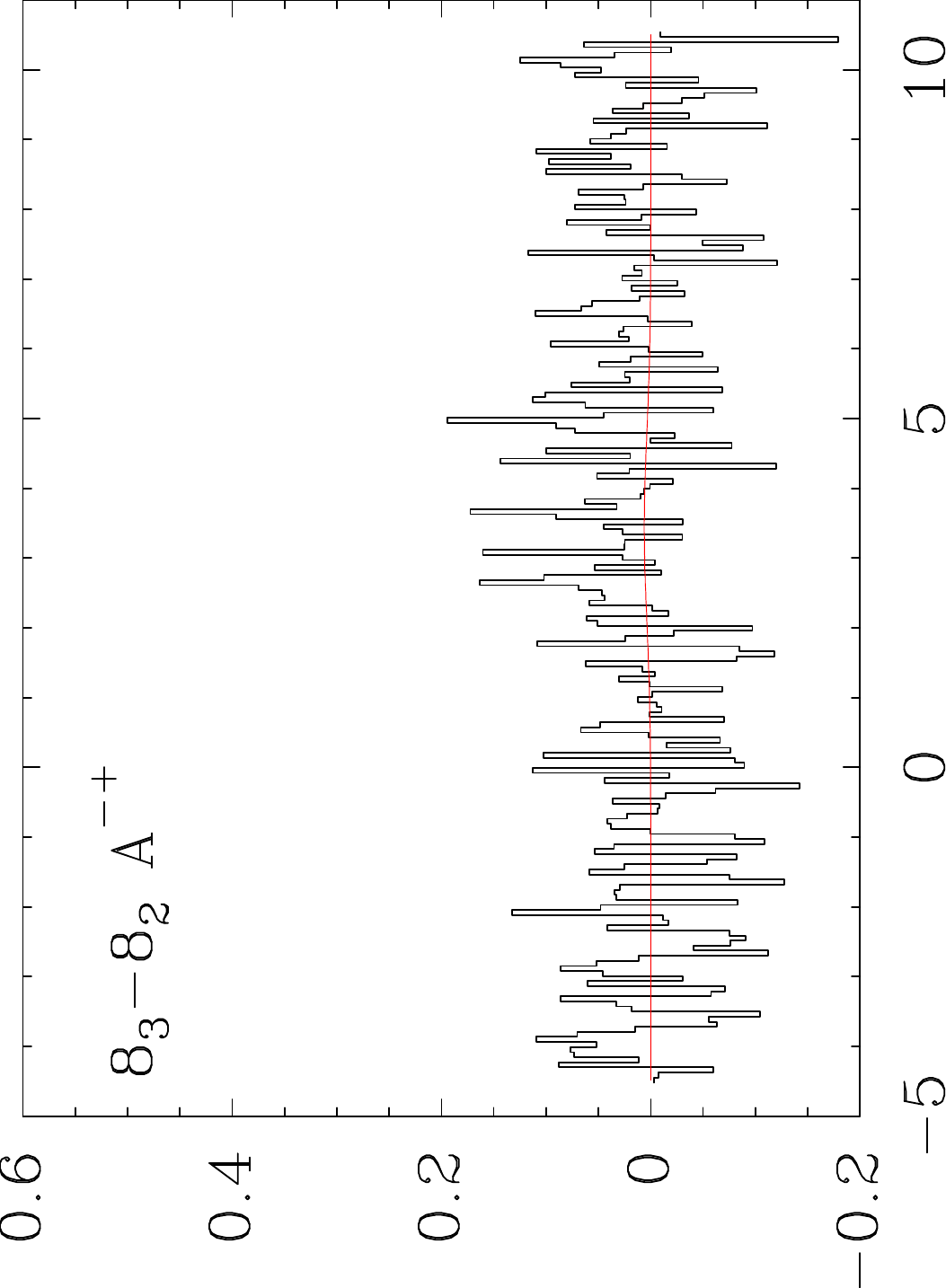}
\end{minipage}
\hspace{11mm}
\begin{minipage}[b]{0.25\textwidth}
    \includegraphics[width=\textwidth,angle=-90]{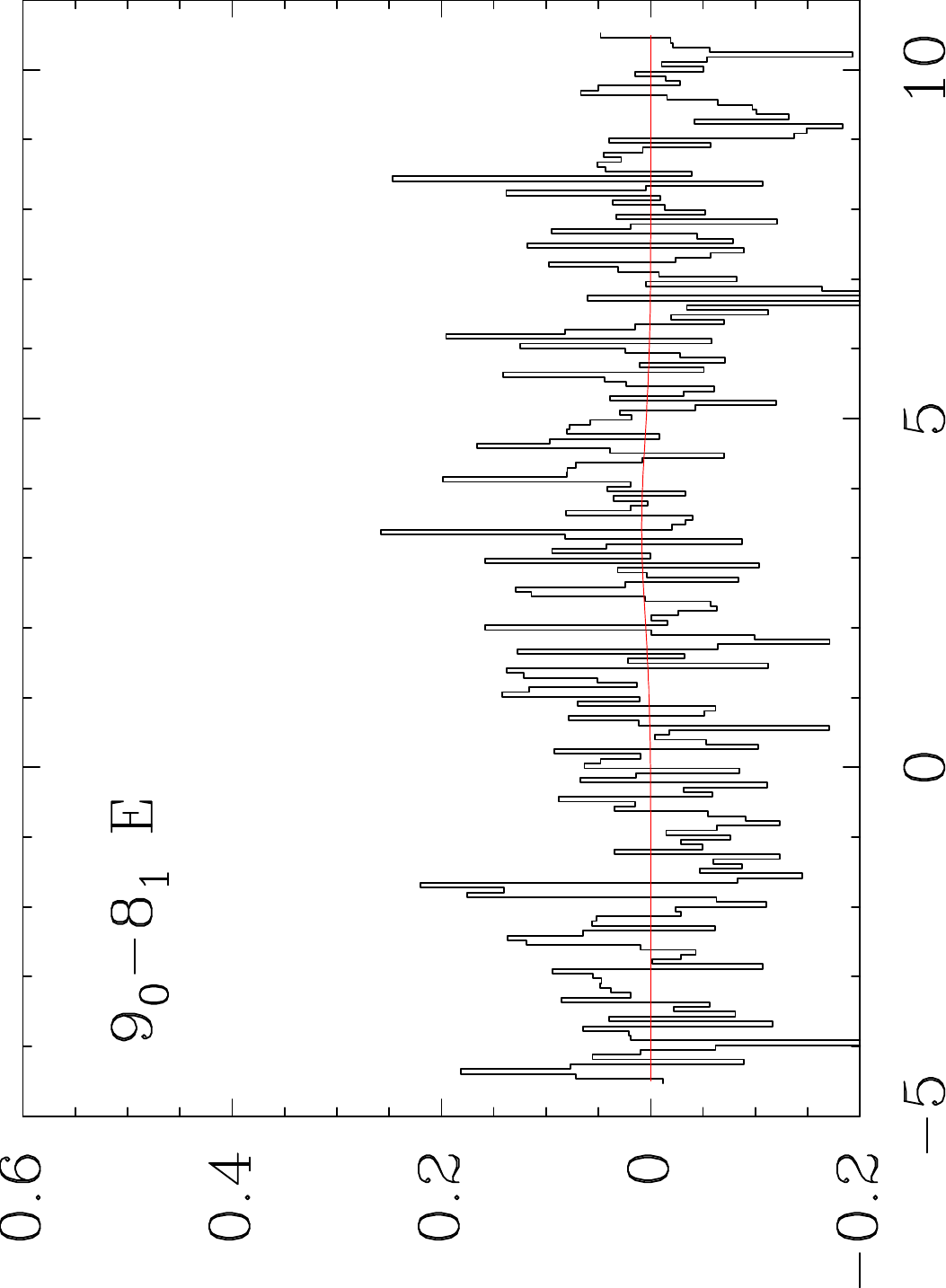}
\end{minipage}
\hspace{11mm}
\begin{minipage}[b]{0.25\textwidth}
    \includegraphics[width=\textwidth,angle=-90]{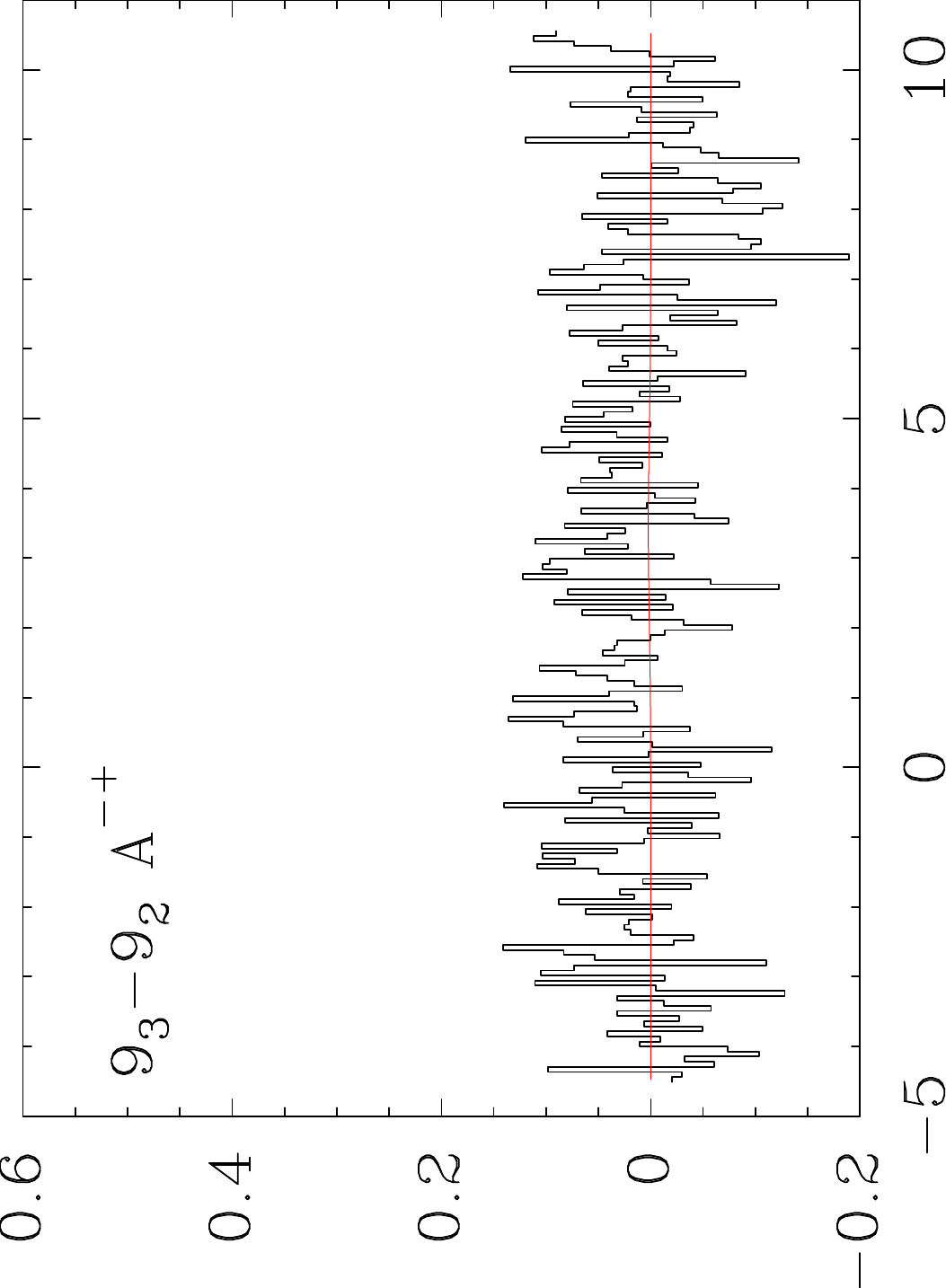}
\end{minipage}

\vskip 1mm
\begin{minipage}[b]{0.25\textwidth}
    \includegraphics[width=\textwidth,angle=-90]{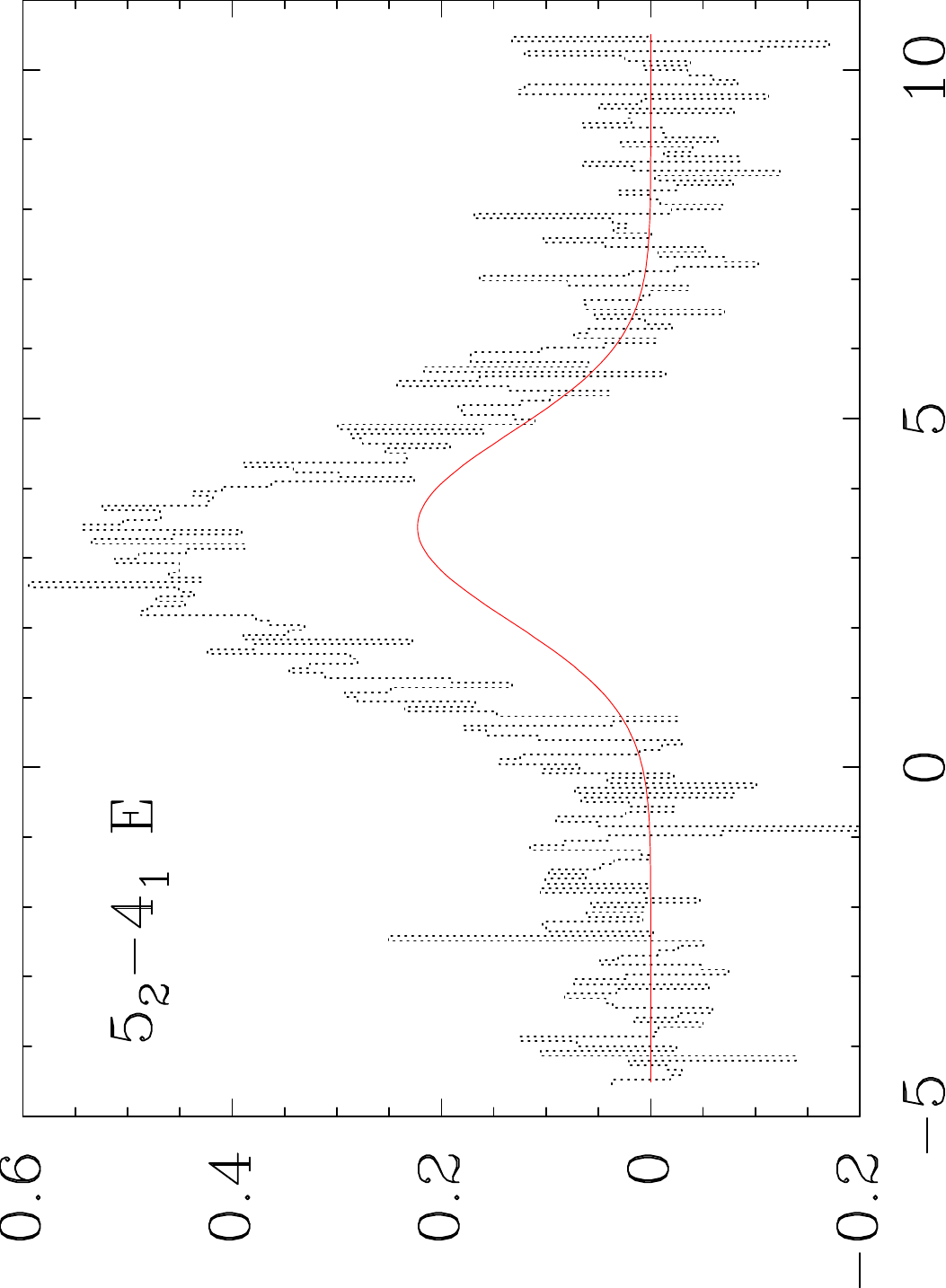}
\end{minipage}
\hspace{11mm}
\begin{minipage}[b]{0.25\textwidth}
    \includegraphics[width=\textwidth,angle=-90]{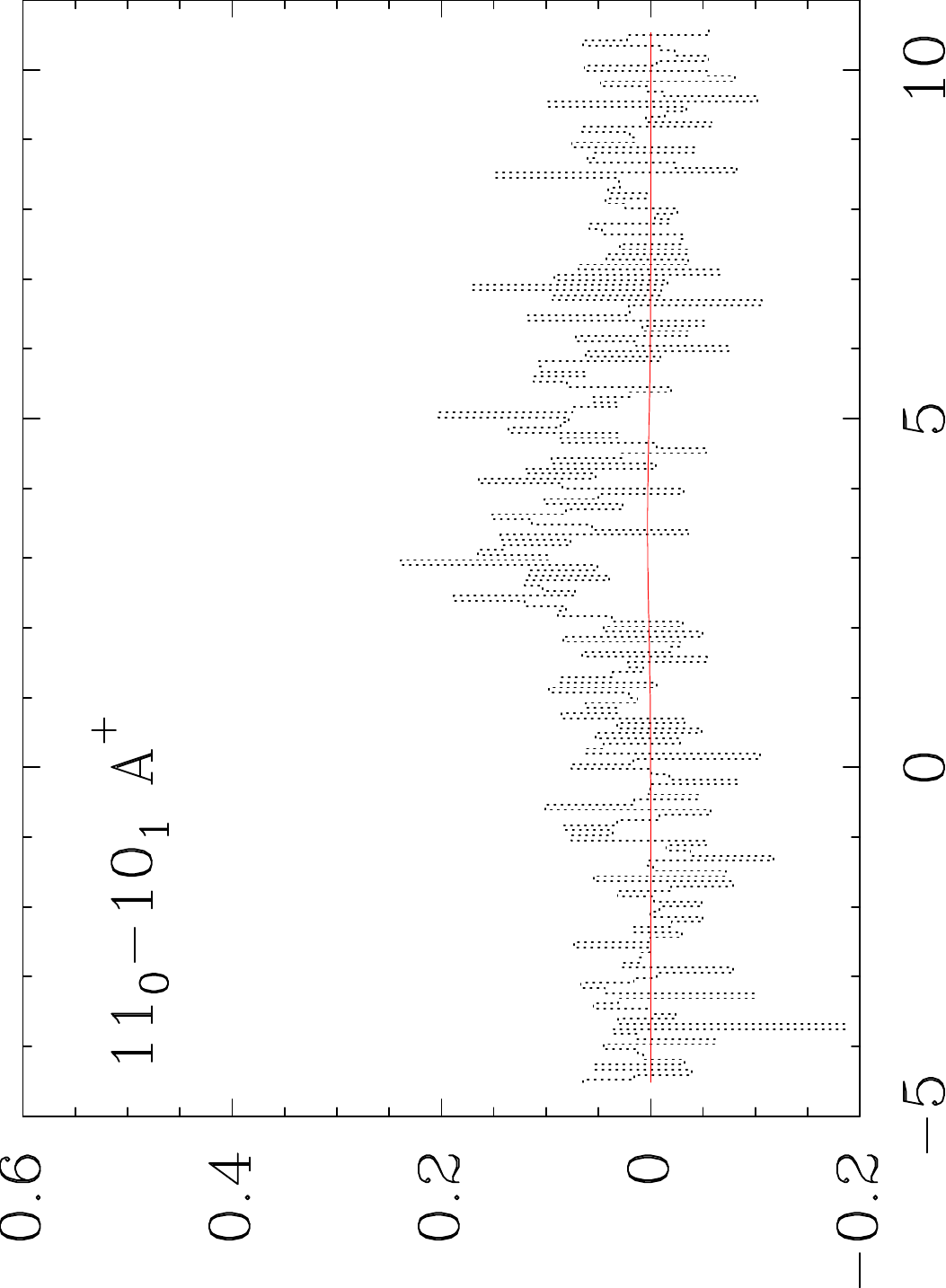}
\end{minipage}
\hspace{11mm}
\begin{minipage}[b]{0.25\textwidth}
    \includegraphics[width=\textwidth,angle=-90]{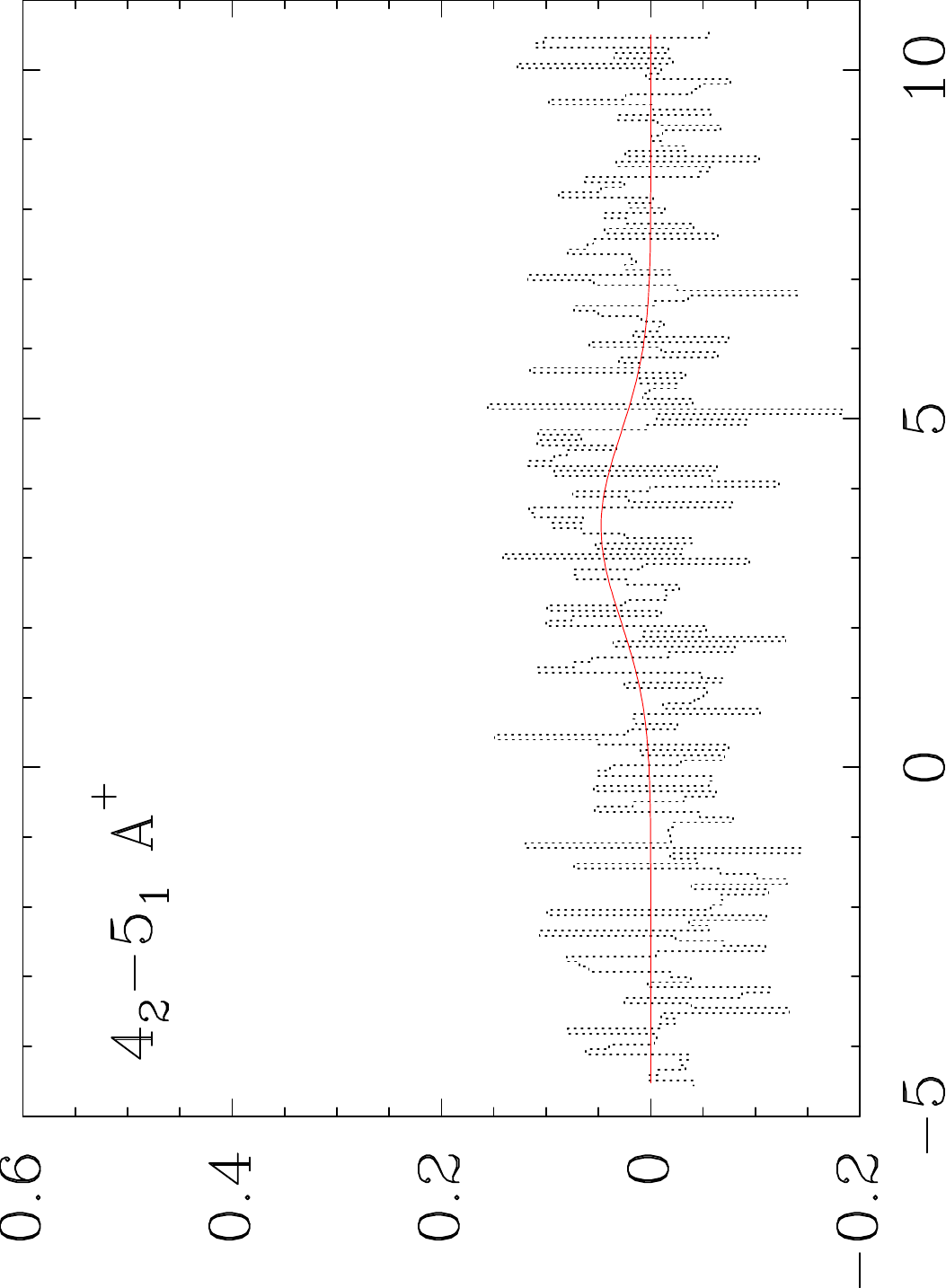}
\end{minipage}

\caption{\footnotesize
Results of an LTE analysis of CH$_3$OH lines observed toward G268.42($0'',-8''$), performed using the SLIM (MADCUBA) software.
See the caption for Fig.~\ref{fig:G340_ch3oh}.
}
\label{fig:G268_ch3oh1}
\end{figure}

\begin{figure}[h!]

\begin{minipage}[b]{0.25\textwidth}
    \includegraphics[width=\textwidth,angle=-90]{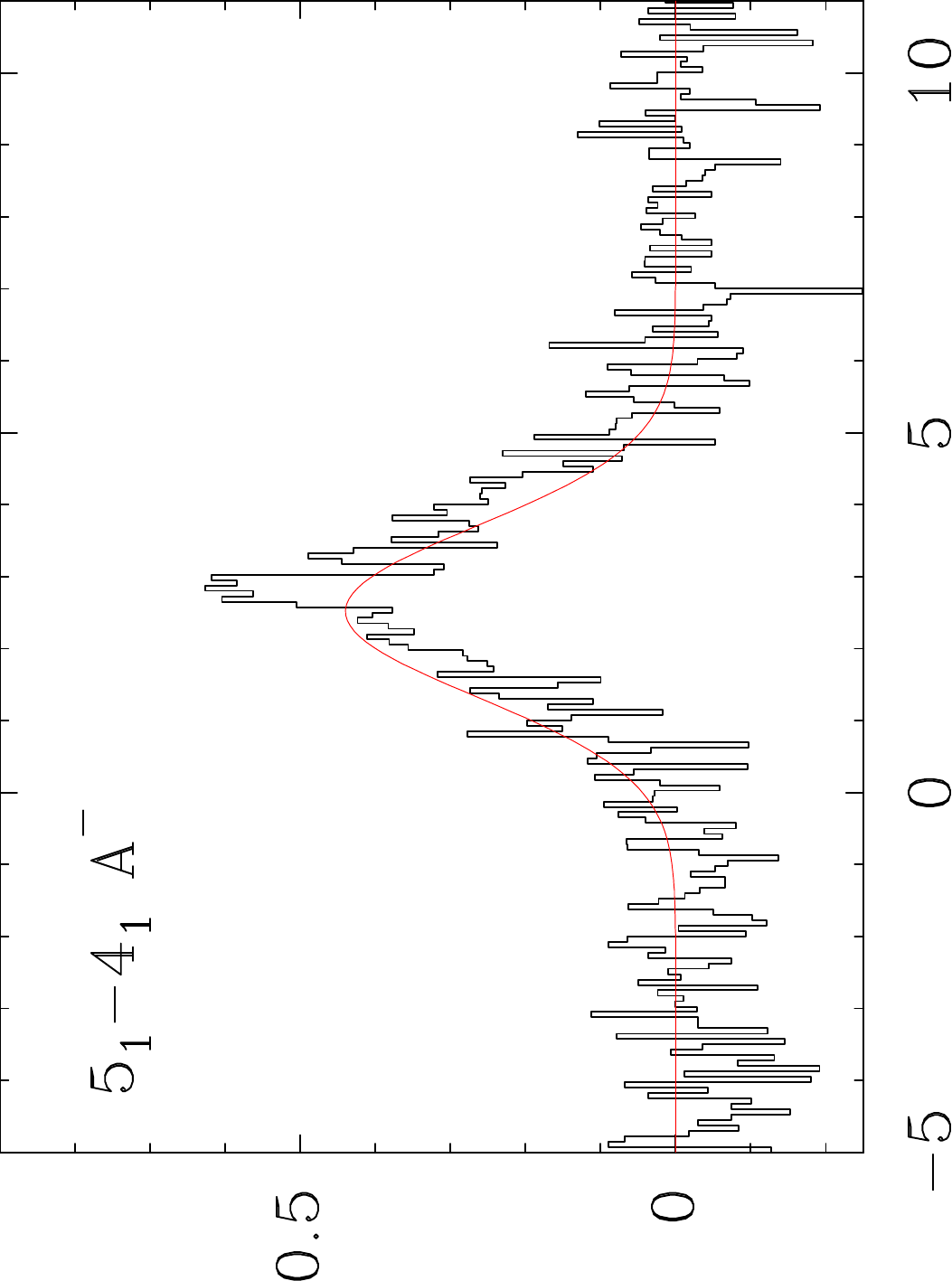}
\end{minipage}
\hspace{11mm}
\begin{minipage}[b]{0.25\textwidth}
    \includegraphics[width=\textwidth,angle=-90]{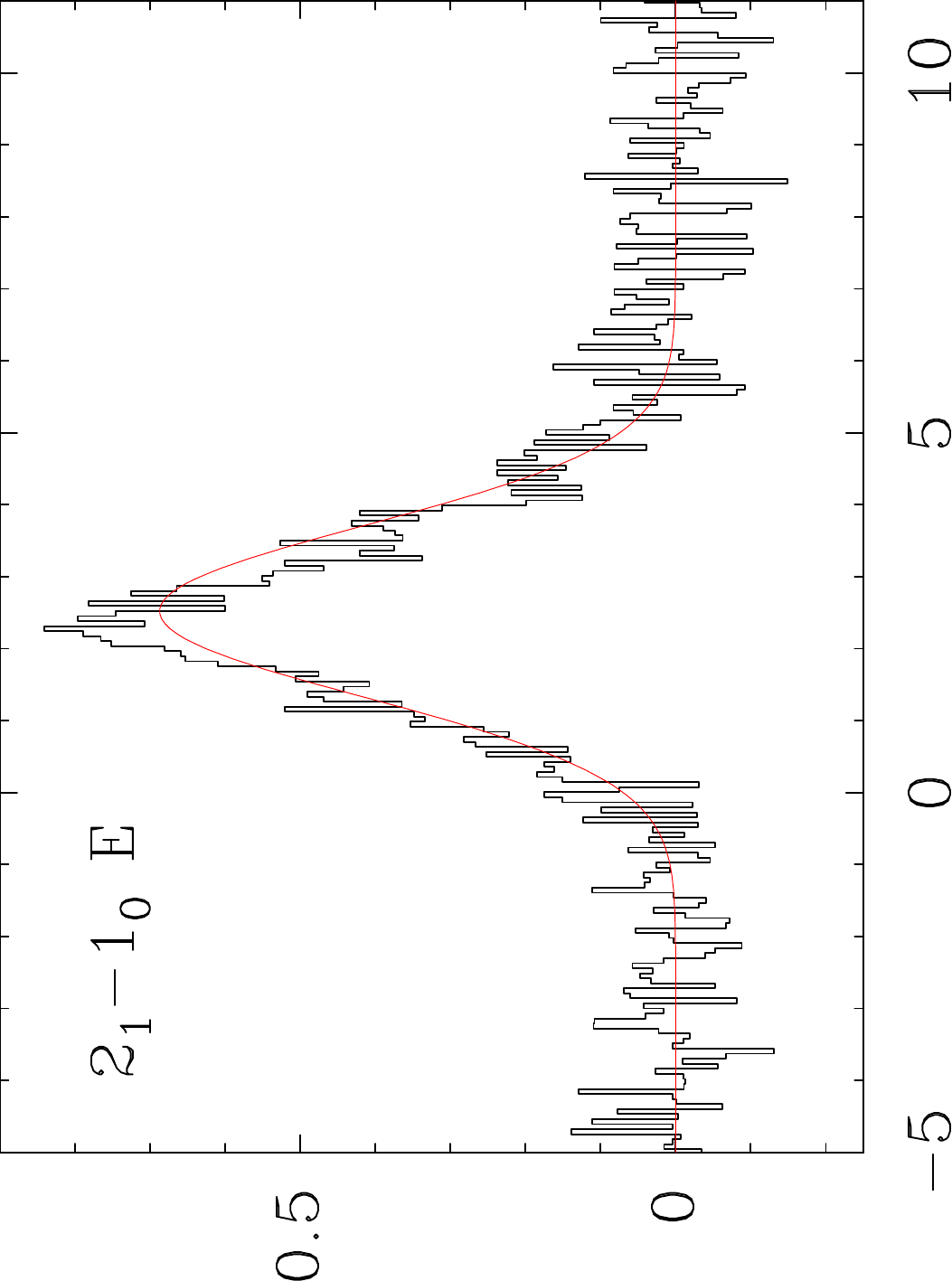}
\end{minipage}
\hspace{11mm}
\begin{minipage}[b]{0.25\textwidth}
    \includegraphics[width=\textwidth,angle=-90]{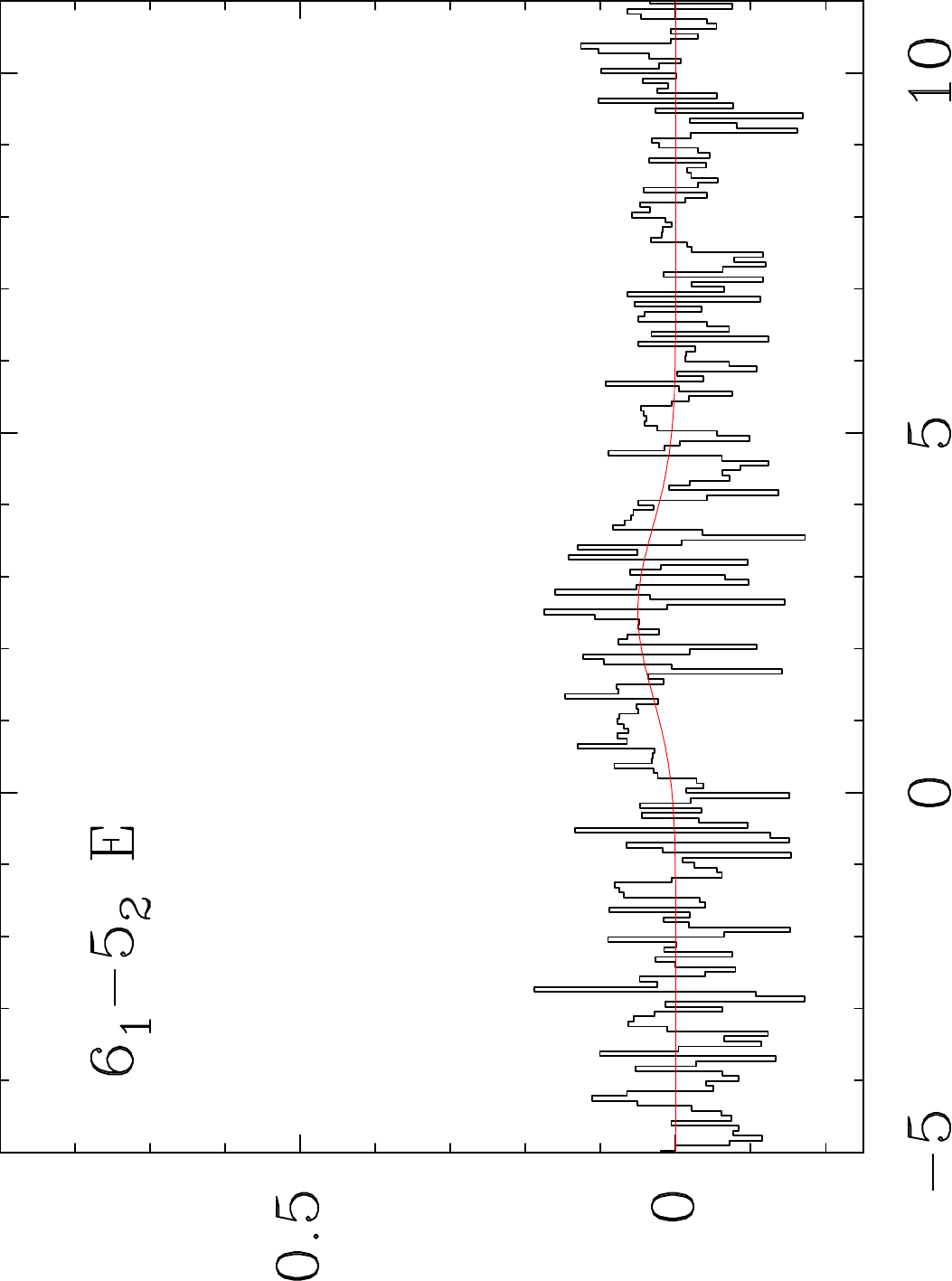}
\end{minipage}

\vskip 1mm
\begin{minipage}[b]{0.25\textwidth}
    \includegraphics[width=\textwidth,angle=-90]{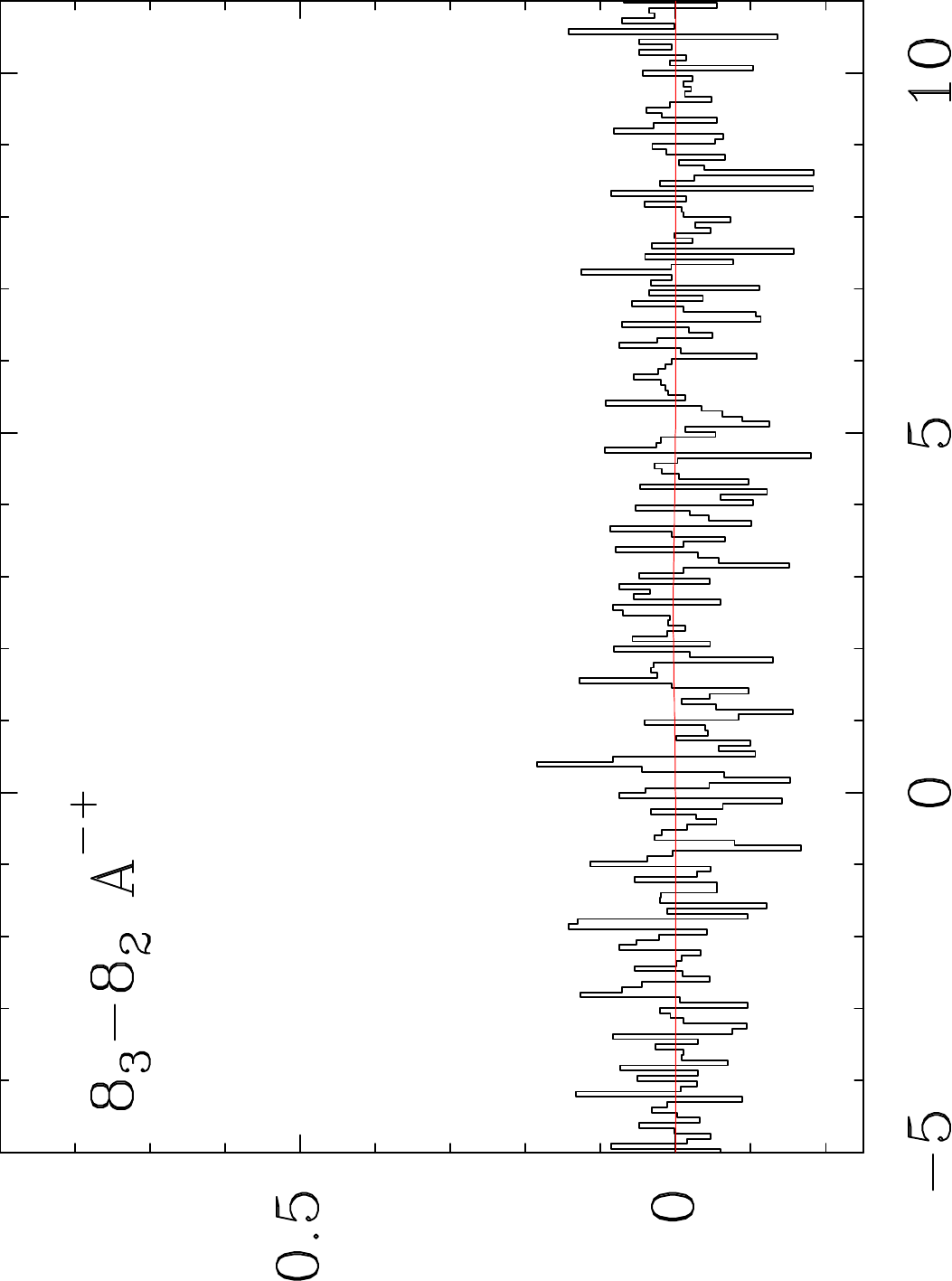}
\end{minipage}
\hspace{11mm}
\begin{minipage}[b]{0.25\textwidth}
    \includegraphics[width=\textwidth,angle=-90]{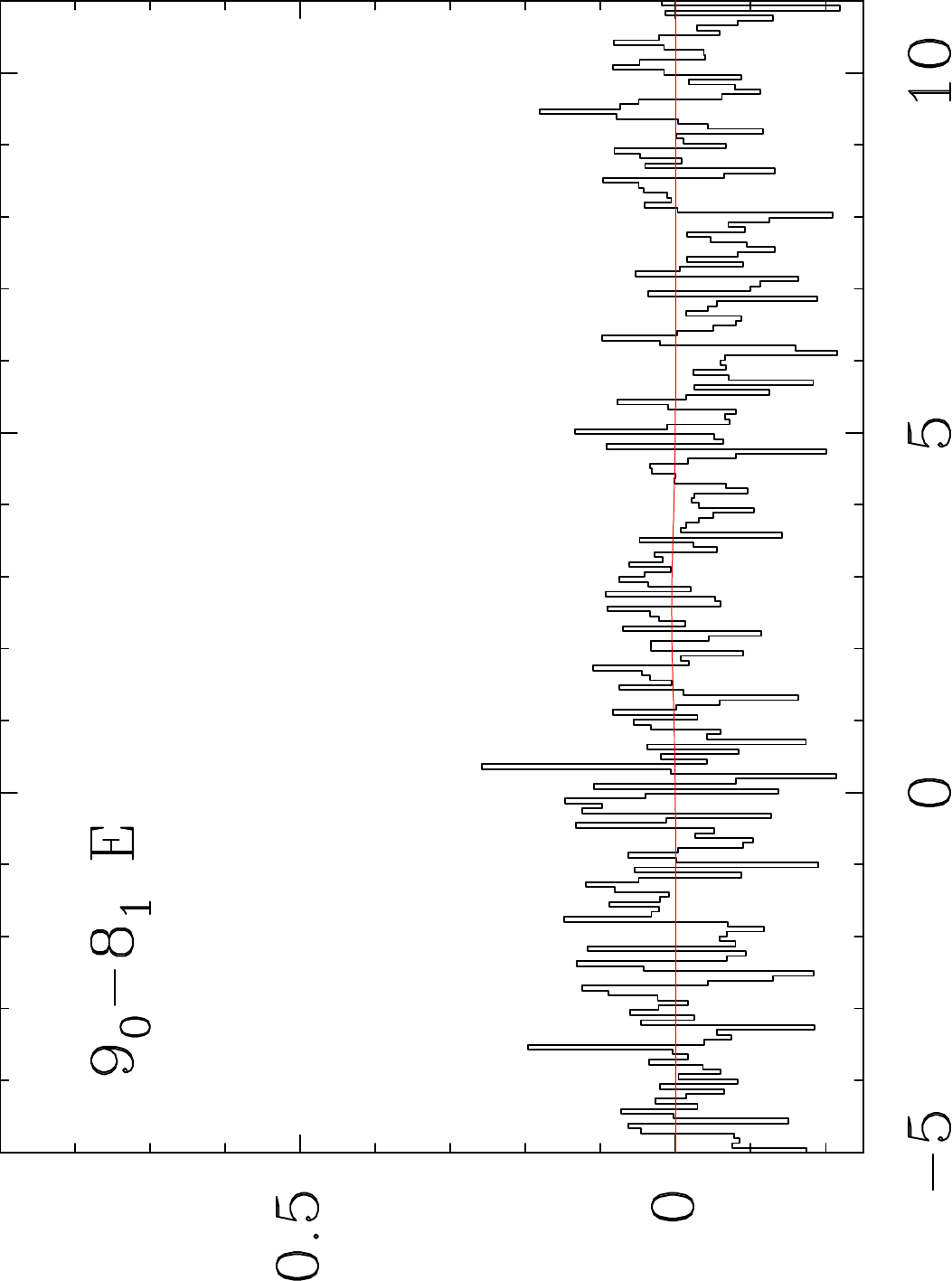}
\end{minipage}
\hspace{11mm}
\begin{minipage}[b]{0.25\textwidth}
    \includegraphics[width=\textwidth,angle=-90]{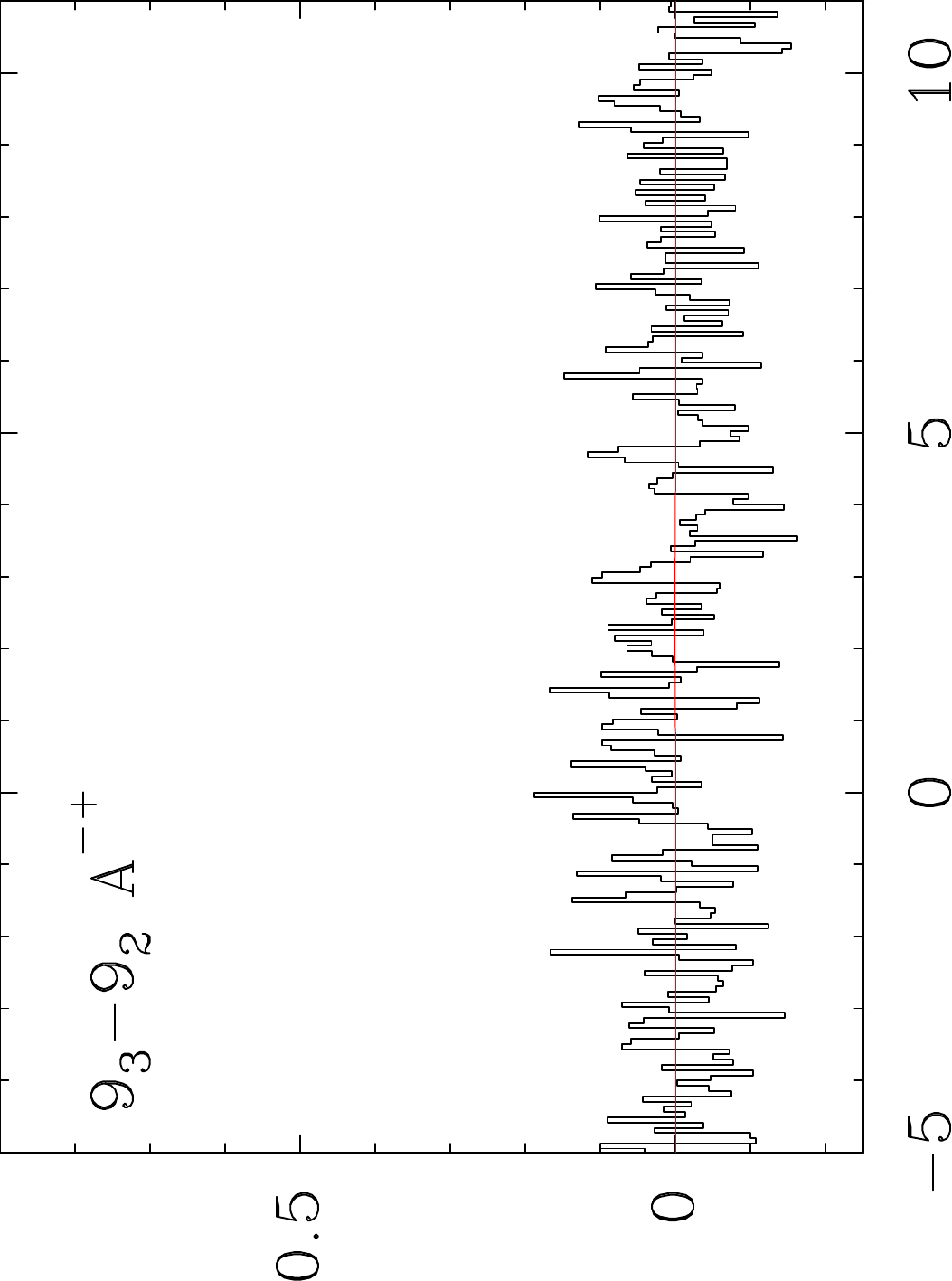}
\end{minipage}

\vskip 1mm
\begin{minipage}[b]{0.25\textwidth}
    \includegraphics[width=\textwidth,angle=-90]{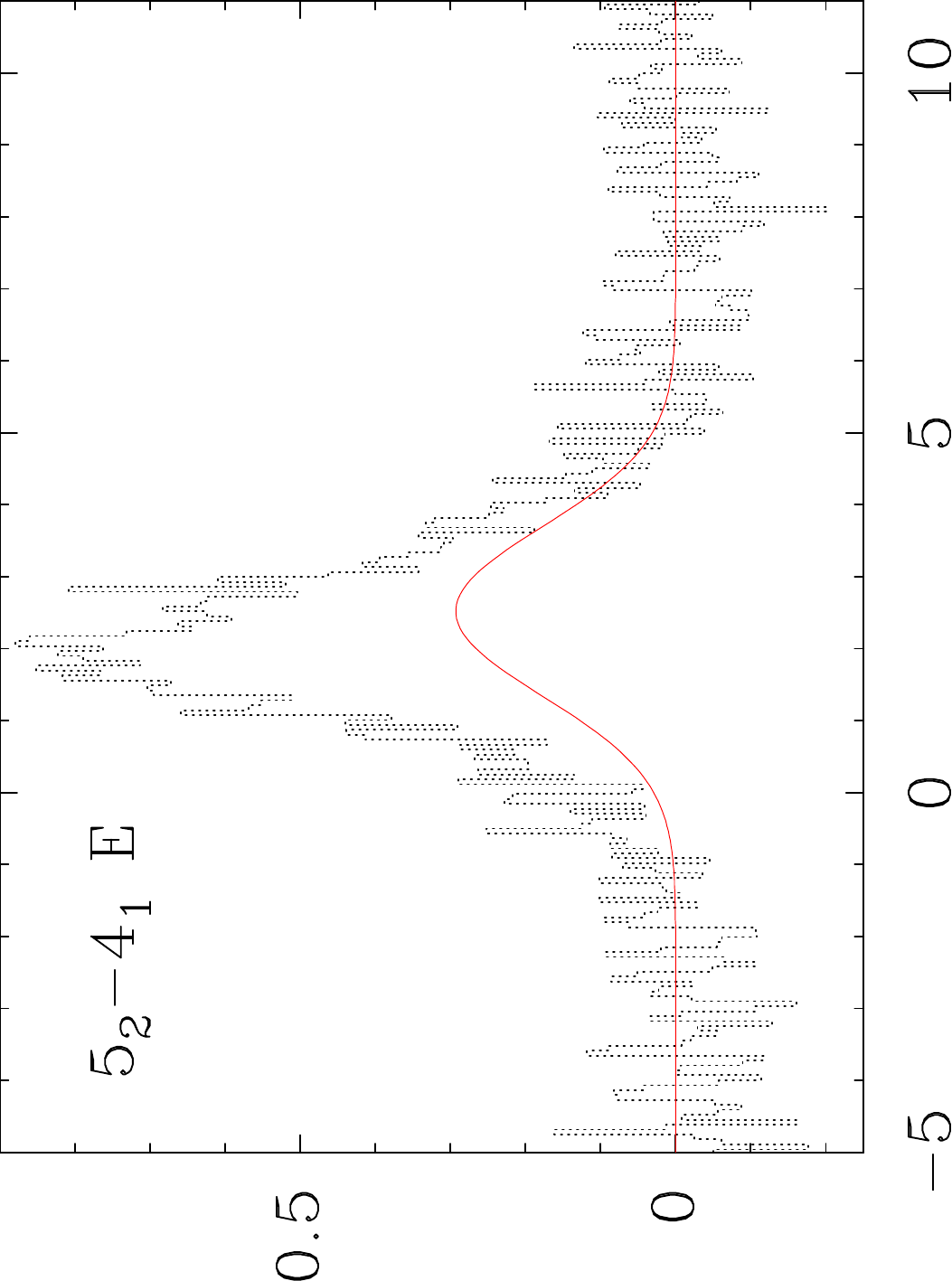}
\end{minipage}
\hspace{11mm}
\begin{minipage}[b]{0.25\textwidth}
    \includegraphics[width=\textwidth,angle=-90]{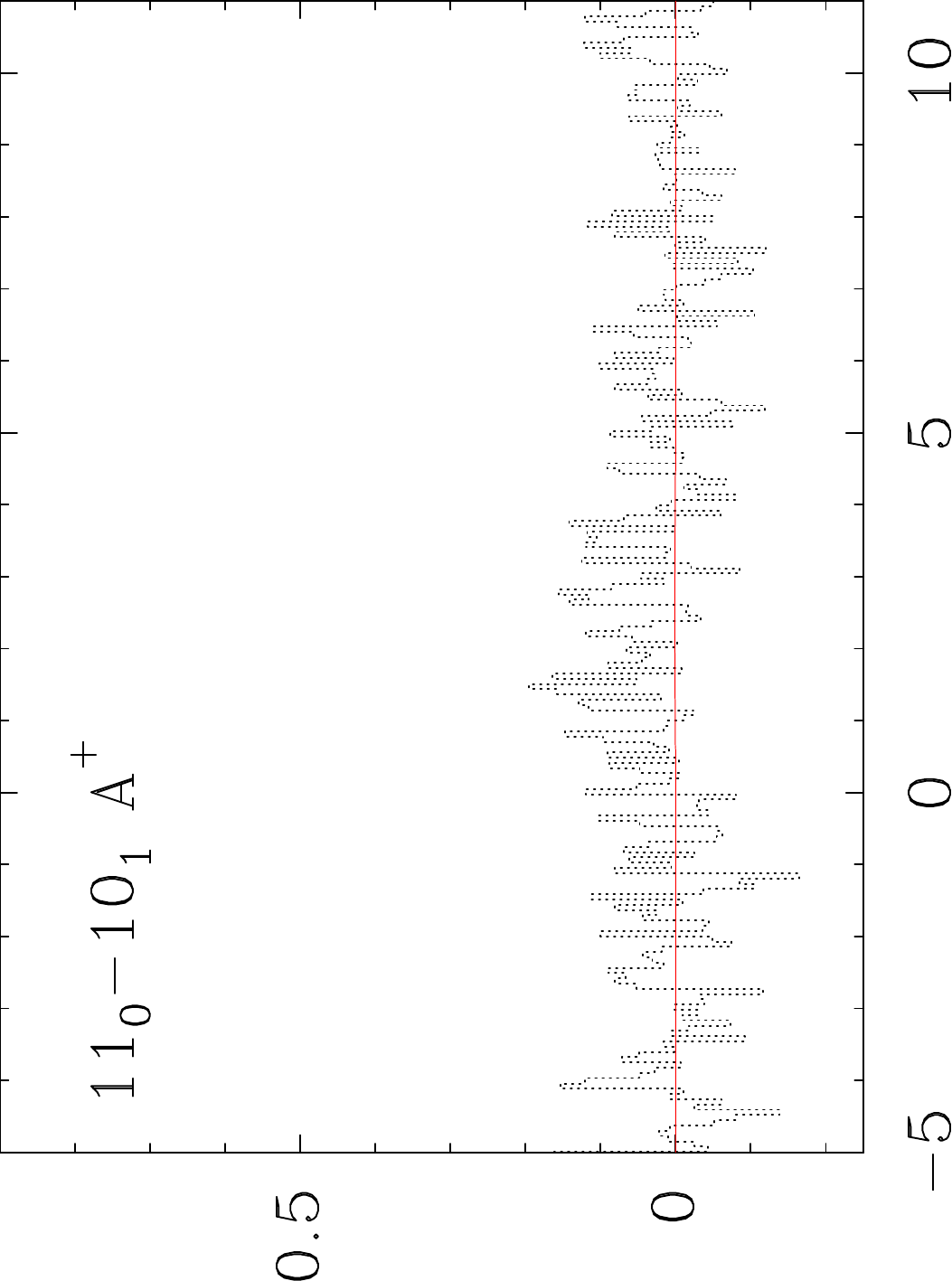}
\end{minipage}
\hspace{11mm}
\begin{minipage}[b]{0.25\textwidth}
    \includegraphics[width=\textwidth,angle=-90]{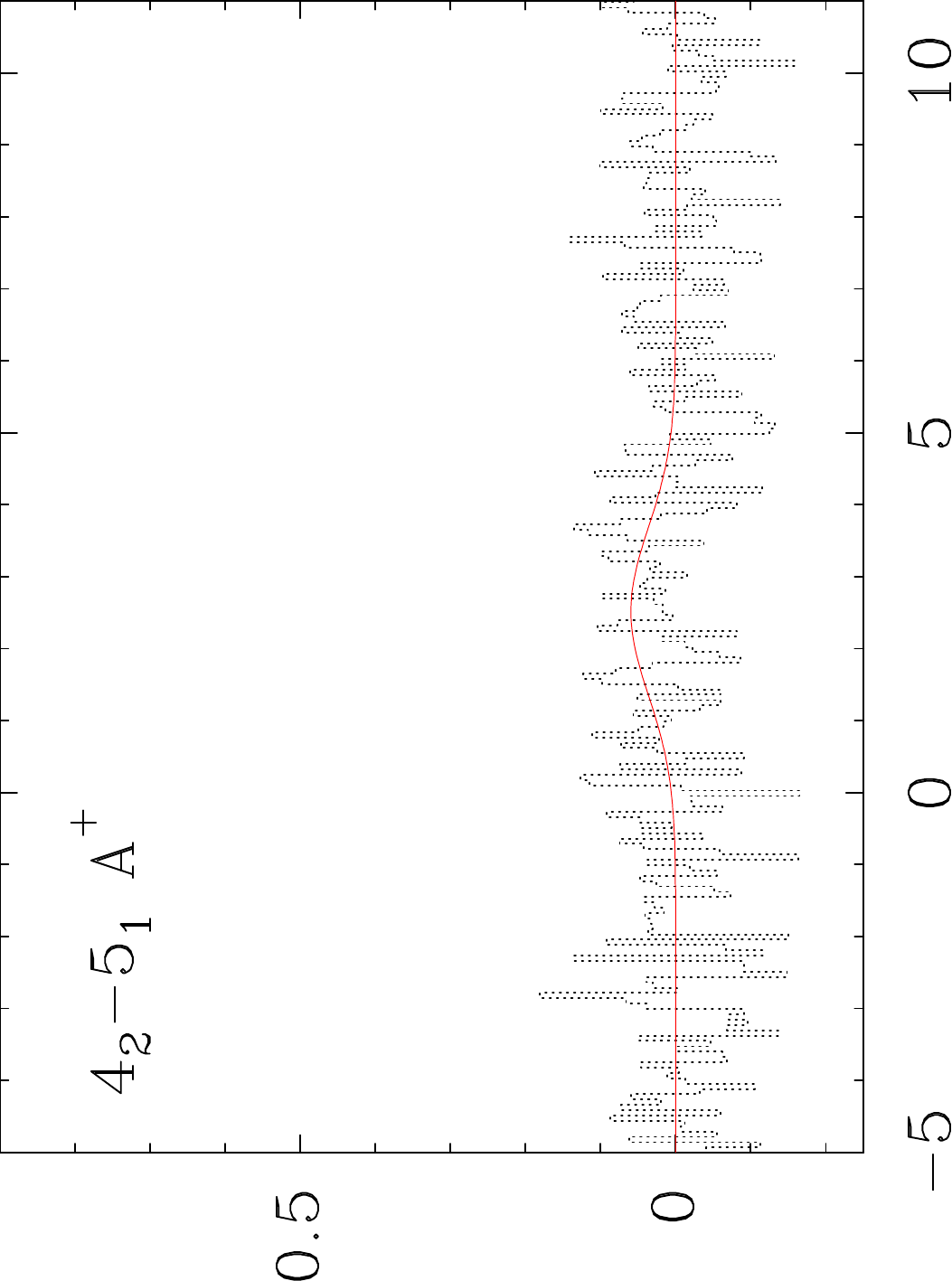}
\end{minipage}

\caption{\footnotesize
Results of an LTE analysis using the SLIM (MADCUBA) program for CH$_3$OH lines observed toward G268.42($-24'',16''$).
See the description for Fig.~\ref{fig:G340_ch3oh}.
}
\label{fig:G268_ch3oh2}
\end{figure}

\begin{figure}[h!]

\begin{minipage}[b]{0.25\textwidth}
    \includegraphics[width=\textwidth,angle=-90]{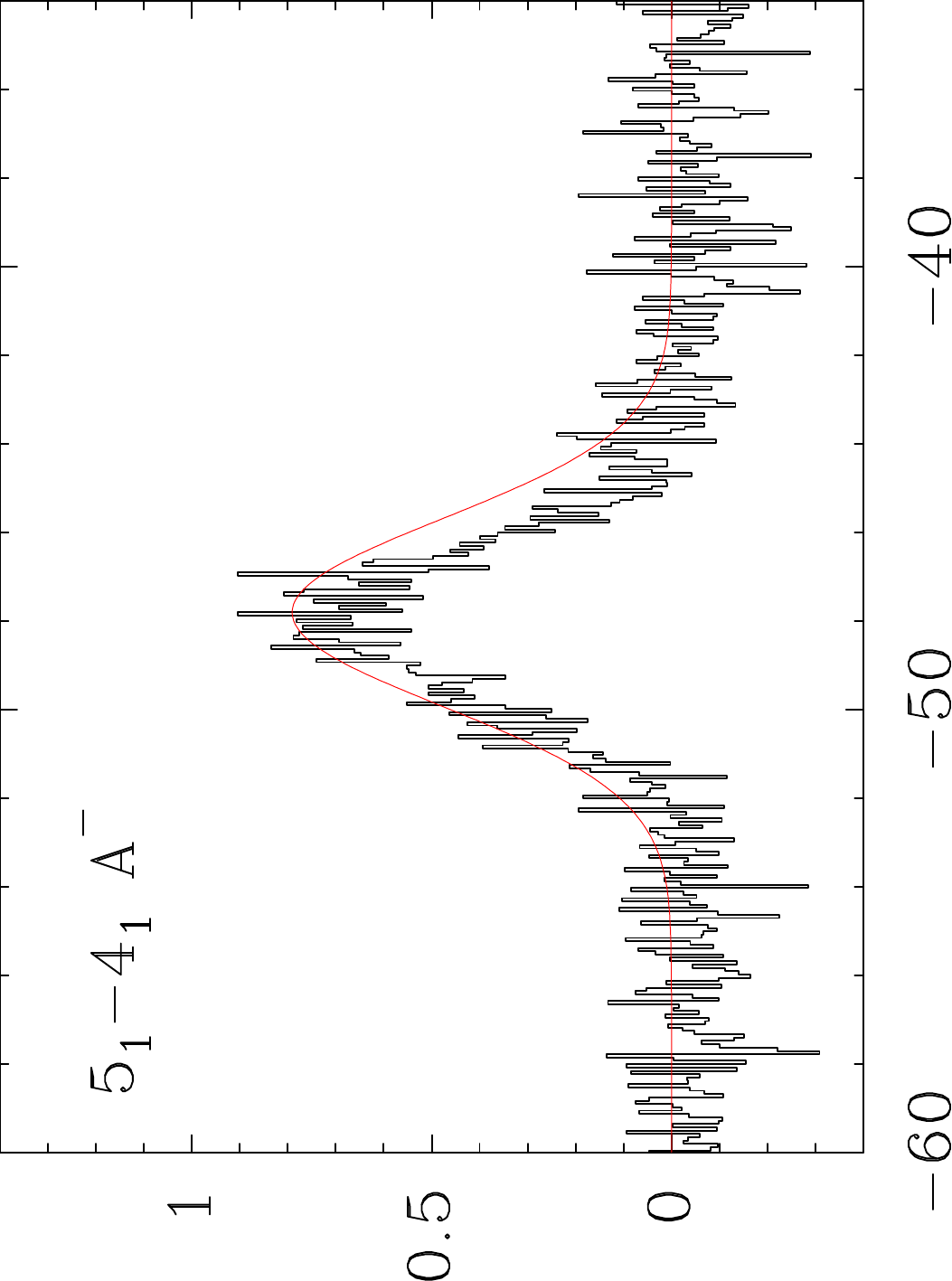}
\end{minipage}
\hspace{11mm}
\begin{minipage}[b]{0.25\textwidth}
    \includegraphics[width=\textwidth,angle=-90]{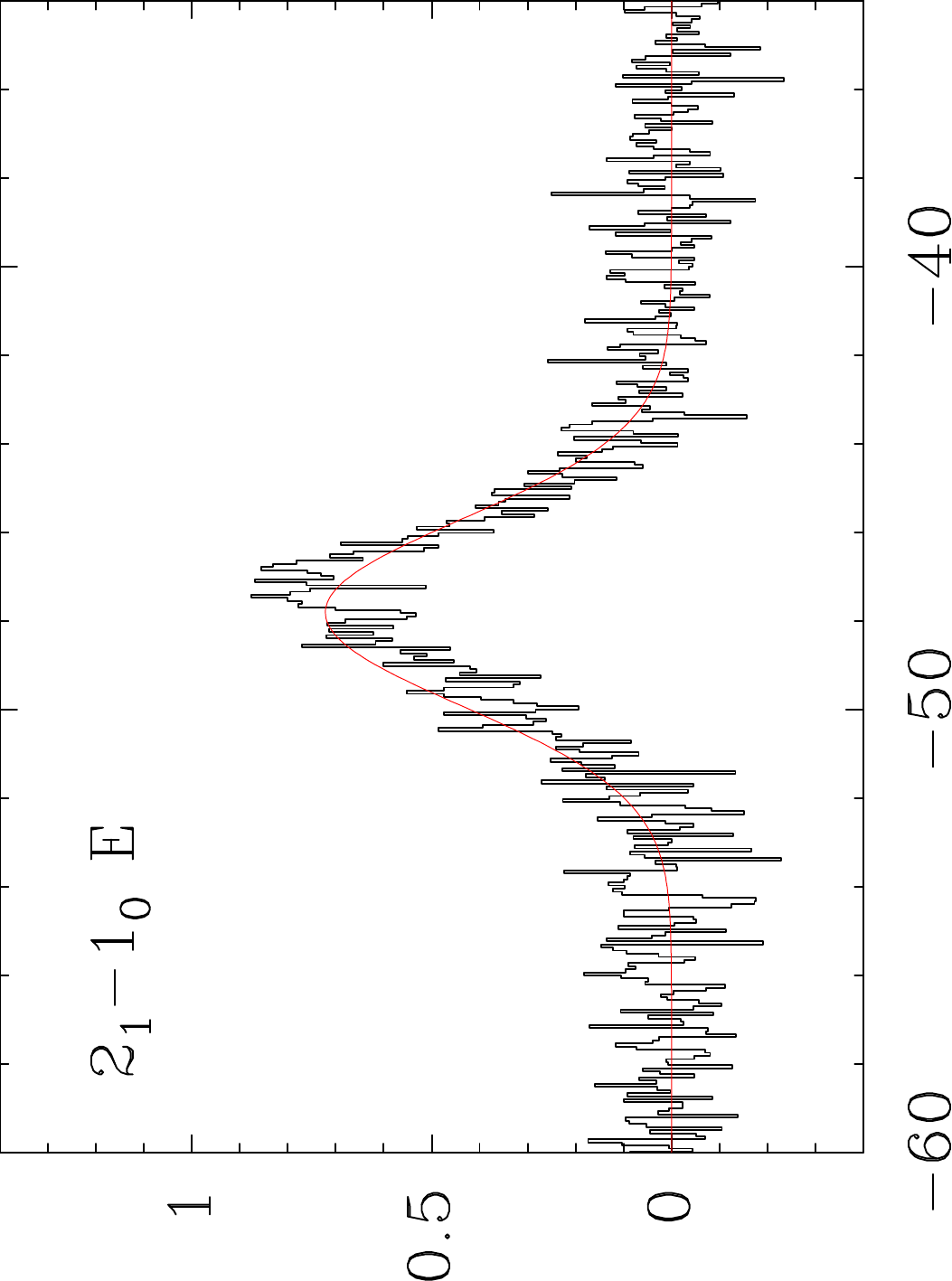}
\end{minipage}
\hspace{11mm}
\begin{minipage}[b]{0.25\textwidth}
    \includegraphics[width=\textwidth,angle=-90]{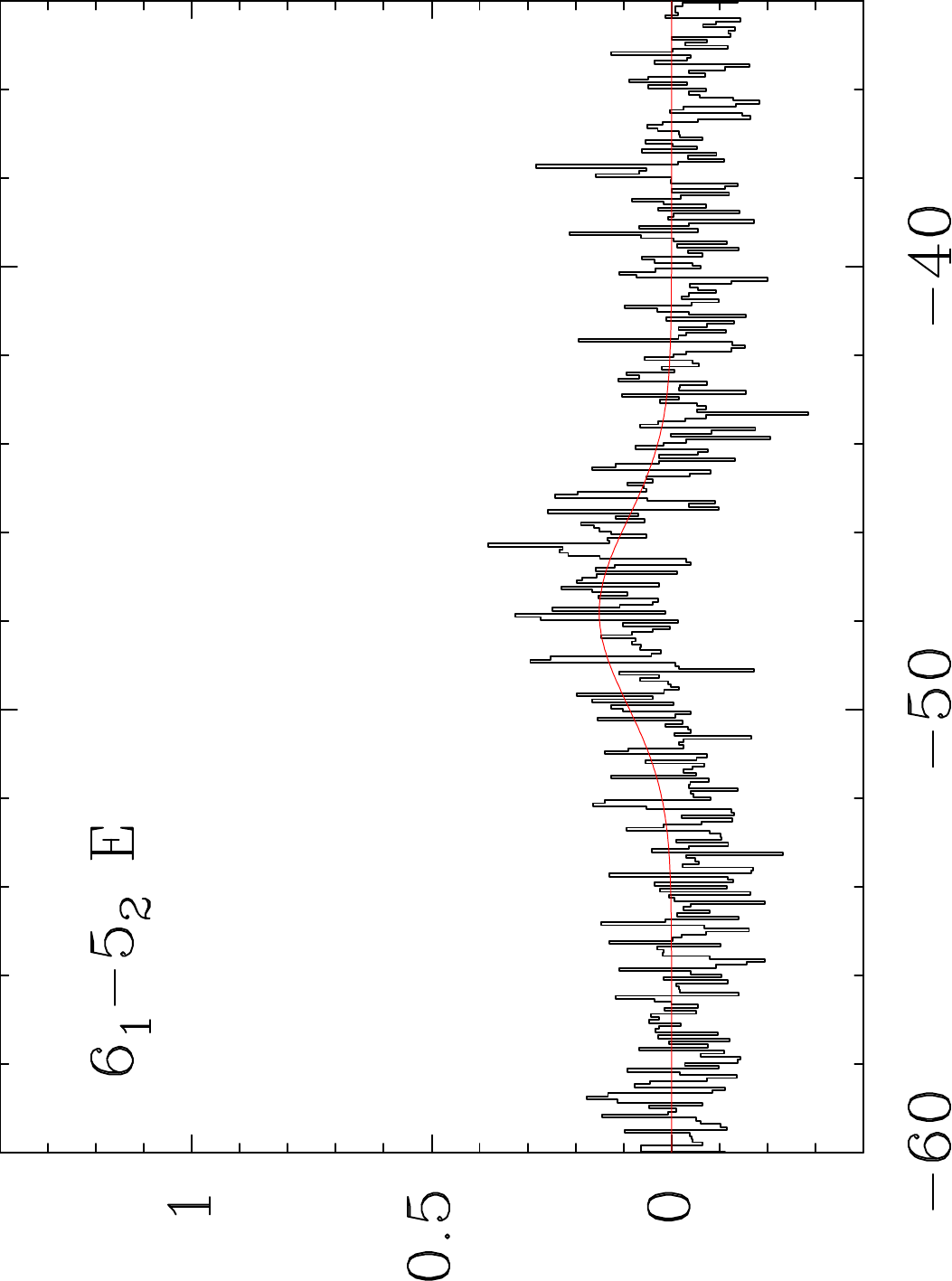}
\end{minipage}

\vskip 1mm
\begin{minipage}[b]{0.25\textwidth}
    \includegraphics[width=\textwidth,angle=-90]{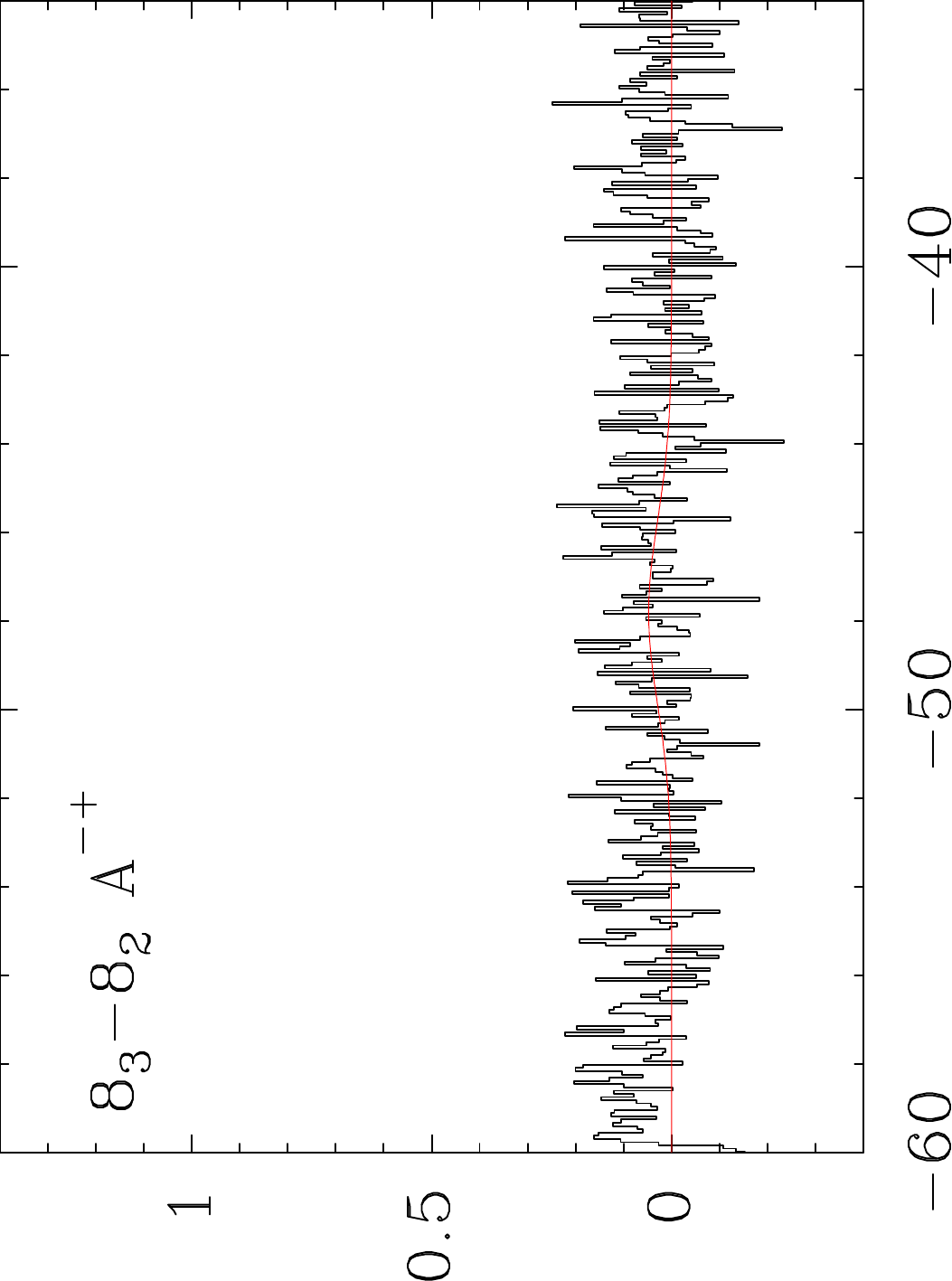}
\end{minipage}
\hspace{11mm}
\begin{minipage}[b]{0.25\textwidth}
    \includegraphics[width=\textwidth,angle=-90]{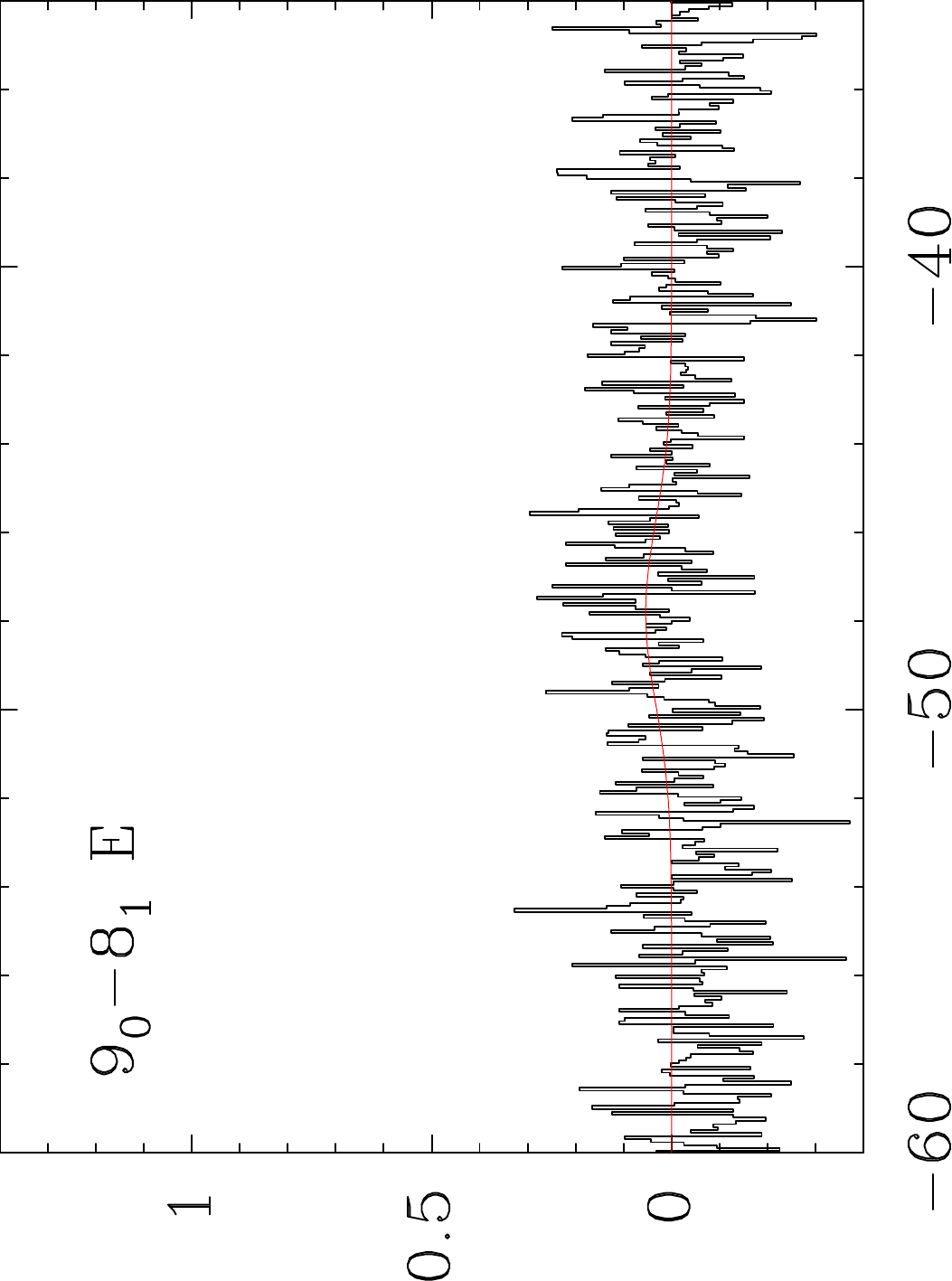}
\end{minipage}
\hspace{11mm}
\begin{minipage}[b]{0.25\textwidth}
    \includegraphics[width=\textwidth,angle=-90]{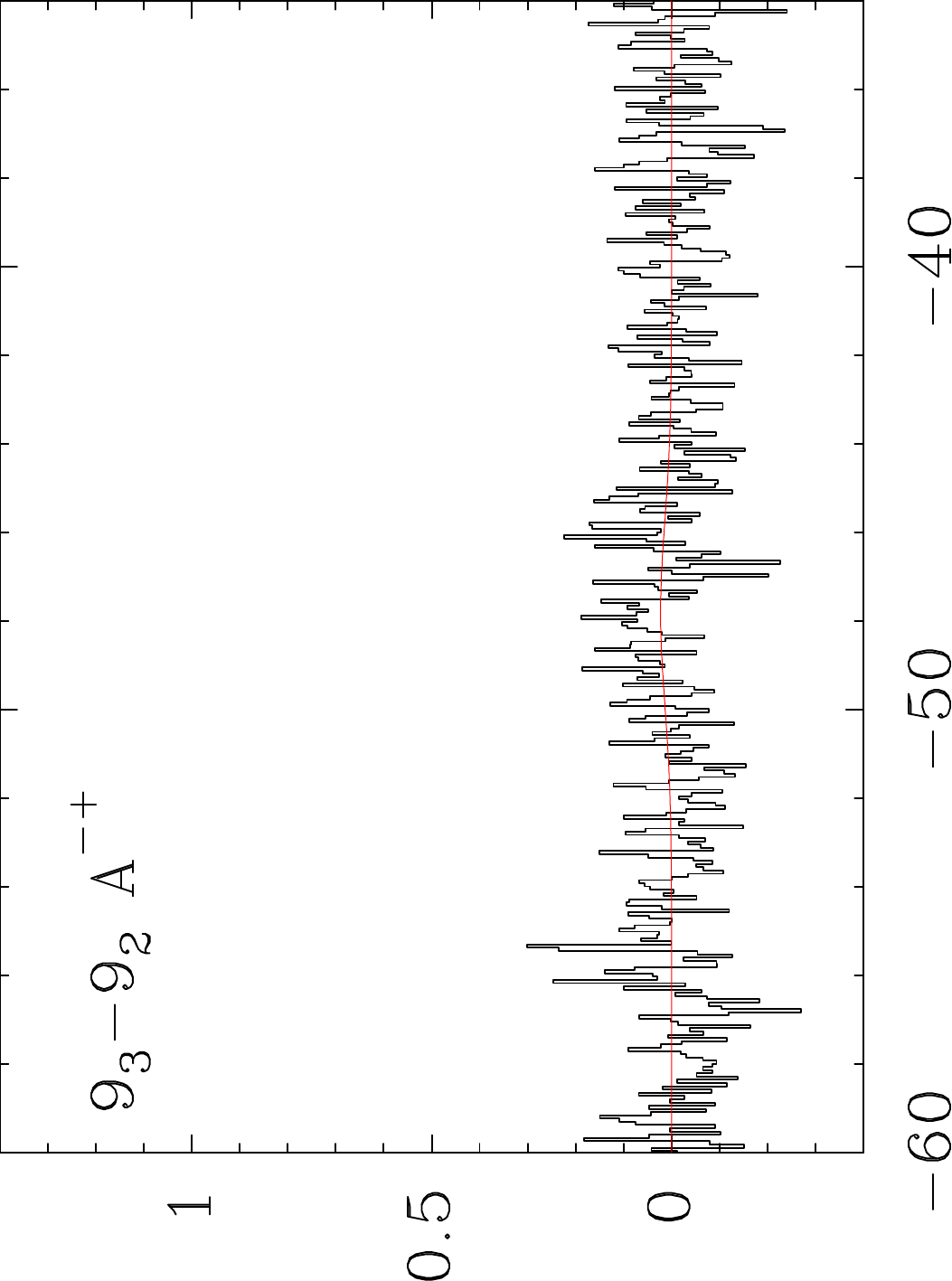}
\end{minipage}

\vskip 1mm
\begin{minipage}[b]{0.25\textwidth}
    \includegraphics[width=\textwidth,angle=-90]{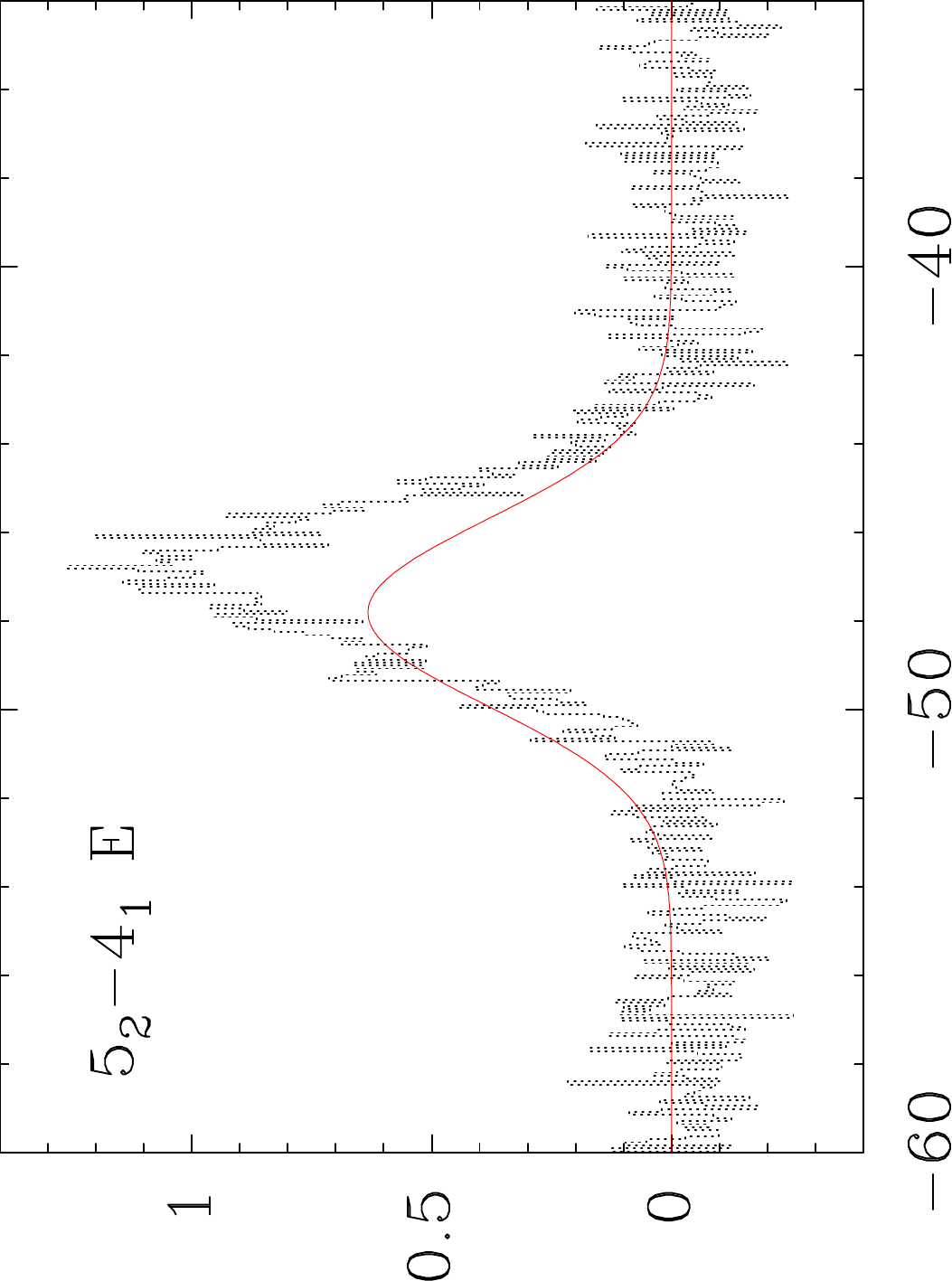}
\end{minipage}
\hspace{11mm}
\begin{minipage}[b]{0.25\textwidth}
    \includegraphics[width=\textwidth,angle=-90]{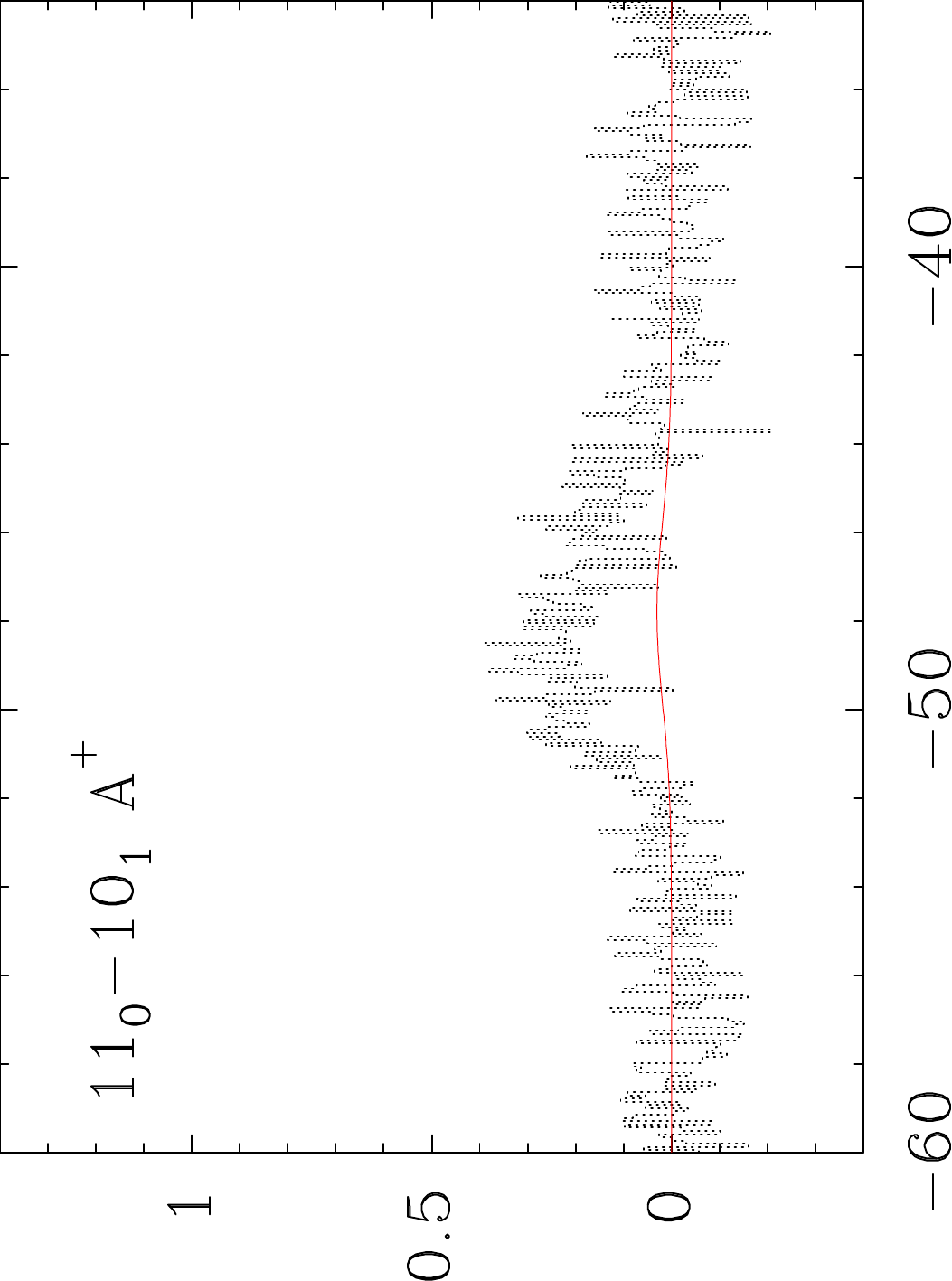}
\end{minipage}
\hspace{11mm}
\begin{minipage}[b]{0.25\textwidth}
    \includegraphics[width=\textwidth,angle=-90]{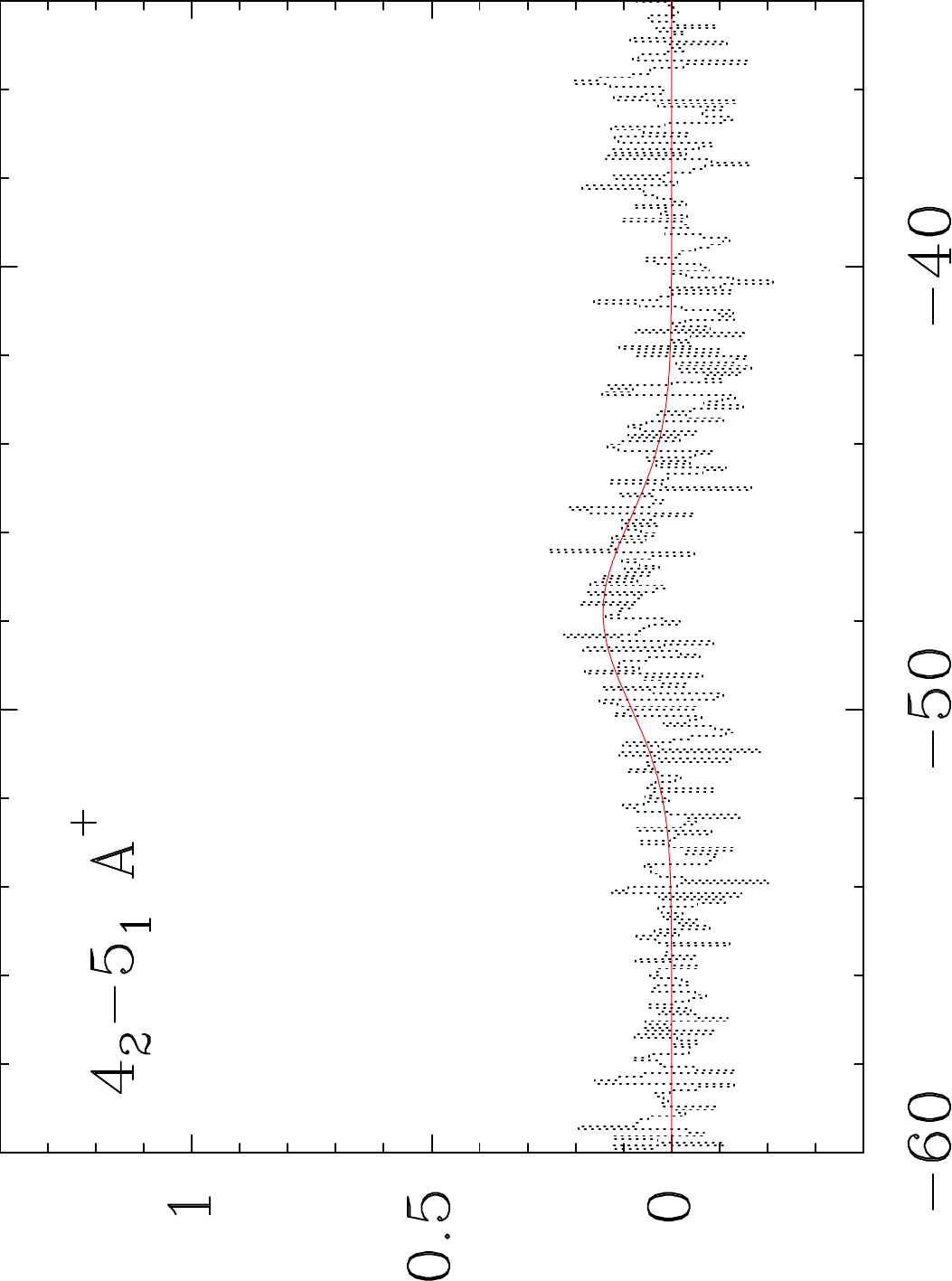}
\end{minipage}


\caption{\footnotesize
Results of an LTE analysis of CH$_3$OH lines observed toward G328.567($0'',0''$), performed using the SLIM (MADCUBA) software.
See the description for Fig.~\ref{fig:G340_ch3oh}.
}
\label{fig:G328_ch3oh}
\end{figure}

\end{document}